\documentclass[11pt,a4paper]{article}
\usepackage[T1]{fontenc}
\usepackage{lmodern}
\usepackage[margin=28mm]{geometry}
\usepackage{amsmath,amssymb,amsthm,mathrsfs,mathtools,booktabs,array,microtype}
\usepackage{xcolor}
\usepackage{enumitem}
\usepackage{tikz}
\usepackage{graphicx,rotating}
\usetikzlibrary{arrows.meta,decorations.pathmorphing,positioning,calc}
\usepackage[colorlinks=true,linkcolor=blue!45!black,citecolor=blue!45!black,urlcolor=blue!45!black]{hyperref}
\numberwithin{equation}{section}
\newtheorem{theorem}{Theorem}[section]
\newtheorem{proposition}[theorem]{Proposition}
\newtheorem{lemma}[theorem]{Lemma}
\newtheorem{corollary}[theorem]{Corollary}
\theoremstyle{definition}

\newtheorem{definition}[theorem]{Definition}
\theoremstyle{remark}
\newtheorem{remark}[theorem]{Remark}
\newcommand{\Q}{\mathbb Q}
\newcommand{\C}{\mathbb C}
\newcommand{\eps}{\epsilon}
\newcommand{\vblk}{{v_{\mathrm{blk}}}}
\newcommand{\dd}{\mathrm d}
\newcommand{\D}{\Delta}
\newcommand{\PP}{\mathrm{PP}}
\newcommand{\Z}{\mathbb Z}
\newcommand{\R}{\mathbb R}
\newcommand{\XH}{X_{H}}
\newcommand{\Ysix}{Y_{6d}}
\newcommand{\Xsix}{X_{6d}}
\newcommand{\spc}{\operatorname{sp}}
\newcommand{\Res}{\operatorname{Res}}
\newcommand{\wt}{\operatorname{wt}}
\newcommand{\Disc}{\operatorname{disc}}
\newcommand{\calF}{\mathcal F}
\newcommand{\Bern}{\mathbb B}
\newcommand{\calN}{\mathcal N}
\newcommand{\prop}{\mathrm{prop}}
\newcommand{\Vir}{\mathrm{Vir}}
\newcommand{\raw}{\mathrm{raw}}

\allowdisplaybreaks[2]
 \title{Refined Argyres--Douglas free energies from geometry,\\
matrix models and irregular blocks}
\author{%
  Zhou Cheng$^{1}$ \quad Babak Haghighat$^{2,3}$ \quad Raphael Senghaas$^{3}$\\[0.8em]
   {\small $^{1}$Qiuzhen College, Tsinghua University, Beijing 100084, China}\\
  {\small $^{2}$Yau Mathematical Sciences Center (YMSC), Tsinghua University,
  Beijing 100084, China}\\
  {\small $^{3}$Beijing Institute of Mathematical Sciences and Applications
  (BIMSA), Beijing 101408, China}%
}
\date{}
\hypersetup{
  pdftitle={Refined Argyres-Douglas free energies from geometry, matrix models and irregular blocks},
  pdfauthor={Zhou Cheng, Babak Haghighat, Raphael Senghaas}
}
\begin{document}
\maketitle
\begin{abstract}
	We compute the refined free energies of the Argyres--Douglas chain
	$H_2\to H_1\to H_0$ from Seiberg--Witten geometry and formal matrix
	integrals. We embed the chain as limiting points in the moduli space of the mirror of the elliptic $(-3)$ Calabi--Yau threefold,
	and successively show that it supplies all four deformations of $H_2$. Continuing the light periods
	to large radius identifies their charges in the lattice of the
	six-dimensional $\mathfrak{su}(3)$ parent.
	At every genus $g\ge2$, the refined holomorphic anomaly equation,
	the full conifold gaps and decay at Coulomb infinity determine the
	free energy before a choice of electric cycle. These free energies
	are compatible with both decoupling limits.
	Without assuming AGT, we identify the rank-$2$ and rank-$3/2$
	irregular Virasoro blocks with the normalized Gaussian--Penner and
	two-cut cubic $\beta$-ensemble interactions, respectively, to all
	orders. We derive refined special geometry from the loop equations and prove that the Coulomb and coupling derivatives of the matrix-model free energies match those of the marked geometric amplitudes at every genus $g\ge2$.
	Restoring the Gaussian factors gives the marked geometric free energy
	at $H_1$. At $H_2$ a determinant depending only on the puncture mass
	and refinement remains. Its flavour charge has a compact surface
	component in our large-radius frame.
	At $H_0$ we prove the full conifold gap at general refinement for
	the Painlev\'e~I free energies of Iorgov, Iwaki, Lisovyy and Zhuravlov.
	We also prove their conjectured normalization of the rank-$5/2$ state
	and the genus expansion of its block at fixed filling, including the
	universal power of the expansion parameter. At $c=1$ the block gives
	the regular part of one formal Fourier coefficient of the tau function.
\end{abstract}
\setcounter{tocdepth}{1}
\tableofcontents

\section{Introduction}\label{sec:intro}
\begin{figure}[!htbp]\centering
	\begin{tikzpicture}[>=Stealth,font=\small,
			card/.style={rounded corners=2pt,align=center,text width=5.6cm,
					inner sep=5pt,minimum height=1.15cm},
			geom/.style={card,draw=blue!55!black,fill=blue!4},
			mat/.style={card,draw=teal!55!black,fill=teal!5},
			hdr/.style={font=\small\bfseries,align=center},
			obsarrow/.style={->,line width=.75pt},
			lab/.style={font=\scriptsize,align=left}]
		\node[hdr,text=blue!55!black] at (0,1.05) {Four dimensional field theory};
		\node[hdr,text=teal!55!black] at (7.2,1.05) {Two dimensional irregular CFT};
		\node[geom] (p) at (0,0) {Proper amplitude $F_g(S)$\\{\scriptsize from
		the Seiberg--Witten curve, conifold gaps, and decay condition}};
		\node[mat] (n) at (7.2,0) {Matrix-model partition function $\widehat Z = 1+\cdots$\\{\scriptsize (normalized irregular Virasoro block $\widehat{\calF}$)}};
		\node[geom] (a) at (0,-2.55) {Free energy $F_g(a)$};
		\node[mat] (z) at (7.2,-2.55) {Full matrix-model free energy $\log Z$};
		\draw[obsarrow] (p)--node[lab,right,xshift=3pt]{choice of an $A$-cycle\\(set $S=S_A$)}(a);
		\draw[obsarrow] (n)--node[lab,right,xshift=3pt]{restore saddle \&
			measure}(z);
		\node[font=\scriptsize\bfseries,align=center,inner xsep=6pt] (c) at
		(3.6,-4.2) {Compare at fixed $a$\\in common period units};
		\draw[obsarrow] (a.south) |- (c.west);
		\draw[obsarrow] (z.south) |- node[lab,pos=0.25,right,xshift=3pt]{extract $[\eps^{2g-2}]\log Z$} (c.east);
	\end{tikzpicture}
	\caption{The two routes at fixed $a$ for $H_2$ and $H_1$: geometry
		(left) and matrix model / irregular block (right). At $H_2$ the
		restored coefficient includes the puncture determinant $\Sigma_g$.}
	\label{fig:agt-roadmap}
\end{figure}
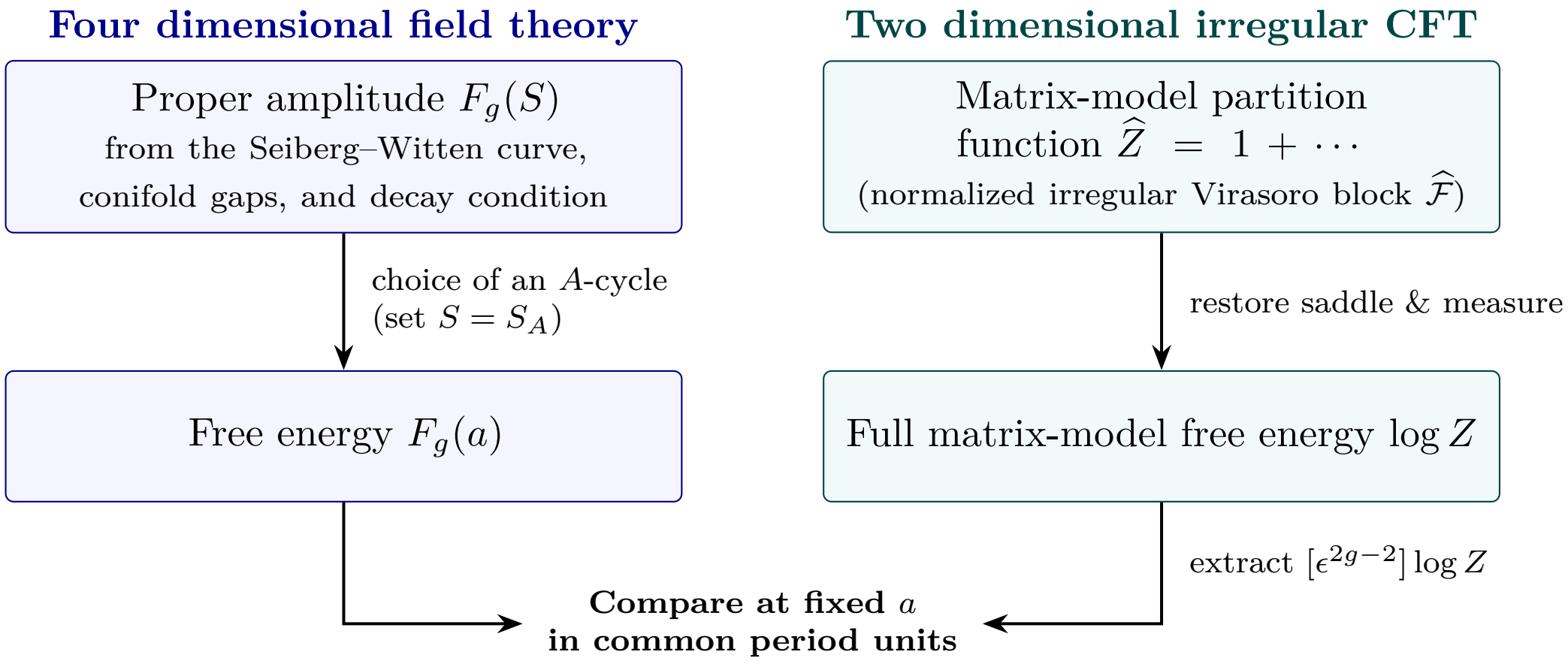

Four-dimensional $\mathcal{N} = 2$ superconformal field theories of
Argyres--Douglas type occupy a special place at the interface of gauge theory,
enumerative geometry, and two-dimensional field theory. Because they arise
at strongly coupled loci where mutually non-local dyons become simultaneously
massless, they admit no Lagrangian description and standard equivariant
localization methods for computing their $\Omega$-background BPS partition
functions are unavailable. The AGT correspondence \cite{AGT, GT} relates
four-dimensional $\mathcal{N} = 2$ theories of class $S$ to two-dimensional
Liouville conformal field theories. Under this correspondence,
the refined partition functions of
Argyres--Douglas theories are expected to be dual to conformal blocks of
two-dimensional Liouville theory built from irregular Virasoro states of integer
and half-integer rank on the Gaiotto curve.
In this paper we study the minimal rank-one Argyres--Douglas chain
$H_2\to H_1\to H_0$ from a unified geometric and matrix-model viewpoint and
establish a correspondence of the four dimensional partition function and
irregular conformal blocks on a formal level without appealing to AGT. Instead,
we compute both sides independently as formal series,
along the two routes of Figure~\ref{fig:agt-roadmap}, and then compare at all genera.

On the gauge theory side, our approach shines new light on the BPS partition
functions of Argyres--Douglas theories themselves.
We uncover an all-genus quasi modular form structure.
The Seiberg--Witten curve, the refined holomorphic anomaly equation
\cite{KW1,HK10,HKK}, the full conifold gaps and decay as the Coulomb
modulus $u\to\infty$ fix $F_g(u,S)$ uniquely as a rational function in the
Coulomb parameter $u$ and a polynomial in the propagator
$S$ at every stable genus $g \ge 2$.
Upon choosing an $A$-cycle we pass from $u$ to the flat
coordinate $a$ given by a period of $\lambda$ and the marked evaluation of the
quasi-modular propagator is $E_2 (\tau) / (12 \varpi^2)$. Moreover, this
modular structure is compatible with the decoupling limits $H_2$ to $H_1$ and
$H_0$.

On the AGT dual CFT side, our framework provides a better analytic handle on irregular
Liouville conformal blocks. Whereas regular conformal blocks admit explicit
combinatorial expansions via Nekrasov instanton sums, irregular states are
characterized only implicitly by Whittaker-type differential constraints.
Evaluating their pairings directly from Virasoro descendants quickly becomes
intractable, and basic questions concerning their normalization and all-genus
asymptotics as well as their relation to Painlev\'e tau functions \cite{IILZ},
have remained delicate open problems.
The Coulomb-gas representation suggests writing
the irregular block as a formal $\beta$-ensemble whose spectral curve
is the Seiberg--Witten curve.
At $H_2$ and $H_1$ we prove that the normalized matrix-model partition function
$\widehat Z=1+\cdots$ equals the normalized irregular block
$\widehat\calF$.
Restoring the saddle and reference factors gives the full matrix
integral. Its logarithm is the matrix-model free energy. The centred
filling of the chosen well plays the role of the flat coordinate~$a$.

Combining the geometric, matrix-model, and conformal field theory perspective
also reveals some phenomena that neither the Seiberg--Witten curve nor the
two-dimensional Virasoro algebra can see by itself.
In common period units, the stable geometric and matrix-model
free energies agree at $H_1$. However, at $H_2$ the matrix measure divides
$Z_{\rm GP}$ by a shifted puncture hypermultiplet factor
$Z_{\rm hyp}^{\rm punct}$ ($G(1-2n/\eps)$ at self-duality), so
$Z_{\rm GP}\sim Z_{H_2}^{\rm BCOV}/Z_{\rm hyp}^{\rm punct}$ at every $g\ge2$
and the free energy keeps one extra term, the puncture determinant
$2^{1-g}\Sigma_g$, which only depends on the flavour mass and the refinement
and which the conifold gaps cannot see (Theorem~\ref{thm:h2-coupling}).
At $H_0$ we use the matrix-model comparison to show that the refined
Painlev\'e~I free energies of \cite{IILZ}, defined with a weaker gap
condition, and our geometric amplitudes, satisfying the stronger gap, lie in the same class of functions.
Since the weaker gap determines the free energies uniquely within this class, the two coincide. Hence the
Painlev\'e~I free energies are the $H_0$ free energies and satisfy the physical gap at both nodes.

\begin{figure}[!htbp]\centering
	\begin{tikzpicture}[>=Stealth,every node/.style={font=\small}]
		\node[draw,align=center] (m) at (0,0) {6d minimal $\mathfrak{su}(3)$\\elliptic $(-3)$ model};
		\node[draw] (h) at (5.4,0) {4d $H_2$};
		\node[draw] (j) at (7.9,0) {$H_1$};
		\node[draw] (k) at (10.4,0) {$H_0$};
		\draw[->] (m)--node[above,font=\scriptsize]{$T^2$ compactification}
		node[below,font=\scriptsize]{local AD limit}(h);
		\draw[->] (h)--(j);
		\draw[->] (j)--(k);
	\end{tikzpicture}
	\caption{From six to four dimensions. The elliptic $(-3)$ mirror
		gives the local $H_2$ family; the next two arrows are decoupling
		limits within that four-dimensional family.}\label{fig:chain}
\end{figure}
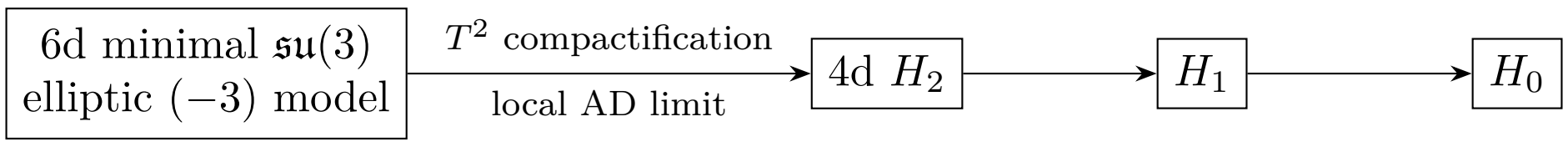

\paragraph{The six-dimensional parent.}
The Argyres--Douglas chain admits global charge and moduli-space data that no
purely local four-dimensional singularity can provide on its own.
The four-parameter
deformation space of $H_2$ embeds, however, into the complex-structure moduli space of a
UV-complete six-dimensional $(1,0)$ SCFT parent: the minimal
$\mathfrak{su}(3)$ theory geometrically engineered by the elliptic
Calabi--Yau threefold over $\operatorname{Tot}(\mathcal O_{\mathbb P^1}(-3))$
\cite{DVX,HKLV}. Compactifying
this six-dimensional \emph{parent geometry} on $T^2$ and taking the limit to a special point in
moduli space produces
the full deformed $H_2$ family, from which one reaches
$H_1$ and $H_0$ as decoupling limits in four dimensions.
Figure~\ref{fig:chain} shows the hierarchy of theories from the 6d parent on top
down to $H_0$.

$H_2$ is the theory on a D3-brane probing a Kodaira type~IV
seven-brane, whose gauge algebra $\mathfrak{su}(3)$ becomes its four-dimensional
flavour symmetry \cite{AharonyTachikawa,Halverson}. Over an isolated rational
$(-3)$ curve, F-theory requires a split type~IV singular fibre,
which geometrically engineers the minimal six-dimensional $(1,0)$ SCFT with
gauge algebra $\mathfrak{su}(3)$ \cite[Table~2]{MT}. On the mirror threefold
the light curve then develops the $D_4$ triple
point of \cite[App.~A]{DVX}. The four complex-structure parameters of the mirror potential induce the
miniversal deformation of the triple point
(Proposition~\ref{prop:embedding}): the parent contains every
deformation of $H_2$, and in this sense realizes the deformed $H_2$
theory geometrically.\footnote{Carta et al.\ assign
	$D_3(SU(2))=H_1$ to their $n=1$, $k=3$ limit \cite[\S2.2]{CGMM}.
	The adjacent $H_1$ stratum in Proposition~\ref{prop:adjacency}
	provides a natural point of comparison once the deformation paths
	are matched.}
Transporting the light periods back to the
large-radius regime of the parent identifies
which six-dimensional cycles become light, something that the local
four-dimensional curve cannot determine.
It also tells us which charge $\Sigma_g$ selects: in the large-radius
frame reached on our path, this flavour charge has a compact surface
component, a global charge that the four-dimensional geometry cannot see.

\subsection{The three geometries}\label{sec:three-geometries}
Our four-dimensional analysis rests on
three families of rank-one Seiberg--Witten curves. Each is
a double cover $Y^2=P(X)$ with a Seiberg--Witten
differential $\lambda$, whose periods are the BPS central charges:
\begin{equation}
	\renewcommand{\arraystretch}{1.25}
	\begin{array}{c|l|l|l}
		    & P(X)                        & \lambda            & \text{parameters}                                    \\ \hline
		H_2 & X^4+2\kappa X^3+LX^2+vX+n^2 & \sqrt2\,Y\,\dd X/X & L=\kappa^2+2m_2,\ v=u_2+2\kappa n                    \\
		H_1 & X^4+tX^2+mX+u               & Y\,\dd X           & \text{coupling }t,\ \text{mass }m,\ \text{modulus }u \\
		H_0 & X^3+tX+u                    & Y\,\dd X           & \text{coupling }t,\ \text{modulus }u
	\end{array}\label{eq:curves}
\end{equation}
At $H_2$, $\kappa$ is the relevant coupling, $m_2$ and $n$
are the two flavour masses, and $u_2$ (equivalently $v$) is the Coulomb
modulus; the differential $\lambda$ carries a regular puncture at $X=0$
with residues $\pm\sqrt2\,n$. At $H_1$ and $H_0$, $t$ is
the relevant coupling, $m$ is the single flavour mass of $H_1$, and $u$
denotes the Coulomb modulus. Table~\ref{tab:geometries} shows the
geometric as well as the dual 2d data.

\begin{table}[!htbp]\centering\footnotesize
	\renewcommand{\arraystretch}{1.3}\setlength{\tabcolsep}{3pt}
	\begin{tabular}{l|lll}
		                                 & $H_2=(A_1,D_4)$                             & $H_1=(A_1,A_3)\cong(A_1,D_3)$  & $H_0=(A_1,A_2)$            \\ \hline
		singularity at AD point          & $D_4$: $w_1w_2=4(\xi^3+\eta^3)$             & $A_3$: $w_1w_2=Y^2-X^4$        & $A_2$: $w_1w_2=Y^2-X^3$    \\
		Milnor number                    & $4$                                         & $3$                            & $2$                        \\
		scaling dimensions               & $u_2,m_2,n,\kappa$: $\tfrac32,1,1,\tfrac12$ & $u,m,t$: $\tfrac43,1,\tfrac23$ & $u,t$: $\tfrac65,\tfrac45$ \\
		weights $\wt(X,Y)$, $\wt\lambda$ & $(1,2)$, $2$                                & $(1,2)$, $3$                   & $(2,3)$, $5$               \\
		$\partial_u\lambda$              & $\dd X/(\sqrt2\,Y)$                         & $\dd X/(2Y)$                   & $\dd X/(2Y)$               \\
		matrix model                     & Gaussian--Penner                            & two-cut cubic                  & critical cubic             \\
		irregular block                  & \shortstack[l]{rank-$2$ vertex                                                                            \\vacuum pairing}
		                                 & \shortstack[l]{rank-$3/2$ state                                                                           \\+ regular puncture}
		                                 & \shortstack[l]{rank-$5/2$ state                                                                           \\+ vacuum}
	\end{tabular}
	\caption{The three Argyres--Douglas geometries. The Milnor number
		counts ordinary nodes on a generic Coulomb slice; $\partial_u$ denotes
		$\partial_{u_2}$ at $H_2$. The second presentation of $H_1$, with a regular puncture, is derived in Section~\ref{sec:h1-two-limits}.}
	\label{tab:geometries}
\end{table}

On the compact cycles that survive the decoupling limit $H_2\to H_1$,
the differential $\lambda_2$ tends to $\lambda_1/\sqrt2$. These period units
account for the factors of two that enter the decoupling relations below.

$H_1$ arises from $H_2$ in two ways, as an $A_3$ or a $D_3$ limit
(Section~\ref{sec:h1-two-limits}); the smooth compactifications are isomorphic, and
their periods differ by a flavour shift \eqref{eq:flavour-shift}. In the
Calabi--Yau threefold, every ordinary node is a conifold point with a
primitive vanishing three-sphere (Theorem~\ref{thm:CYgap}). We use the
standard physical input of one massless hypermultiplet of unit charge.
\subsection{Main results}\label{sec:main-results}
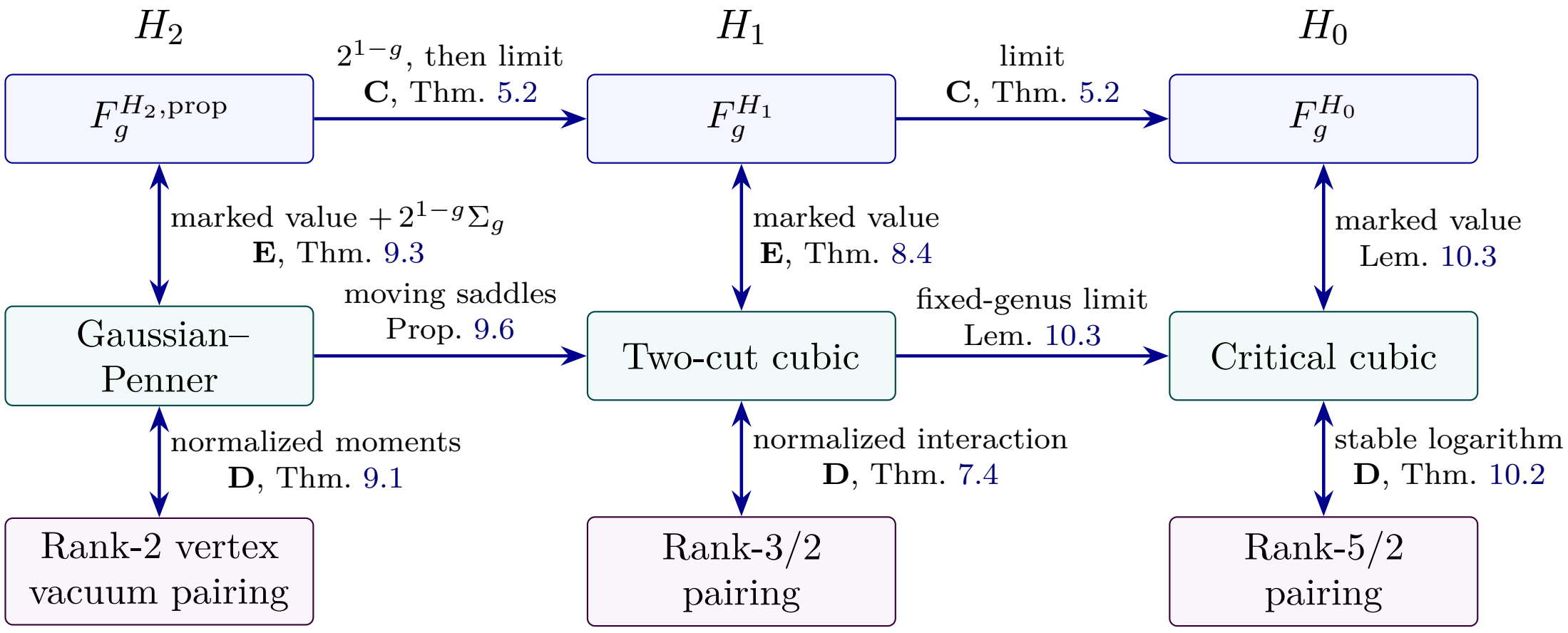
\begin{figure}[!htbp]\centering
	\begin{tikzpicture}[>=Stealth,box/.style={rounded corners=2pt,draw,align=center,text width=2.6cm,minimum height=.82cm,font=\small},geom/.style={box,draw=blue!55!black,fill=blue!4},mat/.style={box,draw=teal!55!black,fill=teal!5},cft/.style={box,draw=violet!45!black,fill=violet!4},arr/.style={->,draw=blue!55!black,line width=.85pt},lab/.style={font=\scriptsize,inner sep=2.5pt,align=center}]
		\node at (0,.85) {$H_2$};
		\node[geom] (g2) at (0,0) {$F_g^{H_2,\prop}$};
		\node[mat] (m2) at (0,-2.2) {Gaussian--Penner};
		\node[cft] (c2) at (0,-4.2) {Rank-$2$ vertex\\vacuum pairing};
		\node at (5.4,.85) {$H_1$};
		\node[geom] (g1) at (5.4,0) {$F_g^{H_1}$};
		\node[mat] (m1) at (5.4,-2.2) {Two-cut cubic};
		\node[cft] (c1) at (5.4,-4.2) {Rank-$3/2$ pairing};
		\node at (10.8,.85) {$H_0$};
		\node[geom] (g0) at (10.8,0) {$F_g^{H_0}$};
		\node[mat] (m0) at (10.8,-2.2) {Critical cubic};
		\node[cft] (c0) at (10.8,-4.2) {Rank-$5/2$ pairing};
		\draw[arr] (g2) -- node[lab,above] {$2^{1-g}$, then limit\\\textbf{C}, Thm.~\ref{thm:decoupling}} (g1);
		\draw[arr] (g1) -- node[lab,above] {limit\\\textbf{C}, Thm.~\ref{thm:decoupling}} (g0);
		\draw[arr] (m2) -- node[lab,above] {moving saddles\\Prop.~\ref{prop:gp-upper-limit}} (m1);
		\draw[arr] (m1) -- node[lab,above] {fixed-genus limit\\Lem.~\ref{lem:h0-rational-transport}} (m0);
		\draw[arr,<->] (g2) -- node[lab,right] {marked value $+\,2^{1-g} \Sigma_g$\\\textbf{E}, Thm.~\ref{thm:h2-coupling}} (m2);
		\draw[arr,<->] (g1) -- node[lab,right] {marked value\\\textbf{E}, Thm.~\ref{thm:allgenus}} (m1);
		\draw[arr,<->] (g0) -- node[lab,right] {marked value\\Lem.~\ref{lem:h0-rational-transport}} (m0);
		\draw[arr,<->] (m2) -- node[lab,right] {normalized moments\\\textbf{D}, Thm.~\ref{thm:h2-native}} (c2);
		\draw[arr,<->] (m1) -- node[lab,right] {normalized interaction\\\textbf{D}, Thm.~\ref{thm:ward}} (c1);
		\draw[arr,<->] (m0) -- node[lab,right] {stable logarithm\\\textbf{D}, Thm.~\ref{thm:h0-stable-correspondence}} (c0);
	\end{tikzpicture}
	\caption{The main results on one grid: columns are the three
		theories, rows the geometric, matrix-model and Virasoro descriptions.
		The moving-saddle limit adjusts the reference measures. At $H_0$
		the lower arrow subtracts the surviving Gaussian pole.
		Letters refer to Section~\ref{sec:main-results}.}
	\label{fig:ad-grid}
\end{figure}

Figure~\ref{fig:ad-grid} summarizes the results concerning the $4d/2d$
correspondence in this paper.
The arrows from left to right follow the decoupling limits $H_2\to H_1\to H_0$.
In the top row, the proper quasi-modular amplitudes specialize along these limits, and in the middle
row we first move the saddles and correct the reference measures, then
continue the restored cubic amplitudes at fixed genus. The bottom row has no horizontal arrows. On the Liouville
side the decoupling
limit is harder to control: in the native expansions, terms of arbitrarily
high order can have order zero after rescaling
(\eqref{eq:h2-weak-upper-test} and Section~\ref{sec:h0-native-bridge}),
so the limit cannot be taken order by order.
We transport the stable coefficients through the $\beta$-ensembles instead.
We hope to address the direct confluence of irregular states in future work (see
also Section~\ref{sec:outlook}).
Reading down a column connects the
four-dimensional geometry, the formal $\beta$-ensemble, and the
two-dimensional irregular Virasoro pairing for each theory.

We summarize the main results informally here and refer to the
body of the paper for full hypotheses and proofs.
\begin{enumerate}[label=\textbf{\Alph*.},leftmargin=2.2em,itemsep=3pt]
	\item \emph{Embedding into the six-dimensional parent.} Near the
	      Argyres--Douglas point of the elliptic $(-3)$ mirror, the four
	      complex-structure parameters of the Landau--Ginzburg potential
	      induce the miniversal deformation of the $D_4$ triple point
	      (Proposition~\ref{prop:embedding}), matching the first arrow of
	      Figure~\ref{fig:chain}. Continuing the periods along a specified path
	      to large radius yields the explicit connection matrix
	      \eqref{eq:parent-adapted-eight}, derived in
	      Appendix~\ref{app:sixd}, which identifies all 4d periods in
	      the parent lattice.
	\item \emph{Proper amplitudes from the anomaly and the full gap.}
	      For each of $H_2$, $H_1$, and $H_0$, the
	      refined holomorphic anomaly equation, together with
	      the genus-one data, admits a unique proper solution on a generic
	      Coulomb line at every stable genus $g\ge2$
	      (Theorem~\ref{thm:reconstruction}) assuming
	      the full conifold gap at every ordinary node, and decay at
	      Coulomb infinity. Each $F_g$ is rational in the
	      Coulomb modulus, polynomial in the quasi-modular propagator $S$,
	      and quasi-homogeneous (Proposition~\ref{prop:homog}), with a
	      single universal expression in the Weierstrass invariants at
	      genus two \eqref{eq:F2}.
	\item \emph{All-genus refined decoupling.} Along the top row of
	      Figure~\ref{fig:ad-grid}, the geometric free energies
	      specialize at every stable genus $g\ge2$ as rational
	      functions in the independent propagator $S$,
	      \begin{equation}\label{eq:introflow}
		      \spc_{21}(2^{1-g}F_g^{H_2,\prop})=F_g^{H_1},\qquad
		      \spc_{10}F_g^{H_1}=F_g^{H_0}
	      \end{equation}
	      (Theorem~\ref{thm:decoupling}). Here $\spc_{21}$ and $\spc_{10}$
	      denote the specialization maps taking the decoupling limits
	      $H_2\to H_1$ and $H_1\to H_0$ coefficientwise in the rescaled
	      propagator $S$ and refinement parameter $\zeta$ (defined
	      explicitly in \eqref{eq:spmaps}). The factor $2^{1-g}$
	      comes from the period normalization between $\lambda_2$
	      and $\lambda_1$.
	\item \emph{Formal matrix interactions as irregular Virasoro blocks.}
	      We normalize both series to start with~$1$. At $H_1$ and $H_2$
	      the lower vertical arrows of Figure~\ref{fig:ad-grid} are
	      all-order identities. At $H_1$ the two-cut cubic interaction equals the
	      rank-$3/2$ block (Theorem~\ref{thm:ward}), while at $H_2$ the
	      Gaussian--Penner interaction equals the rank-$2$ vertex pairing,
	      whose coefficients can be computed from moments of a Laguerre and a
	      Gaussian ensemble (Theorem~\ref{thm:h2-native}). At $H_0$, the genus
	      $g \ge 2$ coefficients
	      of the logarithm of the normalized rank-$5/2$ block at fixed
	      nonzero filling equal the marked cubic
	      amplitude minus the contribution of the surviving Gaussian well
	      (Theorem~\ref{thm:h0-stable-correspondence}).
	\item \emph{Restoring the reference measures and the 4d/2d match.}
	      Along the upper vertical arrows of Figure~\ref{fig:ad-grid} (and
	      the right-hand path of Figure~\ref{fig:agt-roadmap}), restoring
	      the reference measures reconstructs the marked geometric free
	      energies at $H_1$, and up to one mass-only term at $H_2$.
	      For both matrix ensembles, the filling and coupling
	      derivatives match those of the marked geometric amplitudes
	      (Theorem~\ref{thm:sg-comparison}), after which the
	      boundary measures fix the full scalars. At $H_1$, the two
	      Gaussian--Barnes factors restore $F_g^{H_1}$ exactly on the
	      marked cut (Theorem~\ref{thm:allgenus}). At $H_2$,
	      Theorem~\ref{thm:h2-coupling} gives
	      $[\eps^{2g-2}]\log Z_{\rm GP}=2^{g-1}F_g^{H_2,\prop}|_{S_A}+\Sigma_g$
	      (equivalently $Z_{\rm GP}\sim Z_{H_2}^{\rm BCOV}/Z_{\rm hyp}^{\rm punct}$),
	      where $\Sigma_g$ depends only on $n$ and refinement. On our
	      continuation path, its flavour charge carries a compact surface
	      component (Corollary~\ref{cor:flavour-surface}; see
	      Section~\ref{sec:outlook} for the six-dimensional comparison).
	\item \emph{Painlev\'e~I.}
	      At $H_0$ we prove that the proper solution of~B lies in the
	      quasi-modular class of \cite{IILZ}
	      (Lemma~\ref{lem:h0-pi-modular}); consequently, the refined
	      Painlev\'e~I free energies---defined there by a weak gap---satisfy
	      the full conifold gap in the vanishing frame at each ordinary node
	      (Corollary~\ref{cor:pi-strong-gap}). This answers the question
	      raised in \cite[\S1.7]{IILZ}. We use their weak-gap uniqueness
	      theorem \cite[Thm.~5.6]{IILZ} as an input. In their notation,
	      Proposition~\ref{prop:h0-state} constructs and uniquely normalizes the
	      reduced rank-$5/2$ irregular state of Conjecture~3.6, while
	      Corollary~\ref{cor:h0-iilz-pi} proves Conjecture~3.8 by showing that its
	      normalized vacuum pairing at $c=1$ coincides with the regular part of a
	      fixed-momentum Fourier coefficient of the formal Painlev\'e~I tau
	      function. At general refinement, Theorem~\ref{thm:h0-iilz-refined}
	      proves the graded, fixed-filling genus expansion of Conjecture~5.8,
	      including genera zero and one and the universal factor
	      $h^{(B^2+B^{-2}-1)/10}$ in scaled variables.
\end{enumerate}

\subsection{Relation to previous work}\label{sec:prior}
Table~\ref{tab:expectation} compares our results with earlier work.
\begin{table}[!htbp]\centering\small
	\renewcommand{\arraystretch}{1.21}
	\begin{tabular}{@{}p{.2\linewidth}@{\hspace{.025\linewidth}}>{\raggedright\arraybackslash}p{.33\linewidth}@{\hspace{.025\linewidth}}>{\raggedright\arraybackslash}p{.42\linewidth}@{}}
		\toprule
		Topic & Earlier work                                                         & This paper \\ \midrule
		Six-dimensional parent
		      & $D_4$ point in the $(-3)$ mirror \cite{DVX}; elliptic genera of the
		six-dimensional strings \cite{HKLV}.
		      & All four deformations of $H_2$ (Prop.~\ref{prop:embedding}); charges
		of the light states along one path \eqref{eq:parent-adapted-eight};
		the charge selected by $\Sigma_g$ (Cor.~\ref{cor:flavour-surface}).                       \\
		Geometric free energies
		      & Direct integration with gap conditions \cite{HK10,HKK}; genus two
		\cite{FGMS,BST}.
		      & Uniqueness for $g\ge2$, and compatibility with the decoupling
		limits up to a factor $2^{1-g}$
		(Thms.~\ref{thm:reconstruction}, \ref{thm:decoupling}).                                   \\
		Cubic matrix model ($H_1$)
		      & Comparison at general $\beta$ \cite{GG}, assuming the refined
		anomaly of the matrix model \cite{Huang13}.
		      & The anomaly derived from the loop equations; exact agreement with
		$F_g^{H_1}$ (Thms.~\ref{thm:sg-main}, \ref{thm:allgenus}).                                \\
		Puncture ($H_2$)
		      & Matrix models for irregular blocks \cite{NR,Rim12,CRZ14}; NS limit
		\cite{CRZ16}; uniqueness of the rank-two state \cite{Nagoya15}.
		      & The block from Laguerre and Gaussian moments; one extra term
		$\Sigma_g$ in the free energy
		(Thms.~\ref{thm:h2-native}, \ref{thm:h2-coupling}).                                       \\
		Painlev\'e~I ($H_0$)
		      & First block coefficients \cite{PP52}; full gap at
		$c=1$, weak-gap uniqueness at general refinement \cite{IILZ}.
		      & The full gap at general refinement; the genus expansion of the
		block; one Fourier coefficient of the tau function at $c=1$
		(Cor.~\ref{cor:pi-strong-gap}--Cor.~\ref{cor:h0-iilz-pi}).                                \\
		\bottomrule
	\end{tabular}
	\caption{Earlier work and the results of this paper.}
	\label{tab:expectation}
\end{table}

\paragraph{Inputs to the comparisons.}
The comparisons with matrix models, irregular Virasoro states, and Painlev\'e~I
tau functions rely on the following results from the literature.

\begin{enumerate}[label=\textnormal{I\arabic*.},ref=I\arabic*,leftmargin=2.6em,itemsep=3pt]
	\item\label{input:weber} \emph{Gaussian wells.}
	      To restore the Gaussian factor of each well, we use the refined
	      topological recursion of a single Gaussian well (the Weber curve,
	      with divisor parameter $\mu=0$): its correlators
	      \cite[Thms.~2.8, 3.14]{OsugaRTR} and its free energy and mass
	      derivative \cite[Prop.~2.11, Thm.~4.6]{KO},
	      \cite[Thm.~3.5]{OsugaQtop}. Lemma~\ref{lem:weber-all-indices}
	      shows that these agree with the cumulants of one well of our
	      matrix models.
	\item\label{input:vertices} \emph{Irregular Virasoro states.}
	      At rank two we use the uniqueness of the irregular vertex with
	      prescribed leading data and nonzero highest character
	      \cite[Def.~2.10, Thm.~2.12]{Nagoya15}. At rank $5/2$ we use the
	      high-mode vector with unit cyclic coefficient
	      \cite[Thm.~3.4]{IILZ}, and Proposition~\ref{prop:h0-state} fixes
	      the lower scalar equation in that normalization.
	\item\label{input:weakgap} \emph{Refined Painlev\'e~I free energies.}
	      To identify our $H_0$ amplitudes with the Painlev\'e~I free
	      energies, we use the uniqueness theorem
	      \cite[Thm.~5.6]{IILZ}, which applies inside their class of
	      quasi-modular functions; Lemma~\ref{lem:h0-pi-modular} shows that
	      our amplitudes belong to this class. At genus zero and one we
	      follow the conventions of \cite[(4.70a), (5.34), (5.44)]{IILZ}
	      for the choice of cycles and of the logarithm and Barnes branches.
	\item\label{input:tau} \emph{Painlev\'e~I tau function.}
	      For the comparison with the tau function at $c=1$ only, we use
	      the self-dual recursion of \cite[Thms.~5.1--5.2]{IILZ} and the
	      definition of the tau function as a sum over integer shifts of
	      the filling \cite[Rem.~4.1, Thm.~4.3]{IwakiPI}.
	      Lemma~\ref{lem:h0-pi-fourier} carries the resulting equation
	      from smooth Painlev\'e~I curves to the degenerate curve used
	      here.
\end{enumerate}

\paragraph{The main technical ingredient.}
The comparison of matrix models with geometry rests on refined special
geometry for the matrix models (Theorem~\ref{thm:sg-main}). For
Hermitian matrix models the holomorphic anomaly is known \cite{EMO},
and filling derivatives have been written as $B$-cycle integrals
\cite[Sect.~6.2]{CEM11}, \cite[(1.29)]{BG}. In refined topological
recursion the corresponding formula is proved on genus-zero curves and
conjectured in general \cite{OsugaRTR}, \cite[Thm.~3.5 and
	Conj.~3.6]{OsugaQtop}. Earlier comparisons at general $\beta$
assumed the refined anomaly \cite{GG,Huang13}. We derive both the
filling derivatives and the refined anomaly equations from the loop equations of
our two matrix models. Hence, the
matrix-model side does not rely on the anomaly it is compared with. The
difficulty is to exchange the order of two period integrals, since the
integrand has poles where its two points meet on opposite sheets; these
poles obstruct the exchange only for the planar two-point function,
which is treated separately (Lemma~\ref{lem:all-interchange}).

\begin{table}[!htb]\centering\small
	\renewcommand{\arraystretch}{1.12}
	\begin{tabular}{p{3.4cm}p{10.8cm}}
		\toprule
		refinement             & $\eps_1=\eps B$, $\eps_2=-\eps/B$, $\beta=B^2$, $Q_s=B-B^{-1}$,
		$\zeta=-Q_s^2=2-\beta-\beta^{-1}$, $c_{\Vir}=1+6\zeta$; self-dual means $\zeta=0$.                       \\
		genus                  & total order $g$ in the refined expansion; stable genus means $g\ge2$; $p=2g-2$. \\
		curves                 & \eqref{eq:curves}; Coulomb coordinates $v$ ($H_2$) and $u$ ($H_1,H_0$).         \\
		propagator             & the independent variable $S$ of the anomaly equations; after an
		$A$-cycle is chosen it takes the value $S_A$ \eqref{eq:GMcoeffs}.                                        \\
		proper amplitude       & the free energy before an $A$-cycle is chosen: polynomial in $S$, with
		proper rational coefficients in $u$ (vanishing at $u\to\infty$; Definition~\ref{def:proper}).            \\
		stable coefficient     & $b_g(\zeta)=-(2g-3)!\,[w^{2g}]K_B(w)$: the coefficient of the pole produced by
		one light hypermultiplet \eqref{eq:kernel}; $b_g(0)=\Bern_{2g}/(2g(2g-2))$.                              \\
		full gap               & at each ordinary node, $F_g$ has exactly this one-hypermultiplet pole and no
		subleading poles \eqref{eq:gap}; called the strong gap in \cite{IILZ}.                                   \\
		\midrule
		centred fillings       & $J_i=\eps BN_i+\eps Q_s/2$ for $N_i$ eigenvalues in well $i$; the filling of
		the marked cut corresponds to the Coulomb parameter $a$ (Section~\ref{sec:sg-data}).                     \\
		source units           & the units of the matrix models: $H_1$: $\hbar=2\eps$, $U_i=2J_i$,
		$\widehat F_g=2^{2g-2}F_g^{H_1}$;\enspace $H_2$: $\hbar_2=\sqrt2\,\eps$,
		$\Phi_g=2^{g-1}F_g^{H_2,\prop}$;\enspace $H_0$: scale $h$ \eqref{eq:h0-physical-dictionary}.             \\
		normalized interaction & a matrix integral or conformal block divided by its classical, Gaussian and
		leading factors, so that its series starts with $1$.                                                     \\
		restored free energy   & the logarithm of the full matrix integral, with the Gaussian--Barnes and
		puncture factors put back.                                                                               \\
		accessory              & the $x$-independent constant in a loop equation, $[x^{-2}]$ of the
		one-point function.                                                                                      \\
		\midrule
		native pairing         & a Virasoro pairing in its own normalization, before any matrix-model factor
		is divided out.                                                                                          \\
		\bottomrule
	\end{tabular}
	\caption{Recurring conventions: four-dimensional data (top), matrix models (middle), conformal blocks (bottom).}\label{tab:conventions}
\end{table}

\subsection{Conventions and organization}\label{sec:conventions}
All free energies in this article are formal power series, treated
coefficient by coefficient at generic parameters. On the matrix-model side we
fix the saddle point, the branch cuts, and Gaussian--Barnes
normalization of each well.
Polynomial dependence of the normalized moments on the populations
allows continuation to generic~$a$; the Barnes factors are fixed separately.

Table~\ref{tab:conventions} collects the notation, refinement
parameters, period normalizations, and terminology used
throughout the paper.

\paragraph{Organization of the paper.}
The paper has two main parts, following the conceptual flow of Figures~\ref{fig:chain}
and~\ref{fig:ad-grid}. The first part,
Sections~\ref{sec:parents}--\ref{sec:degeneration}
are about the four-dimensional gauge theory side and its six-dimensional origin.
In the second part of the paper, Sections
\ref{sec:special-geometry}--\ref{sec:h0-correspondence}, we study the CFT and
matrix model side of the story.

Section~\ref{sec:parents} embeds the full
deformed $H_2$ family into the elliptic $(-3)$ mirror and establishes
the signed eight-period connection to large radius, whose detailed
analytic continuation is given in Appendix~\ref{app:sixd}.

Section~\ref{sec:sw-geometry} develops the four-dimensional
Seiberg--Witten geometry of the chain, including the two presentations
of $H_1$ and the vanishing-sphere geometry at ordinary nodes.

Section~\ref{sec:reconstruction} establishes the existence and uniqueness of the
the intrinsic refined free energies of $H_2$,
$H_1$ and $H_0$ directly from their Seiberg-Witten geometry, using the
holomorphic anomaly equation and conifold gap conditions.

Section~\ref{sec:degeneration} proves that the free energies of Section
\ref{sec:reconstruction} degenerate along the chain $H_2 \to H_1 \to H_0$ at
every stable order $g \ge 2$. The main difficulty is to show that the heavy
state escaping to infinity leaves no residual contribution.

Section~\ref{sec:special-geometry}
develops the refined special geometry of the cubic and
Gaussian--Penner $\beta$-ensembles from their loop equations,
derives their polarization anomaly, and proves the general
comparison theorem (Theorem~\ref{thm:sg-comparison}) matching
their free energies to the intrinsic amplitudes of
Section~\ref{sec:reconstruction} up to scalar normalization. The underlying period calculus, the
treatment of intersecting cycles and the polynomial sescent in the
deformation parameters are developed in Appendix D.

Sections~\ref{sec:ward} and~\ref{sec:normalization}
establish the complete correspondence at $H_1$:
Section~\ref{sec:ward} identifies the unit-normalized cubic
interaction with the rank-$3/2$ irregular Virasoro block via
characteristic-polynomial Ward identities and
Benoit--Saint-Aubin singular vectors, and
Section~\ref{sec:normalization} restores the two-well
Gaussian--Barnes reference measure to equate the full cubic
free energy with $F_g^{H_1}$.

Section~\ref{sec:h2-correspondence} lifts the match to
$H_2$, expressing Nagoya's rank-$2$ irregular Virasoro block
through the Gaussian--Penner ensemble via Jack moments,
isolating the puncture-mass scalar $\Sigma_g$, and proving the
source-level decoupling limit $Z_{\rm GP}\to Z_{\rm raw}$.

Section~\ref{sec:h0-correspondence} descends to the
critical cubic limit $H_0$, matching the critical source to
the rank-$5/2$ irregular Virasoro block and identifying its
self-dual specialization with the large-time Painlev\'e~I
Fourier expansion. The ordered-current comparison establishing the critical
correspondence is proved in Appendix G, while Appendix H develops the modular
and Fourier analysis underlying the Painlev\'e I identification.

Readers interested primarily in the four-dimensional all-genus free energies can
begin with the intrinsic modular reconstruction and universal genus-two
formula \eqref{eq:F2} in Section~\ref{sec:reconstruction}, follow the
decoupling identities \eqref{eq:introflow}, and proceed directly to the
marked 4d/2d comparisons in Sections~\ref{sec:h2-correspondence}
and~\ref{sec:h0-painleve}.

Similarly, readers aiming directly at the
full gap for Painlev\'e~I can pass from
Theorem~\ref{thm:reconstruction} through the polynomial descent of
Corollary~\ref{cor:all-mass}, which uses the special geometry of
Section~\ref{sec:special-geometry}, to Lemma~\ref{lem:h0-pi-modular}.

\section{The elliptic parent and its local limit}\label{sec:parents}
We begin by constructing the full four-parameter deformation space of
the $H_2=(A_1,D_4)$ theory inside a UV-complete six-dimensional
$(1,0)$ parent: the minimal $\mathfrak{su}(3)$ theory geometrically
engineered by the elliptic Calabi--Yau threefold $\Xsix$ over
$\operatorname{Tot}(\mathcal O_{\mathbb P^1}(-3))$ \cite{HMV,HKLV,DVX}.
Compactifying on one spacetime circle yields M-theory on the resolved
threefold $\Xsix$, and compactifying on a second circle yields Type~IIA
string theory on $\Xsix$, whose quantum K\"ahler geometry is encoded in
the classical complex-structure periods of its B-model mirror $\Ysix$.
In Section~\ref{sec:lg-mirror} we recall why the mirror is best
formulated as a Landau--Ginzburg model and identify the geometric role
of each term in its superpotential. Section~\ref{sec:minus-three}
locates the Argyres--Douglas point inside the complex-structure moduli
space $\mathcal M_{\rm cs}(\Ysix)$, explains why the non-normal-crossing
self-intersection of the conifold discriminant there requires a weighted
blow-up, and extracts the local $H_2$ family in both its cubic and
punctured-quartic presentations. Finally,
Section~\ref{sec:parent-period-connection} transports the local periods
along a discriminant-avoiding path back to large radius to identify
precisely which six-dimensional parent charges become light and how the
remaining heavy and torsion charges are distributed inside the global
parent lattice.
\subsection{The Landau--Ginzburg mirror of the elliptic \texorpdfstring{$(-3)$}{(-3)} threefold}
\label{sec:lg-mirror}
On the A-model side, the minimal six-dimensional $(1,0)$ SCFT with
gauge algebra $\mathfrak{su}(3)$ is engineered by F-theory on the
resolved elliptic Calabi--Yau threefold $\Xsix$ over the non-compact
base $\operatorname{Tot}(\mathcal O_{\mathbb P^1}(-3))$
\cite{MT,HMV,HKLV}. Over the isolated $(-3)$ rational curve in the base,
a split Kodaira type~IV singular fibre is forced without tuning; its
three rational components span the affine $\widehat A_2$ root lattice
and sum to the smooth elliptic fibre class $F$. Upon compactification
on $T^2$, the K\"ahler moduli space of $\Xsix$ controls both the
compactified gauge-theory central charges and the six-dimensional
string elliptic-genus expansion \cite{HKLV,DGHKKL}.

Because $\Xsix$ is a non-compact local Calabi--Yau threefold admitting
a gauged linear sigma model realization, Hori--Vafa mirror symmetry
\cite{HIV} presents its Type~IIB B-model mirror $\Ysix$ directly as a
\emph{Landau--Ginzburg model}---equivalently, a hypersurface $W=0$
inside a weighted $\C^*$-quotient equipped with a holomorphic residue
three-form $\Omega_{\rm mirror}$. Two features make this
Landau--Ginzburg formulation indispensable for our programme:
\begin{enumerate}[label=(\roman*),itemsep=2pt]
	\item \emph{Global-to-local reach across moduli space.} The A-model
	      string expansion in exponentiated K\"ahler parameters converges
	      only near the large-volume cusp, and the standard large-radius
	      algebraic coordinates become singular or indeterminate in the
	      strongly coupled interior. By contrast, the Landau--Ginzburg
	      superpotential $W$ provides a smooth global parametrization of
	      the complex-structure moduli space $\mathcal M_{\rm cs}(\Ysix)$
	      that passes directly through the strongly coupled
	      Argyres--Douglas point.
	\item \emph{Direct separation of massive and light modes.} Near a
	      singular fibre of $W=0$, expanding the superpotential splits
	      off nondegenerate quadratic (massive) directions from
	      degenerate higher-order (light) directions via the holomorphic
	      Morse lemma. This makes miniversality of the local deformation
	      transparent while retaining an explicit global ambient space in
	      which periods can be analytically continued back to large
	      radius.
\end{enumerate}

In the homogeneous Landau--Ginzburg coordinates of \cite{HKLV,DVX}, the
mirror superpotential of the elliptic $(-3)$ threefold is
\begin{equation}\label{eq:Wmirror}
	W=\underbrace{x_1^3+x_2^3+x_3^3+a\,x_1x_2x_3}_{\text{elliptic fibre}}
	+\underbrace{y_1^3+y_2^3}_{\mathcal O(-3)\text{ base}}
	+\underbrace{y_1y_2\sum_{i=1}^3\varsigma_ix_i}_{\text{fibre--base couplings}},
	\qquad x_i\in\C,\ y_j\in\C^* .
\end{equation}
Its three groups of terms play distinct geometric roles:
\begin{itemize}[itemsep=2pt]
	\item \emph{Mirror of the elliptic fibre.} The homogeneous cubic
	      $C_a(x)=x_1^3+x_2^3+x_3^3+a\,x_1x_2x_3$ is the Hesse pencil of
	      plane cubics describing the mirror of the elliptic fibre of
	      $\Xsix$. Its single parameter $a$ fixes the modular parameter
	      $\tau_6$ of the parent torus through the exact $j$-invariant
	      \begin{equation}\label{eq:j-invariant}
		      j(\tau_6)=-\frac{a^3(a^3-216)^3}{(a^3+27)^3} .
	      \end{equation}
	      Here $a\to\infty$ is the large-fibre cusp ($\tau_6\to i\infty$),
	      $a^3=-27$ marks the degeneration to a triangle of lines
	      ($j=\infty$), and $a=0$ is the smooth $\Z_3$-symmetric Fermat
	      cubic with $j(\tau_6)=0$ ($\tau_6\sim\omega:=e^{2\pi i/3}$).
	\item \emph{Mirror of the non-compact $\mathcal O(-3)$ base.} The
	      non-compact fields $y_1,y_2\in\C^*$ are the exponentiated
	      Hori--Vafa variables dual to $\operatorname{Tot}(\mathcal O_{\mathbb P^1}(-3))$.
	      Fixing the overall projective scaling by setting $y_1y_2=1$,
	      with $y_1=e^w$ and $y_2=e^{-w}$, turns the base term into
	      $y_1^3+y_2^3=e^{3w}+e^{-3w}=2\cosh(3w)$, encoding the two
	      asymptotic ends of the $(-3)$ base curve. The form $v^2+v$
	      uses the full change of variables and rescaling of the equation
	      in Section~\ref{sec:parent-period-connection}.
	\item \emph{Fibre--base and $\mathfrak{su}(3)$ Cartan couplings.}
	      The bilinear terms $y_1y_2\sum_{i=1}^3\varsigma_i x_i$ couple
	      the base monomial to the three homogeneous fibre coordinates.
	      On the A-model side, the three parameters
	      $\varsigma_1,\varsigma_2,\varsigma_3$ encode the K\"ahler
	      volume of the base $(-3)$ curve together with the two
	      $\mathfrak{su}(3)$ gauge Cartan (Wilson-line) moduli; in the
	      flopped resolution with three compact $\mathbb P^2$ surfaces
	      used in Appendix~\ref{app:parent-cylinder-proof}, the
	      large-radius coordinates associated with the base and the three
	      exceptional lines are $q=-\varsigma_1\varsigma_2\varsigma_3/a$
	      and $z_i=\varsigma_i^{-3}$.
\end{itemize}
To pass from the homogeneous five-variable cover $(x_1,x_2,x_3;y_1,y_2)$
to the mirror threefold $\Ysix$, one divides by the common $\C^*$
scaling and by an effective phase group of order three multiplying
$y_1/y_2$ by $\omega=e^{2\pi i/3}$ while preserving every monomial of
\eqref{eq:Wmirror}. As proved in Lemma~\ref{lem:free}
(Appendix~\ref{app:quotient}), this $\Z_3$ group acts freely on
$\{y_1y_2\ne0\}$. Consequently, the local singularity analysis on a
single lift upstairs faithfully describes the geometry of $\Ysix$
downstairs without introducing orbifold singularities at the light
point.

\subsection{The Argyres--Douglas locus, its blow-up, and the light curve}
\label{sec:minus-three}
We now locate the $H_2=(A_1,D_4)$ Argyres--Douglas point inside the
four-dimensional complex-structure moduli space
$\mathcal M_{\rm cs}(\Ysix)$ parametrized by
$s=(a,\varsigma_1,\varsigma_2,\varsigma_3)$, and use a weighted blow-up
to separate the scale from the deformation parameters.

\paragraph{Discriminant divisors and the choice of weights.}
Three global loci organize $\mathcal M_{\rm cs}(\Ysix)$:
\begin{enumerate}[label=(\roman*),itemsep=2pt]
	\item the \emph{large-radius boundary} $D_{\rm LR}$
	      ($a,\varsigma_i\to\infty$, where $q,z_i\to0$), where the
	      Frobenius period basis has standard logarithmic asymptotics;
	\item the \emph{elliptic-fibre discriminant}
	      $\Delta_E=\{27+a^3=0\}$, where the Hesse torus itself
	      degenerates ($j(\tau_6)=\infty$);
	\item the \emph{conifold discriminant}
	      $\Delta_{\rm con}=\{D_c(a,\varsigma_1,\varsigma_2,\varsigma_3)=0\}$,
	      where the mirror hypersurface $W=0$ develops singular fibres.
	      As derived in Lemma~\ref{lem:parent-clearance}, $D_c$ is an
	      explicit polynomial resultant of total degree $20$ (degree $9$
	      in $a$ and degree $12$ in $\varsigma$), whose generic smooth
	      points correspond to ordinary conifold nodes with a single
	      vanishing $S^3$.
\end{enumerate}

The Argyres--Douglas tuning of \cite[App.~A]{DVX} is
\begin{equation}\label{eq:AD-tuning}
	s_*=(a,\varsigma_1,\varsigma_2,\varsigma_3)=(0,-3,0,0).
\end{equation}
Crucially, $s_*$ sits in the \emph{interior} of
$\mathcal M_{\rm cs}(\Ysix)$, away from both the large-radius boundary
$D_{\rm LR}$ and the elliptic-fibre discriminant $\Delta_E$: at $a=0$
we have $27+a^3=27\ne0$ and $j(\tau_6)=0$, so the parent elliptic fibre
remains the smooth Fermat cubic. Instead, it is the hypersurface
$W=0$ that develops an isolated $D_4$ triple-point singularity at the
image of $q_*=[1,0,0:1,1]$. Four critical values on a generic Coulomb
slice coalesce there, in agreement with $\mu(D_4)=4$.

Two explicit two-dimensional slices make the non-normal-crossing
geometry of $\Delta_{\rm con}$ at $s_*$ completely transparent. Write
$\delta_1:=\varsigma_1+3$.
\begin{itemize}[itemsep=2pt]
	\item On the $(a,\varsigma_1)$ slice ($\varsigma_2=\varsigma_3=0$),
	      solving the critical equations $3x_i^2+a x_jx_k+\varsigma_i=0$
	      with $C_a(x)=1$ splits into two branches ($x_2=x_3=0$ and
	      $x_2x_3=a^2x_1^2/9$), factoring the resultant of
	      Lemma~\ref{lem:parent-clearance} identically as
	      \begin{equation}\label{eq:Dc-slice}
		      D_c(a,\varsigma_1,0,0)
		      =3^6\bigl(27+\varsigma_1^3\bigr)\bigl(27+a^3+\varsigma_1^3\bigr)^3 .
	      \end{equation}
	      Thus $\Delta_{\rm con}$ restricts to a smooth branch
	      $\Delta_1:\varsigma_1^3+27=0$ (locally $\delta_1=0$) and a
	      triple branch $\Delta_2:27+a^3+\varsigma_1^3=0$ (locally
	      $27\delta_1+a^3=0$) that meet at $s_*$ with \emph{cubic
		      tangency}.
	\item On the transverse $(\varsigma_2,\varsigma_1)$ slice
	      ($a=\varsigma_3=0$), the vanishing locus of $D_c$ is given by
	      $(27+\varsigma_1^3+\varsigma_2^3)^2=4\varsigma_1^3\varsigma_2^3$
	      (Lemma~\ref{lem:parent-clearance}), whose leading expansion at
	      $s_*$ is the \emph{cusp} $27\delta_1^2+4\varsigma_2^3=0$.
\end{itemize}

The branches in the first slice are not branches of the full
discriminant germ. Indeed, in the miniversal coordinates of
Proposition~\ref{prop:embedding}, the cubic
$x^3+y^3+kxy+\ell x+ry+d$ is singular precisely on the image of the graph
\[
	\ell=-3x^2-ky,\qquad r=-3y^2-kx,\qquad d=2x^3+2y^3+kxy .
\]
Projection to the base is finite as a germ since the central critical
point is isolated. Its image is therefore irreducible.

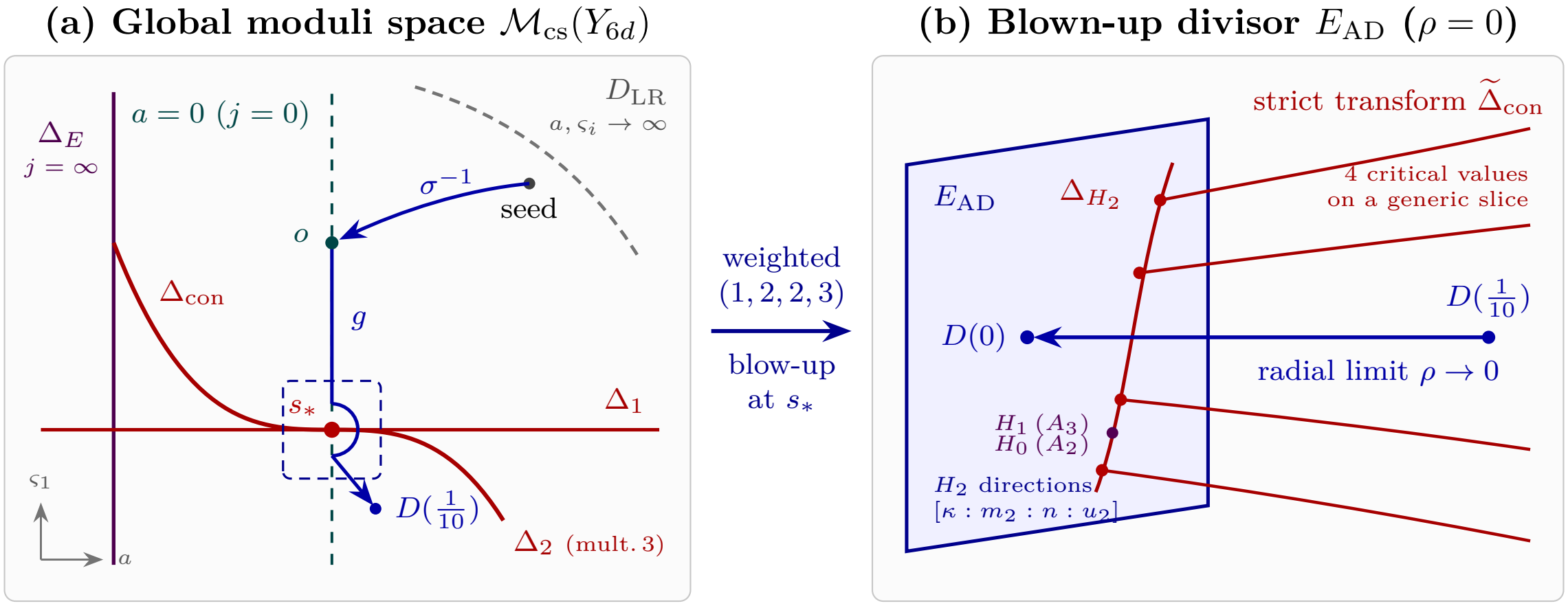
\begin{figure}[!htb]\centering
	\begin{tikzpicture}[>=Stealth,font=\small]
		\draw[draw=black!22,fill=black!1.5,rounded corners=3pt] (0,0) rectangle (6.6,5.25);
		\node[font=\small\bfseries,align=center] at (3.3,5.55) {(a) Global moduli space $\mathcal M_{\rm cs}(\Ysix)$};

		\draw[draw=black!55,densely dashed,line width=0.9pt]
		(3.95,4.95) .. controls (4.85,4.68) and (5.60,4.15) .. (6.12,3.28);
		\node[font=\scriptsize,text=black!70,align=right,anchor=north east] at (6.52,5.16)
		{$D_{\rm LR}$\\[-1pt]{\tiny $a,\varsigma_i\to\infty$}};

		\draw[draw=violet!60!black,line width=1.0pt] (1.05,0.35) -- (1.05,4.90);
		\node[font=\scriptsize,text=violet!60!black,align=center] at (0.55,4.35) {$\Delta_E$\\[-1pt]{\tiny $j=\infty$}};

		\draw[draw=teal!55!black,dashed,line width=0.75pt] (3.15,0.35) -- (3.15,4.90);
		\node[font=\scriptsize,text=teal!55!black,anchor=east] at (3.08,4.68) {$a=0$ ($j=0$)};

		\draw[draw=red!65!black,line width=0.95pt] (0.35,1.65) -- (6.30,1.65);
		\node[font=\scriptsize,text=red!65!black,anchor=south east] at (6.30,1.68) {$\Delta_1$};

		\draw[draw=red!65!black,line width=1.15pt,domain=1.05:4.80,samples=60]
		plot (\x, {1.65 - 0.1944*(\x-3.15)*(\x-3.15)*(\x-3.15)});
		\node[font=\scriptsize,text=red!65!black,anchor=west] at (4.76,0.56) {$\Delta_2$ {\tiny(mult.\,$3$)}};
		\node[font=\scriptsize,text=red!65!black,anchor=south west] at (1.35,2.72) {$\Delta_{\rm con}$};

		\draw[draw=blue!55!black,densely dashed,rounded corners=2pt,line width=0.6pt]
		(2.68,1.18) rectangle (3.62,2.12);

		\fill[black!75] (5.05,4.02) circle (1.6pt);
		\node[font=\scriptsize,anchor=north,inner sep=2pt] at (5.05,3.96) {seed};
		\draw[->,draw=blue!65!black,line width=0.95pt]
		(5.05,4.02) .. controls (4.42,3.96) and (3.80,3.75) .. (3.22,3.48);
		\node[font=\scriptsize,text=blue!65!black] at (4.26,4.04) {$\sigma^{-1}$};

		\draw[draw=blue!65!black,line width=0.95pt] (3.15,3.45) -- (3.15,1.90);
		\draw[draw=blue!65!black,line width=0.95pt]
		(3.15,1.90) arc[start angle=90,end angle=-90,radius=0.25];
		\draw[->,draw=blue!65!black,line width=0.95pt]
		(3.15,1.40) -- (3.55,0.92);
		\node[font=\scriptsize,text=blue!65!black,anchor=west] at (3.20,2.70) {$g$};
		\fill[blue!65!black] (3.57,0.89) circle (1.6pt);
		\node[font=\scriptsize,text=blue!65!black,anchor=west] at (3.62,0.88) {$D(\tfrac{1}{10})$};

		\fill[teal!55!black] (3.15,3.45) circle (1.8pt);
		\node[font=\scriptsize,text=teal!55!black,anchor=east] at (3.06,3.52) {$o$};
		\fill[red!70!black] (3.15,1.65) circle (2.2pt);
		\node[font=\scriptsize\bfseries,text=red!70!black,anchor=south east,inner sep=1.5pt] at (3.08,1.72) {$s_*$};

		\draw[->,draw=black!55,line width=0.55pt] (0.35,0.40) -- (0.95,0.40) node[right,font=\tiny,text=black!65] {$a$};
		\draw[->,draw=black!55,line width=0.55pt] (0.35,0.40) -- (0.35,0.95) node[above,font=\tiny,text=black!65] {$\varsigma_1$};

		\draw[->,draw=blue!55!black,line width=1.1pt] (6.80,2.60) -- (8.15,2.60);
		\node[font=\scriptsize,text=blue!55!black,align=center,anchor=south] at (7.48,2.68) {weighted\\$(1,2,2,3)$};
		\node[font=\scriptsize,text=blue!55!black,align=center,anchor=north] at (7.48,2.52) {blow-up\\at $s_*$};

		\draw[draw=black!22,fill=black!1.5,rounded corners=3pt] (8.35,0) rectangle (15.0,5.25);
		\node[font=\small\bfseries,align=center] at (11.68,5.55) {(b) Blown-up divisor $E_{\rm AD}$ ($\rho=0$)};

		\filldraw[draw=blue!55!black,fill=blue!6,line width=0.95pt]
		(8.68,0.48) -- (11.58,0.92) -- (11.58,4.64) -- (8.68,4.20) -- cycle;
		\node[font=\scriptsize\bfseries,text=blue!55!black,anchor=north west] at (8.80,4.14) {$E_{\rm AD}$};
		\node[font=\tiny,text=blue!55!black,align=left,anchor=south west] at (8.80,0.62) {$H_2$ directions\\$[\kappa:m_2:n:u_2]$};

		\draw[draw=red!65!black,line width=0.95pt]
		(10.50,1.05) .. controls (10.82,1.90) and (10.88,3.20) .. (11.24,4.22);
		\node[font=\scriptsize,text=red!65!black,anchor=east] at (10.90,3.92) {$\Delta_{H_2}$};

		\draw[draw=red!65!black,line width=0.85pt]
		(11.12,3.86) .. controls (12.25,4.08) and (13.45,4.28) .. (14.68,4.55);
		\draw[draw=red!65!black,line width=0.85pt]
		(10.92,3.16) .. controls (12.15,3.32) and (13.45,3.48) .. (14.68,3.62);
		\draw[draw=red!65!black,line width=0.85pt]
		(10.74,1.94) .. controls (12.10,1.80) and (13.45,1.64) .. (14.68,1.46);
		\draw[draw=red!65!black,line width=0.85pt]
		(10.56,1.26) .. controls (12.05,1.06) and (13.45,0.82) .. (14.68,0.58);

		\fill[red!70!black] (11.12,3.86) circle (1.7pt);
		\fill[red!70!black] (10.92,3.16) circle (1.7pt);
		\fill[red!70!black] (10.74,1.94) circle (1.7pt);
		\fill[red!70!black] (10.56,1.26) circle (1.7pt);

		\node[font=\scriptsize,text=red!65!black,align=center] at (13.42,4.86) {strict transform $\widetilde\Delta_{\rm con}$};
		\node[font=\tiny,text=red!65!black,align=right,anchor=east] at (14.80,3.98) {4 critical values\\on a generic slice};

		\fill[violet!65!black] (10.66,1.62) circle (1.6pt);
		\node[font=\tiny,text=violet!65!black,align=right,anchor=east] at (10.58,1.60)
		{$H_1\,(A_3)$\\[-1.5pt]$H_0\,(A_2)$};

		\fill[blue!65!black] (14.28,2.54) circle (1.8pt);
		\node[font=\scriptsize,text=blue!65!black,anchor=south] at (14.28,2.60) {$D(\tfrac{1}{10})$};
		\draw[->,draw=blue!65!black,line width=1.05pt] (14.28,2.54) -- (9.90,2.54);
		\fill[blue!65!black] (9.84,2.54) circle (1.9pt);
		\node[font=\scriptsize,text=blue!65!black,anchor=east] at (9.78,2.54) {$D(0)$};
		\node[font=\scriptsize,text=blue!65!black,anchor=north] at (13.22,2.46) {radial limit $\rho\to0$};
	\end{tikzpicture}
	\caption{Schematic complex-structure moduli space
		$\mathcal M_{\rm cs}(\Ysix)$ near $s_*=(0,-3,0,0)$.
		\textbf{(a)}~On the $(a,\varsigma_1)$ slice ($\varsigma_2=\varsigma_3=0$),
		$\Delta_E=\{27+a^3=0\}$ stays disjoint from $s_*$, whereas the
		conifold branches $\Delta_1:\varsigma_1^3+27=0$ and
		$\Delta_2:27+a^3+\varsigma_1^3=0$ meet at $s_*$ with cubic tangency
		(multiplicity four; cusp $27(\varsigma_1+3)^2+4\varsigma_2^3=0$ on
		$a=\varsigma_3=0$). The path $\gamma_0=g\circ\sigma^{-1}$ avoids
		$\Delta_E\cup\Delta_{\rm con}$ (Lemma~\ref{lem:parent-clearance})
		and reaches $D(\tfrac{1}{10})$.
		\textbf{(b)}~The weighted $(1,2,2,3)$ blow-up~\eqref{eq:weighted-chart}
		replaces $s_*$ by $E_{\rm AD}=\{\rho=0\}$, where $\widetilde\Delta_{\rm con}$
		cuts out the projectivized $H_2$ discriminant. The four dots
		represent the nodes on a generic Coulomb slice. The marked ray
		$D(\rho)$ approaches a smooth direction off the discriminant.}
	\label{fig:moduli-space}
\end{figure}

Unlike a weak-coupling limit at a boundary divisor, this singularity
lies in the interior. The quasi-homogeneous unfolding suggests weights
$(1,2,2,3)$ on $(a,\varsigma_2,\varsigma_3,\delta_1)$. The corresponding
blow-up replaces $s_*$ by the three-dimensional space of directions
$E_{\rm AD}=\mathbb P(1,2,2,3)$ on the parameter cover
(Figure~\ref{fig:moduli-space}). The strict transform cuts out the
projectivized discriminant there. Wherever the initial equation has a
nonzero derivative along the divisor, the intersection is transverse.
The $A_3$ curve and $A_2$ surface of Proposition~\ref{prop:adjacency}
refer to the four-dimensional \emph{affine} deformation base.

\paragraph{Extracting the local $H_2$ family.}
Taking the local Argyres--Douglas limit proceeds in two steps. First,
we prove that the four global parameters of \eqref{eq:Wmirror} induce a
\emph{miniversal} deformation of the $D_4$ triple point at $q_*$,
guaranteeing that no light deformation is missed
(Proposition~\ref{prop:embedding}). Second, we use the weighted
$(1,2,2,3)$ scaling to read off the physical
$H_2$ parameters and transform the resulting suspended plane cubic into
the punctured quartic double cover used for periods and the matrix
model (Lemma~\ref{lem:presentations}). In two light coordinates
$(\xi,\eta)$, a general local deformation of the triple point takes the
form $\xi^3+\eta^3+c_{11}\xi\eta+c_{10}\xi+c_{01}\eta+c_{00}=0$;
miniversality says precisely that the mirror supplies all four
coefficients independently.

\begin{proposition}[The mirror induces the full local $H_2$ family]\label{prop:embedding}
	Near $q_*$ there is a local change of the four parameters
	$s=(a,\varsigma_1,\varsigma_2,\varsigma_3)\mapsto(\kappa,m,n,u)$
	taking $s_*$ to the origin, and a fibrewise biholomorphism
	\[
		\{\Ysix(s)\cap\mathcal U\}_{s\in\mathcal N}\ \cong\ \{\XH^{\rm cub}(\kappa,m,n,u)\cap\mathcal U'\}.
	\]
	Here $\mathcal U,\mathcal U'$ are neighbourhoods of the respective
	singular points and $\mathcal N$ is a neighbourhood of $s_*$ on
	which the parameter change is biholomorphic. The target is the
	suspended plane cubic of \eqref{eq:XHcub}. The residue form pulls
	back from the cubic model up to a holomorphic unit:
	$\Omega_{\rm mirror}=h\,\Omega_{\rm cub}$ in these coordinates,
	with $h(q_*,s_*)\ne0$.
\end{proposition}
\begin{proof}
	Fix the common scaling by setting $y_1y_2=1$; this is a local slice
	since the product has weight two and is nonzero. With $y_1=e^w$,
	$y_2=e^{-w}$ the potential near $(x_1,x_2,x_3,w)=(1,0,0,0)$ is
	\[
		W_s=x_1^3+x_2^3+x_3^3+e^{3w}+e^{-3w}+a\,x_1x_2x_3+\varsigma_1x_1+\varsigma_2x_2+\varsigma_3x_3 .
	\]
	At $s_*$ the two massive directions split off explicitly:
	\[
		W_{s_*}=(x_1-1)^2(x_1+2)+\bigl(2\sinh\tfrac{3w}2\bigr)^2+x_2^3+x_3^3
		=3\sigma^2+9\tau^2+x_2^3+x_3^3 ,
	\]
	where $\sigma=(x_1-1)\sqrt{(x_1+2)/3}$ and $\tau=\tfrac23\sinh\tfrac{3w}2$.
	The light plane curve $x_2^3+x_3^3=0$ has three distinct tangent
	lines, hence an ordinary triple point. Infinitesimal changes of the
	germ modulo coordinate and equation changes form its Tjurina algebra
	$\C\{x_2,x_3\}/(x_2^2,x_3^2)$. There are four independent classes:
	the constant, the two linear terms and the mixed quadratic term.

	The parent supplies each of them. Modulo the Jacobian ideal, which
	contains $x_1-1$ and $w$,
	\[
		\partial_aW=x_1x_2x_3\equiv x_2x_3,\quad \partial_{\varsigma_1}W=x_1\equiv1,\quad
		\partial_{\varsigma_2}W=x_2,\quad \partial_{\varsigma_3}W=x_3 .
	\]
	Thus the Kodaira--Spencer map is an isomorphism, the criterion for
	a miniversal deformation of an isolated hypersurface
	\cite[\S8]{AGZV,Looijenga}. The two quadratic terms are linearly
	equivalent over $\C$ to $w_1w_2$, and \eqref{eq:XHcub} unfolds
	the same four classes. Uniqueness of the miniversal deformation
	identifies the two families by a local biholomorphic base change.
	Both residue forms generate the relative canonical line; their ratio
	is a unit tending to $h(q_*,s_*)$ on the shrinking Milnor ball.
\end{proof}

\paragraph{The weighted blow-up chart and the light curve.}
To retain the scale as well as the direction, assign the light coordinates
$(\xi,\eta)$ weight one. In a plane cubic, the coefficients of
$\xi\eta$, of $\xi,\eta$, and of the constant then scale as
$\rho$, $\rho^2$, and $\rho^3$, respectively---precisely the
$(1,2,2,3)$ blow-up weights corresponding to the scaling dimensions
$(\tfrac12,1,1,\tfrac32)$ of the relevant coupling $\kappa$, the two
flavour masses $m_2,n$, and the Coulomb modulus $u_2$. Put
\begin{equation}\label{eq:UM-dict}
	U=u_2+2\kappa n-\frac23\kappa m_2-\frac4{27}\kappa^3,\qquad
	M_X=2m_2-2i\sqrt3\,n,\qquad M_r=-2m_2-2i\sqrt3\,n.
\end{equation}
Use the following homogeneous parametrization of the blow-up:
\begin{equation}\label{eq:weighted-chart}
	a=\rho\kappa+\tfrac12\rho^2 M_X,\quad \varsigma_1=-3+\tfrac14\rho^3 U,\quad
	\varsigma_2=\tfrac14(3\rho^3 U-\rho^2 M_r),\quad \varsigma_3=\tfrac14\rho^2 M_X.
\end{equation}
Here $\rho\mapsto t\rho$ and
$(\kappa,M_X,M_r,U)\mapsto(t^{-1}\kappa,t^{-2}M_X,t^{-2}M_r,t^{-3}U)$
leave the parent point unchanged. Fixing one nonzero homogeneous
coordinate gives a chart up to a finite choice of root.
Rescaling the light fibre coordinates as $x_2=\rho\xi$ and
$x_3=\rho\eta$, the transverse critical equations for the massive
fields give $w=0$ and $x_1=(1-b/3)^{1/2}$ with
$b=\varsigma_1+3+a x_2 x_3=O(\rho^3)$. Eliminating $(x_1,w)$
contributes $2-2(1-b/3)^{3/2}=b+O(\rho^6)$. Dividing by $\rho^3$ and
taking the radial limit $\rho\to0$ onto $E_{\rm AD}$ yields the
polynomial $P$ in the suspended plane cubic
\begin{equation}\label{eq:XHcub}
	\XH^{\rm cub}=\{w_1w_2=4P(\xi,\eta)\},\qquad
	P(\xi,\eta)=\xi^3+\eta^3+\kappa\xi\eta-\tfrac{M_r}{4}\xi+\tfrac{M_X}{4}\eta+\tfrac{U}{4},
\end{equation}
equipped with the residue three-form
$\Omega_{\rm cub}=\dd w_1\wedge\dd\xi\wedge\dd\eta/w_1$.

The plane cubic presentation \eqref{eq:XHcub} keeps all three
asymptotic branches visible and treats the three flavour residues
symmetrically. For computing Seiberg--Witten periods and comparing with
the Gaussian--Penner matrix model, however, it is more convenient to
realize the same curve as a double cover of the $X$-plane. Passing to
this double cover singles out one divisor $\{X=0\}$, an important
qualification whenever the mass $n$ vanishes. In this $H_2$ chart we
abbreviate $m=m_2$ and $u=u_2$.

\begin{lemma}[The cubic and the punctured quartic]\label{lem:presentations}
	Put $X=\xi+\eta-\kappa/3$, $Y=n-i\sqrt3\,X(\xi-\eta)$, $w_1'=Xw_1$, and
	\[
		P_4(X)=X^4+2\kappa X^3+(\kappa^2+2m)X^2+(u+2\kappa n)X+n^2 .
	\]
	Then $4XP=P_4(X)-Y^2$, and $(w_1,w_2,\xi,\eta)\mapsto(w_1',w_2,X,Y)$ is a biholomorphism from $\XH^{\rm cub}\cap\{X\ne0\}$ onto
	\[
		\XH^{\log}=\{(w_1',w_2,X,Y)\in\C^2\times\C^*\times\C:\ w_1'w_2=H(X,Y)\},\qquad H:=P_4(X)-Y^2,
	\]
	under which
	\[
		\Omega_{\log}:=\frac{\dd w_1'\wedge\dd X\wedge\dd Y}{w_1'X}=2\sqrt3\,i\;\Omega_{\rm cub}.
	\]
	The divisor $\{X=0\}\subset\XH^{\rm cub}$ maps into the line $\{X=0,\,Y=n,\,w_1'=0\}$ in the closure.
\end{lemma}
\begin{proof}
	Substitution in \eqref{eq:XHcub} gives the polynomial identity. The inverse map on $X\ne0$ is $\xi+\eta=X+\kappa/3$, $\xi-\eta=(n-Y)/(i\sqrt3X)$, $w_1=w_1'/X$. A direct computation gives $\dd X\wedge\dd Y=2\sqrt3\,i\,X\,\dd\xi\wedge\dd\eta$. Since $\dd w_1'/w_1'=\dd w_1/w_1+\dd X/X$, we get $\dd w_1'\wedge\dd X\wedge\dd Y/(w_1'X)=\dd w_1\wedge\dd X\wedge\dd Y/(w_1X)=2\sqrt3\,i\,\dd w_1\wedge\dd\xi\wedge\dd\eta/w_1$. On $X=0$ one has $Y=n$ and $w_1'=0$.
\end{proof}

\subsection{The four light charges in the parent lattice}
\label{sec:parent-period-connection}
Miniversality shows that the mirror $\Ysix$ contains the full
four-parameter $H_2$ family, but it does not by itself tell us how the
four vanishing cycles of the $D_4$ singularity sit inside the
rank-eight charge lattice of the six-dimensional parent. Answering this
question requires three ingredients: normalizing the local tube
periods on the weighted chart, analytically continuing the full
eight-period system back to large radius along $\gamma_0$, and reading
off the light charges, their partners and the parent radical.

\paragraph{Local tube periods and the positive suspension factor.}
On the punctured quartic $Y^2=P_4(X)$ we use the Seiberg--Witten
differential $\lambda_2=\sqrt2\,Y\,\dd X/X$, obtained by taking
$\Omega_{H_2}=\sqrt2\,\Omega_{\log}$ and integrating out the collapsing
conic-bundle circle first \cite{ESW}. Its integrals over the two
compact cycles give the electric and magnetic central charges
$a_{\rm el},a_D$, which vary with the Coulomb modulus $u$; its
integrals over small loops encircling the punctures measure the flavour
masses by residues.

The four oriented local tube cycles span a primitive rank-four
sublattice of the parent cycle lattice. To normalize their raw periods
in the global mirror $\Ysix$, use the symmetric slice $y_1=e^w$,
$y_2=e^{-w}$. In the coarse coordinates $z_i=e^{3w}x_i$ and
$v=e^{6w}$, the mirror equation is $F=e^{9w}W$. Since
$\dd v/v=6\,\dd w$, the left residue of $\dd^3z\wedge\dd v/(vF)$ pulls
back on this lift to $6\Res(\dd^3x\wedge\dd w/W)$. Take the critical
branch $h=\sqrt{-(\varsigma_1+a x_2x_3)/3}$ near $x_1=1$, and set
$A=(x_1-h)\sqrt{x_1+2h}$ and $B=2\sinh(3w/2)$, so that the massive
quadratic part is $A^2+B^2$. At the light point $h=1$, the Jacobian is
$\partial(x_1,w)/\partial(A,B)=1/(3\sqrt3)$, and integrating over the
positive suspension circle $(A,B)=R(\cos\phi,\sin\phi)$ gives
$\oint\dd B/(2A)=\pi$. Rescaling $x_2=\rho\xi$, $x_3=\rho\eta$ and
dividing by $\rho^2$, the limiting area form at fixed smooth shape is
\begin{equation}\label{eq:suspension-factor}
	\frac{6}{3\sqrt3}\left(\oint\frac{\dd B}{2A}\right)\dd\xi\wedge\dd\eta
	=\frac{2\pi}{\sqrt3}\,\dd\xi\wedge\dd\eta .
\end{equation}
This is a limit of marked smooth periods along the radial ray
$\rho\to0$ into $E_{\rm AD}\setminus\Delta_{H_2}$
(Figure~\ref{fig:moduli-space}(b)), not an integral on the singular
fibre itself; the marking is the one transported from the reference
fibre $D(\tfrac{1}{10})$ of Appendix~\ref{app:parent-cycle-matrix}
along the radial extension of $g$ (Lemma~\ref{lem:parent-clearance}), in which
\eqref{eq:parent-adapted-eight} is stated.

The cubic area form $\dd\xi\wedge\dd\eta$ has primitive $\xi\,\dd\eta$.
By Lemma~\ref{lem:presentations},
\[
	-2i\sqrt6\,\xi\,\dd\eta=\lambda_2-\sqrt2\,n\,\dd\log X
	\qquad\pmod{\text{exact}} .
\]
Subtracting $\sqrt2\,n\,\dd\log X$ makes the differential regular at
$(X,Y)=(0,n)$, the point filled in on the smooth cubic. At the two
infinities $q_\pm$, where $Y\sim\pm(X^2+\kappa X+m)$, its residues are
$\sqrt2(n\mp m)$ in the uniformizer $1/X$. Taking our two flavour
cycles positively around $q_-$ and negatively around $q_+$, converting
their residue integrals to $\xi\,\dd\eta$, and multiplying by the
suspension factor \eqref{eq:suspension-factor} gives
\begin{equation}\label{eq:flavour-limit}
	\lim_{\rho\to0}\rho^{-2}(\Pi_{f_1},\Pi_{f_2})
	=-\frac{2\pi^2}{3}(m+n,\,m-n).
\end{equation}
The remaining two light cycles yield the compact periods
$a_{\rm el},a_D$. At fixed $(m,n,\kappa)$, the four-dimensional
Seiberg--Witten coupling is
$\tau_{\rm SW}=(\partial_u a_D)/(\partial_u a_{\rm el})$, which varies
with the Coulomb modulus and is distinct from both the ratio
$a_D/a_{\rm el}$ and the frozen parent elliptic modulus, whose limiting
class is represented by $\omega$.

\paragraph{Changing the marked puncture.}
The third infinity of the affine cubic is $p_-=(0,-n)$ in quartic
coordinates. The normalized cubic differential
$\alpha=\lambda_2-\sqrt2\,n\,\dd\log X$ has residues
\begin{equation}\label{eq:three-residues}
	(r_1,r_2,r_3)=\sqrt2\,(n-m,\,n+m,\,-2n)
	\qquad\text{at }(q_+,q_-,p_-),
\end{equation}
so the flavour period of the puncture determinant in
Section~\ref{sec:walls} is $T_{\rm fl}=-r_3=2\sqrt2\,n$. To see how the
choice of quartic chart selects this residue among the three, hold
$\kappa,U$ fixed in \eqref{eq:XHcub} and act by the order-three
rotation $(\xi,\eta)\mapsto(\omega\xi,\omega^2\eta)$ or by the
transposition $(\xi,\eta)\mapsto(\eta,\xi)$. The rotation multiplies
the linear coefficients of $P$ by $(\omega^2,\omega)$ and cycles the
residue triple to $(r_3,r_1,r_2)$ while preserving $\xi\,\dd\eta$; the
transposition exchanges the linear coefficients and maps the triple to
$(-r_2,-r_1,-r_3)$, reversing the overall sign because
$\eta\,\dd\xi=-\xi\,\dd\eta+\dd(\xi\eta)$.

\paragraph{Analytic continuation to large radius.}
To identify these local vanishing cycles inside the global parent
lattice---in coordinates defined well away from the Argyres--Douglas
locus---we take the eight large-radius Frobenius sections in
Gamma-series normalization,
\[
	f=(X_0,L_1,L_2,L_4,L_5,M_1,M_2,M_3)^t/(3m_{\rm aux}).
\]
Here $X_0$ is the fundamental period, the $L_i$ and $M_i$ are the
chosen logarithmic and double-logarithmic sections, and $m_{\rm aux}$
is the common gauge factor, not a flavour mass; we do not divide by
$X_0$. Write $P_\gamma=\Pi_\gamma/(2\pi i)^3$ for the geometric
three-form period on a marked cycle. At a smooth fibre near $s_*$, we
order the eight target periods into three blocks:
\[
	{\boldsymbol P}=(P_e,P_{m_0},P_{f_1},P_{f_2}\mid
	P_{M_1^{\rm heavy}},P_{M_2^{\rm heavy}}\mid P_F,P_d)^t .
\]
The first four entries are the local vanishing periods: $(e,m_0)$ is
the light electric--magnetic pair and $(f_1,f_2)$ span the radical of
the \emph{local} intersection pairing. The middle two entries are
specified partners of the flavour cycles, and the
final two are the elliptic-fibre and point periods spanning the radical
of the \emph{global parent} pairing. Because the heavy partners may be
shifted by integer combinations of the light flavour cycles without
altering their pairings with the light cycles, their marking must be
fixed independently of the first four rows. Such shifts need not
preserve the mutual pairing of the two partners.

We fix the target cycles by analytic continuation along the composite
path $\gamma_0=g\circ\sigma^{-1}$ sketched in
Figure~\ref{fig:moduli-space}(a). Let $\sigma$ be the large-radius
connector from the smooth Fermat base point $o=(0,0,0,0)$ to the
Frobenius seed on the positive auxiliary-root branch. Starting from the
seed, we retrace $\sigma$ back to $o$ and then follow $g$: descend
along the $\varsigma_1$-axis to $-3+10^{-3}$, bypass the singular point
$-3$ on the upper semicircle, and proceed along the short bridge and
final segment to the smooth reference fibre $D(\tfrac{1}{10})$ at
$\rho=1/10$ and $(u_2,m_2,n,\kappa)=(-4,1/50,3/100,1/25)$. The exact
connector and its clearance from both $\Delta_E$ and $\Delta_{\rm con}$
are established in Appendix~\ref{app:parent-clearance}
(Lemma~\ref{lem:parent-clearance}), and the seed logarithm lift is
derived in Appendix~\ref{app:parent-log-lift}. Writing $f^{\gamma_0}$
for the analytically continued Frobenius sections, the exact
eight-period connection is
\begin{equation}\label{eq:parent-adapted-eight}
	{\boldsymbol P}=C_0 f^{\gamma_0},\qquad
	C_0=
	\left(\begin{array}{rrrrrrrr}
			-2 & 1  & 1  & 0  & 1  & 0  & -1 & 0  \\
			2  & -5 & -3 & -1 & -2 & 0  & 1  & 0  \\
			-1 & 0  & -2 & -2 & 0  & 1  & 0  & -1 \\
			0  & -3 & 0  & 1  & 0  & -1 & 0  & 1  \\ \hline
			0  & 0  & -1 & 0  & 0  & -1 & 1  & 0  \\
			0  & 0  & -2 & -1 & 0  & 0  & 1  & -1 \\ \hline
			-3 & 6  & 3  & 1  & 3  & 0  & 0  & 0  \\
			1  & 0  & 0  & 0  & 0  & 0  & 0  & 0
		\end{array}\right).
\end{equation}
Its determinant is $-3$: the specified geometric cycle periods have
index three inside the integer span of these eight Frobenius sections
(which is a feature of the chosen Frobenius basis, not an
identification of a physical brane lattice; starting instead from the
eight capped geometric cylinders of Appendix~\ref{app:parent-factors}
yields a unimodular transformation matrix $K$ with $\det K=+1$). By the
Picard--Lefschetz formula, deforming the path by loops around compact
ordinary conifold nodes fixes the fibre and point rows, whose cycles
have zero intersection with every vanishing cycle; the remaining six
rows can depend on the marking and are specified here on $\gamma_0$.

\paragraph{Decomposition of the eight parent charges in the geometric basis.}
The rows of $C_0$ in \eqref{eq:parent-adapted-eight} express the
target periods in the large-radius Frobenius sections, while their
integral charges are read in the intermediate \emph{geometric} compact
basis $(C,\ell_1,\ell_2,\ell_3,S_1,S_2,S_3,d)$: here $C$ is the base
curve, $\ell_1,\ell_2,\ell_3$ are the three exceptional lines (with
smooth elliptic fibre class $F=3C+\ell_1+\ell_2+\ell_3$),
$S_i=[\mathcal O_{\mathbb P_i^2}]$ ($i=1,2,3$) are the three compact
surface classes, and $d$ is the point (D0-brane) class.
Appendix~\ref{app:parent-cycle-matrix} factors
$C_0=B\,C_{\rm loc}\,G$ as in \eqref{eq:C0-factorization}: the rows of
$B$ ($\det B=-1$) record the exact charges of all eight target cycles
in this compact basis, including the tube orientations, while
$C_{\rm loc}G$ expresses those compact basis periods in the Frobenius
sections. Reading off the rows of $B$ from
Appendix~\ref{app:parent-factors} organizes the eight parent charges
into four labelled pairs:
\begin{equation}\label{eq:eight-charges}
	\renewcommand{\arraystretch}{1.18}
	\begin{array}{l@{\quad}r@{\;=\;}l}
		\text{\emph{Light Coulomb} ($O(\rho^2)$)}
		 & e               & C+2\ell_1-S_1+d,                 \\
		 & m_0             & -2C-2\ell_1-\ell_2-\ell_3+S_1-d, \\[3pt]
		\text{\emph{Light flavour} ($O(\rho^2)$)}
		 & f_1             & -2\ell_2+\ell_3+S_2-S_3,         \\
		 & f_2             & \ell_2-2\ell_3-S_2+S_3,          \\[3pt]
		\text{\emph{Marked partners}}
		 & M_1^{\rm heavy} & -2\ell_1+2\ell_2+S_1-S_2-d,      \\
		 & M_2^{\rm heavy} & -2\ell_1+2\ell_3+S_1-S_3-d,      \\[3pt]
		\text{\emph{Parent radical / KK} ($O(1)$)}
		 & F               & 3C+\ell_1+\ell_2+\ell_3,         \\
		 & d               & d .
	\end{array}
\end{equation}
Several structural features stand out immediately from
\eqref{eq:eight-charges}:
\begin{enumerate}[label=(\roman*),itemsep=2pt]
	\item \emph{Mutually non-local charge classes.} Neither $e$ nor
	      $m_0$ is a pure curve class: both
	      carry compact surface charge $\pm S_1$ and point charge
	      $\pm d$ whose $O(1)$ large-radius central charges cancel down
	      to $O(\rho^2)$ at $s_*$, while their sum
	      $e+m_0=-C-\ell_2-\ell_3$ is purely a curve class.
	\item \emph{Compact surface charge of the flavour lattice.}
	      Extracting the two signed flavour rows from
	      \eqref{eq:eight-charges},
	      \begin{equation}\label{eq:compact-flavour-rows}
		      f_1=-2\ell_2+\ell_3+S_2-S_3,\qquad
		      f_2=\ell_2-2\ell_3-S_2+S_3 ,
	      \end{equation}
	      reveals an asymmetry invisible to the local curve alone: the
	      sum $f_1+f_2=-\ell_2-\ell_3$ is the unique primitive
	      surface-free flavour direction (up to sign), whereas the
	      difference $\Gamma_{\rm fl}=f_1-f_2=-3\ell_2+3\ell_3+2(S_2-S_3)$
	      carries nonzero compact surface charge $2(S_2-S_3)$.
	      Corollary~\ref{cor:flavour-surface} uses precisely these two
	      rows to show that the puncture determinant $\Sigma_g$ of the
	      Gaussian--Penner measure singles out the surface-carrying
	      charge $\Gamma_{\rm fl}$.
	\item \emph{Partners of the flavour cycles.} Although $f_1,f_2$
	      span the radical of the \emph{local} $D_4$ pairing, they do
	      not lie in the radical of the \emph{global} parent pairing:
	      they pair nontrivially with $M_i=M_i^{\rm heavy}$. On the
	      $\varsigma_1$ axis both partners have nonzero limiting periods.
	      Indeed, in \eqref{eq:cylinder-germ} the last two indices give
	      the column $(1,\omega,\omega,\omega^2)^t$. Contracting each
	      four-column block of $K$ with it gives $(2+3\omega,2-\omega)$
	      for either partner, $(-3-3\omega,-3)$ for $d$ and $(1,1)$ for $e$.
	      Thus $P_{M_i}+\tfrac43P_d=-(2+\omega)P_e$ on this slice.
	      In particular, both limits in point units are $-4/3$.
	      Their difference illustrates why these constants alone do not
	      classify the light charges on a general approach to $s_*$.
\end{enumerate}

\paragraph{Why the parent radical stays heavy and where the parent torsion sits.}
Comparing the global parent lattice with the local $D_4$ Milnor lattice
clarifies two subtle charge-theoretic questions concerning the
Argyres--Douglas limit.

First, both the global parent radical $\Z F\oplus\Z d$ and the local
$H_2$ flavour lattice $\Z f_1\oplus\Z f_2$ are free abelian groups of
rank two, so one might wonder whether the parent fibre and point
classes descend to the four-dimensional flavour charges. They do not.
At $s_*$ the smooth Fermat torus has $j=0$, which fixes its modulus
only up to $SL(2,\Z)$. In the basis of \eqref{eq:eight-charges}, the
last two rows of $K$ applied to \eqref{eq:cylinder-germ} give
(Appendix~\ref{app:parent-cylinder-proof})
\[
	P_d\longrightarrow\frac{\Gamma(1/3)^3}{4\pi^2},\qquad
	\frac{P_F}{P_d}\longrightarrow\tau_*=\frac{1}{1-\omega}
	=\frac12+\frac{i}{2\sqrt3}.
\]
In the unimodular basis $F'=F-d$, $d'=F$, the ratio instead tends to
$1-1/\tau_*=\omega$. Thus for $(p,q)\in\Z^2\setminus\{(0,0)\}$,
\begin{equation}\label{eq:kk-gap}
	\begin{aligned}
		\lim_{\rho\to0}\left|\frac{P_{pd+qF}}{P_d}\right|^2
		 & =|p+q\tau_*|^2=\frac{3p^2+3pq+q^2}{3}\ge\frac13, \\
		\lim_{\rho\to0}\left|\frac{P_{pd'+qF'}}{P_{d'}}\right|^2
		 & =|p+q\omega|^2=p^2-pq+q^2\ge1 .
	\end{aligned}
\end{equation}
The bounds follow from the positive definiteness and integrality of
$3p^2+3pq+q^2$ and $p^2-pq+q^2$. The charge $F=d'$ attains both
bounds in the respective units. By continuity the squared norms remain
uniformly positive on the real unit circle for small $\rho$, so no
nonzero parent radical charge enters the $O(\rho^2)$ light action scale.

Second, consider the cokernel of the alternating intersection pairing
(cf.~\cite{screening}). On the local rank-four
$D_4$ Milnor lattice $\Lambda_{\rm AD}$, the pairing $\mu_{\rm AD}$ has
Smith normal form $\operatorname{diag}(1,1,0,0)$---equivalently
$\mathsf U\oplus 0_2$, where
$\mathsf U=\bigl(\begin{smallmatrix}0&1\\-1&0\end{smallmatrix}\bigr)$---so
its screening cokernel is torsion-free:
\begin{equation}\label{eq:screening-ad}
	\mathbb B_{\rm AD}=\operatorname{coker}(\mu_{\rm AD})\cong\Z^2 .
\end{equation}
On the compact lattice $\Lambda_{\rm par}$ with ordered basis
$(C,\ell_1,\ell_2,\ell_3,S_1,S_2,S_3,d)$, the base meets each plane
once and each line has degree $-3$ against its own plane. The planes
are disjoint and $d$ is radical. Thus
\[
	D=\begin{pmatrix}1&1&1\\-3&0&0\\0&-3&0\\0&0&-3\end{pmatrix},
	\qquad \mu_{\rm par}=\begin{pmatrix}0&D\\-D^t&0\end{pmatrix}\oplus 0_1 .
\]
The gcds of the minors of $D$ of orders one, two and three are
$1,3,9$, respectively. Each Smith factor of $D$ occurs twice in the
alternating form, giving $\operatorname{diag}(1,1,3,3,3,3,0,0)$ and
\begin{equation}\label{eq:screening-par}
	\mathbb B_{\rm par}=\operatorname{coker}(\mu_{\rm par})
	\cong\Z^2\oplus(\Z/3\Z)^4 .
\end{equation}
This calculation concerns the displayed compact charges. Identifying a
physical screening group with the six-dimensional tensor defect group
$\Z/3\Z$ \cite{defect6d} wrapped on the two cycles of $T^2$ would
require a separate identification of the allowed charge lattice.

By \eqref{eq:eight-charges}, $\langle e,m_0\rangle=-1$,
$\langle e,M_i\rangle=0$ and $\langle m_0,M_i\rangle=-3$.
The integral projection
\[
	p_{\rm EM}(x)=
	\frac{\langle x,m_0\rangle e-\langle x,e\rangle m_0}{\langle e,m_0\rangle}
\]
splits the lattice at the marked smooth fibre as
\begin{equation}\label{eq:em-splitting}
	\Lambda_{\rm par}=\Lambda_{\rm EM}\oplus\Lambda_{\rm EM}^\perp,
	\qquad \mu_{\rm par}\simeq\mathsf U\oplus\mu_\perp,
\end{equation}
with $\Lambda_{\rm EM}=\Z e\oplus\Z m_0$. Because the unimodular block
$\mathsf U$ has trivial cokernel, all torsion comes from the rank-six
orthogonal summand, with basis $f_1,f_2,M_1+3e,M_2+3e,F,d$.
Smooth transport preserves $\mathbb B_{\rm par}$. Restricting the
pairing to the four light cycles \emph{before} taking its cokernel
gives \eqref{eq:screening-ad}. This lattice
splitting is a fibrewise algebraic statement at the marked reference
point rather than a monodromy-invariant physical product decomposition,
and establishing a full K-theoretic brane lift or a flux-resolved limit
of the six-dimensional string partition function lies beyond the local
amplitude match proved below (cf.\ Section~\ref{sec:outlook}).

\section{Seiberg--Witten geometry of the Argyres--Douglas chain}\label{sec:sw-geometry}
From here on the geometry is purely four-dimensional: we work with the
three rank-one Seiberg--Witten curves \eqref{eq:curves} and their
associated local Calabi--Yau conic bundles. Section~\ref{sec:adjacency}
shows how the lower theories $H_1$ and $H_0$ sit as nested $A_3$ and
$A_2$ singular strata inside the four-parameter $H_2$ deformation space
and records their quasi-homogeneous scaling dimensions.
Section~\ref{sec:h1-two-limits} constructs the two scaling limits from
$H_2$ to $H_1$---letting the regular puncture at $X=0$ escape to
infinity to produce the unpunctured $A_3$ polynomial quartic, or
centring on the puncture to obtain the $D_3$ presentation---and proves
that the two endpoints are birationally equivalent up to an explicit
flavour shift of the periods. In Section~\ref{sec:CYgap} we formulate
the refined $\Omega$-background BPS partition functions via geometric
engineering on the Calabi--Yau threefold cones, show that every simple
conifold node carries a primitive vanishing $S^3$, and derive the full
conifold gap together with its $H_2\to H_1$ unit conversion from the
one-loop hypermultiplet Schwinger integral. Finally,
Section~\ref{sec:walls} examines the near-puncture degeneration
$u,n\to0$ in $H_2$, constructing the lifted $S^2\times S^1$ flavour
three-cycle and proving that the two splitting vanishing charges differ
precisely by this flavour period.
\subsection{The lower theories inside the \texorpdfstring{$H_2$}{H2} family}
\label{sec:adjacency}
In Section~\ref{sec:parents} we embedded the full four-parameter
deformation space of $H_2=(A_1,D_4)$ inside the six-dimensional parent
mirror. The reason we needed the \emph{entire} $H_2$ deformation---not
just a single slice---is that the lower rank-one theories $H_1$ and
$H_0$ sit directly on its singular discriminant strata
(Figure~\ref{fig:moduli-space}(b)).

At the three superconformal fixed points, the local Calabi--Yau
threefolds are the suspended ADE surface singularities
\begin{equation}\label{eq:ad-cones}
	H_2:\ w_1w_2=4(\xi^3+\eta^3),\qquad
	H_1:\ w_1w_2=Y^2-X^4,\qquad
	H_0:\ w_1w_2=Y^2-X^3 .
\end{equation}
These are the $D_4$, $A_3$, and $A_2$ cones, with Milnor numbers
$\mu=4,3,2$ counting both the dimension of each miniversal deformation
space and the number of ordinary conifold nodes along a generic
Coulomb line. Assigning the holomorphic residue three-form $\Omega$
physical mass dimension $1$ fixes the quasi-homogeneous scaling
dimensions of the coordinates and of every deformation parameter:
\begin{itemize}[itemsep=2pt]
	\item at $H_2$ ($D_4$): $\dim(\xi,\eta)=(\tfrac12,\tfrac12)$,
	      giving dimensions $(\tfrac32,1,1,\tfrac12)$ for
	      $(u_2,m_2,n,\kappa)$;
	\item at $H_1$ ($A_3$): $\dim(X,Y)=(\tfrac13,\tfrac23)$,
	      giving dimensions $(\tfrac43,1,\tfrac23)$ for $(u,m,t)$;
	\item at $H_0$ ($A_2$): $\dim(X,Y)=(\tfrac25,\tfrac35)$,
	      giving dimensions $(\tfrac65,\tfrac45)$ for $(u,t)$.
\end{itemize}
Because $D_4$ deforms to $A_3$ and $A_3$ deforms to $A_2$, the entire
chain $H_2\to H_1\to H_0$ is realized by nested closures of singular
strata inside the four-dimensional $H_2$ base.

\begin{proposition}[The lower theories inside the $H_2$ family]\label{prop:adjacency}
	The family $\XH^{\rm cub}$ contains $A_3$ points along a curve and
	$A_2$ points along a surface in its parameter space. At a generic
	point of each stratum, the family germ at the singular point is the
	$H_1$ or $H_0$ miniversal family pulled back along a smooth projection,
	with respectively one or two smooth base parameters.
\end{proposition}
\begin{proof}
	In Arnold's singularity hierarchy, $D_4$ is adjacent to $A_3$ and
	$A_3$ is adjacent to $A_2$ \cite{AGZV}, so the four-dimensional
	miniversal base of $\XH^{\rm cub}$ contains nearby singular fibres
	of types $A_3$ and $A_2$. A fundamental property of versal
	deformations is openness of versality \cite{Looijenga}: a family
	that is versal at the central $D_4$ fibre remains versal at every
	nearby singular point. At an $A_k$ point ($k=3$ for $H_1$, $k=2$
	for $H_0$), the classifying map from the four-dimensional $H_2$
	base to the $k$-dimensional miniversal base of $A_k$ therefore has
	surjective differential. By the analytic submersion theorem, the
	$H_2$ base splits locally as a smooth product of the
	$k$-dimensional $A_k$ miniversal base with $4-k$ smooth directions
	running along the $A_k$ stratum (a curve for $A_3$ and a surface
	for $A_2$). Applying the same argument inside the three-dimensional
	$A_3$ base yields a one-dimensional $A_2$ stratum with one smooth
	direction.
\end{proof}

Physically, the $k$ transverse directions at a generic point of the
$A_k$ stratum are the genuine deformations of the infrared theory
($H_1$ or $H_0$), while the remaining $4-k$ smooth directions move the
ultraviolet endpoint along the stratum without changing the local
singularity type.

\subsection{One \texorpdfstring{$H_1$}{H1} theory in two charts}
\label{sec:h1-two-limits}
Adjacency guarantees that $H_1$ sits inside the $H_2$ family, but it
does not by itself tell us what becomes of the regular puncture at
$X=0$ when we flow from $H_2$ to $H_1$. This question matters directly
for our 4d/2d comparisons: the two-cut cubic matrix model of $H_1$
lives on the \emph{unpunctured} polynomial quartic $y^2=X_1^4+tX_1^2+mX_1+u$,
whereas the rank-$3/2$ irregular Virasoro conformal block of
$(A_1,D_3)\cong(A_1,A_3)$ naturally lives on a curve that retains a
\emph{regular puncture}.

Both presentations arise as explicit scaling limits of the same $H_2$
curve in \eqref{eq:curves},
\[
	Y^2=P_4(X)=X^4+2\kappa X^3+(\kappa^2+2m_2)X^2+v_2 X+n^2,
	\qquad \lambda_2=\sqrt2\,\frac{Y\,\dd X}{X},
\]
where $v_2:=v=u_2+2\kappa n$ and the two points over $X=0$ carry
residues $\pm\sqrt2\,n$. The difference between the two limits is
purely geometric: in the first limit we zoom in on a pair of branch
cuts away from $X=0$ and let the regular puncture escape to infinity;
in the second we centre the zoom directly on the puncture itself. We
then construct an explicit birational equivalence showing that the two
endpoints define the exact same $H_1$ geometry, up to a controlled
flavour shift of the periods.

\paragraph{Limit 1: letting the puncture escape (the $A_3$ polynomial quartic).}
To separate a pair of classical wells from the puncture at $X=0$,
introduce the mass combination $J:=n-m_2$ and complete the square in
the leading terms of $P_4(X)$:
\[
	P_4(X)=(X^2+\kappa X+n)^2-2JX^2+u_2 X .
\]
At $J=u_2=0$ the curve has two double roots (the two wells) at the
zeros of $X^2+\kappa X+n=0$. We now pass to a shifted and rescaled
coordinate $X=c+bx$ tailored to three requirements:
\begin{enumerate}[label=(\roman*),itemsep=2pt]
	\item \emph{Keep two wells at finite separation $M\ne0$.} Requiring
	      $X^2+\kappa X+n=b^2x(x+M)$ places the two wells at $x=0$ and
	      $x=-M$, which fixes $\kappa=bM-2c$ and $n=c(c-bM)$.
	\item \emph{Send the puncture to infinity.} Putting $c=b/\delta$
	      moves the puncture $X=0$ to $x=-1/\delta$, which escapes the
	      finite $x$-plane as $\delta\to0$.
	\item \emph{Keep the differential and perturbation finite.}
	      Rescaling $Y=b^2y$ turns $\lambda_2=\sqrt2\,Y\,\dd X/X$ into
	      $\sqrt2\,b^2\delta\,y\,\dd x/(1+\delta x)$, so imposing
	      $2b^2\delta=1$ fixes the overall scale cleanly to $1/\sqrt2$.
	      With $c=b/\delta=2b^3$, the remaining perturbation divides by
	      $b^4$ as
	      \[
		      \frac{-2JX^2+u_2 X}{b^4}
		      =(1+\delta x)\left(\frac{2(u_2-2cJ)}{b}-4Jx\right),
	      \]
	      which stays finite as $\delta\to0$ once we set
	      $u_2=2cJ+bC/2$ for a finite constant $C$.
\end{enumerate}
Collecting these relations gives the upper decoupling chart with finite
parameters $(M,J,C)$:
\begin{equation}
	\begin{gathered}
		X=c+bx,\qquad c=b/\delta,\qquad 2b^2\delta=1,\qquad
		\kappa=b(M-2/\delta),\\
		n=c(c-bM),\qquad m_2=n-J,\qquad u_2=2cJ+bC/2 .
	\end{gathered}\label{eq:upperchart}
\end{equation}
In these variables the $H_2$ curve and Seiberg--Witten differential
take the manifestly finite form
\begin{equation}
	Y=b^2y,\qquad y^2=x^2(x+M)^2+(1+\delta x)(C-4Jx),\qquad
	\lambda_2=\frac{y\,\dd x}{\sqrt2\,(1+\delta x)} .
	\label{eq:upperfinite}
\end{equation}
As $\delta\to0$, the puncture at $x=-1/\delta$ disappears from the
finite chart. Shifting the origin to the midpoint $X_1=x+M/2$ removes
the cubic term and yields the standard $A_3$ polynomial quartic
$y^2=X_1^4+tX_1^2+mX_1+u$, with parameter dictionary
\begin{equation}
	t=-M^2/2,\qquad m=-4J,\qquad u=C+2MJ+M^4/16 .
	\label{eq:quarticdict}
\end{equation}

Notice the factor of $1/\sqrt2$ in \eqref{eq:upperfinite}: the limiting
$H_2$ differential is $y\,\dd X_1/\sqrt2$, whereas our canonical
monic-quartic convention for $H_1$ in \eqref{eq:curves} is
$\lambda_1=y\,\dd X_1$. On every compact cycle that survives the limit
$\delta\to0$, the signed central charges are therefore related by
\begin{equation}
	T_{H_2}\ \longrightarrow\ \frac{1}{\sqrt2}\,T_{H_1} .
	\label{eq:action-rescaling}
\end{equation}
We will see in Section~\ref{sec:CYgap} how this rescaling of periods
determines the relative normalization between the $H_2$ and $H_1$ free
energies in \eqref{eq:introflow}.

\paragraph{Which singularities do the decoupling limits magnify?}
In \eqref{eq:upperchart}, the raw $H_2$ parameters
$(\kappa,m_2,n,u_2)$ diverge as $\delta\to0$, so it is natural to ask
how this limit lands on a finite point of the $A_3$ curve of
Proposition~\ref{prop:adjacency}. The answer is weighted rescaling.
Put $s=1/c$, so that $sb=\delta$ and $s^2=2\delta^3$, and define
rescaled coordinates $\bar X=sX$ and $\bar Y=s^2Y$. The weighted
parameters then remain completely finite as $\delta\to0$:
\[
	(\bar\kappa,\bar m_2,\bar n,\bar u_2)
	=(s\kappa,\,s^2m_2,\,s^2n,\,s^3u_2)
	=(\delta M-2,\;1-\delta M-2\delta^3J,\;1-\delta M,\;
	4\delta^3J+\delta^4C).
\]
At $\delta=0$, this approaches the finite point $(-2,1,1,0)$, where the
quartic collapses to the quadruple root $\bar Y^2=(\bar X-1)^4$ while
the regular puncture remains cleanly separated at $\bar X=0$. The
finite chart $\bar X=1+\delta x$, $\bar Y=\delta^2 y$ simply zooms in
on this $A_3$ quadruple root. Applying a weighted dilation by any
$\sigma\ne0$ moves the same $A_3$ point to $X=\sigma$ over
$(\kappa,m_2,n,u_2)=(-2\sigma,\sigma^2,\sigma^2,0)$, tracing out the
explicit one-parameter $A_3$ stratum inside the cubic family of
Lemma~\ref{lem:presentations} and meeting the $D_4$ origin as
$\sigma\to0$.

The lower decoupling step $H_1\to H_0$ works in exactly the same way.
As written in \eqref{eq:lowerescaping} of Section~\ref{sec:lower-chart},
the $H_1$ quartic at fixed finite $(T,U)$ takes the form
$y_e^2=z^3(1-z)+r^2Tz+r^3U$: at $r=0$ it has a triple root ($A_2$ cusp)
at $z=0$ and a fourth simple root at $z=1$. Rescaling $z=r v_c$ and
$y_e=r^{3/2}y$ magnifies the triple root at $z=0$ while pushing the
simple root to $v_c=1/r\to\infty$, giving $y^2=-rv_c^4+v_c^3+Tv_c+U$,
which reduces at $r=0$ to the deformed $A_2$ cubic of $H_0$. This
identifies the exact singularities magnified by the two
four-dimensional arrows of Figure~\ref{fig:chain}.

\paragraph{Limit 2: keeping the puncture (the $D_3$ punctured presentation).}
To obtain the alternative $(A_1,D_3)$ presentation used for the
rank-$3/2$ irregular conformal block \cite[\S3.1]{HNNT}, we instead
centre the zoom on the regular puncture at $X=0$. Introduce the
covariant momentum $p:=Y/X$, so that $\lambda_2=\sqrt2\,p\,\dd X$ and
the $H_2$ curve reads
\[
	p^2=X^2+2\kappa X+L+\frac{v_2}{X}+\frac{n^2}{X^2},
	\qquad L=\kappa^2+2m_2 .
\]
Hold a nonzero coupling $\kappa=\kappa_0\ne0$ fixed and scale towards
$X=0$ by setting
\[
	X=s^2 z,\qquad p=s\,h,\qquad
	L=s^2 T,\qquad v_2=s^4 U,\qquad n=s^3\mu .
\]
This is a smooth tuning inside the same $H_2$ family, corresponding to
$m_2=(s^2T-\kappa_0^2)/2$ and $u_2=s^4U-2\kappa_0 s^3\mu$. Every term
except $X^2=s^4z^2$ now scales homogeneously as $s^2$, turning the
curve and differential into
\begin{equation}
	h^2=s^2z^2+2\kappa_0z+T+\frac{U}{z}+\frac{\mu^2}{z^2},
	\qquad s^{-3}\lambda_2=\sqrt2\,h\,\dd z .
	\label{eq:h1-kept-puncture}
\end{equation}
Taking $s\to0$ simply drops the $s^2z^2$ term. For generic $\mu$, the
limiting quadratic differential
$\phi_2=h^2\,\dd z^2=(2\kappa_0 z+T+U/z+\mu^2/z^2)\,\dd z^2$ has a
double pole at $z=0$ and---setting $w=1/z$, so that
$z\,\dd z^2=w^{-5}\,\dd w^2$---a pole of order $5$ at $z=\infty$.
These are precisely the regular puncture and the rank-$3/2$ irregular
puncture of $(A_1,D_3)$. In the units $h\,\dd z$, the residues at
$z=0$ are $\pm\mu$, while $(T,U,\mu)$ carry the $H_1$ scaling
dimensions $(\tfrac23,\tfrac43,1)$ of the relevant coupling, Coulomb
modulus, and flavour mass.

\paragraph{Equivalence of the $A_3$ and $D_3$ presentations.}
At the superconformal fixed point, the isomorphism $D_3\cong A_3$ is
elementary: completing the square turns $w^2+wq^2$ into
$(w+q^2/2)^2-q^4/4$ without changing the quadratic suspension. To
verify that the two \emph{deformed} limits describe the exact same
Seiberg--Witten geometry, we must match both the curves and their
differentials.

Start from the monic $A_3$ quartic $Y^2=X^4+tX^2+mX+u$ (writing $X,Y$
for $X_1,y$), and rewrite it as
\[
	(Y+X^2+t/2)(Y-X^2-t/2)=mX+u-t^2/4 .
\]
Introducing the coordinate $V:=Y+X^2+t/2$, the second factor is
$V-2X^2-t$, so dividing by $2V$ on $\{V\ne0\}$ produces a quadratic
equation in $X$:
\[
	X^2+\frac{m}{2V}X=\frac{V}{2}-\frac{t}{2}-\frac{u-t^2/4}{2V} .
\]
Completing the square in $X$ by setting $\xi:=-X-m/(4V)$ gives a
birational map $(X,Y)\mapsto(V,\xi)$ on $\{V\ne0\}$---invertible via
$X=-\xi-m/(4V)$ and $Y=V-X^2-t/2$---that transforms the $A_3$ curve
and its differential directly into the $D_3$ form:
\begin{align}
	\xi^2    & =\frac{V}{2}-\frac{t}{2}-\frac{u-t^2/4}{2V}
	+\frac{m^2}{16V^2},\label{eq:D3curve}                  \\
	Y\,\dd X & =\xi\,\dd V+\frac{m}{4}\,\dd\log V
	+\dd\!\left(VX-\frac{X^3}{3}-\frac{t}{2}X\right).\label{eq:residue}
\end{align}
The second identity follows in one line from
$\dd(VX-X^3/3-tX/2)=X\,\dd V+(V-X^2-t/2)\,\dd X=X\,\dd V+Y\,\dd X$
together with $-X=\xi+m/(4V)$.

To match \eqref{eq:D3curve} directly to the $s=0$ limit of
\eqref{eq:h1-kept-puncture}, pick $a$ with $a^3=4\kappa_0$ and set
$V=az$ and $\xi=h/a$. Then $h\,\dd z=\xi\,\dd V$, and comparing
coefficients yields the exact parameter dictionary
\[
	t=-\frac{2T}{a^2},\qquad u=\frac{t^2}{4}-\frac{2U}{a},\qquad m=4\mu
\]
(up to the sign of the flavour mass). Thus for generic parameters
the two smooth compactifications are isomorphic. Comparing the curves alone would,
however, overlook the logarithmic term in \eqref{eq:residue}: on any
closed cycle $\gamma$ avoiding the zeros and poles of $V$, the exact
differential integrates to zero, leaving
\begin{equation}
	\frac{1}{2\pi i}\oint_\gamma\bigl(Y\,\dd X-\xi\,\dd V\bigr)
	=\frac{m}{4}\,\operatorname{wind}_\gamma(V).
	\label{eq:flavour-shift}
\end{equation}
Consequently, the Coulomb dependence of the two presentations is
identical, while their periods differ by an explicit flavour charge:
what appears as the linear mass coefficient $m$ in the $A_3$ polynomial
quartic reappears as the puncture residue $\mu=m/4$ in the $D_3$
presentation. There is thus a single $H_1$ geometry reached in two
charts, not two distinct limits. Note that this classical change of
variables matches periods up to the flavour shift
\eqref{eq:flavour-shift}; fixing the normalization of the corresponding
irregular conformal block is a separate step carried out in
Section~\ref{sec:ward}.
\subsection{BPS partition functions, vanishing cycles, and the full conifold gap}
\label{sec:CYgap}
Our central objective in four dimensions is to compute the refined
$\Omega$-background BPS partition functions
\begin{equation}\label{eq:Z-bps}
	Z_{\rm BPS}=\exp\!\left(\sum_{g\ge0}\eps^{2g-2}F_g(\zeta)\right)
\end{equation}
of the Argyres--Douglas theories $H_2$, $H_1$, and $H_0$ via
\emph{geometric engineering} on the non-compact Calabi--Yau threefold
cones $\mathcal X=\{w_1w_2=y^2-P(z)\}$ obtained by unfolding the ADE
singularities \eqref{eq:ad-cones}. In Type~IIB string theory on
$\mathcal X$, four-dimensional BPS particles arise from D3-branes
wrapping compact special Lagrangian three-cycles $\Gamma\subset\mathcal X$,
and their central charges are given by periods of the holomorphic
three-form $\Omega_i$. Integrating out the conic-bundle circle reduces
these three-fold periods directly to integrals of the Seiberg--Witten
differential $\lambda_i$ on the spectral curve $\Sigma=\{y^2=P(z)\}$
\cite{HIV,AV,BKMP,ESW}, for which we adopt the signed action convention
\begin{equation}\label{eq:action-conv}
	T_\gamma=-\frac{1}{2\pi i}\oint_\gamma\lambda_i .
\end{equation}

Because Argyres--Douglas theories are non-Lagrangian, standard
localization methods do not apply. Instead, within the B-model
topological string framework \cite{KW1,HK10,HKK}, the refined
holomorphic anomaly equations fix each stable free energy $F_g$
($g\ge2$) up to a rational holomorphic ambiguity on the Coulomb branch.
Determining that ambiguity requires exact physical \emph{boundary
	conditions} at the singular loci where the geometry degenerates. To
obtain them, we hold the masses and relevant couplings generic and vary
the Coulomb modulus until two branch points of $\Sigma$ collide. We
must then establish two facts: first, that the resulting degeneration
of $\mathcal X$ is an ordinary conifold whose vanishing three-cycle is
a single primitive $S^3$; and second, given the physical input of one
massless charged BPS hypermultiplet, how integrating out that
light hypermultiplet in the $\Omega$-background fixes the singular
behaviour of $F_g$ in terms of its vanishing period $T$.

\begin{theorem}[Vanishing cycles and periods of the AD families]\label{thm:CYgap}\label{lem:lift}\label{lem:topology}
	Use the polynomials $P$ of \eqref{eq:curves}. Write $\lambda_i=s_i y\,\dd z/D(z)$ with $(s_i,D)=(\sqrt2,z),(1,1),(1,1)$ at $H_2,H_1,H_0$ respectively. Let
	\[
		\mathcal X=\{w_1w_2=y^2-P(z)\}\subset\C^2_{w}\times\{D(z)\ne0\}\times\C_y,\qquad
		\Omega_i=s_i\,\frac{\dd w_1\wedge\dd z\wedge\dd y}{w_1D(z)} .
	\]
	At generic parameters with all masses nonzero:
	\begin{enumerate}
		\item $\mathcal X$ is smooth iff the curve $\Sigma$ is smooth, and $\Omega_i$ is a nowhere-vanishing holomorphic 3-form.
		\item Let $\mathcal D\subset\{D\ne0\}\times\C$ be a compact oriented surface with $\mathcal D\cap\Sigma=\partial\mathcal D$, along which $y^2-P$ vanishes to first order in the inward normal. The set $\Gamma_{\mathcal D}$ of points over $\mathcal D$ with $|w_1|=|w_2|$ is a closed oriented 3-manifold, and $\int_{\Gamma_{\mathcal D}}\Omega_i=2\pi i\oint_{\partial\mathcal D}\lambda_i$ up to orientation. If $\mathcal D$ is a disc, $\Gamma_{\mathcal D}\simeq S^3$; if $\mathcal D$ is an annulus with both boundary circles on $\Sigma$, $\Gamma_{\mathcal D}\simeq S^2\times S^1$.
		\item At every simple zero $u_i$ of the discriminant, $\Sigma$ has one node, located away from the punctures. $\mathcal X$ has one ordinary double point, whose vanishing cycle is a primitive $S^3$, and the local vanishing homology has rank one.
	\end{enumerate}
\end{theorem}
\begin{proof}
	(1) Singular points of $\mathcal X$ have $w_1=w_2=0$, $y^2=P$, $y=0$ and $P'=0$, i.e.\ they are singular points of $\Sigma$. $\Omega_i$ is $s_i$ times the residue of $\dd w_1\,\dd w_2\,\dd z\,\dd y/(D(w_1w_2-y^2+P))$, and $D\ne0$ on the ambient space.
	(2) Integrate the fibre circle first, $\oint\dd w_1/w_1=2\pi i$, then use $\dd z\wedge\dd y/D=-\dd(y\,\dd z/D)$ and Stokes \cite{ESW}; near $\partial\mathcal D$ the collapsing circle bundle is locally $\R^3$. A circle bundle over a disc that collapses on the boundary is the join $S^1*S^1=S^3$; over an annulus each radial segment with its circle collapsing at both ends is an $S^2$. In the punctured chart this gives $\Omega_{H_2}=\sqrt2\,\Omega_{\log}$, the normalization of Section~\ref{sec:parent-period-connection}.
	(3) A node is a double root of $P$; at $H_2$ it cannot occur at the puncture since $P(0)=n^2\ne0$. The local Morse model is the deformed conifold, with Milnor fibre $T^*S^3$; the vanishing disc lifts to its zero section. To see primitivity in the whole smooth fibre, intersect with the smooth divisor $\{w_1=0\}=\Sigma\times\C_{w_2}$ and project to the compactified curve. The lifted sphere meets the divisor along the boundary waist of the disc, transversely: near the collapsing circle $w_1$ is a complex normal coordinate on the lift. The waist is nonseparating, since removing the double factor from $P$ leaves a nonsquare and hence the normalization of the nodal curve is connected. A dual loop therefore meets the waist once. This integral intersection functional takes value $\pm1$ on the sphere.
\end{proof}
By freeness (Lemma~\ref{lem:free}), each nearby ordinary node of the
parent lifts to three distinct ordinary nodes, each with vanishing sphere
$S^3$. These are three lifts of a single node in the quotient.
The lens space $L(3,1)$ occurs instead in the base surface, as the
circle bundle of Euler number $-3$ surrounding the contracted curve
\cite{GompfStipsicz,HMV}.

\paragraph{Physical boundary condition at an ordinary node.}
Near a simple zero $u_i$ of the discriminant, Theorem~\ref{thm:CYgap}
shows that the local Calabi--Yau threefold develops a single deformed
conifold with primitive vanishing sphere $S^3$. We use the conifold
identification of the wrapped D3-brane and its antiparticle with one light charged BPS
hypermultiplet \cite{Strominger,GV,GopV}, whereas all states that
remain massive contribute only a regular germ to the free energy.

Integrating out this single hypermultiplet of central charge
$T=-\oint_\gamma\lambda_i/(2\pi i)$ in the four-dimensional
$\Omega$-background $\mathbb R^4_{\eps_1,\eps_2}$---with
$\eps_1=\eps B$, $\eps_2=-\eps/B$, and $\zeta=2-B^2-B^{-2}$ held
fixed---yields a one-loop determinant whose two hyperbolic sine factors
reflect the two equivariant spacetime rotations \cite[\S3.7]{HKK}. In
our conventions its logarithm is given by the Schwinger proper-time
integral
\begin{equation}\label{eq:schwinger}
	F^{\rm hyp}(T)=-\int_0^\infty\frac{\dd s}{s}\,e^{-sT}
	\frac{1}{4\sinh(B\eps s/2)\sinh(\eps s/(2B))}.
\end{equation}
At genus zero and one the integral uses the usual local subtractions at
$s=0$. Writing the integrand kernel as $K_B(w)/w^2$ with $w=\eps s$
gives $K_B(w)=1+(\zeta-2)w^2/24+O(w^4)$, producing the nonanalytic
leading terms $T^2\log T/(2\eps^2)$ at $g=0$ and $(\zeta-2)\log T/24$
at $g=1$ (with regular terms in the centred Gaussian convention fixed
by \eqref{eq:Gaussianlog}).

At each stable genus $g\ge2$, expanding the kernel in $w=\eps s$ with
$k_{2g}=[w^{2g}]K_B(w)$ gives an integral that converges for
$\Re T>0$ and continues analytically to a single pure pole:
\begin{equation}\label{eq:hyp-pole}
	[\eps^{2g-2}]F^{\rm hyp}(T)
	=-k_{2g}\int_0^\infty s^{2g-3}e^{-sT}\,\dd s
	=-(2g-3)!\,k_{2g}\,T^{2-2g}
	=b_g(\zeta)\,T^{2-2g}.
\end{equation}
Because only a single power of $s$ appears in the integrand at each
order $g\ge2$, every subleading pole $T^{3-2g},\dots,T^{-1}$ vanishes
identically: there is no singular term between $b_g(\zeta)T^{2-2g}$ and
the regular germ. This is the \emph{full conifold gap} \eqref{eq:gap},
which serves as the boundary condition fixing the holomorphic ambiguity
of $F_g$ in Section~\ref{sec:reconstruction}.

Finally, notice how the gap depends on the period normalization. While
the genus-one coefficient of $\log T$ is invariant under a constant
rescaling of $T$, the stable pole $b_g(\zeta)T^{2-2g}$ is homogeneous
of degree $2-2g$ in $T$ (measured in the same units as $\eps$). In the
upper decoupling limit $H_2\to H_1$ of Section~\ref{sec:h1-two-limits},
the action rescaling $T_{H_2}\to T_{H_1}/\sqrt2$ in
\eqref{eq:action-rescaling} therefore transforms the stable conifold
gap at each of the three surviving ordinary nodes as
\begin{equation}\label{eq:gap-factor}
	b_g(\zeta)\,T_{H_2}^{\,2-2g}\ \longrightarrow\
	2^{g-1}\,b_g(\zeta)\,T_{H_1}^{\,2-2g}.
\end{equation}
This accounts directly for the factor $2^{1-g}$ in the all-genus
decoupling identity \eqref{eq:introflow}: multiplying $F_g^{H_2,\prop}$
by $2^{1-g}$ converts the gaps at the three surviving nodes into $H_1$
units. Controlling the fourth node, which escapes with the regular
puncture, is the additional analytic step proved in
Theorem~\ref{thm:decoupling}.

\subsection{The flavour period and the splitting of two vanishing charges}\label{sec:walls}
Theorem~\ref{thm:CYgap}(3) applies at generic nonzero masses, where
every ordinary conifold node stays away from the regular puncture at
$X=0$ (since $P_4(0)=n^2\ne0$). In the $H_2$ family, however, dialing
$u\to0$ and $n\to0$ sends two ordinary nodes simultaneously into the
removed divisor $\{X=0\}$. Turning on a small nonzero mass $n\ne0$
splits these two nodes apart, and the topological difference between
their vanishing spheres isolates a pure flavour three-cycle
$\Gamma_{\rm fl}\simeq S^2\times S^1$ with action up to sign
$T_{\rm fl}=2\sqrt2\,n$ encountered in
Section~\ref{sec:parent-period-connection}.

\paragraph{Lifting the flavour cycle.}
Over the regular puncture $X=0$, the two points $(X,Y)=(0,\pm n)$ on
the quartic curve carry residues $\pm\sqrt2\,n$ of
$\lambda_2=\sqrt2\,Y\,\dd X/X$. Let $\gamma_\pm$ denote small positively
oriented loops around $(0,\pm n)$, and fix the local branch of
$\sqrt{P_4(X)}$ with value $+n$ at $X=0$. Over a sufficiently small
circle $|X|=\rho$, the annulus
\[
	Y=(1-2s)\sqrt{P_4(X)},\qquad 0\le s\le1,
\]
interpolates between the two sheets and has oriented boundary
$\gamma_+-\gamma_-$ in our chosen orientation. Along this annulus,
$H(X,Y)=P_4(X)-Y^2=4s(1-s)P_4(X)$ vanishes to first order at both
boundary circles $s=0$ and $s=1$. By Theorem~\ref{thm:CYgap}(2), its
circle-bundle lift is a closed three-manifold
$\Gamma_{\rm fl}\simeq S^2\times S^1$. Because the puncture loops
$\gamma_\pm$ have zero intersection with every compact cycle on
$\Sigma$, the class $\Gamma_{\rm fl}$ carries pure flavour charge.
We distinguish its signed action from the opposite orientation used
in the determinant:
\begin{equation}\label{eq:Tfl-def}
	T_{\Gamma_{\rm fl}}=-\frac{1}{2\pi i}\oint_{\gamma_+-\gamma_-}\lambda_2
	=-2\sqrt2\,n,\qquad T_{\rm fl}:=T_{-\Gamma_{\rm fl}}=2\sqrt2\,n=-r_3 .
\end{equation}

\begin{lemma}[The difference of the two vanishing charges]\label{lem:difference}
	Fix $\kappa,m$ with $m(\kappa^2+2m)\ne0$. For sufficiently small
	$n\ne0$ the two zeros of $\Disc_X P_4$ near $u=0$ are simple.
	Transport their vanishing cycles $\nu_1,\nu_2$ to a common smooth
	fibre within this two-node neighbourhood, keeping the punctures
	labelled and the compact orientation the same. Their classes satisfy
	\[
		\nu_1-\nu_2=\pm(\gamma_+-\gamma_-),\qquad
		|T_{\nu_1}-T_{\nu_2}|=2\sqrt2\,|n| .
	\]
\end{lemma}
\begin{proof}[Proof of Lemma~\ref{lem:difference}]
	We track the two nodes in three steps.

	\emph{Step 1: Counting the nodes at $n=0$.} Setting $n=0$ factors
	$P_4(X)=XC(X)$ with $C(X)=X(X^2+2\kappa X+\kappa^2+2m)+u$, so
	$\Disc_X P_4=u^2\Disc_X C$. Under the hypothesis
	$m(\kappa^2+2m)\ne0$, the three roots of $C(X)$ at $u=0$ are
	distinct ($\Disc_X C\ne0$). Exactly two zeros of $\Disc_X P_4$
	therefore collide at $u=0$ when $n=0$, counted with multiplicity.

	\emph{Step 2: Local conic zoom for small $n\ne0$.} Set
	$L:=\kappa^2+2m$ and $v:=u+2\kappa n$, and zoom into the puncture
	by rescaling $X=n\chi$, $Y=n\psi$, and $v=n\varpi$. Near $X=0$ the
	quartic reduces to the local conic
	\[
		\psi^2=1+\varpi\chi+L\chi^2+O(n).
	\]
	At $n=0$, the conic is nodal precisely at $\varpi=\pm2\sqrt L$,
	with double roots at $\chi_0=-\varpi/(2L)\ne0$. At each double root
	we have $\partial_\varpi(\psi^2)|_{\chi_0}=\chi_0\ne0$ and
	$\partial_\chi^2(\psi^2)|_{\chi_0}=2L\ne0$, so both nodes are
	nondegenerate and split into two simple discriminant zeros for
	sufficiently small $n\ne0$.

	\emph{Step 3: Comparing the two vanishing waists.} Write the
	deformed conic as $\psi^2-L(\chi-\chi_0)^2=\delta$ and pass to the
	$\C^*$-coordinate $s:=\psi+\sqrt L(\chi-\chi_0)$, which identifies
	the smooth conic with $\C^*_s$. Near either degeneration the
	vanishing cycle is the waist circle $|s|=|\delta|^{1/2}$.

	The two punctures over $\chi=0$ sit at
	$s_\pm=\pm1-\sqrt L\chi_0=\pm1+\varpi/(2\sqrt L)$. As
	$\varpi\to2\sqrt L$, $s_-=\varpi/(2\sqrt L)-1$ approaches $0$
	linearly while the waist radius $|\delta|^{1/2}$ shrinks like a
	square root, so $s_-$ lies inside the waist; as
	$\varpi\to-2\sqrt L$, $s_+=\varpi/(2\sqrt L)+1$ falls inside the
	waist in the same way. Thus near each end
	$\chi(s)=\chi_0+(s-\delta/s)/(2\sqrt L)$ has one zero and one pole
	inside the waist, giving zero $X$-winding. Letting $c_0$ be the small loop around
	$s=0$, the two oriented waists therefore enclose $c_0+\gamma_-$ and
	$c_0+\gamma_+$, respectively. Transport these classes by isotopy
	in the labelled punctured annulus, not by keeping the waist round:
	at $\varpi=0$ the circle passes through both punctures. In a common
	fibre the $c_0$ terms cancel, giving $\nu_1-\nu_2=\gamma_--\gamma_+$.
	Along a compact connecting path the representatives stay in a compact
	part of the smooth chart away from the punctures, so this relation
	persists for small $n\ne0$. Integrating the residues
	of $\lambda_2$ gives $|T_{\nu_1}-T_{\nu_2}|=2\sqrt2\,|n|$.
\end{proof}

In the Gaussian--Penner source units of
Section~\ref{sec:h2-correspondence} (where actions are rescaled by
$1/\sqrt2$), this splitting becomes $2n$, explaining why the two
vanishing actions $T$ and $T-2n$ appear together in
Proposition~\ref{prop:weak-boundary}. Crucially, however, this
difference of nodal actions does not fix a purely mass-dependent term
such as the puncture determinant $\Sigma_g$ in the matrix measure,
which is regular at every ordinary Coulomb node for $n\ne0$. To
reconstruct the intrinsic four-dimensional free energy $F_g$, we
instead impose the full conifold gap of Section~\ref{sec:CYgap} at each
\emph{separate} ordinary node on a generic Coulomb line.
\section{Intrinsic refined free energies}
\label{sec:reconstruction}
Our goal in this section is to compute the refined $\Omega$-background
BPS partition functions of the three Argyres--Douglas theories $H_2$,
$H_1$, and $H_0$ directly from their four-dimensional Seiberg--Witten
geometry. Writing the $\Omega$-background parameters at fixed ratio $B$
as $\eps_1=\eps B$ and $\eps_2=-\eps/B$, with
$\zeta=-(B-B^{-1})^2=2-B^2-B^{-2}$, we have $-\eps_1\eps_2=\eps^2$ and
$(\eps_1+\eps_2)^2=-\eps^2\zeta$. The standard two-index refined
topological string expansion in $F^{(n,h)}$ (where $h$ is the unrefined
genus and $n$ is the refinement index) therefore packages cleanly by
\emph{total order} $g=n+h$:
\begin{equation}\label{eq:refined-packaging}
	\begin{gathered}
		\log Z_{\rm BPS}
		=\sum_{n,h\ge0}(\eps_1+\eps_2)^{2n}(-\eps_1\eps_2)^{h-1}F^{(n,h)}
		=\sum_{g\ge0}\eps^{2g-2}F_g(\zeta),\\
		F_g(\zeta)=\sum_{n=0}^{g}(-\zeta)^n F^{(n,g-n)}.
	\end{gathered}
\end{equation}
Each $F_g(\zeta)$ is a polynomial of degree at most $g$ in $\zeta$ that
simultaneously encodes all refined amplitudes of total order $g$:
setting $\zeta=0$ ($B=1$) recovers the unrefined (self-dual) genus-$g$
free energy $F^{(0,g)}$, while the top coefficient $[\zeta^g]F_g(\zeta)$
gives the Nekrasov--Shatashvili piece $(-1)^g F^{(g,0)}$.

Because Argyres--Douglas theories lack a Lagrangian description, we
exploit their \emph{geometric engineering} in Type~IIB string theory on
the local Calabi--Yau threefold cones $\mathcal X=\{w_1w_2=y^2-P(z)\}$
of Section~\ref{sec:CYgap}: integrating out the conic-bundle circle
reduces the computation of $Z_{\rm BPS}$ to the B-model refined
topological string on the elliptic spectral curve
$\Sigma=\{y^2=P(z)\}$, where the free energies $F_g(\zeta)$ are governed
by the refined Bershadsky--Cecotti--Ooguri--Vafa (BCOV) holomorphic
anomaly equations \cite{BCOV,HK,KW1,HK10,HKK}.

In B-model topological string theory, the free energy $F_g$ is not a
purely holomorphic function on the Coulomb branch: its dependence on the
choice of symplectic marking (polarization) $(A,A^\vee)$ of $\Sigma$ is
encoded in a single non-holomorphic, or quasi-modular, building block
known as the \emph{propagator} $S$. On a marked elliptic curve with
holomorphic period $\Omega_A=2\pi\varpi$ and modulus $\tau$, the
propagator is realized by the second Eisenstein series
$S_A=E_2(\tau)/(12\varpi^2)$ (equivalently, as a ratio of first- and
second-kind periods). Promoting $S$ to an independent algebraic
variable turns each stable free energy $F_g(u,S)$ into a polynomial in
$S$ whose coefficients are rational functions of the Coulomb modulus
$u$. At each stable total order $g\ge2$, the refined holomorphic
anomaly equation expresses the derivative $\partial_S F_g$ recursively
in terms of lower-order amplitudes $F_{<g}$ (with $\zeta$ carried
polynomially through the genus-one seed). Direct integration in $S$
therefore fixes all $S$-dependent terms immediately, leaving only an
$S$-independent rational function $f_g(u)$---the \emph{holomorphic
	ambiguity}---whose finite poles can lie only at the discriminant nodes
$\D(u_i)=0$.

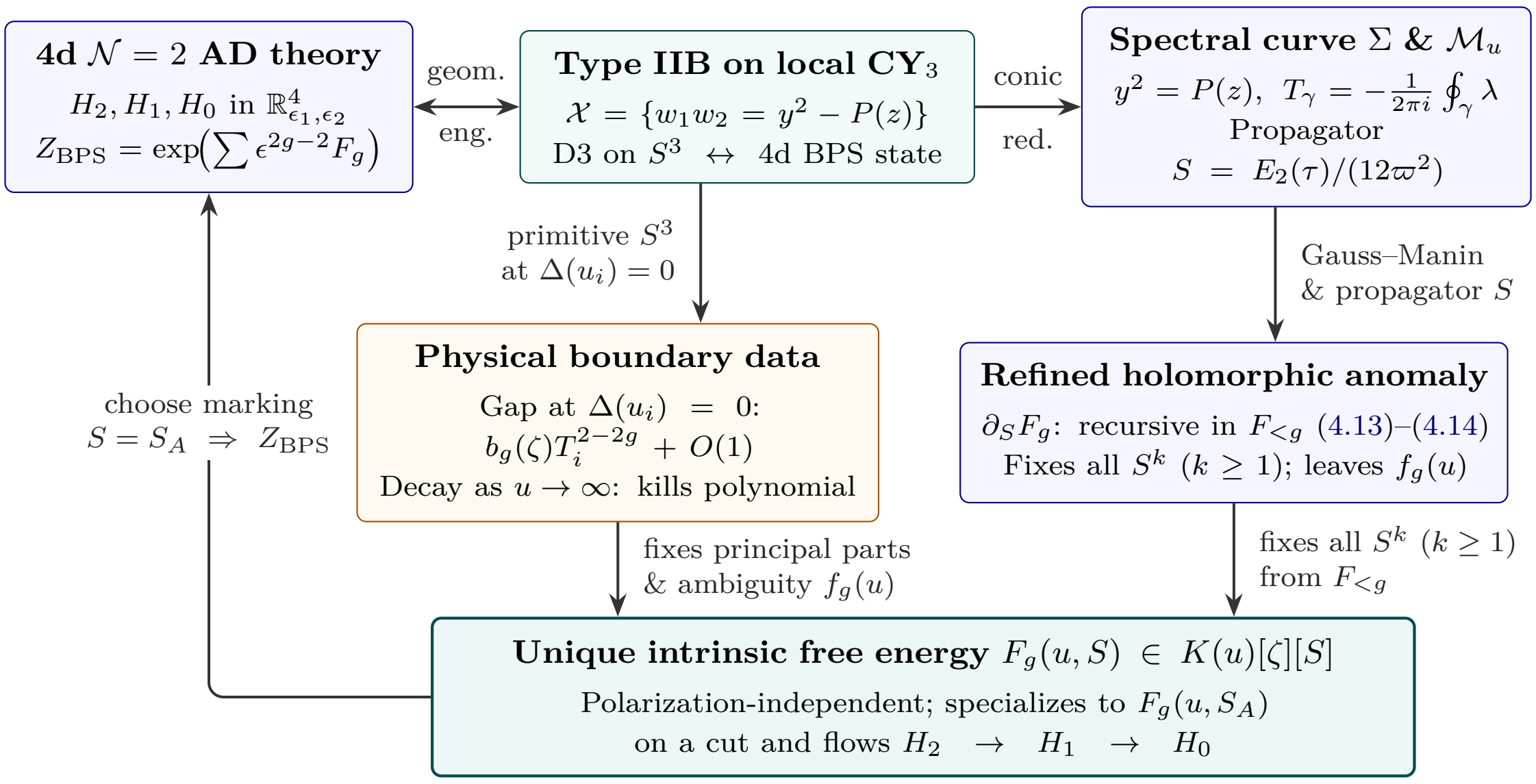
\begin{figure}[!htb]\centering
	\begin{tikzpicture}[>=Stealth,font=\footnotesize,
			card/.style={rounded corners=2.5pt,align=center,
					inner sep=5.5pt,minimum height=1.35cm},
			phys/.style={card,draw=blue!55!black,fill=blue!4},
			geom/.style={card,draw=teal!55!black,fill=teal!5},
			bdy/.style={card,draw=orange!65!black,fill=orange!5},
			outcard/.style={card,draw=teal!60!black,fill=teal!7,line width=.8pt,minimum height=1.15cm},
			arr/.style={->,line width=.75pt,draw=black!80},
			biarr/.style={<->,line width=.75pt,draw=black!80},
			lab/.style={font=\scriptsize,align=center,text=black!85}]

		\node[phys,text width=3.55cm] (ad) at (0,0)
		{\textbf{4d $\mathcal N=2$ AD theory}\\[2.5pt]
		{\scriptsize $H_2,H_1,H_0$ in $\R^4_{\eps_1,\eps_2}$}\\
		{\scriptsize $Z_{\rm BPS}=\exp\!\bigl(\sum\eps^{2g-2}F_g\bigr)$}};

		\node[geom,text width=4.0cm] (cy) at (5.2,0)
		{\textbf{Type IIB on local CY$_3$}\\[2.5pt]
		{\scriptsize $\mathcal X=\{w_1w_2=y^2-P(z)\}$}\\
		{\scriptsize D3 on $S^3\ \leftrightarrow\ $ 4d BPS state}};

		\node[phys,text width=3.95cm] (curve) at (10.6,0)
		{\textbf{Spectral curve $\Sigma$ \& $\mathcal M_u$}\\[2.5pt]
		{\scriptsize $y^2=P(z)$,\; $T_\gamma=-\frac{1}{2\pi i}\oint_\gamma\lambda$}\\
		{\scriptsize Propagator $S=E_2(\tau)/(12\varpi^2)$}};

		\draw[biarr] (ad.east) --
		node[lab,above,yshift=2pt]{geom.}
		node[lab,below,yshift=-2pt]{eng.} (cy.west);
		\draw[arr] (cy.east) --
		node[lab,above,yshift=2pt]{conic}
		node[lab,below,yshift=-2pt]{red.} (curve.west);

		\node[bdy,text width=4.65cm] (bc) at (3.95,-3.05)
		{\textbf{Physical boundary data}\\[2.5pt]
		{\scriptsize Gap at $\D(u_i)=0$:\; $b_g(\zeta)T_i^{2-2g}+O(1)$}\\
		{\scriptsize Decay as $u\to\infty$: kills polynomial}};

		\node[phys,text width=4.9cm] (hae) at (9.9,-3.05)
		{\textbf{Refined holomorphic anomaly}\\[2.5pt]
		{\scriptsize $\partial_S F_g$: recursive in $F_{<g}$ \eqref{eq:hae2}--\eqref{eq:hae}}\\
		{\scriptsize Fixes all $S^k$ ($k\ge1$); leaves $f_g(u)$}};

		\draw[arr] ([xshift=-0.45cm]cy.south) --
		node[lab,left,xshift=-3pt,align=right]{primitive $S^3$\\at $\D(u_i)=0$}
		([xshift=-0.45cm]cy.south |- bc.north);
		\draw[arr] ([xshift=-0.3cm]curve.south) --
		node[lab,right,xshift=3pt,align=left]{Gauss--Manin\\\& propagator $S$}
		([xshift=-0.3cm]curve.south |- hae.north);

		\node[outcard,text width=9.1cm] (out) at (6.9,-5.7)
		{\textbf{Unique intrinsic free energy $F_g(u,S)\in K(u)[\zeta][S]$}\\[2.5pt]
		{\scriptsize Polarization-independent; specializes to $F_g(u,S_A)$ on a cut and flows $H_2\to H_1\to H_0$}};

		\draw[arr] (bc.south) --
		node[lab,right,xshift=3pt,align=left]{fixes principal parts\\\& ambiguity $f_g(u)$}
		(bc.south |- out.north);
		\draw[arr] (hae.south) --
		node[lab,right,xshift=3pt,align=left]{fixes all $S^k$ ($k\ge1$)\\from $F_{<g}$}
		(hae.south |- out.north);

		\draw[arr,rounded corners=4pt] (out.west) -- (0,-5.7) -- (ad.south);
		\node[lab,fill=white,inner sep=2pt] at (0,-3.05) {choose marking\\$S=S_A\ \Rightarrow\ Z_{\rm BPS}$};
	\end{tikzpicture}
	\caption{Geometric engineering and refined holomorphic anomaly
		reconstruction for the Argyres--Douglas chain. Top row: Type~IIB
		string theory on the local Calabi--Yau threefold cone $\mathcal X$
		engineers the four-dimensional $\mathcal N=2$ theory in the
		$\Omega$-background, and conic-bundle reduction maps D3-brane
		periods on compact three-cycles to Seiberg--Witten periods on the
		elliptic curve $\Sigma$. Middle and bottom rows: treating the
		quasi-modular propagator $S$ as an independent variable, the
		refined holomorphic anomaly equation fixes every $S$-dependent
		term of $F_g(u,S)$ recursively from lower genera, while the
		conifold gaps at the simple nodes $\D(u_i)=0$ and decay at
		$u\to\infty$ determine the remaining rational holomorphic
		ambiguity $f_g(u)$ uniquely. Choosing a symplectic marking
		$S=S_A$ then recovers the framed BPS partition function
		$Z_{\rm BPS}$.}
	\label{fig:geom-engineering}
\end{figure}

The physical boundary conditions derived in Section~\ref{sec:CYgap}
then close the problem completely. At each simple node $u_i$,
integrating out the single massless D3-brane hypermultiplet wrapping the
vanishing $S^3$ prescribes the full conifold gap
$F_g(u,S_i(u))=b_g(\zeta)T_i(u)^{2-2g}+O(1)$, which determines the
entire principal part of $f_g(u)$ at $u_i$; decay at Coulomb infinity
$u\to\infty$ eliminates any residual polynomial. Because this
reconstruction never commits to a particular $A$-cycle, it produces a
single, polarization-independent (\emph{intrinsic}) polynomial
$F_g(u,S)$ before any cut is chosen (Figure~\ref{fig:geom-engineering}).

The remainder of this section carries out the intrinsic reconstruction
in two steps: we set up the Weierstrass invariants, Gauss--Manin system,
and propagator $S$ (Section~\ref{sec:curves}), and then formulate the
refined holomorphic anomaly and full-gap boundary problem, prove unique
finite algebraic reconstruction and quasi-homogeneity, and exhibit the
universal total-order-two expression across all three theories
(Sections~4.2--4.5). Section~\ref{sec:degeneration} then specializes
these intrinsic amplitudes across the two-chart degeneration limits of
Section~\ref{sec:h1-two-limits} to prove the exact all-genus decoupling
flow $H_2\to H_1\to H_0$. Throughout Sections~\ref{sec:reconstruction}
and~\ref{sec:degeneration} we prescribe the geometric data of
Theorem~\ref{thm:reconstruction}; beginning in Section~\ref{sec:special-geometry}, we
cross to the matrix-model and two-dimensional conformal field theory
side, where the same anomaly will instead follow from loop equations.

\subsection{Curves, actions and propagator}
\label{sec:curves}

Use $B\ne0$, $\beta=B^2$, $Q_s=B-B^{-1}$ and $\zeta=-Q_s^2=2-\beta-\beta^{-1}$. The source equivariant parameters are $\eps_1=\eps B$, $\eps_2=-\eps/B$. At fixed $B$, stable total order $g$ refers to the coefficient of $\hbar^{2g-2}$ in the even expansion in the relevant geometric scale $\hbar$. Thus the refinement index plus the usual genus is $g$, and $\zeta=0$ is the self-dual case. We use the spectral curves and differentials \eqref{eq:curves} of Section~\ref{sec:three-geometries}; the differential is part of the data. In the first row $L=\kappa^2+2m_2$, $v=u_2+2\kappa n$; $m_2,n$ are masses and $\kappa$ is a relevant coupling. We distinguish $m_2,u_2$ from the corresponding parameters of the monic quartic. The factor $\sqrt2$ in the $H_2$ differential is a normalization: it gives $\partial_{u_2}\lambda=\dd X/(\sqrt2\,Y)$, and in the critical limit of Section~\ref{sec:degeneration} it makes $\lambda$ tend to $\lambda_1/\sqrt2$ on compact cycles, which is the origin of the factor $2^{1-g}$ in \eqref{eq:introflow}. The Coulomb derivatives in the three rows are $\partial_v$ (equivalently $\partial_{u_2}$), $\partial_u$ and $\partial_u$ at fixed remaining parameters. We use $n\ne0$ in the punctured quartic. All parameters are generic unless a particular regular specialization is stated. In particular the finite nodal values on the Coulomb line are distinct. Choose a local marking $(A,A^{\vee})$ of the elliptic curve with $A\cdot A^{\vee}=1$ and nonzero holomorphic period $\Omega_A=\oint_A\dd X/Y$. The signed action of a cycle $\gamma$ is $T_\gamma=-\oint_\gamma\lambda/(2\pi i)$. Only even inverse powers of $T_\gamma$ enter the stable Gaussian gaps.

Each family in \eqref{eq:curves} is quasi-homogeneous. We assign the positive weights
\begin{equation}
	\begin{gathered}
		H_2:\ (X,Y,\kappa,m_2,n,u_2)\mapsto(1,2,1,2,2,3),\qquad
		H_1:\ (X,Y,t,m,u)\mapsto(1,2,2,3,4),\\
		H_0:\ (X,Y,t,u)\mapsto(2,3,4,6),
	\end{gathered}\label{eq:weights}
\end{equation}
and weight $0$ to $\zeta$. Then $\lambda$ has weight $w_\lambda=2,3,5$ respectively, the invariants $f,G,\D$ below have weights $4,6,12$, and the propagator $S$ below has weight $2$ in all three cases.

The differential-normalized Weierstrass equation is
\begin{equation}
	V^2=4W^3-fW-G,\qquad \frac{\dd W}{V}=\frac{\dd X}{Y},\qquad \D=f^3-27G^2. \label{eq:weierstrass}
\end{equation}
For a quartic $aX^4+bX^3+cX^2+dX+e$, use
\begin{equation}
	f=\frac{c^2}{12}-\frac{bd}{4}+ae,\qquad
	G=-\frac{c^3}{216}+\frac{bcd}{48}+\frac{ace}{6}-\frac{ad^2}{16}-\frac{b^2e}{16}.\label{eq:quarticinvariants}
\end{equation}
Indeed, at a simple root $r$ the substitution $W=P'(r)/(4(X-r))+P''(r)/24$, $V=-P'(r)Y/(4(X-r)^2)$ gives \eqref{eq:weierstrass}. For the cubic take $W=X/4$, $V=Y/4$. The invariants are
\begin{equation}
	\begin{array}{c|ll}
		    & f                     & G                                                 \\\midrule
		H_2 & L^2/12-\kappa v/2+n^2 & -L^3/216+\kappa Lv/24+Ln^2/6-v^2/16-\kappa^2n^2/4 \\[1pt]
		H_1 & t^2/12+u              & -t^3/216+tu/6-m^2/16                              \\[1pt]
		H_0 & -t/4                  & -u/16.
	\end{array}\label{eq:invariants}
\end{equation}
In each row $\Disc_X(P)=256\D$. The degrees of $\D$ in the respective Coulomb moduli are $4,3,2$. For the monic quartic and cubic,
\begin{align}
	\D_{H_1} & =u^3-\tfrac12 t^2u^2+\tfrac1{16}(t^4+9tm^2)u-\tfrac1{64}t^3m^2-\tfrac{27}{256}m^4, \\
	\D_{H_0} & =-(4t^3+27u^2)/256.\label{eq:discmonic}
\end{align}

Put $H=3Gf'-2fG'$, where the prime denotes the Coulomb derivative. Reduction of the derivatives of the first- and second-kind forms modulo exact differentials gives the Gauss--Manin equation
\begin{equation}
	\partial_u\begin{pmatrix}\dd W/V\\W\dd W/V\end{pmatrix}
	\equiv
	\begin{pmatrix}-\D'/12\D&-3H/2\D\\ fH/8\D&\D'/12\D\end{pmatrix}
	\begin{pmatrix}\dd W/V\\W\dd W/V\end{pmatrix}.
	\label{eq:GM}
\end{equation}
Here and in formulas common to the three theories, $u$ means the Coulomb coordinate of that row. To avoid using the cycle name as a coefficient, define
\begin{equation}
	\mathfrak a_u=\frac{3H}{2\D},\quad \mathfrak b_u=\frac{\D'}{6\D},\quad \mathfrak c_u=\frac{fH}{8\D},\quad
	S_A=-\frac{\oint_A W\dd W/V}{\oint_A \dd W/V}.\label{eq:GMcoeffs}
\end{equation}
On the marked section, $\partial_u S_A=-\mathfrak a_u S_A^2+\mathfrak b_u S_A-\mathfrak c_u$ and $\partial_u\log\Omega_A=\mathfrak a_u S_A-\mathfrak b_u/2$. During reconstruction introduce $S$ as an independent variable, and set
\begin{equation}
	D=\partial_u+(-\mathfrak a_uS^2+\mathfrak b_uS-\mathfrak c_u)\partial_S,\qquad k=\mathfrak a_uS-\mathfrak b_u/2.
	\label{eq:lift}
\end{equation}
The marking evaluation of $D$ is the ordinary Coulomb derivative on the section. On a quartic the period ratio is
\begin{equation}
	S_A=-\frac{\oint_A (X^2+\kappa X)\dd X/Y}{2\Omega_A}-\frac{L}{12}
	\quad(H_2),\qquad
	S_A=-\frac{\oint_A X^2\dd X/Y}{2\Omega_A}-\frac{t}{12}\quad(H_1),\label{eq:quarticS}
\end{equation}
and on the cubic $S_A=-\oint_A X\dd X/Y/(4\Omega_A)$. Indeed the root
substitution gives, with $(\kappa,L)=(0,t)$ for $H_1$,
\[
	\left(W-\frac{X^2+\kappa X}{2}-\frac L{12}\right)\frac{\dd X}{Y}
	=-\frac12\dd\!\left(\frac{Y}{X-r}\right).
\]
These identities also fix the propagator shifts in the limit charts. We use Eisenstein series as in the modular description of Seiberg--Witten amplitudes \cite{HK}. With $\varpi=\Omega_A/(2\pi)$ and $\tau=\oint_{A^{\vee}}\dd X/Y\,/\Omega_A$, our convention is $S_A=E_2(\tau)/(12\varpi^2)$, $E_4=12f\varpi^4$, $E_6=216G\varpi^6$. The independent variable records the polynomial dependence on the polarization. The pole bounds below do not involve a division by $H$.

\subsection{The anomaly and the full gap}

We formulate the intrinsic amplitudes as a prescribed boundary-value problem. The refined genus-one derivative seed is
\begin{equation}
	j=DF_1=-\frac{\mathfrak a_uS}{2}+\frac{\zeta-1}{4}\mathfrak b_u.\label{eq:seed}
\end{equation}
On a marked cut this is the derivative of
$-\tfrac12\log\Omega_A+(\zeta-2)\log\D/24$. On the $H_2$ light curve the period logarithm is equivalently the logarithm of the electric Jacobian, since
$\partial_u a_{\rm el}\propto\Omega_A$ at fixed masses and coupling.

In the differential units of \eqref{eq:curves} use the refined anomaly equations \cite{KW1,HK10,HKK} (see \cite{EMO} for the self-dual matrix-model form and \cite{FGMS} for the application to rank-one Argyres--Douglas theories)
\begin{align}
	\partial_S F_2 & =c_\lambda\bigl((D-k)j+j^2\bigr),\label{eq:hae2} \\
	\partial_S F_g & =c_\lambda\left[(D^2+(2j-k)D)F_{g-1}+
		\sum_{a=2}^{g-2}(DF_a)(DF_{g-a})\right],\quad g\ge3,\label{eq:hae}
\end{align}
where $c_\lambda=1$ for $H_2$ and $c_\lambda=2$ for $H_1,H_0$. The factor follows from the squared action Jacobian: $\partial_{u_2}\lambda=\dd X/(\sqrt2 Y)$ in $H_2$ and $\partial_u\lambda=\dd X/(2Y)$ in the other rows. In particular the genus-one terms in the higher-order equation contribute $2j-k$, not just the connection term. We use these equations as data, without presupposing their realization by an actual refined saddle expansion.

In terms of the centred kernel of \eqref{eq:schwinger}, the stable coefficients are
\begin{equation}
	K_B(w)=\frac{w^2}{4\sinh(Bw/2)\sinh(w/(2B))},\qquad
	b_g(\zeta)=-(2g-3)![w^{2g}]K_B(w).\label{eq:kernel}
\end{equation}
These polynomials are symmetric in $B^2,B^{-2}$, hence have degree at most $g$ in $\zeta=2-B^2-B^{-2}$. They reduce at $B=1$ to $\Bern_{2g}/(2g(2g-2))$, with $\Bern_j$ the Bernoulli numbers. At a simple discriminant zero $u_i$, take the vanishing cycle $A_i$, its regular propagator section $S_i$, and its signed action $T_i$. The full gap is
\begin{equation}
	F_g(u,S_i(u))=b_g(\zeta)T_i(u)^{2-2g}+O(1),\qquad u\to u_i .\label{eq:gap}
\end{equation}
Regularity here is in the flat coordinate $T_i$, with the propagator specialized to $S_i$. For instance, at self-duality $F_2=-1/(240T_i^2)+O(1)$, with zero $T_i^{-1}$ coefficient. In an algebraic coordinate $e=u-u_i$ the same double pole generally has a simple-pole term, since $T_i=c_i e+O(e^2)$ with $c_i\ne0$. Reconstruction therefore prescribes the entire principal part of $b_g(\zeta)T_i(e)^{2-2g}$ in $e$.

\begin{lemma}[Gaussian anchor]\label{lem:gauss-anchor}
	Suppose the marked germ of $F_g$ is meromorphic and satisfies \eqref{eq:gap} at $u_i$, and put $p=2g-2$. On the section $S=S_i(u)$ the action $T_i$ is a local coordinate at $u_i$, and
	\[
		F_g(u,S_i(u))=b_g(\zeta)T_i^{-p}+R_g(T_i),
	\]
	with $R_g$ a power series in $T_i$. The centred Gaussian logarithm \eqref{eq:Gaussianlog} has the same principal part in its argument: $[\eps^p]G_\eps(T)=b_g(\zeta)T^{-p}$.
\end{lemma}
\begin{proof}
	Since $T_i=c_ie+O(e^2)$ with $c_i\ne0$ and $S_i$ is regular, $F_g(u,S_i(u))$ is meromorphic in $T_i$, and \eqref{eq:gap} states that its principal part is $b_gT_i^{-p}$. The second statement is the definition of $G_\eps$.
\end{proof}
The lemma is used four times: at the two-empty-cut corner of $H_1$ (Proposition~\ref{prop:two-cut-anchor}), on the generic nodal axis of both matrix sources (Theorem~\ref{thm:sg-comparison}), at weak coupling in $H_2$ (Proposition~\ref{prop:weak-boundary}) and at the Gaussian point of $H_0$ (Theorem~\ref{thm:h0-stable-correspondence}). In each case a matrix source with a centred Gaussian (Barnes) factor of action $T_i$ has the same principal part on the corresponding filling axis.

\begin{definition}[Proper amplitudes]\label{def:proper}
	Let $K$ be the field of rational functions of the fixed non-Coulomb parameters, and write $K(u)[\zeta]$ for polynomials in $\zeta$ with coefficients rational in the Coulomb modulus $u$ over $K$. At a stable order put $p=2g-2$. A proper amplitude is a polynomial in $S$ with coefficients in $K(u)[\zeta]$, whose only finite Coulomb poles lie at $\D=0$, and whose coefficients vanish at $u=\infty$. We take the pole order at most $p$, the propagator degree at most $3g-3$, and the refinement degree at most $g$.
\end{definition}
The punctured quartic requires care: a mass-only function, such as $c_g(\zeta)n^{2-2g}$, is regular at every ordinary node for $n\ne0$ and is killed by both $D$ and the fixed-$n$ coupling derivative. Properness fixes the intrinsic decaying part. The puncture scalar of the ordinary recursion and the shifted inverse Gaussian scalar in a refined formal source are additional normalization data. We denote the intrinsic solution for $H_2$ by $F_g^{H_2,\prop}$ and that for the monic curves simply by $F_g^{H_i}$. This convention is not an assertion that a Virasoro pairing equals the proper part without restoration (see Section~\ref{sec:normalization}).

\subsection{Finite reconstruction as a principal-part problem}
\begin{theorem}[Intrinsic reconstruction]\label{thm:reconstruction}
	For each of the three generic Coulomb lines in \eqref{eq:curves}, equations \eqref{eq:hae2}--\eqref{eq:gap} have a unique proper solution at every stable total order. In particular
	\begin{equation}
		\D^{2g-2}F_g\in K[u,S,\zeta],\qquad
		\deg_S F_g\le3g-3,\qquad\deg_\zeta F_g\le g.\label{eq:bounds}
	\end{equation}
	At each zero $u_i$ the calculation uses finitely many normalized jets. The period ratio $S_i$ and the even powers $T_i^{2-2g}$ descend to the local coefficient field $K(u_i)$, with the refinement polynomial carried as a parameter. Changing the sign of the chosen square root leaves these interpolation data invariant.
\end{theorem}
\begin{proof}
	From \eqref{eq:invariants}, each coefficient of the quadratic vector field in $D-\partial_u$, and those of $k,j$, is $O(u^{-1})$ or faster. The coefficientwise derivative $D$ improves decay at infinity and raises the discriminant pole order by at most one, and the $S$-degree by at most one. At genus two the right side of \eqref{eq:hae2} has pole order and $S$-degree at most two. At higher genus the connected term has pole order at most $(2g-4)+2=p$ and $S$-degree at most $3g-4$. A split term with $a+(g-a)=g$ has pole order at most $(2a-1)+(2g-2a-1)=p$ and the same degree bound. The refinement degrees are preserved by $D$ and bounded by $g$ in the products. Integrating in $S$ with zero constant gives a positive-propagator polynomial $F_g^+$, already proper with the asserted bounds. This step is important: an $S$-independent ambiguity cannot cure growth of a positive-propagator coefficient.

	Write $e=u-u_i$. At an ordinary double root of the pencil $P$ with $P_{xx}P_u\ne0$, solving $(P,P_x)=0$ continues the node holomorphically in the deformation parameters. A fixed projected circle about the two colliding roots, away from any puncture, computes the local period jets by residues. The nodal period of $\dd X/Y$ is nonzero, and the Coulomb variation of $\lambda$ is a nonzero multiple of this form. Thus $T_i=e$ times a joint unit. The second-kind numerator is regular on the circle and its ratio to the first-kind period gives a regular $S_i$. The double root is the common linear factor of $P,P'$ and lies in $K(u_i)$. The square root of the complementary factor at the node cancels from the period ratio and from the even negative power $T_i^{-p}$. Thus the jets of $S_i,T_i^{-p}$ have coefficients in $K(u_i)$ and are Galois-equivariant.

	The unique proper ambiguity is the sum of the required principal parts, each read as a rational function vanishing at infinity:
	\begin{equation}\label{eq:pp-reconstruction}
		F_g=F_g^++\sum_i\PP_{u_i}\!\left[b_gT_i^{-p}-F_g^+(u,S_i(u))\right].
	\end{equation}
	Indeed these terms impose the full gap at each node. Any other correction differs by a polynomial in $u$ decaying at infinity and therefore vanishes. Galois equivariance descends the sum to $K$ and the construction is linear in the refinement coefficients. The construction allows vertical denominators over the generic parameter field.
\end{proof}

\subsection{Quasi-homogeneity, decay at infinity and the gap as physical input}
\label{sec:premise}

Over the field of rational deformation parameters, properness is a boundary condition at Coulomb infinity. When the numerator is polynomial also in the deformations and the denominator is a power of the discriminant, negative weight already implies this boundary condition, as anticipated in \cite[Sect.~4.3]{HKK}.

\begin{lemma}[Decay from quasi-homogeneity]\label{lem:decay}
	Use the weights \eqref{eq:weights}. Let $\Phi$ be a polynomial in $S$ whose coefficients have the form $P/\D^p$, where $P$ is a polynomial in the Coulomb modulus and in the deformation parameters with coefficients in $\Q[\zeta]$. If $\Phi$ is quasi-homogeneous of negative weight, then every $S$-coefficient of $\Phi$ vanishes at $u=\infty$.
\end{lemma}
\begin{proof}
	Let $\Phi_\ell=P_\ell/\D^p$ be the coefficient of $S^\ell$, of weight $w_\ell=\wt\Phi-2\ell<0$. Then $P_\ell$ is quasi-homogeneous of weight $w_\ell+12p$. Every monomial of $P_\ell$ has the form $u^a m$, with $m$ a monomial in the deformation parameters of nonnegative weight, so $a\,\wt(u)\le w_\ell+12p<12p$. The discriminant contains the pure power $u^{\deg_u\D}$ with nonzero coefficient ($u^3$ in $H_1$, $-27u^2/256$ in $H_0$ and $-27v^4/256$ in $H_2$), so $\deg_u\D=12/\wt(u)$. Hence $\deg_uP_\ell<p\deg_u\D=\deg_u\D^p$.
\end{proof}

\begin{proposition}[Quasi-homogeneity]\label{prop:homog}
	The unique proper solution of Theorem~\ref{thm:reconstruction} is quasi-homogeneous of weight $-(2g-2)w_\lambda$, with $S$ of weight $2$.
\end{proposition}
\begin{proof}
	The weighted rescaling by $\mu\in\C^\times$ maps each family in \eqref{eq:curves} to itself. It multiplies $f,G,\D,H$ by $\mu^{4},\mu^{6},\mu^{12},\mu^{10-\wt(u)}$, maps discriminant zeros to discriminant zeros and propagator sections to propagator sections, multiplies $D,k,j$ by $\mu^{-\wt(u)}$ and $\partial_S$ by $\mu^{-2}$, and multiplies every action by $\mu^{w_\lambda}$. In all three rows $w_\lambda=\wt(u)-1$, since $\partial_u\lambda$ is proportional to $\dd X/Y$, which has weight $-1$. Hence \eqref{eq:hae2}--\eqref{eq:gap} are covariant when $F_g$ is assigned weight $-(2g-2)w_\lambda$: the left side of \eqref{eq:hae} has weight $\wt F_g-2$, the right side has weight $\wt F_{g-1}-2\wt(u)$, and the two agree because $2w_\lambda+2=2\wt(u)$; the same count applies to \eqref{eq:hae2}, and the gap term $b_gT_i^{2-2g}$ has weight $-(2g-2)w_\lambda$. Decay at infinity is preserved by the rescaling. The rescaled solution therefore solves the same problem, and uniqueness identifies it with $F_g$.
\end{proof}

\subsection{A worked example: the universal genus-two expression for the AD chain}

For each of the three invariant pairs in \eqref{eq:invariants}, define
\begin{align}
	\calN={} & \frac{15}{16}H^2S^3+\left(-\frac38H'\D+\frac{11-2\zeta}{32}H\D'\right)S^2\notag \\
	         & +\left(\frac3{32}fH^2+\frac{\zeta-1}{24}\D''\D
	+\frac{(\zeta-1)(\zeta-23)}{576}(\D')^2\right)S\notag                                      \\
	         & -\frac{9-18\zeta+7\zeta^2}{160}fH'\D
	+\frac{71-142\zeta+53\zeta^2}{1920}fH\D'
	+\frac{3(43-96\zeta+39\zeta^2)}{320}GH^2.\label{eq:N2}
\end{align}
Then the intrinsic amplitudes are
\begin{equation}
	F_2^{H_2,\prop}=\frac{\calN}{\D^2},\qquad F_2^{H_i}=\frac{2\calN}{\D^2}\quad(i=0,1),\label{eq:F2}
\end{equation}
where the invariants and derivatives are taken in the respective curve conventions. The $S$-dependent terms are the zero-constant primitive of \eqref{eq:hae2}; the remaining terms solve the two generic nodal jet conditions \eqref{eq:jetchecks}. Equivalently, one may use the homogeneous invariant ansatz of Proposition~\ref{prop:homog}. Direct differentiation clears the anomaly denominator $\D^2$, the coefficientwise numerator degree is less than $2\deg_u\D$, and Appendix~\ref{app:jets} verifies the full gaps. Here
\begin{equation}
	b_2(\zeta)=-\frac{7\zeta^2-28\zeta+24}{5760},\qquad b_2(0)=-\frac1{240}.\label{eq:b2}
\end{equation}
Uniqueness in Theorem~\ref{thm:reconstruction} identifies the formula over the generic parameter field without chiral input.

Appendix~\ref{app:jets} computes the two required jets once for an affine smoothing of a double root. Each of the three AD pencils is a specialization of that local calculation.

For use on smooth fibres, three short specializations of \eqref{eq:F2}
are shown below. Each retains the full refinement dependence and leaves
$S$ independent. Take the Coulomb derivatives \emph{before} imposing
the indicated parameter values.
\[
	\renewcommand{\arraystretch}{1.6}
	\begin{array}{c|l|l}
		    & \text{fibre}                                               & F_2^{\rm prop} \\ \hline
		H_2 & \kappa=m_2=v=0,\ n\ne0
		    & -\dfrac{3S^2}{32n^4}-\dfrac{9-18\zeta+7\zeta^2}{640n^2}                     \\
		H_1 & t=u=0,\ m\ne0
		    & \dfrac{160S^3}{27m^4}-\dfrac{43-96\zeta+39\zeta^2}{270m^2}                  \\
		H_0 & u=0,\ t\ne0
		    & \dfrac{15S^3}{2t^4}+\dfrac{3(6\zeta-7)S}{16t^3}
	\end{array}
\]
For example, on the first fibre $f=n^2$, $G=H=0$, but
$H'=n^2/4$. Dropping that derivative would lose the entire row.
To obtain the restored $H_2$ coefficient in geometric units, set
$S=S_A$ and add $(3+4\zeta-\zeta^2)/(5760 n^2)$; the table itself
contains no endpoint determinant.

As a check, set $g_2=f$, $g_3=G$, $w=-H$, $Q^2=\zeta$ and $X=2S/3$ in
Bonelli--Shchechkin--Tanzini \cite[Eq.~(5.14)]{BST}. The right-hand side
is $(128/9)\calN$, giving $\mathcal F_2=\calN/(8\D^2)$ in their units.
The deformed round-sphere formulas of Fucito--Grassi--Morales--Savelli
\cite[\S\S4.1--4.3]{FGMS} give this expression at $\zeta=4$ with primes
in $U=-u/16,\,u,\,iv/4$. Each term of $\calN$ carries two Coulomb
derivatives, so $8c_\lambda(\partial_u U)^2$ converts their coefficients
to \eqref{eq:F2}: $1/16,\,16,\,-1/2$ for $H_0$, $H_1$ and proper $H_2$,
respectively (no mass-only addition from Proposition~\ref{prop:shifted}).

\section{Decoupling the escaping node}
\label{sec:degeneration}
Section~\ref{sec:reconstruction} constructed the unique intrinsic
refined free energies $F_g(u,S)$ separately for $H_2$, $H_1$, and $H_0$.
We now prove the exact all-genus decoupling flow $H_2\to H_1\to H_0$ of
\eqref{eq:introflow} directly at the level of these intrinsic
amplitudes.

\begin{figure}[ht]
	\centering
	\begin{tikzpicture}[scale=1.0,>=Stealth]
		\begin{scope}
			\draw[rounded corners=3pt,gray] (-0.3,-1.7) rectangle (5.6,1.6);
			\node[anchor=north west] at (-0.25,1.55) {\small finite chart $u$};
			\foreach \x/\y in {0.6/0.4,1.1/-0.5,1.7/0.2} {\fill (\x,\y) circle (2pt); \draw[gray] (\x,\y) circle (7pt);}
			\node[below] at (1.1,-0.8) {\footnotesize $u_i(\delta)\to u_i(0)$};
			\fill (3.9,0.3) circle (2pt);
			\draw[->,thick] (3.9,0.3) -- (5.1,0.95);
			\node[below] at (4.3,0.05) {\footnotesize $u_e(\delta)\sim\delta^{-a}w_e(0)$};
		\end{scope}
		\begin{scope}[xshift=6.4cm]
			\draw[rounded corners=3pt,gray] (-0.3,-1.7) rectangle (5.6,1.6);
			\node[anchor=north west] at (-0.25,1.55) {\small escaping chart $w=\delta^a u$};
			\foreach \x/\y in {0.75/0.08,0.85/-0.06,0.95/0.05} {\fill (\x,\y) circle (1.4pt);}
			\draw[gray,dashed] (0.85,0) circle (9pt);
			\node[below] at (0.95,-0.45) {\footnotesize $\delta^a u_i(\delta)\to0$};
			\fill (3.9,0.3) circle (2pt); \draw[gray] (3.9,0.3) circle (9pt);
			\node[below] at (3.9,-0.15) {\footnotesize $w_e(\delta)\to w_e(0)\ne0$};
		\end{scope}
	\end{tikzpicture}
	\caption{The two charts of Lemma~\ref{lem:escape}. Left: in the finite chart the finite nodes have distinct limits, each in a collar (solid circles), while one discriminant zero escapes to infinity. Right: in the escaping chart the finite nodes cluster at $w=0$, away from the collar of the escaping node. The escaping principal part is controlled in the right chart and evaluated in the left one.}
	\label{fig:charts}
\end{figure}
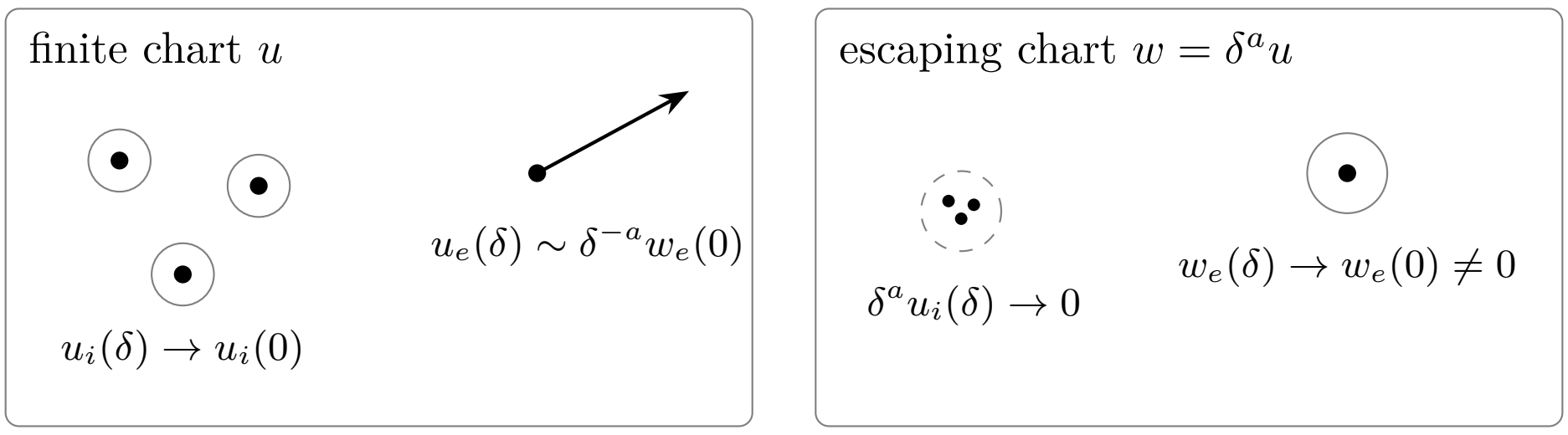

Why do the curve degenerations of Section~\ref{sec:h1-two-limits} and
the surviving conifold gaps not establish the flow immediately? Because
as a deformation parameter $\delta\to0$, one of the ordinary conifold
nodes escapes to Coulomb infinity ($u_e(\delta)\sim\delta^{-a}w_e(0)$).
A rational amplitude that decays at infinity for every $\delta\ne0$ can
nevertheless acquire a nonvanishing constant or polynomial remnant when
a pole runs off to infinity: for instance, $(1-\delta u)^{-1}$ vanishes
at $u=\infty$ for all $\delta\ne0$, yet tends to $1$ as $\delta\to0$. To
rule out such remnants, we track the escaping node inside a second,
rescaled Coulomb chart $w=\delta^a u$ (Figure~\ref{fig:charts}). In
this escaping chart the heavy vanishing action scales as $\delta^{-3}$
(for $H_2\to H_1$) or $r^{-5/2}$ (for $H_1\to H_0$), allowing us to
prove a general two-chart specialization lemma (Lemma~\ref{lem:escape})
showing that the entire escaping principal part vanishes in the finite
chart and yielding the decoupling theorem (Theorem~\ref{thm:decoupling}).

\subsection{A two-chart specialization lemma}

We use the following terminology. A family is parametrized by $\delta$ in a small disc $|\delta|<\delta_0$, possibly after a finite ramification of the original deformation parameter; all exponents below are integers in the uniformizing parameter. A \emph{collar} of a node is a closed disc of fixed small radius around the limiting position of that node, in the finite $u$-plane for a finite node and in the escaping $w$-plane for the escaping node; the radii are chosen so that the collars are pairwise disjoint, the escaping collar does not contain $w=0$, and for $|\delta|<\delta_0$ each collar contains exactly one moving node. A \emph{joint unit} on a collar is a function that is holomorphic and nowhere zero in $\delta$ and the collar coordinate jointly.

\begin{lemma}[Escaping principal parts]\label{lem:escape}
	Let $F_g$, $g\ge2$, be the proper amplitudes of Theorem~\ref{thm:reconstruction} for a family with finite Coulomb coordinate $u$ and independent propagator $S$. Suppose that $n$ nodal values $u_1(\delta),\dots,u_n(\delta)$ are holomorphic at $\delta=0$ with distinct limits, and that one further nodal value escapes: in the coordinates
	\begin{equation}
		w=\delta^a u,\qquad S_e=\delta^b S,\qquad a\ge1,\ b\ge0,\label{eq:escapingcoords}
	\end{equation}
	it is a holomorphic function $w_e(\delta)$ with $w_e(0)\ne0$. Assume:
	\begin{enumerate}
		\item[(H1)] \emph{Anomaly data.} The finite-chart anomaly prefactor may have a multiplier holomorphic in the deformation parameter, including at its zeros. In the finite chart the coefficients of $D-\partial_u$, $k$ and $j$ are holomorphic in $(\delta,u)$ on compact subsets of the $u$-plane minus the finite collars, and on each finite collar they become holomorphic after multiplication by $u-u_i(\delta)$. In the escaping variables the anomaly equations \eqref{eq:hae2}--\eqref{eq:hae} hold with $c_\lambda$ replaced by $c_\lambda\delta^\alpha$, $\alpha\ge1$, and with operators $D_e,k_e,j_e$ whose coefficients are holomorphic on the escaping collar after multiplication by $w-w_e(\delta)$.
		\item[(H2)] \emph{Gap data.} At each node the local propagator section is holomorphic in $\delta$ and the collar coordinate, and the vanishing action is the centred collar coordinate times a joint unit. At the escaping node the gap term, written with the action $T_e$ in escaping units, is $\delta^{\gamma_g}b_g(\zeta)T_e^{-p}$ with $\gamma_g\ge1$.
		\item[(H3)] \emph{Properness.} For $\delta\ne0$ every $S$-coefficient of $F_g$ is proper with poles only at the $n+1$ nodes.
	\end{enumerate}
	Then, for each $g\ge2$ and each $\ell$, the coefficient $[S^\ell]F_g$ converges as $\delta\to0$, uniformly on compact subsets of the finite $u$-plane minus $\{u_1(0),\dots,u_n(0)\}$. The limit is proper with poles only at the $u_i(0)$, satisfies the specialized anomaly equations, and satisfies the full gap at each $u_i(0)$. On such compact sets the contribution of the escaping principal part to $[S^\ell]F_g$ is $O(\delta^{\min(\alpha,\gamma_g)+b\ell})$.
\end{lemma}

\begin{proof}
	We prove by induction on $g\ge2$ the following two statements, in which $F_1$ is replaced by the seed $j$ (with exponent $1$ in place of $2a-2$):
	\begin{enumerate}
		\item[(I$_g$F)] On compact subsets of the finite $u$-plane minus the finite collars the $S$-coefficients of $F_g$ are holomorphic in $(\delta,u)$; on the $i$-th finite collar they become holomorphic after multiplication by $(u-u_i(\delta))^{2g-2}$.
		\item[(I$_g$E)] On the escaping collar the $S_e$-coefficients of $F_g$, written in $(w,S_e)$, become holomorphic in $(\delta,w)$ after multiplication by $(w-w_e(\delta))^{2g-2}$.
	\end{enumerate}
	For the seed these hold by (H1).

	\emph{Positive-propagator part.} Let $F_g^+$ be the primitive in $S$ of the right side of \eqref{eq:hae2} or \eqref{eq:hae}, with zero constant term. In the finite chart its coefficients are built from those of $D-\partial_u$, $k$, $j$ and the lower $F_a$ by differentiation and multiplication, so by (H1) and (I$_a$F) they are holomorphic on compact subsets off the finite collars; the pole count in the proof of Theorem~\ref{thm:reconstruction} shows that on the $i$-th collar they become holomorphic after multiplication by $(u-u_i)^p$. In the escaping chart the same computation, using (H1) and (I$_a$E), shows that the $S_e$-coefficients of $F_g^+$ are $\delta^\alpha$ times functions that become holomorphic on the escaping collar after multiplication by $(w-w_e)^p$. Since $S_e=\delta^bS$ has no constant term, the zero-constant primitive in $S_e$ coincides with the zero-constant primitive in $S$, so these two descriptions concern the same function $F_g^+$. This step would fail for an affine change of propagator.

	\emph{Ambiguity.} For $\delta\ne0$, $A_g=F_g-F_g^+$ is independent of $S$ and, by (H3), equal to the sum of its principal parts $\Pi_1,\dots,\Pi_n,\Pi_e$ at the nodes. By the full gap,
	\begin{equation}
		\Pi_i=\PP_{u_i}\bigl[b_gT_i^{-p}-F_g^+(u,S_i(u))\bigr],\qquad
		\Pi_e=\PP_{w_e}\bigl[\delta^{\gamma_g}b_gT_e^{-p}-F_g^+(w,S_{e,e}(w))\bigr],
	\end{equation}
	where $S_i$ and $S_{e,e}$ are the local propagator sections. A principal part at a pole inside a collar is given by Cauchy integrals over the fixed boundary circle of that collar, so its coefficients are holomorphic in $\delta$ whenever the integrand is holomorphic on the circle. By (H2) and the previous step, the coefficients of $\Pi_i$ are holomorphic in $\delta$, and the Laurent coefficients of $\Pi_e$ in $w-w_e(\delta)$ are holomorphic and divisible by $\delta^{\min(\alpha,\gamma_g)}$.

	\emph{Induction.} A finite principal part $c(\delta)(u-u_i(\delta))^{-k}$ equals $c(\delta)\delta^{ak}(w-\delta^au_i(\delta))^{-k}$, which is holomorphic on the escaping collar because that collar does not meet a neighbourhood of $w=0$. An escaping principal part $c(\delta)(w-w_e(\delta))^{-k}$, evaluated at $w=\delta^au$ with $u$ in a compact set, is holomorphic in $(\delta,u)$ because $|\delta^au-w_e(\delta)|\ge|w_e(0)|/2$ for small $\delta$. Together with the previous steps this proves (I$_g$F) and (I$_g$E); no conversion between $S$ and $S_e$ is needed for $A_g$, which is independent of the propagator.

	\emph{Limit.} Fix $\ell$ and let $f_\ell=[S^\ell]F_g$. By (H3), $f_\ell$ is the sum of its finite principal parts and its escaping principal part. The finite principal parts have holomorphic coefficients, by (I$_g$F) and the Cauchy-integral argument, so they converge to principal parts at the $u_i(0)$. For $\ell\ge1$ we have $f_\ell=[S^\ell]F_g^+=\delta^{b\ell}[S_e^\ell]F_g^+$, so the escaping principal part of $f_\ell$ is $\delta^{b\ell}$ times that of $[S_e^\ell]F_g^+$, whose coefficients are divisible by $\delta^\alpha$. For $\ell=0$ it is $\Pi_e$, with coefficients divisible by $\delta^{\min(\alpha,\gamma_g)}$. In either case, on compact subsets of the finite chart the escaping principal part is bounded by a constant times $\delta^{\min(\alpha,\gamma_g)+b\ell}$ and tends to zero. The limit of $f_\ell$ is therefore a sum of principal parts at the $u_i(0)$, i.e.\ proper with poles only at the limiting finite nodes.

	\emph{Gap and anomaly in the limit.} On the $i$-th finite collar, $(u-u_i(\delta))^p\bigl[F_g(u,S_i(u))-b_gT_i(u)^{-p}\bigr]$ is holomorphic in $(\delta,u)$, and for $\delta\ne0$ its first $p$ Taylor coefficients in $u-u_i(\delta)$ vanish. By continuity they vanish at $\delta=0$. This is the full gap at $u_i(0)$, including every subleading negative power. The anomaly equations hold for $\delta\ne0$ with coefficients that converge on compact subsets, so they hold in the limit. The argument neither estimates an unknown regular gap remainder nor interchanges a genus sum with the limit.
\end{proof}

\begin{table}[ht]\centering
	\begin{tabular}{lccccc}\toprule
		Limit        & parameter & $a$ & $b$ & $\alpha$ & $\gamma_g$ \\\midrule
		$H_2\to H_1$ & $\delta$  & 4   & 2   & 6        & $3p$       \\
		$H_1\to H_0$ & $r$       & 3   & 1   & 5        & $5p/2$     \\
		weak $H_2$   & $\sigma$  & 2   & 2   & 4        & $2p$       \\\bottomrule
	\end{tabular}
	\caption{Exponents of the escaping charts, $p=2g-2$.}\label{tab:exp5}
\end{table}

In the charts below, $D,k,j$ each acquire the factor $\delta^a$ from the Coulomb derivative and $\partial_S=\delta^b\partial_{S_e}$. Thus the remote anomaly prefactor gains $\delta^{2a-b}$ in addition to the finite multiplier; if $\lambda=\delta^{-d}\lambda_e$, the gap gains $\delta^{dp}$. The weak $H_2$ row uses the shifted finite propagator and the multiplier $\sigma^2$ of Proposition~\ref{prop:weak-boundary}.

\subsection{The punctured quartic to the monic quartic}\label{sec:upper-chart}

For the amplitude theorem we use the first scaling of
Section~\ref{sec:h1-two-limits}, with $M,J,C$ finite and $M\ne0$.
Equation~\eqref{eq:upperfinite} specifies the finite-chart curve and
differential independently of the sign chosen for $b$ in \eqref{eq:upperchart}.
The limiting compact action is that of $\lambda_1$ divided by $\sqrt2$.
Hence $\Phi_g=2^{1-g}F_g^{H_2,\prop}$, pulled back to this chart, has
the correct limiting gap. It remains to control the node outside the chart.

The invariants and propagator in the finite chart satisfy
\begin{equation}
	(f_2,G_2,\D_2,S_2)=(b^4 f,b^6G,b^{12}\D,b^2S),\qquad \partial_{u_2}=(2/b)\partial_C,
\end{equation}
where $(f,G,\D)$ are those of \eqref{eq:upperfinite}. The identity follows directly from \eqref{eq:quarticinvariants} or from $\dd X/Y=b^{-1}\dd x/y$. Equation \eqref{eq:quarticS} gives the same scaling for the marked propagator. In independent $S$, the original $D,k,j$ scale by $2/b$ relative to those computed in $C,S$. Before genus conversion the anomaly acquires a factor $4$; after conversion to $\Phi_g$ the factor is $2$ at every stable order. For example $2^{1-g}\cdot 4\cdot 2^{g-2}=2$ in the connected term; the split terms have the same factor. This is the correct monic-quartic anomaly. The finite Coulomb derivative is through the whole polynomial, $\partial_C y^2=1+\delta x$, not a derivative at fixed raw linear coefficient. Three distinct finite nodal values survive at generic $(M,J)$.

In the escaping chart put
\begin{equation}
	z=\delta x,\quad w=\delta^4 C,\quad y_e=\delta^2 y,
	\qquad y_e^2=z^2(z+\delta M)^2+(1+z)(w-4J\delta^3 z).\label{eq:upperescaping}
\end{equation}
Now $\lambda_2=\delta^{-3}y_e\dd z/(\sqrt2(1+z))$. At $\delta=0$ the nonzero critical value of $w=-z^4/(1+z)$ occurs at $z=-4/3$, with $w_e=256/27$. It is ordinary and distinct from the puncture $z=-1$. This is the fourth discriminant zero. The other three values tend to $w=0$, outside the escaping collar. The invariants and propagator in the two charts are related by $f_e=\delta^4 f$, $G_e=\delta^6G$, $S_e=\delta^2S$ and $\partial_C=\delta^4\partial_w$. Consequently the finite-chart $D,k,j$ are $\delta^4$ times those in escaping units. The transformed anomaly for $\Phi_g$ has prefactor $2\delta^6$ and the escaping gap carries $\delta^{3p}$ with $p=2g-2$.

For Lemma~\ref{lem:escape}, the finite and escaping invariants are polynomial in their respective chart coordinates. At each ordinary node the discriminant is a simple local factor times a unit. In the Coulomb variation of $\lambda$, the factor $1+\delta x$ cancels in the finite chart and $1+z$ cancels in the remote chart, leaving a nonzero multiple of the first-kind form. The fixed-circle argument of Theorem~\ref{thm:reconstruction} gives a regular period ratio and unit action slope on both collars. At nonzero $\delta$, $u_2$ is affine in $C$, so properness holds in $C$.

\subsection{The monic quartic to the cubic}\label{sec:lower-chart}

A convenient chart for this degeneration is
\begin{equation}
	y^2=-r v_c^4+v_c^3+T v_c+U,\qquad a_r^6=-1/r,\qquad
	v_c=a_r X_1+(4r)^{-1},\qquad Y_1=a_r y.
	\label{eq:lowerchart}
\end{equation}
The differential $Y_1\dd X_1=y\dd v_c$ is unchanged. Expanding gives
\begin{equation}
	t=\frac{3a_r^4}{8r},\quad m=a_r^3\left(T+\frac{1}{8r^2}\right),\quad
	u=a_r^2\left(U+\frac{T}{4r}+\frac{3}{256r^3}\right).\label{eq:lowerdict}
\end{equation}
As in the upper chart, the root $a_r$ enters only this dictionary; the finite-chart curve $y^2=-rv_c^4+v_c^3+Tv_c+U$ with differential $y\dd v_c$ does not involve it, so the specialization does not depend on the choice of $a_r$. Varying $U$ keeps the parent coupling and mass fixed, which is useful for the lifted Coulomb derivative. The finite-chart invariants and propagator are
\begin{equation}
	f_f=-T/4-rU,\quad G_f=-U/16+rT^2/16,\quad
	S_f=-\frac{\oint_A(v_c-2r v_c^2)\dd v_c/y}{4\oint_A\dd v_c/y}.
	\label{eq:lowerinv}
\end{equation}
They satisfy $f_1=a_r^8f_f$, $G_1=a_r^{12}G_f$, $S_1=a_r^4S_f$. In fact $\dd X_1/Y_1=a_r^{-2}\dd v_c/y$; the propagator relation also follows by substituting into \eqref{eq:quarticS}. The relation $\partial_u=a_r^{-2}\partial_U$ gives $D_1,k_1,j_1$ equal to $a_r^{-2}$ times the finite-chart expressions, so the anomaly keeps its factor $2$. Two finite ordinary nodes persist at $r=0$ for $T\ne0$.

For the remote node use $z=rv_c$, $w=r^3U$, $y_e=r^{3/2}y$. The curve and differential become
\begin{equation}
	y_e^2=-z^4+z^3+r^2Tz+w,\qquad y\dd v_c=r^{-5/2}y_e\dd z.\label{eq:lowerescaping}
\end{equation}
The escaping discriminant zero tends to $w_e=-27/256$, at the ordinary double root $z=3/4$; the two finite values approach $w=0$. The escaping curve depends on $r$ only through $r^2$, so $w_e(r)$ is holomorphic. The invariants and propagator scale as $(f_e,G_e,S_e)=(r^2f_f,r^3G_f,rS_f)$. The finite-chart $D,k,j$ are $r^3$ times the escaping expressions, and $\partial_{S_f}=r\partial_{S_e}$, so the escaping anomaly carries $2r^5$. The Gaussian gap carries $r^{5p/2}=r^{5(g-1)}$, an integral power, so no ramification is needed in the lemma.

The same collar argument applies: both sets of invariants are polynomial, $P_U=P_w=1$, and the first variations are $\dd v_c/(2y)$ and $\dd z/(2y_e)$. The ordinary nodes give simple discriminant factors and unit action slopes, and $u$ is affine in $U$ for $r\ne0$. These verify the remaining hypotheses of Lemma~\ref{lem:escape}.

\subsection{The decoupling theorem}

For each chart we specialize on the subring of rational functions
$\Phi$ whose pullback, including the propagator rescaling, is regular
at zero in the degeneration parameter (on the chosen root cover):
\begin{equation}
	\begin{aligned}
		(\spc_{21}\Phi)(t,m,u,S)   & =\lim_{\delta\to0}\Phi\bigl(\kappa,m_2,n,u_2;\,b^2S\bigr), \\
		(\spc_{10}\Phi)(t_0,u_0,S) & =\lim_{r\to0}\Phi\bigl(t,m,u;\,a_r^4S\bigr),
	\end{aligned}\label{eq:spmaps}
\end{equation}
where in the first line $(\kappa,m_2,n,u_2)$ are given by \eqref{eq:upperchart} with $(M,J,C)$ determined from $(t,m,u)$ by \eqref{eq:quarticdict} (for either sign of $M$), and in the second line $(t,m,u)$ are given by \eqref{eq:lowerdict} with $(T,U)=(t_0,u_0)$. The limits are taken coefficientwise in $S$ and in the refinement polynomial.

\begin{theorem}[Refined decoupling]\label{thm:decoupling}
	At every stable total order $g\ge2$, with the prescribed anomaly, full gaps and decay, and generic deformation parameters as in Theorem~\ref{thm:reconstruction}, the limits \eqref{eq:spmaps} exist and
	\begin{equation}
		\boxed{\spc_{21}\left(2^{1-g}F_g^{H_2,\prop}\right)=F_g^{H_1},\qquad
			\spc_{10}F_g^{H_1}=F_g^{H_0}.}\label{eq:decoupling}
	\end{equation}
	The convergence is uniform on compact subsets away from the limiting discriminants, and the limits satisfy the full gaps at the surviving nodes.
\end{theorem}
\begin{proof}
	Sections~\ref{sec:upper-chart} and~\ref{sec:lower-chart} verify the hypotheses of Lemma~\ref{lem:escape} for the two charts and identify the limiting anomaly and Gaussian action units. The lemma shows that the limits are proper solutions of the limiting anomaly with full gaps, and Theorem~\ref{thm:reconstruction} identifies them uniquely with the intrinsic proper solutions of $H_1$ and $H_0$. No Virasoro or matrix-model data enter.
	In light units the escaping action scales as $\delta^{-3}$ or $r^{-5/2}$,
	the central charge of a heavy state; Lemma~\ref{lem:escape} suppresses
	its entire principal part, not only the leading Gaussian pole.
\end{proof}
\section{Refined special geometry of the cubic and Gaussian--Penner sources}
\label{sec:special-geometry}
Sections~\ref{sec:parents}--\ref{sec:degeneration} worked entirely on
the four-dimensional geometric-engineering side, constructing the
intrinsic refined free energies $F_g(u,S)$ from the Seiberg--Witten
curves and proving their all-genus decoupling flow $H_2\to H_1\to H_0$.
We now cross over to the \emph{two-dimensional conformal field theory
	side} of the 4d/2d correspondence. Under the irregular extension of the
Alday--Gaiotto--Tachikawa (AGT) correspondence \cite{AGT,GT}, the
refined $\Omega$-background BPS partition functions of the rank-one
Argyres--Douglas theories $H_2$, $H_1$, and $H_0$ are realized by
irregular conformal blocks of the Virasoro algebra with central charge
$c=1-6Q_s^2$ ($Q_s=B-B^{-1}$), built from rank-$2$, rank-$3/2$, and
rank-$5/2$ irregular states
\cite{Nagoya15,NishinakaUetoko,HNNT,PP32,PP52}.

The concrete bridge between irregular Virasoro blocks and
four-dimensional Seiberg--Witten geometry is furnished by formal
multi-cut \emph{$\beta$-deformed matrix integrals} ($\beta=B^2$),
arising from the Dijkgraaf--Vafa / Dotsenko--Fateev free-boson
(Coulomb-gas) representation of Virasoro correlators
\cite{DV,NR,Rim12,CRZ14,CRZ16,Krefl12,Huang13}. In that representation,
inserting $N_1+N_2$ screening charges into an irregular conformal block
produces an eigenvalue integral with Vandermonde repulsion
$\prod_{i<j}(q_i-q_j)^{2\beta}$ (from screening-charge OPEs) and an
effective potential $V_\delta(q)$ determined by the irregular and
regular vertex operators at the punctures:
\begin{itemize}
	\item the \emph{two-cut cubic $\beta$-ensemble}, with potential
	      $V_0(q)=\frac{q^3}{3}+\frac{Mq^2}{2}$, whose planar spectral
	      curve is the unpunctured $H_1$ quartic (and whose critical
	      limit yields the $H_0$ cubic);
	\item the \emph{Gaussian--Penner $\beta$-ensemble}, with potential
	      $V_1(q)=q^2+2\kappa q+(2n-\eps Q_s)\log q$, whose logarithmic
	      Penner term represents the regular puncture at $X=0$ and whose
	      planar spectral curve is the punctured $H_2$ quartic.
\end{itemize}
Because these two formal ensembles act simultaneously as generating
functions for the irregular Virasoro blocks and as loop-equation
realizations of the four-dimensional curves, establishing the full
4d/2d correspondence splits into two clean steps: proving that the
matrix-model free energies satisfy the \emph{same} refined holomorphic
anomaly equations and boundary conditions as the intrinsic geometric
amplitudes of Section~\ref{sec:reconstruction}, and proving that their
normalized interactions match the native irregular Virasoro pairings
(Figure~\ref{fig:agt-roadmap}).

\paragraph{What this section proves.}
Concretely, we ask what it means in either two-cut $\beta$-ensemble to
transfer filling from one well to the other while holding the total
filling fixed. On both quartic curves, the answer is to insert a
resolvent and integrate its new variable around the cycle dual to the
compact cut; varying the polarization then cuts a connected correlator
into one- and two-insertion terms. These correlator identities follow
directly from the loop hierarchy with its prescribed periods and centred
parity, whereas promoting them to a filling derivative of the \emph{free
	energy} also requires fixing the normalization of the reference measure.

For confining, off-critical multi-cut $\beta$-ensembles, Borot and
Guionnet express filling derivatives of free energies as iterated dual
periods, and their next formula gives the same operation on connected
correlators at fixed spectral arguments \cite[(1.29) and the following
	formula]{BG} (their $\beta$ is the Vandermonde exponent, $2\beta$ in
\eqref{eq:cubicZ}). Theorem~\ref{thm:sg-main} is not an application of
those analytic hypotheses to complex saddles: its period interchange
accounts for the conjugate-diagonal pole of each of the two formal
sources, and its scalar derivative uses the corresponding Gaussian
measure, calibrated on the Weber sphere (\ref{input:weber}). The
resulting polarization derivative yields the refined holomorphic
anomaly directly on these curves.

\subsection{Fillings and polarization}\label{sec:sg-data}
Fix $\beta=B^2\ne0$, $Q_s=B-B^{-1}$ and two populations $N_1,N_2$.
Both sources use one factorial per population and the ordered measure
\begin{equation}\label{eq:cubicZ}
	Z_\delta=\frac1{N_1!N_2!}\int\prod_i\frac{\dd q_i}{2\pi}
	\prod_{i<j}(q_i-q_j)^{2\beta}
	\exp\!\left[-\frac B\eps\sum_i V_\delta(q_i)\right],
	\qquad Z_0=Z_{\raw},\quad Z_1=Z_{\rm GP}.
\end{equation}
The two potentials are
\begin{equation}\label{eq:h2-potential}
	V_0(q)=\frac{q^3}{3}+\frac{Mq^2}{2},\qquad
	V_1(q)=q^2+2\kappa q+(2n-\eps Q_s)\log q .
\end{equation}
These integrals denote formal expansions about two simple classical
centres. For the cubic these are $0,-M$ ($M\ne0$), with the second
Gaussian tangent rotated by $+i$ from the first. For the punctured
potential they are the two nonzero roots of $q^2+\kappa q+n$; the
logarithm is expanded on the transported branches. In each case the
first group precedes the second in the cross differences. Put
$J_i=\eps BN_i+\eps Q_s/2$, $J=J_1+J_2$. The filling derivative
transfers occupation between wells at fixed $J$ and potential. The
coupling derivative instead holds both $J_i$ fixed: it varies
$t=-M^2/2$ for the cubic or $\kappa$ at fixed $n$ for the punctured
source, whose endpoint filling is $T=J_1$.

Use spectral coordinates $X_i=q_i+M/2$ for the cubic and $X_i=q_i$
for the punctured source. With expectations normalized by $Z_\delta$,
the scaled trace and its connected correlators are
\begin{equation}\label{eq:source-correlators}
	\widehat R(x)=\eps B\sum_i\frac1{x-X_i},\qquad
	W_n(x_1,\ldots,x_n)=\eps^{2-2n}
	\operatorname{Cum}\bigl(\widehat R(x_1),\ldots,\widehat R(x_n)\bigr).
\end{equation}
Write $W_{n,r}=[\eps^r]W_n$, $R=W_1$ and $R_r=W_{1,r}$. A row is
stable if $n+r-2>0$; we include the differentials in integrated
variables. For the one-point accessory $a_r=[x^{-2}]R_r$ our first
theorem assumes the following parity condition:
\begin{enumerate}[label=(P),ref=(P)]
	\item\label{hyp:odd} $a_{2b+1}=0$ for $b\ge1$.
\end{enumerate}
This is a condition on the centred accessory, not a parity assumption
on the full measure. Each application below verifies it from the
corresponding normalized interaction.

Table~\ref{tab:sg-data} gives the curve data in the two spectral
coordinates. In particular $\mathscr V_\varphi$ is the lift of the
coupling derivative that preserves the fillings and differentiates the
marked period section with them, rather than holding $S_A$ constant.

\begin{table}[!htbp]\centering\small
	\renewcommand{\arraystretch}{1.3}
	\begin{tabular}{>{\raggedright\arraybackslash}p{4.6cm}|p{4.3cm}|p{4.6cm}}
		                                                              & cubic, $\delta=0$                        & Gaussian--Penner, $\delta=1$                  \\ \hline
		curve $y^2=P(x)$                                              & $x^4+tx^2+mx+u$                          & $x^4+2\kappa x^3+Lx^2+vx+n^2$                 \\
		Coulomb coordinate $u_\delta$                                 & $u$                                      & $v$                                           \\
		second-kind form $\eta_\delta$                                & $x^2\,\dd x/y$                           & $(x^2+\kappa x)\,\dd x/y$                     \\
		$\rho=-2S-\ell_\delta/6$                                      & $\ell_0=t$                               & $\ell_1=L$                                    \\
		planar seed $R_0$                                             & $(x^2+t/2-y)/2$                          & $(x^2+\kappa x+n-y)/x$                        \\
		left factor $\mathsf y_\delta$                                & $y$                                      & $2y$                                          \\
		coupling $\varphi$ and its lift                               & $t$, $\mathscr V$                        & $\kappa$, $\mathscr V_\kappa$                 \\
		$\partial_\varphi f_r=-e_\delta a_r$ ($r\ge2$)                & $e_0=1/2$                                & $e_1=2$                                       \\
		filling unit: $\partial_{u_\delta}J_1=-\Omega_A/(4\pi i c_F)$ & $c_F=2$                                  & $c_F=1$                                       \\
		source units $\Phi_g=\sigma_\delta^{\,g-1}F_g$                & $\sigma_0=4$, $\Phi_g=2^{2g-2}F_g^{H_1}$ & $\sigma_1=2$, $\Phi_g=2^{g-1}F_g^{H_2,\prop}$ \\
		weight of $\mathcal K_{2g}$                                   & $2-6g$                                   & $1-4g$
	\end{tabular}
	\caption{Data of the two formal sources. Here $a_r=[x^{-2}]R_r$ and $f_r=[\eps^{r-2}]\log Z_\delta$. For $r\ge2$, the quantum Coulomb coordinates have coefficients $[\eps^r]u_{\rm src}=-4a_r$ and $[\eps^r]v_{\rm src}=-2a_r$. The anomaly constants satisfy $2c_F^2=\sigma_\delta c_\lambda$.}
	\label{tab:sg-data}
\end{table}

Write $\omega=\dd x/y$ and let $\eta_\delta$ be the second-kind form in the table. For a residue-free differential $\alpha\equiv c_0\omega+c_2\eta_\delta$ modulo exact forms put $C\alpha=-c_2$. On an $A$-normalized slot this contraction is $-(\Omega_A/4\pi i)\oint_{A^\vee}\alpha$ on the marked section. Set $\mathcal K_r=C(R_r\,\dd x)$ for $r\ge2$ and $f_r=[\eps^{r-2}]\log Z_\delta$. The operators $D,k$ and seed $j$ are those of Section~\ref{sec:reconstruction} in the respective Coulomb coordinate.

\begin{theorem}[Refined special geometry of the two sources]\label{thm:sg-main}
	Assume \ref{hyp:odd}. Then for both sources:
	\begin{enumerate}[label=(\alph*)]
		\item \emph{Rationality.} Every stable connected correlator $W_{n,r}$ has a rational representative, polynomial in the propagator $S$, with only discriminant denominators in the curve parameters. It is symmetric, residue-free, regular on same-sheet diagonals, and represents the actual cumulant on the marked filling germ (Lemma~\ref{lem:all-hierarchy}).
		\item \emph{Variational formula.} At fixed total filling the filling derivative is a dual period, $\partial_{J_1}W_{n,r}=\oint_{A^\vee}W_{n+1,r}$. Equivalently $C_zW_{n+1,r}=c_F\,DW_{n,r}$ (Lemma~\ref{lem:all-filling}).
		\item \emph{Refined anomaly.} The resolvent obeys $\partial_SR=2c_F^2\eps^2(D-k)DR+4c_F\,\mathcal KDR$, with $\mathcal K=\sum_{r\ge2}\eps^r\mathcal K_r$. Hence $\mathcal K_{\rm odd}=0$, $\mathcal K_2=c_Fj$, and for $r\ge3$
		      \[
			      \partial_S\mathcal K_r=(D-2k)\Bigl(2c_F^2(D-k)\mathcal K_{r-2}+2c_F\sum_{a+b=r,\,a,b\ge2}\mathcal K_a\mathcal K_b\Bigr)
		      \]
		      with $\mathcal K_1=0$ in this recursion only
		      (Lemma~\ref{lem:all-cutting}).
		\item \emph{Scalar identity.} For $g\ge2$, $\partial_{J_1}f_{2g}=\oint_{A^\vee}R_{2g}\,\dd x$ and $\partial_{u_\delta}f_{2g}=c_F^{-1}\mathcal K_{2g}|_{S_A}$ (Lemma~\ref{lem:all-weber}).
	\end{enumerate}
\end{theorem}

Part (c) gives the polarization equation for connected correlators. Under $\mathcal K_{2g}=c_FD\Phi_g$ it is the differentiated refined anomaly in source units, since $2c_F^2=\sigma_\delta c_\lambda$. Part (d) uses the Gaussian calibration to identify the contraction with a scalar derivative.

\paragraph{Ideas of the proofs.}
(a) The hierarchy \eqref{eq:all-loop} is triangular in the complexity $n+r-2$. Multipoint rows follow by division. For one-point rows the unknown accessory is fixed by the period normalization; to compute that period without assuming rationality, the forcing is reduced in algebraic de Rham cohomology, which introduces only powers of the discriminant. Odd rows are invariant under the sheet involution, so they descend to the $x$-sphere; their residues at the branch points vanish because continuation around the nodes moves the marked propagator through infinitely many values (Lemma~\ref{lem:all-mono}).

(b) and (c) have the same structure. In each, two candidates for a derivative of the source, for instance $\partial_{J_1}W_{n,r}$ and the inserted dual period $\oint_{A^\vee}W_{n+1,r}$, solve the same linearized loop equation up to an unknown constant, and have the same normalized period. A uniqueness lemma for the linearized hierarchy (Lemma~\ref{lem:all-linear}) then identifies them. For (c) the two candidates are $\partial_\rho R$ and an explicit quadratic expression in contracted insertions, built with labelled sources so that no diagonal is crossed. The refined case brings one new difficulty: the correlators have poles on the \emph{conjugate} diagonal, so the order of two intersecting periods can matter. Lemma~\ref{lem:all-interchange} shows that the obstruction is one constant, which vanishes for stable correlators by their decay at infinity.

(d) The difference $\partial_{J_1}f_{2g}-\oint_{A^\vee}R_{2g}$ is independent of a stiffness parameter that separates the two wells; this follows from (b) applied to a potential insertion. At infinite stiffness both wells become Gaussian, and the difference reduces to the Gaussian (Weber) endpoint integral of the genus-zero refined recursion \cite{KO,OsugaRTR,OsugaQtop}, which equals the derivative of the centred Gaussian free energy (Lemma~\ref{lem:weber-all-indices}).

\subsection{Comparison with the intrinsic amplitudes}
\begin{theorem}[Comparison with the proper amplitude]\label{thm:sg-comparison}
	Fix a source $\delta\in\{0,1\}$ with \ref{hyp:odd}, at generic parameters, and let $\Phi_g$ be the proper amplitude of Theorem~\ref{thm:reconstruction} for the corresponding curve in source units (Table~\ref{tab:sg-data}), with $D\Phi_1=j$. Assume:
	\begin{enumerate}[label=(G),ref=(G)]
		\item\label{hyp:gauss} at a generic point of the nodal branch $\{J_1=0\}$, the difference $f_{2g}-\Phi_g|_{S_A}$ has no negative powers of $J_1$ in the filling completion.
	\end{enumerate}
	Then for every $g\ge2$, as rational identities in independent $S$,
	\begin{equation}
		\mathcal K_{2g}=c_F\,D\Phi_g,\qquad
		-e_\delta\,a_{2g}=\mathscr V_\varphi\Phi_g ,
		\label{eq:sg-comparison}
	\end{equation}
	and $f_{2g}-\Phi_g|_{S_A}$ is independent of the Coulomb modulus and of the coupling $\varphi$ at fixed fillings.
\end{theorem}
\begin{proof}
	We first compare Coulomb derivatives. Their difference
	$\mathcal A_g=c_F^{-1}\mathcal K_{2g}-D\Phi_g$ could depend on
	both $S$ and $u_\delta$. The anomaly removes the $S$-dependence;
	the gap and decay then rule out any remaining rational function
	of $u_\delta$. The coupling derivative requires a separate argument.

	\emph{Step 1 (contracted anomaly).} In source units the anomaly \eqref{eq:hae2}--\eqref{eq:hae} reads
	\begin{equation*}
		\partial_S\Phi_g=2c_F^2\left[(D-k)D\Phi_{g-1}+\sum_{a=1}^{g-1}(D\Phi_a)(D\Phi_{g-a})\right],
	\end{equation*}
	since $\sigma_\delta c_\lambda=2c_F^2$. Because $[\partial_S,D]=-2k\partial_S$, the contraction equation \eqref{eq:all-cut-K} has precisely the differentiated anomaly normalization. Start with $\mathcal K_2=c_Fj$; if $\mathcal K_{2a}=c_FD\Phi_a$ for $1\le a<g$, then $\partial_S\mathcal A_g=0$.

	\emph{Step 2 (no discriminant pole).} By Lemma~\ref{lem:all-weber}, $\mathcal A_g$ is the Coulomb derivative of $f_{2g}-\Phi_g|_{S_A}$ on the marked section. By Lemma~\ref{lem:irreducible} the fillings are formal local coordinates at the two-empty-cut point, with the local nodal branches as axes. Let $K$ be the field of the generic fixed parameters with the centres adjoined, and work at a generic point of $\{J_1=0\}$ in $K((J_2))[[J_1]]$. By \ref{hyp:gauss} the difference lies in this ring; the Coulomb derivative at fixed $J$ is a unit times $(\partial_{J_1}-\partial_{J_2})$, which preserves it. Hence $\operatorname{ord}_{J_1}\mathcal A_g\ge0$. At a generic smooth point of this nodal branch $J_1$ is a uniformizer for the reduced divisor. The order computed in the filling completion is its divisorial order: a unit in the local ring stays a unit upon completion. Thus the rational difference has no pole at the generic point of the discriminant, which is irreducible by Lemma~\ref{lem:irreducible} (for varying $t$ use the same parametrization with coordinates $(r,t)$). All possible finite Coulomb poles lie on that divisor. Vertical denominators are units over the field of generic fixed parameters.

	\emph{Step 3 (decay).} By Lemma~\ref{lem:all-hierarchy} the source contraction $\mathcal K_{2g}$ has polynomial numerator and only discriminant denominators. The source is quasi-homogeneous: for $\delta=0$ under $x\mapsto a x$, $M\mapsto aM$, $J_i,\eps\mapsto a^3(J_i,\eps)$, for $\delta=1$ with weights $1,1,2,2,2$ for $x,\kappa,n,J,\eps$ (scaling the logarithm in the potential adds only an unstable constant). The contraction $C$ extracts minus the coefficient of $\eta_\delta$, of weight $1$, so $\mathcal K_{2g}$ has the weight in Table~\ref{tab:sg-data}, and its rational lift has the same homogeneity by marked injectivity. Lemma~\ref{lem:decay} (applied with the actual discriminant denominator power, which need not be the minimal pole bound) makes $\mathcal K_{2g}$ proper coefficientwise. Independently the proper $\Phi_g$ decays coefficientwise, and so does $D\Phi_g$: the three coefficients of the $\partial_S$ part of $D$ in \eqref{eq:GMcoeffs} are $O(u_\delta^{-1})$ or smaller. A rational function with no finite pole that tends to zero at infinity vanishes, so $\mathcal K_{2g}=c_FD\Phi_g$.

	\emph{Step 4 (coupling identity).} Now $f_{2g}-\Phi_g|_{S_A}$ has zero Coulomb derivative at fixed total filling and coupling, hence is independent of the relative filling in the local period coordinates. Its fixed-filling $\varphi$-derivative is the restriction of
	\[
		E_g=-e_\delta a_{2g}-\mathscr V_\varphi\Phi_g ,
	\]
	because $\mathscr V_\varphi$ evaluated at $S_A$ is the fixed-filling derivative of the marked section (for $\delta=0$ by \eqref{eq:fixed-action-tangent}, for $\delta=1$ by the vanishing $A$-period of the planar coupling derivative). This restriction is again independent of $u_\delta$; this is equally an argument in the formal filling completion, where the period inverse is a change of formal coordinates. Thus $DE_g=0$ after marking, and Lemma~\ref{lem:all-mono} gives the identity in independent $S$. No commutation of $D$ with $\mathscr V_\varphi$ is needed. The accessory $a_{2g}$ has negative weight and only discriminant denominators, so it is proper; $\mathscr V_\varphi$ preserves coefficientwise properness, its $\partial_S$ coefficient having numerator of Coulomb degree at most $\deg\D$ over $\D$. The kernel of $D$ on proper functions is zero over any characteristic-zero coefficient field with $H\ne0$: for $\mathcal P=\sum_{i=0}^dp_i(u)S^i$ of positive degree,
	\[
		[S^{d+1}]D\mathcal P=-d\,\frac{3H}{2\Delta}\,p_d ,
	\]
	so $D\mathcal P=0$ forces $d=0$, then $p_0'=0$, and properness gives $\mathcal P=0$. Applied to $E_g$ this gives $E_g=0$, which is \eqref{eq:sg-comparison}. The last assertion of the theorem is the vanishing of the $u_\delta$- and $\varphi$-derivatives just proved.
\end{proof}

For example, at $g=2$ the cubic relation $[\eps^4]u_{\rm src}=-4a_4$,
the insertion factor $e_0=1/2$ and $\Phi_2=4F_2^{H_1}$ give
\[
	[\eps^4]u_{\rm src}=32\,(\mathscr V F_2^{H_1})\big|_{S=S_A}.
\]
The fourth-order accessory measures a derivative of the genus-two
amplitude, not its additive constant.

\paragraph{Checking the hypotheses of Theorem~\ref{thm:sg-comparison}.}
For the cubic, the even interaction of Lemma~\ref{lem:degree} and
the even stable Barnes terms give parity \ref{hyp:odd} through
the exact flow \eqref{eq:cubic-exact-flow}; for Gaussian--Penner
it is Lemma~\ref{lem:h2-odd}. For \ref{hyp:gauss} we need only the
generic point of $J_1=0$. Work in $K((J_2))[[J_1]]$ over the field
of generic parameters, with $n\ne0$ in the punctured case. At stable
order the interaction is regular in the fillings by the connected
degree bound of Appendix~\ref{app:chiralproofs}. The second Gaussian
and any mass-only factor are regular in $J_1$, so the only principal
part of $f_{2g}$ is $b_gJ_1^{-p}$, $p=2g-2$. The geometric gap gives
exactly this pole: the actions $\pm2J_1$ and $\pm\sqrt2 J_1$ cancel
the respective factors $2^p$ and $2^{p/2}$ in $\Phi_g$
(Lemma~\ref{lem:gauss-anchor}). This proves \ref{hyp:gauss} without
assuming regularity at $J_1=J_2=0$. Only after comparing derivatives
do we fix the remaining scalar, by the joint Gaussian limit for $H_1$
(Corollary~\ref{cor:all-mass} and Proposition~\ref{prop:two-cut-anchor})
or the weak-coupling limit for $H_2$
(Proposition~\ref{prop:weak-boundary} and Appendix~\ref{app:h2-coupling}).
\section{The normalized cubic interaction at \texorpdfstring{$H_1$}{H1}}\label{sec:ward}
Having established the refined special geometry of both formal
$\beta$-ensembles in Section~\ref{sec:special-geometry}, we now fix a
compact cut $A$ (evaluating the intrinsic amplitudes at $S=S_A$) and
begin the explicit 4d/2d comparison at the middle theory of the chain,
$H_1=(A_1,A_3)\cong(A_1,D_3)$ (the central column of
Figure~\ref{fig:ad-grid}). $H_1$ is the natural anchor point: its
two-cut cubic $\beta$-ensemble has two ordinary Gaussian wells, so all
normalizations can be fixed cleanly before ascending to $H_2$ or
descending to $H_0$.

Recall from Section~\ref{sec:h1-two-limits} that $H_1$ admits two
equivalent Seiberg--Witten presentations: the unpunctured $A_3$ monic
quartic (the planar spectral curve of the two-cut cubic ensemble
\cite{NR,GG}) and the punctured $D_3$ curve (suggesting a regular
primary paired with a rank-$3/2$ irregular Virasoro state
\cite{AGT,GT}). On the CFT side, Hamachika et al.\ \cite[\S5.2]{HNNT}
matched the first three nonconstant coefficients of this rank-$3/2$
pairing to the rank-three vacuum block of \cite{NishinakaUetoko}. Here
we work directly with the cubic matrix realization on the $A_3$ side
and prove Theorem~\ref{thm:ward}: after stripping off the classical
saddle and Gaussian reference factors, the unit-normalized cubic
interaction $R_{\rm cub}$ coincides with the normalized rank-$3/2$
Virasoro pairing at every order in the inverse cubic scale, without
appealing to the geometric free energy.

\paragraph{Strategy of the proof.}
At nonnegative integer populations $N_1,N_2$, the expectation of the
characteristic polynomial $\prod_i(v-\xi_i)$ in the cubic ensemble
obeys a differential equation first order in $t_{\rm W}$ and
second order in $v$,
eq.~\eqref{eq:charpde}. Expanding in $v$ gives a three-term chain
\eqref{eq:chain} that closes into a scalar differential operator of
order $N+1$ annihilating $Z_c$, the source with its constant potential removed. On the
Virasoro side, the transposed Benoit--Saint-Aubin singular vector at
level $N+1$ annihilates the outgoing functional whenever its cyclic
value vanishes; on the rank-$3/2$ induced module that cyclic value is
a tridiagonal continuant (the characteristic polynomial of an
$\mathfrak{sl}_2$ symmetric power) vanishing precisely on the
population lattice \eqref{eq:annihilator}. Expressing the high Virasoro
modes as differential operators converts this singular vector into the
\emph{exact same} three-term chain. Because the resulting scalar
operator admits a unique unit-normalized formal solution, polynomial
continuation in the fillings identifies $R_{\rm cub}$ with the
rank-$3/2$ block identically.

\subsection{The signed cubic source}

Take the cubic source $Z_{\raw}$ of \eqref{eq:cubicZ}, initially with
nonnegative integer populations. The wells at $q=0,-M$ have opposite
Gaussian covariances: the second tangent is $+i$ times the real tangent
at the first. In this \emph{signed saddle expansion} each group has the
Mehta measure continued with its tangent, and the cross differences have
leading separation $M$. Continue all logarithms and non-integer powers
from the real tangent along the specified rotation.

Put $N=N_1+N_2$, $s=N_1-N_2$, and define the centred variables
\begin{equation}
	Q_s=B-B^{-1},\qquad J_i=\eps BN_i+\frac{\eps Q_s}{2},\quad J=J_1+J_2,\quad a_B=\frac{J_1-J_2}{2},\quad E_1=\eps Q_s.\label{eq:centred}
\end{equation}
The normalized interaction $R_{\rm cub}$ is the expectation of $\exp I$ in the product of the two normalized Gaussian-beta functionals, where
\begin{align}
	I                                       & =-\frac\eta3(p_3(\mathbf u)+p_3(\mathbf v))
	+2\beta\sum_{i,j}\log(1+\eta(u_i-v_j)), &
	\eta^2                                  & =\frac{\eps}{BM^3}.\label{eq:interaction}
\end{align}
The first functional has covariance $+1$ and the second $-1$; $p_d$ denotes the power sum of degree $d$ within one group. These normalized expectations take the value one on the identity. Each coefficient of $R_{\rm cub}$ is a finite Gaussian moment calculation; the interaction is even in $\eta$ by simultaneous reversal. For example, the normalized positive-covariance Gaussian integration-by-parts rule is, for $d\ge2$ and $P=\prod_jp_{e_j}$,
\begin{align}
	\langle p_dP\rangle={} & (d-1)(1-\beta)\langle p_{d-2}P\rangle
	+\beta\sum_{a=0}^{d-2}\langle p_a p_{d-2-a}P\rangle\notag                                                        \\
	                       & +\sum_j e_j\left\langle p_{d+e_j-2}\prod_{k\ne j}p_{e_k}\right\rangle.\label{eq:moment}
\end{align}
For $d=1$ the split and first terms are absent and only the joins remain. Use $p_0=N_i$ in the corresponding population. For the rotated well a moment of even total degree $D$ is multiplied by $(-1)^{D/2}$; odd total degree has zero expectation. Equation \eqref{eq:moment} proves polynomial dependence of the normalized coefficients on each $N_i$ and $\beta$ by induction on total degree. We define noninteger populations coefficientwise by this polynomial rule. We do not interpolate an analytic contour integral.

\paragraph{From the planar resolvent to the SW curve.}
In the depressed coordinate $X=q+M/2$ the potential is $X^3/3-M^2X/4+M^3/12$. Write $R_0(X)$ for the planar limit of $\eps B\langle\sum_i(X-X_i)^{-1}\rangle$ and let $\mathcal H_0=[X^{-2}]R_0$. The leading Schwinger--Dyson equation and the asymptotics $R_0=J/X+\mathcal H_0/X^2+\cdots$ give
\begin{equation}
	R_0^2-(X^2-M^2/4)R_0+JX+\mathcal H_0=0.\label{eq:planarloop}
\end{equation}
With $Y=X^2-M^2/4-2R_0$ this becomes the monic quartic of \eqref{eq:curves}, with $t=-M^2/2$, $m=-4J$ and $u_0=M^4/16-4\mathcal H_0$. The cut integrals of $R_0\dd X$ equal $2\pi iJ_i$, so the corresponding signed actions for $Y\dd X$ are $U_i=2J_i$. This selects the classical period inverse, not the quantum modulus at finite $\eps$. We justify the formal filling expansion used in this argument in Appendix~\ref{app:cubic-insertions}.

In the source units $J_i=U_i/2$ (with the expansion scale halved as
well), the residue $m/4$ in \eqref{eq:residue} becomes $m/8=-J/2$,
with opposite sign on the other sheet. The classical dictionary thus
identifies the mass in the block. To compare interactions we still
need the Ward equations of the two sources.

\subsection{The rank-\texorpdfstring{$3/2$}{3/2} Virasoro pairing}

Use the Virasoro bracket
\begin{equation}
	[L_n,L_m]=(n-m)L_{n+m}+\frac{c_{\Vir}}{12}(n^3-n)\delta_{n+m,0}.
\end{equation}
The Virasoro-side variables are
\begin{equation}
	c_{\Vir}=1+6\zeta=13-6(\beta+\beta^{-1}),\quad
	z=\frac{i a_B}{\eps},\quad d=\frac{J^2}{4\eps^2}-\frac{Q_s^2}{4},\quad
	q_{\rm irr}=\frac{8i\eps}{M^3}.\label{eq:nativedict}
\end{equation}
Write $q_*=q_{\rm irr}$ temporarily. Let $\mathcal W$ be the universal induced module with generator $\omega$ satisfying
\begin{equation}
	L_1\omega=-2z\omega,\quad L_2\omega=-\omega,\quad L_{n\ge3}\omega=0.
\end{equation}
This is consistent since $[L_2,L_1]=L_3$ acts by $(-1)(-2z)-(-2z)(-1)=0$. Its PBW basis consists of the ordered words $L_{-j_1}\cdots L_{-j_k}\omega$ with $j_1\ge\dots\ge j_k\ge0$. The normalized irregular state $\Psi(q_*)$ is determined by
\begin{align}
	(L_2+1)\Psi                                                                 & =0,                                  & L_3\Psi & =q_*\Psi, & L_{n\ge4}\Psi & =0,\label{eq:high} \\
	\left(L_1+2z+\frac{q_*}{2}(L_0+3z^2)-\frac32 q_*^2\partial_{q_*}\right)\Psi & =0,                                  &
	\Psi                                                                        & =\omega+O(q_*).\label{eq:normalizer}
\end{align}
The outgoing functional is
\begin{equation}
	\ell_d(L_{-Y}L_0^j \omega)=\delta_{Y,\emptyset}d^j,
	\qquad \calF_{3/2}=\ell_d(\Psi),\label{eq:pairing}
\end{equation}
where $Y$ contains strictly positive indices. In particular $\ell_dL_{-k}=0$ for $k>0$ and $\ell_dL_0=d\ell_d$ on the finite PBW module. We refer to the first equation in \eqref{eq:normalizer} as the \emph{normalizer equation}; it fixes the $q_*$-dependent normalization of $\Psi$. Equations \eqref{eq:high}--\eqref{eq:normalizer} define our rank-$3/2$ state. On the $\Lambda_3=1$ slice of \cite[Sect.~2 and App.~A.2]{PP32}, take
$z=c_0-Q_{\rm L}$, $d=\Delta_{\beta_0}$, $x_*=iM/(2\eps^{1/3})$
and $q_*=x_*^{-3}$. Undoing the scaling \eqref{eq:transformstate}
gives the unit-leading pairing above. In our logarithmic lift the
literal scalar is defined by
\begin{equation}
	Z_{\rm PP}=P_B\calF_{3/2},\qquad
	P_B=\left(\frac{M^3}{8i\eps}\right)^{\nu_*}e^{a_BM^3/(6\eps^2)},\qquad
	\nu_*=\frac d3-\frac{a_B^2}{\eps^2}.\label{eq:literal}
\end{equation}
The power and the Gaussian references below use the same logarithmic lift;
this convention does not determine an absolute chiral structure constant.

Existence and uniqueness of formal irregular vectors of every integer and half-integer rank was proved in general by Nagoya \cite{Nagoya26}, in a framework of Virasoro differential operators on parameter space. We give a direct proof in the induced module $\mathcal W$, because the proof of Theorem~\ref{thm:ward} uses two further properties: polynomial dependence on $(c_{\Vir},z,d)$, and the explicit form of the normalizer $N(q_*)$ below. By the \emph{cyclic projection} of a vector in $\mathcal W$ we mean its coefficient on $\omega$ in the PBW basis.

\begin{proposition}[Finite PBW solution]\label{prop:pbw}
	Equations \eqref{eq:high}--\eqref{eq:normalizer} admit a unique formal solution with finite PBW coefficients and leading term $\omega$. The coefficients of $\Psi$ and of $\calF_{3/2}$ are polynomials in $c_{\Vir},z,d$ with rational coefficients.
\end{proposition}
\begin{proof}The equations are solved degree by degree in the PBW grading; at each degree the unknown coefficients enter through an invertible triangular system. See Appendix~\ref{app:chiralproofs}.\end{proof}

All three native objects of this paper are unit-normalized formal vectors (or vertices) in induced Virasoro modules, paired with an outgoing functional. They share one symmetry, which we record once.

\begin{lemma}[Rotation of the irregular coordinate]\label{lem:rotation}
	Let $s\in\C^\times$. Then $\sigma_s(L_n)=s^nL_n$, with the central element fixed, is an automorphism of the Virasoro algebra. Let $V$ and $V'$ be modules induced from characters of the subalgebra spanned by $L_n$, $n\ge k$, with cyclic vectors $v,v'$ such that $L_nv=\Lambda_nv$ and $L_nv'=s^{-n}\Lambda_nv'$ for $n\ge k$.
	\begin{enumerate}[label=(\alph*)]
		\item There is a unique linear isomorphism $U:V\to V'$ with $Uv=v'$ and $UL_n=s^nL_nU$ for all $n$.
		\item Let $\ell$ and $\ell'$ be linear forms with value one on $v$ and $v'$, uniquely determined by conditions $\ell\circ L_j=\lambda_j\ell$ for $j$ in a fixed set of indices, where $\lambda_j=0$ for $j\ne0$; impose the same conditions on $\ell'$. Then $\ell'\circ U=\ell$.
		\item Let $\Psi(z)=\sum_m\psi_mz^m$ be a formal solution in $V$ (or the coefficient vectors of a vertex with values in $V$) of a system $E$ of linear equations, and let $E'$ be the system obtained by conjugating with $U$ and substituting $z\mapsto sz$. Then $\Psi'(z)=U\Psi(sz)=\sum_ms^mU\psi_mz^m$ solves $E'$. If $E$ belongs to a family $E(p)$ with unique unit-normalized solutions and $E'=E(p')$, then the normalized pairings satisfy $F(z;p')=F(sz;p)$.
	\end{enumerate}
\end{lemma}
\begin{proof}
	The bracket is homogeneous of total degree $n+m$, and the central term occurs only for $n+m=0$, where $s^{n+m}=1$. Twisting the induced module $V$ by $\sigma_s$ gives a module induced from the character $s^{-n}\Lambda_n$, which is $V'$; this is (a). For (b), $\ell'\circ U$ has value one on $v$ and satisfies $\ell'(UL_jw)=s^j\ell'(L_jUw)=s^j\lambda_j\ell'(Uw)=\lambda_j\ell'(Uw)$, since $\lambda_j=0$ unless $j=0$; uniqueness gives $\ell'\circ U=\ell$. For (c), apply $U$ coefficientwise; uniqueness identifies $\Psi'$ with the normalized solution of $E'$, and (b) gives $\ell'(\Psi'(z))=\ell(\Psi(sz))$.
\end{proof}
For the cubic and Gaussian--Penner pairings, reversal of $\eps$ at fixed centred fillings is induced by $s=-1$ and $s=i$, respectively (Lemmas~\ref{lem:degree} and~\ref{lem:h2-odd}). This proves the parity needed by the two source hierarchies. At rank $5/2$ the half-turn fixes the module parameter $\nu$ and reverses the irregular parameter $e$. Section~\ref{sec:h0-objects} shows that a quarter-turn implements reversal of the physical scale $h$ at fixed filling.

\subsection{The finite characteristic-polynomial Ward system}

To compare with the singular vector we need a scalar differential
equation in one variable. Centre the source at $X=q+M/2$ and set
$\xi=(B/\eps)^{1/3}X$, ${t_{\rm W}}=(B/\eps)^{2/3}M^2/4$.
The potential is $X^3/3-M^2X/4+M^3/12$. Remove the constant by defining
\begin{equation}
	Z_c=e^{(J-E_1)M^3/(12\eps^2)}Z_{\raw}.
\end{equation}
Up to a ${t_{\rm W}}$-independent scale factor this is the formal unnormalized functional $\langle\cdot\rangle_{\rm un}$ with density $\rho=\Delta(\xi)^{2\beta}\exp\sum_i({t_{\rm W}}\xi_i-\xi_i^3/3)$, expanded around the saddles $\xi=\pm {t_{\rm W}}^{1/2}$ with the tangents, measure and branches of \eqref{eq:cubicZ}. Here and below ${t_{\rm W}}^{1/2}:=(B/\eps)^{1/3}M/2$, for a fixed choice of $\eps^{1/3}$ and $B^{1/3}$ with $\beta^{1/3}=(B^{1/3})^2$, and all powers of ${t_{\rm W}}$ are defined from this square root.

\begin{lemma}[Schwinger--Dyson identities]\label{lem:SD}
	For polynomial insertions $O$, the functional $\langle\cdot\rangle_{\rm un}$ satisfies the following identities of formal saddle expansions (differentiation in ${t_{\rm W}}$ is at fixed populations, $\eps,B$):
	\begin{enumerate}
		\item[(a)] for every polynomial vector field $(\phi_i)$ equivariant within the two labeled wells,
		      \begin{equation}
			      \Bigl\langle\sum_i\partial_i\phi_i+\sum_i({t_{\rm W}}-\xi_i^2)\phi_i+\beta\sum_{i\ne j}\frac{\phi_i-\phi_j}{\xi_i-\xi_j}\Bigr\rangle_{\rm un}=0;
		      \end{equation}
		\item[(b)] $\partial_{t_{\rm W}}\langle O\rangle_{\rm un}=\bigl\langle(\textstyle\sum_i\xi_i)\,O\bigr\rangle_{\rm un}$ for $O$ independent of ${t_{\rm W}}$.
	\end{enumerate}
\end{lemma}
\begin{proof}Both identities follow from Gaussian integration by parts, coefficientwise in the signed saddle expansion. For (b) the motion of the saddle centers and Gaussian widths contributes only total derivatives. Details are in Appendix~\ref{app:chiralproofs}.\end{proof}

Put $Q(v,\xi)=\prod_i(v-\xi_i)$ and let $\mathcal C(v,{t_{\rm W}})=\langle Q(v,\xi)\rangle_{\rm un}$. Applying Lemma~\ref{lem:SD}(a) to $\phi_i=Q/(v-\xi_i)$ and using part (b) gives
\begin{equation}
	\left(\partial_{t_{\rm W}}+\beta\partial_v^2+({t_{\rm W}}-v^2)\partial_v+Nv\right)\mathcal C=0.\label{eq:charpde}
\end{equation}
For example, $2\sum_{i<j}(\phi_i-\phi_j)/(\xi_i-\xi_j)=Q_{vv}$ and $\sum_i({t_{\rm W}}-\xi_i^2)\phi_i=({t_{\rm W}}-v^2)Q_v+(Nv+\sum_i\xi_i)Q$. By Lemma~\ref{lem:SD}(b) the term $\partial_{t_{\rm W}}$ in \eqref{eq:charpde} is the derivative of the unnormalized functional at fixed populations, so no derivative of a normalization is missing.

Write $\mathcal C=\sum_{j=0}^N a_j({t_{\rm W}})v^{N-j}$, $V_j=(-1)^j j!a_j$ and $w_j=j(N+1-j)$. Then
\begin{equation}
	V_{j+1}=\partial_{t_{\rm W}} V_j-w_j{t_{\rm W}}V_{j-1}+\beta w_jw_{j-1}V_{j-2},\quad
	V_0=Z_c,\quad V_{-1}=V_{-2}=V_{N+1}=0.\label{eq:chain}
\end{equation}
The terminal equation is a monic order-$N+1$ scalar operator on $Z_c$. Unlike an equation for a normalized wavefunction, this equation constrains a closed scalar: $Z_c$ is the coefficient of $v^N$ in the unnormalized characteristic-polynomial expectation. The equation still leaves a time-independent multiplier, fixed by the chosen leading products. For $N=1$ it is $\partial_{t_{\rm W}}^2-{t_{\rm W}}$; for $N=2$ it is $\partial_{t_{\rm W}}^3-4{t_{\rm W}}\partial_{t_{\rm W}}+4\beta-2$. In particular the term $-2$ at $N=2$ is a lower-derivative correction from the ordering, not a refinement convention.

\subsection{The same system from the Virasoro singular covector}

The matrix equation terminates because the characteristic polynomial
has degree $N$. On the Virasoro side the same integer appears as
the level $N+1$ of a singular vector. Indeed, on the integral population
lattice at fixed $B\ne0$, \eqref{eq:centred}--\eqref{eq:nativedict} give
\begin{equation}
	z=iBs/2,\qquad d=d_N=\frac{\beta N(N+2)}4-\frac N2 .\label{eq:lattice}
\end{equation}
Set ${\ell}=N+1$. The positive-mode transpose of the $(1,{\ell})$ BSA singular vector in the convention $h_{1,{\ell}}(\beta^{-1})=d_N$ is
\begin{equation}
	P_{\ell}(\beta)=\sum_{I=(i_1,\ldots,i_k)\models\ell}
	\frac{(-\beta)^{\ell-k}(({\ell}-1)!)^2}{\prod_{j=1}^{k-1}s_j({\ell}-s_j)}\,L_{i_1}\cdots L_{i_k},\qquad s_j=i_1+\cdots+i_j .\label{eq:BSA}
\end{equation}
The coefficient of $L_1^{\ell}$ is one. Here we use the classical BSA formula \cite{BSA,Watts}, transposed with reverse word order. Reversal permutes the compositions and preserves the partial-sum denominator product.

The right-Verma functional $\ell_d$ sends the singular vector into the covector $\ell_d P_{\ell}$. Singularity implies that this covector annihilates negative descendants and has right weight $d+{\ell}$. Hence on the universal induced module it is determined by its cyclic value:
\begin{equation}
	(\ell_dP_{\ell})(L_{-Y}L_0^j \omega)=\delta_{Y,\emptyset}(d+{\ell})^j(\ell_dP_{\ell})(\omega).
\end{equation}
At the seed, only parts $1,2$ of the composition contribute, with $L_1=-2z$, $L_2=-1$. Observe that $(({\ell}-1)!)^2=\prod_{k=1}^{{\ell}-1}k({\ell}-k)$, so the coefficient of a composition is the product of its skipped-position weights, times $(-\beta)^{\ell-k}$. Evaluating the composition sum is the tridiagonal continuant with diagonal $-2z$ and off-diagonal products $-\beta k({\ell}-k)$. Equivalently the off-diagonal matrix is $iB$ times the sum of raising and lowering generators in the $N$-th symmetric power of the defining $\mathfrak{sl}_2$ representation. Its eigenvalues are $iB(N-2a)$, $a=0,\ldots,N$. Thus
\begin{equation}
	(\ell_dP_{\ell})(\omega)=(-2)^{\ell}\prod_{a=0}^N\bigl(z-iB(N/2-a)\bigr)=0.\label{eq:annihilator}
\end{equation}
The last equality uses \eqref{eq:lattice}. This gives the annihilator on the entire finite PBW module, including at special central charge.

To convert the relation to a scalar differential equation, introduce an external coordinate $x_*$ and the state
\begin{equation}
	\mathcal I(x_*)=x_*^{3z^2}\exp(4zx_*^3/3)\,x_*^{L_0}\Psi(x_*^{-3}).\label{eq:transformstate}
\end{equation}
Here $x_*^{L_0}$ is understood as a formal scaling between induced modules: it maps the cyclic vector to the vector with characters $(-2zx_*,-x_*^2)$ and conjugates $L_n$ by $x_*^{-n}$. Equivalently the scaling in a pairing is implemented algebraically by $L_n x_*^{L_0}=x_*^{L_0}x_*^n L_n$ and $\ell_d x_*^{L_0}=x_*^d\ell_d$. In pairings against finitely many positive modes, differentiation of the scaling acts as $x_*^{-1}L_0 x_*^{L_0}$; this follows from the same commutation rule and the scalar $x_*^d$. The high-mode equations and the normalizer equation give, by direct differentiation,
\begin{equation}\label{eq:rank32-ward-ops}
	L_1\mathcal I=-\frac{1}{2x_*}\partial_{x_*}\mathcal I,\qquad L_2\mathcal I=-x_*^2\mathcal I,\qquad L_3\mathcal I=\mathcal I,\qquad L_{n\ge4}\mathcal I=0.
\end{equation}
With $\tau_*=-x_*^2$ and ${t_{\rm W}}=\beta^{1/3}\tau_*$ the three replacements are $\beta^{1/3}\partial_{t_{\rm W}}$, $\beta^{-1/3}{t_{\rm W}}$ and $1$. In a mode word these act in reverse order: the external differential operators commute with the unreplaced modes, not with the coefficients of the differential replacements of subsequent modes. This prescription includes derivatives of ${t_{\rm W}}$ when they occur.

Only parts of size $1,2,3$ survive in \eqref{eq:BSA}. After division by the common factor $\beta^{{\ell}/3}$, a part of length one contributes $\partial_{t_{\rm W}}$, a part of length two contributes $-{t_{\rm W}}$, and a part of length three contributes $\beta$. The coefficient for the skipped positions is $w_j$ or $w_jw_{j-1}$ as appropriate. Summing compositions, or splitting them by their terminal step, gives exactly the recurrence \eqref{eq:chain}. It follows from \eqref{eq:annihilator} that $\ell_d\mathcal I$ satisfies the same terminal scalar equation as $Z_c$. This is an all-level operator identity on the lattice; the agreement at $N=2$ above illustrates why word order matters.

\subsection{Uniqueness of the formal sector and continuation in the fillings}
\label{sec:sector}

The proof of Theorem~\ref{thm:ward} rests on the uniqueness of the normalized formal solution sector of the common operator, which we now establish. The operator has simple formal saddle sectors: in the leading scaling $\partial_{t_{\rm W}}\sim s_0\sqrt {t_{\rm W}}$ its monic characteristic polynomial is
\begin{equation}
	\chi_N(s_0)=\prod_{a=0}^N(s_0-(N-2a)).\label{eq:charpoly}
\end{equation}
Indeed the leading recurrence is the tridiagonal continuant with off-diagonal products $w_j$ (the third-step term is suppressed by ${t_{\rm W}}^{-3/2}$); the same symmetric-power representation computes its eigenvalues. For the two populations the source sector is
\begin{equation}
	e^{2s{t_{\rm W}}^{3/2}/3}{t_{\rm W}}^{\alpha}\left(b_0+\sum_{k\ge1}b_k{t_{\rm W}}^{-3k/2}\right),\qquad
	\alpha=\frac{\beta(N^2-3s^2)}8+\frac{N(\beta-1)}4 .\label{eq:sector}
\end{equation}
The exponent follows from the saddle actions at $\pm\sqrt {t_{\rm W}}$, and the power from the Gaussian widths and the internal and cross Vandermondes. Explicitly the Gaussian widths contribute $-N/4$, the within-well Vandermondes contribute $-\beta\sum_i N_i(N_i-1)/4$, and cross differences contribute $\beta N_1N_2$. The resulting sum is $\alpha$. On the Virasoro side take $x_*=iM/(2\eps^{1/3})$, with the same choice of $\eps^{1/3}$ as in ${t_{\rm W}}^{1/2}$. Then $x_*^{-3}=8i\eps/M^3$, ${t_{\rm W}}^{1/2}=-iB^{1/3}x_*$ and ${t_{\rm W}}=-\beta^{1/3}x_*^2$; we define all powers of ${t_{\rm W}}$ as powers of $-iB^{1/3}x_*$ and all powers of $x_*$ from $\log x_*=\log(iM/2)-\log\eps^{1/3}$. With these branches ${t_{\rm W}}^{3/2}=iBx_*^3$, so on the lattice $4zx_*^3/3=2s{t_{\rm W}}^{3/2}/3$, and ${t_{\rm W}}^\alpha=(-iB^{1/3})^{2\alpha}x_*^{2\alpha}$ with $2\alpha=d_N+3z^2$. Hence formula \eqref{eq:transformstate} paired with $\ell_d$ has the same exponential and power as \eqref{eq:sector}. Up to a constant it is \eqref{eq:literal}; the constant is dealt with by the independent Gaussian normalization below.

At a simple root $s$ of \eqref{eq:charpoly}, the first transport equation determines the power $\alpha$. For the recurrence at order ${t_{\rm W}}^{-3j/2}$ the new coefficient has pivot $-3j\chi_N'(s)/2$. To see this, conjugate the scalar operator by $e^{2s{t_{\rm W}}^{3/2}/3}{t_{\rm W}}^\alpha$. At the first subleading weight, the derivative of the remaining series enters with coefficient $\chi_N'(s)$ times ${t_{\rm W}}\partial_{t_{\rm W}}$; the term independent of that derivative vanishes by the leading power equation. On ${t_{\rm W}}^{-3j/2}$ it gives the displayed pivot. The remaining terms involve already determined coefficients. All roots of $\chi_N$ are simple, so the argument applies to every sector, including $s=0$ for even $N$. At $N=0$ the operator is simply $\partial_{t_{\rm W}}$. Thus the normalized formal sector is unique for every nonnegative population pair.

\begin{theorem}[Cubic/rank-$3/2$ identity]\label{thm:ward}
	For every $B\ne0$, under the dictionary \eqref{eq:centred}--\eqref{eq:nativedict}, the normalized signed cubic interaction and the independently constructed rank-$3/2$ Virasoro pairing satisfy
	\begin{equation}
		\boxed{R_{\rm cub}=\calF_{3/2}}\label{eq:normalizedidentity}
	\end{equation}
	coefficientwise in the inverse cubic scale, as an identity of polynomials in the two fillings with coefficients in $\Q(i)[B,B^{-1}]$. No anomaly or geometric amplitude is used.
\end{theorem}
\begin{proof}
	At nonnegative integer $N_1,N_2$, the two functions solve the same scalar operator with the same formal sector and with unit normalized leading coefficient. The uniqueness just proved gives \eqref{eq:normalizedidentity} at all orders. After expressing $q_*=8iB\eta^2$, each coefficient on the matrix side is a polynomial in $N_1,N_2$ with coefficients in $\Q(i)[B,B^{-1}]$, by \eqref{eq:moment}. On the Virasoro side the same follows from Proposition~\ref{prop:pbw}, since $c_{\Vir}$, $z$ and $d$ are polynomials in $N_1,N_2$ with coefficients in $\Q(i)[B,B^{-1}]$. Their difference vanishes on the whole nonnegative integer grid; a polynomial in two variables that vanishes on $\mathbb Z_{\ge0}^2$ is zero, by applying the root bound in each variable separately. This yields the identity for arbitrary fillings and every $B\ne0$.
\end{proof}

\subsection{Connected extraction at fixed centred filling}
At general $\beta$ an ensemble can have half-integer genus terms
\cite{CE06}; shifts of the mass variables can restore an even expansion
\cite{KW2}. Here parity of the interaction follows from a rotation of
the irregular coordinate at fixed centred fillings.

The theorem compares the interactions before taking the large-population genus grading. The next bound is needed to put their connected logarithms in a common formal completion.

\begin{lemma}[Connected degree and parity]\label{lem:degree}
	The connected coefficients of the cubic interaction have
	\begin{equation}
		\deg_{N_1,N_2}[\eta^{2k}]\log R_{\rm cub}\le k+2.
	\end{equation}
	After the centred substitution, the common interaction logarithm belongs to
	\begin{equation}
		\log R_{\rm cub}=\log\calF_{3/2}\in
		\eps^{-2}M^{-3}\Q(i,B,J_1,J_2)[[\eps^2,M^{-3}]].\label{eq:completion}
	\end{equation}
\end{lemma}
\begin{proof}The degree bound follows by counting single-well cumulant blocks in the connected incidence graph of a cumulant. The parity is Lemma~\ref{lem:rotation} with $s=-1$, transferred to the cubic side by Theorem~\ref{thm:ward}. Details are in Appendix~\ref{app:chiralproofs}.\end{proof}

\section{Restoring the cubic free energy}
\label{sec:normalization}
Section~\ref{sec:ward} identified the \emph{unit-normalized} cubic
matrix interaction $R_{\rm cub}$ with the normalized rank-$3/2$
irregular Virasoro block $\widehat{\calF}_1$, dividing out all leading
saddle and measure prefactors. To match the full matrix-model free
energy $\log Z_{\rm raw}$ against the four-dimensional intrinsic
amplitude $F_g^{H_1}|_{S_A}$ of Section~\ref{sec:reconstruction}, we
must now restore those prefactors (the right-hand vertical step of
Figure~\ref{fig:agt-roadmap}). We first compute the two-well
Gaussian--Barnes reference factor explicitly (Section~8.1), then
separate the Coulomb-dependent holomorphic ambiguity from purely scalar
normalization constants (Section~8.2), and finally compare the
fixed-action coupling derivative against the refined special geometry
of Section~\ref{sec:special-geometry} (Sections~8.3--8.4) to establish
the all-order refined $H_1$ correspondence (Theorem~\ref{thm:allgenus}).

\subsection{The two-well Gaussian--Barnes factor}

In the measure of \eqref{eq:cubicZ}, define
\begin{equation}
	\delta_i=\frac{N_i}{2}+\frac{\beta N_i(N_i-1)}2,\qquad
	G_\beta(N)=\frac{\Gamma_2(\beta\mid1,\beta)}{\Gamma_2(\beta(N+1)\mid1,\beta)\Gamma(\beta)^N},\label{eq:Gamma}
\end{equation}
where $\log\Gamma_2=\partial_s\zeta_2(s,x\mid1,\beta)|_{s=0}$ is the double-zeta convention. The analytic products are initially defined for admissible periods (e.g. positive $\beta$) and continued on a specified branch away from their divisors; the stable even coefficients below are formal Laurent-polynomial functions of $B$. We do not claim a globally defined Barnes function for every complex $B\ne0$. At integer rank the recurrence gives
\begin{equation}
	G_\beta(N)=(2\pi)^{-N/2}\prod_{j=1}^N\frac{\Gamma(j\beta)}{\Gamma(\beta)}.
\end{equation}
For example the usual Mehta product with one factorial and plain Lebesgue measure uses $\prod_{j=1}^N\Gamma(1+j\beta)/(N!\Gamma(1+\beta)^N)$, equal to the product of $\Gamma(j\beta)/\Gamma(\beta)$. Including the Gaussian integration with $\dd q/(2\pi)$ gives the above factor. Equation \eqref{eq:Gamma} specifies the continuation independently of the integer values and excludes arbitrary periodic modifications. No uniqueness criterion of Bohr--Mollerup type is invoked: the continuation off integer fillings is part of the definition of the scalar, and a different continuation would define a different scalar.

The Gaussian scale in both wells is $(\eps/(BM))^{1/2}$. The second rotation gives the phase $i^{N_2+\beta N_2(N_2-1)}=e^{i\pi\delta_2}$, including both its Jacobian and its internal Vandermonde. The signed covariance already accounts for the same rotation in the normalized interaction; the phase must be counted only once. The classical cubic potential at $-M$ is $M^3/6$. The full product is therefore
\begin{equation}
	Z_{\raw}=e^{-BN_2 M^3/(6\eps)}M^{2\beta N_1N_2-\delta_1-\delta_2}
	(\eps/B)^{\delta_1+\delta_2}e^{i\pi\delta_2}
	G_\beta(N_1)G_\beta(N_2)R_{\rm cub}.\label{eq:Zfactor}
\end{equation}
At $\beta=1$ one has $\delta_i=N_i^2/2$ and $G_1(N)=(2\pi)^{-N/2}G(N+1)$ with $G$ the Barnes function, and \eqref{eq:Zfactor} reduces to the prefactor of the Hermitian two-cut cubic model found by Grassi and Gu \cite{GG}, $e^{-N_2M^3/(6\eps)}M^{2N_1N_2}(\eps/M)^{(N_1^2+N_2^2)/2}(2\pi)^{-(N_1+N_2)/2}G(1+N_1)G(1+N_2)$, up to the phase. The phase $e^{i\pi\delta_2}$ is the measure factor for the specified rotation of the second well. It should not be equated literally with reversing a filling or with a change of Stokes sector; signed fillings and phases enter related conventions in \cite{GG,Krefl12}. The relation $2\beta N_1N_2-\delta_1-\delta_2=3\nu_*$ and the centred saddle action imply the following result.

\begin{corollary}[Restored Virasoro scalar]\label{cor:restore}
	With the specified products and lifts, define
	\begin{equation}
		C_{\raw}=(8i\eps)^{\nu_*}(\eps/B)^{\delta_1+\delta_2}e^{i\pi\delta_2}G_\beta(N_1)G_\beta(N_2).
	\end{equation}
	Then
	\begin{equation}
		\boxed{Z_{\raw}=e^{-(J-E_1)M^3/(12\eps^2)}C_{\raw}Z_{\rm PP}.}\label{eq:restoration}
	\end{equation}
	This is a formal equality with the prescribed Barnes continuation. At each stable total order, in common units $\hbar=2\eps$, $U_i=2J_i$,
	\begin{equation}
		[\hbar^{2g-2}]\log Z_{\raw}=[\hbar^{2g-2}]\log Z_{\rm PP}
		+b_g(\zeta)(U_1^{2-2g}+U_2^{2-2g}).\label{eq:gaussianrestore}
	\end{equation}
\end{corollary}
\begin{proof}
	The prefactor equality follows from \eqref{eq:Zfactor} and Theorem~\ref{thm:ward}. To extract its stable coefficients use the centred Barnes asymptotics. In the double-zeta integral for the denominator in \eqref{eq:Gamma} the exponent, after symmetrizing the two denominator factors, is $-s(\beta(N+1)-(1+\beta)/2)=-sBJ_i/\eps$. The change $w=Bs$ yields the centred kernel $K_B(w)/w^2$ of \eqref{eq:kernel}; this is the refined form of the statement of \cite{DV} that the Gaussian $\beta$-ensemble volume is the free energy of a single hypermultiplet. The inverse Gamma has the negative of the double-zeta derivative, so the stable term is $b_g(\zeta)\eps^{2g-2}J_i^{2-2g}$, by the elementary Laplace coefficient $(2g-3)!$. This is a formal asymptotic coefficient statement; the logarithmic lower orders are treated by the prescribed product, not by a separate free constant. All the other explicit factors of \eqref{eq:restoration} have log orders at most zero (possibly with logarithms), after centering. In particular $\log Z_{\raw}$ contains odd powers of $\eps$, for instance an $\eps^{-1}$ term from the phase $e^{i\pi\delta_2}$ after centering, and the phase is not set to one; these terms do not affect the even stable coefficients with $g\ge2$. Dividing by $2^{2g-2}$ converts the stable coefficient to the geometric action $U_i$. Lemma~\ref{lem:degree} justifies stable extraction of the common interaction. The result follows.
\end{proof}

The important distinction is that \eqref{eq:gaussianrestore} is established without identifying $[\hbar^{2g-2}]\log Z_{\raw}$ with $F_g^{H_1}$. The identity converts two specified scalars. The further identification with the intrinsic geometric amplitude is proved at all stable genera in Sect.~\ref{sec:allgenus}. It would be incorrect to infer the geometric scalar solely from a normalized Ward equation.

\subsection{Geometric ambiguity versus scalar normalization}
\label{sec:ambiguities}

The full gaps and decay fix the geometric ambiguity within the proper class
(Definition~\ref{def:proper}). At $p=2g-2$ the source coefficient
$f_g^{\rm cub}=[\hbar^p]\log Z_{\raw}$, $\hbar=2\eps$, is fixed by
the measure, but its coupling derivative cannot see a function of the
individual fillings such as the Gaussian terms in \eqref{eq:gaussianrestore}.
The fixed-action tangent used throughout is
\begin{equation}
	\left(\partial_t u\right)_{J_1,m}
	=-\frac{\oint_A X^2\dd X/Y}{\oint_A\dd X/Y}=2S_A+t/6,\label{eq:fixed-action-tangent}
\end{equation}
which follows by differentiating the classical period at fixed $m$ and fixed action, where $J_1=-\oint_A Y\dd X/(4\pi i)$.

\begin{lemma}[Marked evaluation]\label{lem:all-mono}
	For either curve in Table~\ref{tab:sg-data}, evaluation at the compact marked propagator $S_A$ as a germ in the varying curve parameters is injective on polynomials in $S$ with coefficients rational in those parameters and finitely many spectral points. The assertion also holds over a finite algebraic extension of that coefficient field.
\end{lemma}
\begin{proof}
	Write $P=x^4+2kx^3+\cdots$, $\omega=\dd x/y$ and $\eta=(x^2+kx)\omega$. At both infinities $\eta$ has zero residue, and in the coordinate $1/x$ the product of a local primitive of $\omega$ with $\eta$ has residue one. With $E_\gamma=\oint_\gamma\eta$ and $\Omega_\gamma=\oint_\gamma\omega$, the Riemann bilinear identity in our dual orientation gives
	\[
		\Omega_A E_{A^\vee}-E_A\Omega_{A^\vee}=4\pi i .
	\]
	Thus distinct projective integral cycles have distinct values of $\oint\eta/\oint\omega$, and hence of $S_A$.

	Two adjacent branch-point collisions give vanishing cycles of intersection one. For the depressed quartic translate the four roots to sum zero. For the punctured quartic take four nonzero roots, with a choice of square root $n$ of their product; a positive power of each pure braid fixes this choice. These paths occur in the parameter families on which the rational identity is asserted. At least one vanishing cycle intersects the marking nontrivially. Repeated Picard--Lefschetz transvections about that cycle yield infinitely many projective markings, even after taking positive powers to fix any specified finite algebraic extension and external sheets. A polynomial vanishing on the marked section therefore has infinitely many roots over each generic smooth fibre, so all its coefficients vanish. For an identity given initially by a formal filling germ, first clear denominators: the classical inverse periods and cut-period ratios are analytic by the fixed-circle calculation of Lemma~\ref{lem:irreducible}, also for the punctured quartic whose centres are nonzero. The zero Taylor germ then vanishes on an open set where continuation applies.
\end{proof}

A second comparison, at the Gaussian reference, fixes the filling-dependent constant that the potential derivative cannot see. Only the generic one-cut gap, with $J_2$ inverted, enters Theorem~\ref{thm:sg-comparison}. Its derivative identity first excludes vertical poles by Corollary~\ref{cor:all-mass}. We can then clear $(J_1J_2)^p$ and use both axis gaps at the joint corner.

\begin{proposition}[Common two-cut Gaussian boundary]\label{prop:two-cut-anchor}
	At each stable order $g\ge2$ put $p=2g-2$ and let $K_1=\C(B)$ be the refinement coefficient field. Near the two-empty-cut point of the cubic $H_1$ curve, use $x_i=J_i/M^3$. On the compact first-cut marking the intrinsic amplitude and the restored cubic coefficient both belong to
	\begin{equation}
		b_g(\zeta)(U_1^{-p}+U_2^{-p})
		+M^{-3p}K_1[[x_1,x_2]],\qquad U_i=2J_i.\label{eq:commonanchor}
	\end{equation}
	For the intrinsic amplitude this is an assertion about the generic rational solution evaluated on the local period section, with its apparent singularities at the two-empty-cut corner removed after clearing the Gaussian poles. In particular both have the same $M^0$ coefficient in the large-$M$ formal expansion at fixed nonzero $J_i$, and neither has a positive power of $M$ at stable order. Consequently, if their fixed-filling $M$ derivatives coincide at this order, then the two scalar series coincide at this order. This last implication does not require a separate integration constant or an all-markings continuation of the cubic partition function.
\end{proposition}
\begin{proof}See the joint proof after Corollary~\ref{cor:all-mass}, where the generic one-cut comparison first establishes polynomial descent.\end{proof}

\paragraph{The source coupling derivative is explicit.}
In the centred coordinate $X$, let $R(X)=\eps B\langle\sum_i(X-X_i)^{-1}\rangle$, and $\mathcal H=[X^{-2}]R(X)$, with the expectation normalized by the full specified functional. Define the quantum modulus $u_{\rm src}=M^4/16-4\mathcal H$, whose planar term is the modulus in \eqref{eq:planarloop}. This is also the constant in the centred one-point loop equation: writing $Y=V'-2R$, and $C(X,X)$ for the covariance of the scaled resolvent, the Schwinger--Dyson equation is
\begin{equation}
	Y^2-2E_1\partial_XY+4C(X,X)=X^4-\tfrac12M^2X^2-4JX+u_{\rm src}.\label{eq:cubic-centred-stress}
\end{equation}
The derivative term comes from $(1-\beta)\sum_i(X-X_i)^{-2}$ in the uncentered resolvent equation, and the shift from $J-E_1=\eps BN$ to $J$ follows from $V''=2X$. Differentiating the cubic potential $X^3/3-M^2X/4+M^3/12$ at fixed $J_i$ (hence fixed populations before continuation), using Lemma~\ref{lem:SD} including the restored saddle action, gives
\begin{equation}
	\eps^2(\partial_M\log Z_{\raw})_{J_i}
	=\tfrac M2\mathcal H-\tfrac{M^2}4(J-E_1)
	=\tfrac{M^5}{128}-\tfrac M8u_{\rm src}-\tfrac{M^2}4(J-E_1).\label{eq:cubic-exact-flow}
\end{equation}
In particular $\eps^2\partial_t\log Z_{\raw}=-\mathcal H/2+M(J-E_1)/4$.
The last term drops out for $r\ge2$ in Table~\ref{tab:sg-data} and for
connected insertions. Polynomial continuation and the specified Barnes factors preserve the coefficientwise identity (the latter are independent of $M$). Therefore, with $p=2g-2$,
\begin{equation}
	(\partial_M f_g^{\rm cub})_{J_i}=-\frac{M}{8\,2^p}[\eps^{p+2}]u_{\rm src}.\label{eq:actualcoupling}
\end{equation}
\subsection{The fixed-action coupling derivative}\label{sec:coupling}
The matrix derivative in \eqref{eq:actualcoupling} holds the fillings
fixed. On the curve this means moving $u$ with $t$ so that the marked
action stays constant. Holding $u$ fixed would give a different derivative.

\paragraph{Fixed-action derivation.}
In this subsection use $x$ for the depressed spectral coordinate $X$, put $P=x^4+tx^2+mx+u$ and $y^2=P$, and write $\langle \cdot\rangle_A$ for the normalized period functional
\begin{equation}
	\langle r(x)\rangle_A=\frac{\oint_A r(x)\dd x}{\oint_A \dd x/y},\qquad
	\langle 1/y\rangle_A=1,\quad \langle x^2/y\rangle_A=-2S_A-t/6 .\label{eq:A-reduction}
\end{equation}
Here $\langle\cdot\rangle_A$ is a period, not the matrix expectation. Define $L=2S+t/6$, and let $D_t$ be the Gauss--Manin lift of $\partial_t$ as in \eqref{eq:lift}, replacing the Coulomb derivative by $\partial_t$ in \eqref{eq:GMcoeffs}. The derivative at fixed $J_i$ is
\begin{align}
	\mathscr V & =D_t+L D,                                                                                              \\
	           & =\partial_t+L\partial_u+\frac{-3HS^3+\D_u S^2/2-3fHS/4+f\D_u/72}{\D}\partial_S.\label{eq:fixedactionV}
\end{align}
It acts on $y$ through $\mathscr V P=x^2+L$. Evaluation at $S_A$ gives the fixed-action $t$ derivative, since \eqref{eq:fixed-action-tangent} holds. The coefficient of $\partial_S$ can alternatively be found by differentiating the ratio in \eqref{eq:A-reduction}: it equals $\frac14\langle (x^2+L)^2/(P y)\rangle_A-1/12$. Reduction modulo exact differentials gives the expression in \eqref{eq:fixedactionV}. This provides an independent check of the transported propagator, without holding it fixed. Since $t=-M^2/2$, the corresponding $M$ derivative is $-M\mathscr V$.

\subsection{All-genus coupling theorem}
\label{sec:allgenus}
\begin{theorem}[All-genus refined $H_1$ correspondence]\label{thm:allgenus}
	In the two-cut expansion, at generic parameters, with the source normalization of Sect.~\ref{sec:ward}, $\hbar=2\eps$ and $U_i=2J_i$, at every stable total genus $g\ge2$,
	\begin{align}
		[\eps^{2g}]u_{\rm src}   & =2^{2g+1}(\mathscr V F_g^{H_1})|_{S=S_A},\label{eq:allgenus-coupling}                       \\
		F_g^{H_1}(u_0,S_A;\zeta) & =[\hbar^{2g-2}]\log Z_{\raw}\notag                                                          \\
		                         & =[\hbar^{2g-2}]\log Z_{\rm PP}+b_g(\zeta)(U_1^{2-2g}+U_2^{2-2g}).\label{eq:allgenus-scalar}
	\end{align}
	Here the geometric amplitudes are the proper solutions of the anomaly and full gap of Sect.~\ref{sec:reconstruction}. The first identity is induced by a rational identity with independent propagator, and the scalar identities hold as complete formal coupling series in the specified marking.
\end{theorem}
\begin{proof}
	Apply Theorem~\ref{thm:sg-comparison} with $\delta=0$: the centred
	interaction is even (Lemma~\ref{lem:degree}), and the stable Barnes
	terms are even, so \eqref{eq:cubic-exact-flow} gives \ref{hyp:odd}.
	The generic one-cut Gaussian gap gives \ref{hyp:gauss}.
	The joint Gaussian boundary (Proposition~\ref{prop:two-cut-anchor})
	fixes the remaining scalar; Corollary~\ref{cor:restore} converts it to
	the stated units. See Subsection~\ref{app:cubic-closure} for the order of
	the descent and boundary arguments.
\end{proof}
The induction also controls the dependence on the deformations: \(\D^{2g-2}F_g^{H_1}\) is polynomial in \(t,m,u,S,\zeta\) (Corollary~\ref{cor:all-mass}). This matters in the critical limit: a pole in a deformation parameter could otherwise survive even if every Coulomb pole were accounted for.
\section{The punctured theory and the upper source limit}
\label{sec:h2-correspondence}\label{sec:parent}
Having anchored the 4d/2d correspondence at $H_1$, we now climb to the
top of the chain, $H_2=(A_1,D_4)$ (the left column of
Figure~\ref{fig:ad-grid}). Unlike $H_1$, the $H_2$ spectral curve
carries a regular puncture at $X=0$, which modifies both the matrix
potential and its reference measure: the Dotsenko--Fateev source is the
two-cut Gaussian--Penner $\beta$-ensemble $Z_{\rm GP}$ with potential
$W(X)=V_1(X)=X^2+2\kappa X+(2n-\eps Q_s)\log X$ \eqref{eq:h2-potential}.
At endpoint filling $T=J_1$ and total filling $J=J_1+J_2=n-m_2$, its
planar spectral curve is precisely the punctured $H_2$ quartic of
\eqref{eq:curves}, with the signed occupation integral fixing the marked
period inverse $v_0$.

This section resolves three questions at $H_2$:
(i) Section~\ref{sec:h2-block} expands $Z_{\rm GP}$ in monic Jack
polynomials to prove that its unit-normalized interaction equals
Nagoya's rank-$2$ irregular Virasoro conformal block $\widehat{\calF}_2$
\cite{Nagoya15};
(ii) Section~9.2 restores the Laguerre--Gaussian reference measure and
proves the fixed-filling coupling identity matching $\log Z_{\rm GP}$ to
$2^{g-1}F_g^{H_2,\prop}|_{S_A}+\Sigma_g(n)$, isolating the purely mass-dependent
puncture determinant $\Sigma_g(n)$; and
(iii) Section~\ref{sec:h2-source-limit} proves directly at the level of
matrix sources that the upper decoupling limit sends $Z_{\rm GP}$ onto
the cubic source $Z_{\rm raw}$ of Sections~\ref{sec:ward}--\ref{sec:normalization}.

\subsection{A matrix-integral representation of the rank-two vertex}\label{sec:h2-block}

The chiral observable is the outgoing vacuum pairing of a rank-zero primary between two rank-two Virasoro modules. Removing the leading power and exponential gives the unit-normalized block $\widehat{\calF}_2$ of \eqref{eq:h2-nagoya-data}. Put $X=\sqrt{\eps/2}\,x$, $t_N=\sqrt{2/\eps}\,\kappa$, and
$\chi=-B(2n-\eps Q_s)/\eps$. Then up to constants from the affine scale the source weight is $x^\chi\exp[-B(x^2/2+t_Nx)]$. Denote the endpoint and Gaussian populations by $r=N_1$ and $s=N_2$, respectively. Let $\widehat Z_{r,s}(t_N)$ be the unit-normalized interaction after removing leading saddle, scale and reference factors. In $x=u/t_N$ and $x=-t_N+y$ it is the expectation
\begin{equation}
	\widehat Z_{r,s}(t_N)=
	\left\langle
	e^{-B\sum_i u_i^2/(2t_N^2)}
	\prod_j (1-y_j/t_N)^\chi
	\prod_{i,j}(1-y_j/t_N+u_i/t_N^2)^{2\beta}
	\right\rangle_{L_r\otimes G_s}.
	\label{eq:h2-normalized-moments}
\end{equation}
Here $L_r$ is the normalized Laguerre moment functional of weight $u^\chi e^{-Bu}$ and $G_s$ the normalized Gaussian functional of weight $e^{-By^2/2}$. The expression is coefficientwise in $t_N^{-1}$. The normalized moments can be evaluated using monic Jack polynomials of parameter $\alpha_J=1/\beta$. We record the precise normalization, since rank exchange below keeps $\beta$ fixed (rather than replacing it by $1/\beta$).

Appendix~\ref{app:h2-moments} fixes the Jack normalization and proves that this weak-coupling moment series and the moving-saddle source have a common centred completion (Lemmas~\ref{lem:jack-moments} and~\ref{lem:h2-common-completion}).

For the native block take the rank-zero primary vertex between two rank-two modules of \cite{Nagoya15}, with central charge $1-6Q_s^2$. In its normalized large-$t_N$ sector use
\begin{equation}
	\begin{gathered}
		\eta=\tfrac12(Q_s+B(r+s)),\qquad
		b_N=\tfrac12 B(s-r),\qquad
		\theta=\eta+\chi/B-Q_s,\\
		\Lambda=(\theta,0,1/4),\qquad
		\Lambda'=(\theta-b_N,0,1/4),\\
		d_{\rm reg}=\eta^2-Q_s^2/4,\qquad \beta_2^{\rm vert}=b_N/2 .
	\end{gathered}
	\label{eq:h2-nagoya-data}
\end{equation}
Divide the native pairing by its prescribed leading exponential and power and require unit leading coefficient. The outgoing vacuum covector takes value one on the cyclic vector of the target and annihilates $L_j$ acting on its left for $j\le1$. These conditions determine it on each finite PBW word. Denote the resulting block by $\widehat{\calF}_2$.

The data \eqref{eq:h2-nagoya-data} describe a general rank-two vertex in the normalization $\Lambda_3=0$, $\Lambda_4=1/4$: given $Q_s$ and generic $(\theta,b_N,\eta)$, the populations and the exponent are recovered as
\begin{equation}\label{eq:h2-inverse-dictionary}
	r+s=\frac{2\eta-Q_s}{B},\qquad s-r=\frac{2b_N}{B},\qquad \chi=B(\theta-\eta+Q_s).
\end{equation}
The theorem thus covers the vacuum pairing for generic vertex data
in this normalization; the Gaussian--Penner source is one specialization.

\begin{theorem}[Laguerre--Gaussian representation of the rank-two vertex]\label{thm:h2-native}
	\begin{enumerate}[label=(\alph*)]
		\item Let $B$ and the vertex data \eqref{eq:h2-nagoya-data} be generic, and define $(r,s,\chi)$ by \eqref{eq:h2-inverse-dictionary}. Then the unit-normalized vertex pairing equals the two-population expectation \eqref{eq:h2-normalized-moments}, that is, $\widehat{\calF}_2=\widehat Z_{r,s}$ as formal series in $t_N^{-1}$. Each coefficient is an identity of polynomials in $r,s,\chi$ with coefficients in $\Q(B)$.
		\item With the dictionary $X=\sqrt{\eps/2}\,x$, $t_N=\sqrt{2/\eps}\,\kappa$, $\chi=-B(2n-\eps Q_s)/\eps$, $r=N_1$, $s=N_2$, the identity passes to the centred filling completion of the Gaussian--Penner source \eqref{eq:h2-potential}. Barnes reference factors use the branches of Section~\ref{sec:normalization} and Proposition~\ref{prop:shifted}.
	\end{enumerate}
\end{theorem}
\begin{proof}
	Appendix~\ref{sec:rank-two-proof} constructs the normalized vertex by screening residues at integer refinement and identifies the outgoing Gaussian functional. Inversion and the rank exchange of Lemma~\ref{lem:rank-exchange} preserve the chosen pole sector and leading irregular factor. Polynomial continuation gives (a), and Lemma~\ref{lem:h2-common-completion} gives (b).
\end{proof}
\paragraph{A coefficient from the vertex labels.}
Solve \eqref{eq:h2-inverse-dictionary} for $r,s,\chi$ and expand
\eqref{eq:h2-normalized-moments}. For example, put $A_L=\chi+1+\beta(r-1)$ and $C_G=\chi+2\beta r$.
The first correction is
\[
	[t_N^{-2}]\widehat{\calF}_2=
	\frac{rA_L\{4\beta s-\chi-2-2\beta(r-1)\}
		+s C_G\{C_G-1-\beta(s-1)\}}{2B}.
\]
Indeed the exponent of the interaction at order $t_N^{-1}$ is
$-C_G\sum_j y_j$. Its square supplies the $C_G^2$ term, since
$\langle(\sum_j y_j)^2\rangle_G=s/B$. At order $t_N^{-2}$ the
exponent itself contributes $-B\sum_i u_i^2/2+
	2\beta s\sum_i u_i-C_G\sum_j y_j^2/2$. The Laguerre averages
of the two power sums are $rA_L(\chi+2+2\beta(r-1))/B^2$ and
$rA_L/B$, respectively, by \eqref{eq:h2-weak-moment-recursion}.
For $B=r=s=\chi=1$, for instance, the moments reduce to
$\langle u^j\rangle=(j+1)!$ and
$\langle y^{2j}\rangle=(2j-1)!!$ (odd moments vanish). They give
$1+4t_N^{-2}-8t_N^{-4}+36t_N^{-6}+O(t_N^{-8})$ for the
normalized vertex, before the Barnes factors are restored.

Write the vertex of \cite[Def.~2.10]{Nagoya15} in the form
\[
	\Phi(z)|\Lambda\rangle=z^{\alpha}e^{\beta_1/z+\beta_2/z^2}\sum_{m\ge0}v_mz^m,
	\qquad v_0=|\Lambda'\rangle,\quad z=1/t_N .
\]
Then $\widehat{\calF}_2=\sum_m\ell(v_m)t_N^{-m}$. The relation $[L_n,\Phi(z)]=z^n(z\partial_z+(n+1)d_{\rm reg})\Phi(z)$ applied to $|\Lambda\rangle$ gives, for $n\ge2$,
\begin{equation}\label{eq:h2-vertex-recursion}
	(L_n-\Lambda_n)v_m=(\alpha+(n+1)d_{\rm reg}+m-n)\,v_{m-n}-\beta_1v_{m-n+1}-b_N\,v_{m-n+2},
\end{equation}
with $v_k=0$ for $k<0$ and $\Lambda_n=0$ for $n\ge5$; here $L_n$ acts on the rank-two induced module of $\Lambda'$ in \eqref{eq:h2-nagoya-data}. Words of weight at most $m$ suffice for $v_m$, and the recursion fixes $\beta_1=0$ and $\alpha=-3d_{\rm reg}-b_N(2\theta-3b_N)$.

\begin{lemma}[Parity of the centred rank-two source]\label{lem:h2-odd}
	At fixed centred fillings, $n,\kappa,B$, the normalized weak interaction is even in $\eps$. In the original two-saddle expansion,
	$[\eps^{2j+1}][x^{-2}]R(x)=0$ for every $j\ge1$.
\end{lemma}
\begin{proof}
	Write $z=1/t_N$ and denote the unit pairing at fixed $c_{\Vir},d_{\rm reg}$ by $F(z;\theta,b_N)$. The centred substitution gives
	\[
		\eta=\frac{J_1+J_2}{2\eps},\qquad
		b_N=\frac{J_2-J_1}{2\eps},\qquad
		\theta=\frac{J_1+J_2-4n}{2\eps},\qquad z^2=\frac{\eps}{2\kappa^2}.
	\]
	Apply Lemma~\ref{lem:rotation} with $s=i$. It maps the incoming and target characters $(\theta,0,1/4)$ and $(\theta-b_N,0,1/4)$ to $(-\theta,0,1/4)$ and $(-\theta+b_N,0,1/4)$, i.e.\ $(\theta,b_N)\mapsto(-\theta,-b_N)$, and fixes $c_{\Vir}$, $d_{\rm reg}$ and the outgoing functional. In \eqref{eq:h2-vertex-recursion} the leading exponent $\alpha$ is unchanged, the incoming character becomes $s^{-n}\Lambda_n$, and the term at $m-n+2$ acquires $s^{-2}=-1$, which is the sign change of $b_N$. Thus the transformed system is the vertex system at $(-\theta,-b_N)$, and uniqueness of the unit-normalized vertex gives
	\[
		F(z;-\theta,-b_N)=F(iz;\theta,b_N),\qquad F(-z;\theta,b_N)=F(z;\theta,b_N),
	\]
	the second identity by applying the first twice. Changing $\eps$ to $-\eps$ changes $(\theta,b_N,z)$ to $(-\theta,-b_N,iz)$ and leaves $d_{\rm reg}$ fixed. Theorem~\ref{thm:h2-native} therefore gives the asserted parity of the interaction.

	For the normalized resolvent $R(x)=\eps B\langle\sum_i(x-X_i)^{-1}\rangle$ use $\eps^2\partial_\kappa\log Z_{\rm GP}=-2[x^{-2}]R$ at fixed fillings, directly by insertion of the linear term in \eqref{eq:h2-potential}. In the product \eqref{eq:h2-weak-product} the only additional $\kappa$-dependent logarithms are $BN_2 t_N^2/2+e_t\log t_N$. Since $e_t$ has total degree at most two in $N_1,N_2,\chi$, their derivatives multiplied by $\eps^2$ contribute only at orders $0,1,2$. The centred weak expansion thus has zero odd accessory at every higher order.

	To recover the original marked germ, take each filling coefficient separately. The finite connected degree bound for the two Gaussian wells (Appendix~\ref{app:chiralproofs}) and the moment comparison in Lemma~\ref{lem:h2-common-completion} identify its weak series after the elementary factors have been differentiated. At fixed stable refinement order and fixed filling degree, the saddle expansion uses finitely many Gaussian moments and Taylor coefficients of the force at the two simple centres. Their derivatives, Hessians, and separation are algebraic in $\kappa,n$ on the chosen cover. The deterministic centre and Gaussian scale terms have already been accounted for; differentiation removes the undifferentiated logarithmic reference constants. Expansion of this algebraic coefficient at the chosen place $\kappa^{-1}=0$ is injective into the Puiseux field. Its zero weak series therefore gives zero on the original branch. Specifically, Steps 1--4 of the proof of Lemma~\ref{lem:h2-common-completion} compare these source moments. The rational lift in $S$ is constructed subsequently in Lemma~\ref{lem:all-hierarchy}.
\end{proof}

\subsection{The fixed-filling coupling identity}

Lemma~\ref{lem:h2-odd} verifies \ref{hyp:odd} on this marked germ.
The generic Gaussian boundary of Section~\ref{sec:special-geometry}
then gives the differentiated comparison; we must still determine the
part independent of both the modulus and the coupling.

Let $Z_{\rm GP}$ be the source with its Gaussian--Barnes factors retained. Define $v_{\rm src}$ by the weighted loop equation \eqref{eq:h2-weighted-loop}, so its leading term is $v_0$. Let $\mathscr V_\kappa$ be the marked Gauss--Manin lift of $\partial_\kappa$ at fixed centred fillings and $n$. The puncture determinant $\Sigma_g$ is the stable coefficient of the shifted inverse endpoint in the Laguerre normalization (Proposition~\ref{prop:shifted}).

\begin{theorem}[Stable Gaussian--Penner correspondence]\label{thm:h2-coupling}
	At generic refinement and in the marked formal source germ, for every $g\ge2$,
	\begin{align}
		[\eps^{2g}]v_{\rm src}
		 & =2^{g-1}(\mathscr V_\kappa F_g^{H_2,\prop})(v_0,S_A),\notag \\
		[\eps^{2g-2}]\log Z_{\rm GP}
		 & =2^{g-1}F_g^{H_2,\prop}(v_0,S_A)+\Sigma_g .
		\label{eq:h2-restored}
	\end{align}
	The first identity lifts to a rational identity with independent $S$. In geometric units $\hbar_2=\sqrt2\eps$, the endpoint contribution is $2^{1-g}\Sigma_g$.
\end{theorem}

There are two constants to fix, and one limiting experiment cannot fix
both. First multiply the classical potential by a large stiffness at fixed
fillings. The wells separate into ordinary Gaussians. Moving one particle
between them measures the filling derivative of the logarithm; this
calibrates its dual period. Next take the weak-coupling limit of the
\emph{original} potential. One well is Gaussian and the other ends at
the puncture. The Laguerre measure contributes three filled factors
with actions $T$, $J-T$ and $T-2n$, and an inverse factor with no filling
at all. It is this last factor that remains as $\Sigma_g$.

Explicitly, with $Q_s=B-B^{-1}$, in source units the inverse
factor contributes
\[
	\Sigma_g=\frac{(2g-3)!}{(2n)^{2g-2}}[w^{2g}]
	\cosh(Q_s w/2)K_B(w).
\]
The shift must be made in the full Gaussian logarithm, before extracting
its stable coefficients (Proposition~\ref{prop:shifted}).
The differentiated anomaly and the stiffness calibration are the case
$\delta=1$ of the special geometry in Appendix~\ref{app:allgenus}, which
treats the cubic and Gaussian--Penner sources together;
Appendix~\ref{app:h2-coupling} supplies the weighted loop equation and the
weak-coupling calibration.

\begin{remark}[The flavour period in the determinant]\label{rem:sigma-vector}
	The geometric argument of the inverse endpoint is the flavour period
	$T_{\rm fl}=2\sqrt2\,n$ of Section~\ref{sec:walls}.
	Writing $b_g^{\rm vec}=2(2g-3)![w^{2g}]\cosh(Q_sw/2)K_B(w)$ gives
	\[
		\Sigma_g^{\rm geom}=2^{1-g}\Sigma_g
		=\tfrac12 b_g^{\rm vec}\,T_{\rm fl}^{2-2g}.
	\]
	At self-duality this is minus the hypermultiplet coefficient:
	at genus two it gives $+1/(1920n^2)$ rather than $-1/(1920n^2)$.
	Reversing the charge cannot change this sign.
	At genus two it is $(3+4\zeta-\zeta^2)/(5760n^2)$, regular at every
	ordinary Coulomb node for $n\ne0$: the gaps do not fix this term.
\end{remark}

The three residues of Section~\ref{sec:parent-period-connection} give
three possible kernel arguments. Their common sign drops out at stable
genus, but the marked factor at $-r_3$ is not invariant under cycling
the punctures: its mass pole moves. The parent connection identifies
the charge, not just the pole.

\begin{corollary}[The flavour lattice in the marked large-radius frame]\label{cor:flavour-surface}
	On a smooth fibre with $n\ne0$, use the integral marking of
	Section~\ref{sec:parent-period-connection} and let $\pi_{\rm surf}$ project
	onto the three surface components. For $a,b\in\Z$,
	\[
		\pi_{\rm surf}(af_1+bf_2)=(a-b)(S_2-S_3).
	\]
	The unique primitive surface-free flavour direction up to sign is
	$f_1+f_2=-\ell_2-\ell_3$. The determinant selects instead, up to
	orientation, $\Gamma_{\rm fl}=f_1-f_2=-3\ell_2+3\ell_3+2S_2-2S_3$.
\end{corollary}
\begin{proof}
	The $S_i$ are the plane sheaf charges
	$[\mathcal O_{\mathbb P_i^2}]$. The two signed rows
	in \eqref{eq:compact-flavour-rows} have surface
	parts $S_2-S_3$ and $S_3-S_2$. Thus the surface part vanishes
	exactly when $a=b$, and adding the rows gives $-\ell_2-\ell_3$.
	To fix the relative sign for the determinant, take positive loops
	around the punctures. The difference $\gamma_+-\gamma_-$ of
	Section~\ref{sec:walls} has zero $X$-winding. Filling $(0,n)$ kills
	just $\gamma_+$, a loop of winding one, so the zero-winding lattice
	maps isomorphically to cubic homology. The difference becomes the
	negative loop at $p_-$, hence the sum of the loops at $q_+$ and
	$q_-$. These last loops represent $-f_2$ and $f_1$, respectively.
	Subtracting the printed charge rows gives the stated class.
\end{proof}
A fibral M2-brane carries curve charge but no surface charge, even
after adding point charge. The marked determinant therefore does not
carry a pure fibral root on the path specified by the connector
$\sigma$ and the upper bypass $g$ in Section~\ref{sec:parent-period-connection}.
This does not exclude a surface-free representative after transport
around a conifold, nor does it identify the surface-free sum as a W-boson.

In the weak-coupling expansion the stable scalar identity can also be
written directly with the normalized block. For $p=2g-2$,
\begin{equation}
	2^{g-1}F_g^{H_2,\prop}(v_0,S_A)
	=[\eps^p]\log\widehat{\calF}_2
	+b_g(\zeta)\bigl(T^{-p}+(J-T)^{-p}+(T-2n)^{-p}\bigr).
	\label{eq:h2-native-stable}
\end{equation}
The three terms are the filled Gaussian and Laguerre numerator factors in Proposition~\ref{prop:weak-boundary}. Adding $\Sigma_g$ gives the actual source scalar \eqref{eq:h2-restored}. The shift in this last factor is fixed by the puncture charge.

\subsection{The Gaussian--Penner to cubic limit}\label{sec:h2-source-limit}

\begin{proposition}[Upper limit of the centred matrix source]\label{prop:gp-upper-limit}
	In the chart \eqref{eq:upperchart}, the reference-corrected ordered Gaussian--Penner source specializes to the two-cut cubic source. The specialization holds coefficientwise in the centred formal expansion at fixed $\eps$ power and filling degree.
\end{proposition}
\begin{proof}
	We must keep both wells in the limiting chart and account for the
	measure as well as the potential. In the coordinate $X=c+bx$ the
	potential obeys the exact identity
	\[
		W(c+bx)-W(c)=\int_0^x\frac{u(u+M)}{1+\delta u}\,\dd u
		-\eps Q_s\log(1+\delta x).
	\]
	Indeed its derivative follows from $2b^2\delta=1$ and
	$2n=(1-\delta M)/\delta^3$. The limiting classical potential is $x^3/3+Mx^2/2$. The two stationary points $0,-M$ have nonzero Hessians and separation at $\delta=0$. The shift of the constant action and the affine Jacobian give
	\begin{equation}
		\left.e^{BNW(c)/\eps}b^{-N-\beta N(N-1)}Z_{\rm GP}\right|_{\delta=0}
		= Z_{\raw},\qquad N=N_1+N_2 ,
		\label{eq:gp-upper-limit}
	\end{equation}
	on the transported branches. At integer populations the formal Gaussian moments at each fluctuation degree are finite and regular in $\delta$. The centred degree bound of Appendix~\ref{app:chiralproofs} shows that at fixed $\eps$ power and filling degree only one total fluctuation degree contributes to the connected logarithm. The extra logarithm has positive $\delta$ order and its deterministic saddle term is already accounted for by the leading factor. Thus the specialization commutes with centred extraction. The shift and scale in \eqref{eq:gp-upper-limit} have no positive stable powers in their logarithms. The endpoint $\Sigma_g$ tends to zero as $O(\delta^{3(2g-2)})$ by Proposition~\ref{prop:shifted}. In source units the two geometric factors compose as $2^{g-1}2^{g-1}=2^{2g-2}$ by Theorem~\ref{thm:decoupling}, as required by $\hbar=2\eps$ on the cubic side.
\end{proof}

Why change saddles before taking the limit? In the weak moment expansion
\eqref{eq:h2-normalized-moments}, set $z=t_N^{-1}$ and keep $\chi$ as a
coefficient. In the upper chart, at fixed nonzero $\eps,B$,
\begin{equation}\label{eq:h2-weak-upper-test}
	\chi z^2=-B\frac{n}{\kappa^2}+\frac{\eps BQ_s}{2\kappa^2}
	\longrightarrow -\frac B4,\qquad
	\frac{n}{\kappa^2}=\frac{1-\delta M}{(2-\delta M)^2}.
\end{equation}
Thus $(\chi z^2)^k\to0$ in the weak $z$-adic topology as $k\to\infty$,
but its image has $\delta$-valuation zero for every $k$. Even a single
Gaussian eigenvalue ($r=0,s=1$) distinguishes the two expansions:
$\langle(1-zy)^\chi\rangle_{G_1}$ starts with
$1+\chi(\chi-1)z^2/(2B)$ since $\langle y^2\rangle_{G_1}=1/B$.
This correction alone grows as $B/(8\eps\delta^3)$.
Proposition~\ref{prop:gp-upper-limit} takes the limit of the expansion
at $x=0,-M$, not of these individual weak terms.

The puncture thus leaves two finite wells. Gaussian--Penner collisions
also occur in the screening descriptions of irregular blocks
\cite{NR,CRZ14,HNNT,NN26}. In a free-field realization with screening charge
$-iB$, a coherent rank-two bra and a regular charge ket produce exactly the
density $\Delta^{2\beta}e^{-(B/\eps)\sum W}$ of \eqref{eq:h2-potential}, so
\eqref{eq:gp-upper-limit} is also the collision of a rank-two irregular
singularity with a regular puncture in the screening integral. Composing it
with \eqref{eq:restoration} gives $C_{\raw}Z_{\rm PP}$ in the centred cubic
coordinate: the reference factor of the rank-$3/2$ block is inherited from
the Gaussian--Penner measure with both Barnes factors retained. In the
expansion at the moving wells, removing the two surviving Gaussian
factors subtracts their stable logarithms from the limiting scalar.
It does not give a termwise limit of the weak interaction.
\section{The critical cubic source and the rank-\texorpdfstring{$5/2$}{5/2} block}
\label{sec:h0-correspondence}
We now complete the Argyres--Douglas chain by descending from $H_1$ to
its minimal endpoint, $H_0=(A_1,A_2)$ (the right column of
Figure~\ref{fig:ad-grid}). Unlike $H_2$ and $H_1$, the $H_0$ theory has
no flavour mass and no regular puncture: its Seiberg--Witten curve is
the monic cubic $Y^2=X^3+tX+u$, realized on the 2d CFT side by the
rank-$5/2$ irregular Virasoro conformal block \cite{PP52,IILZ} and on
the matrix-model side by the critical limit of the two-cut cubic
$\beta$-ensemble in which a single elliptic compact cycle survives
inside a cubic coordinate chart. Because the critical limit cannot be
taken naively term by term inside the unperturbed weak-coupling series,
we analytically continue the actual normalized $H_1$ matrix currents at
every fixed order and compare the resulting critical source directly
with the independently constructed rank-$5/2$ Virasoro state (keeping
track of the original outgoing functional and its radial ordering).

\paragraph{Structure of the proof.}
The all-order stable correspondence (Theorem~\ref{thm:h0-stable-correspondence})
proceeds in four transparent steps:
\begin{enumerate}[itemsep=1pt]
	\item[(i)] \emph{Scalar transport.} In the critical chart, the
	      restored cubic free energy of Section~\ref{sec:normalization}
	      admits a regular limit equal to the intrinsic $H_0$ amplitude
	      $F_g^{H_0}$ (Lemma~\ref{lem:h0-rational-transport},
	      Section~\ref{sec:h0-source-realization}).
	\item[(ii)] \emph{Current and accessory equality.}
	      Proposition~\ref{prop:h0-inserted-filtration} bounds the
	      connected currents of the rank-$5/2$ outgoing functional,
	      while Lemma~\ref{lem:h0-critical-currents} shows that the
	      continued cubic matrix currents obey the exact same Ward
	      equations in Gaussian ordering. Fixing the integration
	      constants by compact periods and restoring spectator contacts
	      identifies all stress-tensor insertions
	      (Lemma~\ref{lem:h0-gaussian-completion}).
	\item[(iii)] \emph{Scalar flow.} Transporting the $H_1$ coupling
	      identity gives $H_{2g}=30E^3(\partial_E F_g^\star)_A$,
	      matching the differential flow of the rank-$5/2$ block scalar
	      and leaving only an $E$-independent difference.
	\item[(iv)] \emph{Gaussian anchor.} Imposing the full conifold gap
	      on the shrinking-cycle section fixes that remaining constant
	      uniquely, $[E^0]F_g^\star=b_g(\zeta)A^{2-2g}$
	      (Section~\ref{sec:h0-calibration}).
\end{enumerate}
Finally, Section~\ref{sec:h0-painleve} restores the genus-zero and
genus-one contributions at fixed filling and identifies the self-dual
($B=1$) regular block with the regular part of the large-time
Painlev\'e~I Fourier expansion at fixed momentum.

\begin{samepage}
	\paragraph{Period and momentum conventions.}
	The genus expansion holds the filling fixed, whereas a large-time
	Fourier coefficient holds the block momentum fixed. Write $\gamma$
	for the compact contour around the two finite Gaussian roots. In this
	section $A$ denotes a number, not the contour:
	\[
		\begin{array}{ll}
			A=(2\pi i)^{-1}\oint_\gamma y_E\,\dd x & \text{filling of the surviving Gaussian well},              \\
			a=E^2A                                 & \text{filling in the monic cubic chart},                    \\
			\nu=-A                                 & \text{Painlev\'e~I filling},                                \\
			\vblk=\nu/h                            & \text{momentum of the Virasoro block},                      \\
			E,\ h                                  & \text{critical coupling and genus parameter, respectively}, \\
			e=\sqrt h\,E                           & \text{parameter of the rank-$5/2$ state},                   \\
			s=(48\mathrm i E^2)^{-1}               & \text{Painlev\'e~I large-time variable}.
		\end{array}
	\]
\end{samepage}

\subsection{The normalized state and its geometric variables}
\label{sec:h0-objects}
The differential constraint below fixes the native normalization before
comparison with geometry. The outgoing functional annihilates the modes $L_n$ for $n\le1$ and takes value one on the cyclic vector. It evaluates the unit-cyclic high-mode vector below to one because every nonconstant PBW word starts with a mode of index at most one.

\begin{proposition}[The normalized rank-$5/2$ state]\label{prop:h0-state}
	In the universal induced module generated by $\omega_\vblk$ with
	$L_2\omega_\vblk=-\vblk\omega_\vblk$,
	$L_3\omega_\vblk=0$, $L_4\omega_\vblk=\omega_\vblk/4$ and
	$L_n\omega_\vblk=0$ for $n\ge5$, there is a unique normalized formal
	state $I$ satisfying
	\[
		L_3I=0,\qquad L_4I=I/4,\qquad L_5I=eI,\qquad L_nI=0\quad(n\ge6),
	\]
	and
	\[
		(L_2-2eL_1+6e^2L_0)I=(30e^3\partial_e-\vblk)I.
	\]
	Its vacuum pairing is
	$\mathcal F(e\mid \vblk)=e^{\alpha}(1+\sum_{k\ge1}F_k(\vblk,c)e^{2k})$,
	where $\alpha=\vblk^2+(19-7c)/360$ and the leading coefficient of the regular series is one.
	After removing the formal power $e^\alpha$, each state coefficient is a finite PBW sum polynomial in $c,\vblk$.
	This is the state of \cite[Conj.~3.6]{IILZ}.
\end{proposition}
\begin{proof}
	The high-mode theorem in \ref{input:vertices} \cite[Theorem 3.4 and Appendix A.2]{IILZ}
	constructs a unique normalized $\Psi$ satisfying
	\[
		L_3\Psi=0,\quad L_4\Psi=\Psi/4,\quad L_5\Psi=e\Psi,
		\quad L_n\Psi=0\ (n\ge6),\quad \ell(\Psi)=1,
	\]
	where $\ell$ extracts the cyclic-vector coefficient. Its finite pairing
	has constant nonzero diagonal $\prod_j m_j!(j/2)^{m_j}$.
	In particular every finite joint-kernel vector is proportional to $\omega_\vblk$;
	coefficientwise induction makes every formal high-mode eigenvector a
	scalar multiple of $\Psi$.

	Write $\mathsf A_e=L_2-2eL_1+6e^2L_0$ and
	$\mathscr L_e=\mathsf A_e+\vblk-30e^3\partial_e$.
	Then
	\begin{align*}
		[L_3,\mathsf A_e] & =L_5-4eL_4+18e^2L_3,  \\
		[L_4,\mathsf A_e] & =2L_6-6eL_5+24e^2L_4, \\
		[L_5,\mathsf A_e] & =3L_7-8eL_6+30e^2L_5.
	\end{align*}
	The first two annihilate $\Psi$; the third gives $30e^3\Psi$,
	canceled exactly by differentiating the moving $L_5$ eigenvalue.
	Higher modes vanish. Hence $\mathscr L_e\Psi=\rho(e)\Psi$, with
	$\rho(e)=\ell((L_2+\vblk)\Psi)\in e^2\Q[c,\vblk][[e^2]]$: the half-turn of Lemma~\ref{lem:rotation} maps the equations at $e$ to those at $-e$ and commutes with $L_2$, so $\rho$ is even.
	To compute $\rho_2$, write $\omega=\omega_\vblk$ and set
	\[
		Y=2L_{-1}+16 \vblk L_1,\quad U=Y\omega,\quad
		V=YU+(57L_1^2-270 \vblk L_0-21L_{-2})\omega .
	\]
	For $p\ge3$ put $D_p=L_p-\delta_{p4}/4$. Commuting the modes gives
	$D_pU=3\delta_{p5}\omega$ and $D_pV=6\delta_{p5}U$.
	Thus the first two coefficients of $\Psi$ are $U/3$ and $V/18$
	up to cyclic normalization. Moreover,
	\begin{align*}
		(L_2+\vblk)U & =6L_1\omega,          \\
		(L_2+\vblk)V & =12L_1U-108L_0\omega+
		\left(540 \vblk^2+\frac{57-21c}{2}\right)\omega .
	\end{align*}
	The central term comes from $-21[L_2,L_{-2}]$. Cyclic projection
	kills $L_1U$ and $L_0\omega$, and adding a multiple of $\omega$
	to $V$ has no effect. Hence
	$\rho_2/30=(540 \vblk^2+(57-21c)/2)/(18\cdot30)=\alpha$.
	It follows that
	\[
		\mathcal N(e)=\exp((\rho_2/30)\log e)\exp\left(\sum_{k\ge1}\frac{\rho_{2k+2}}{60k}e^{2k}\right),
		\qquad I=\mathcal N(e)\Psi
	\]
	uniquely solves $\mathsf A_eI=(30e^3\partial_e-\vblk)I$ after fixing the regular
	leading coefficient to one. The first factor is a formal power of $e$.
	The normalizer follows by integrating
	$30e^3\partial_e\log\mathcal N=\rho(e)$. Constant pairing pivots
	give polynomial coefficients in $c,\vblk$ at every order.
\end{proof}
In \cite[(3.36)--(3.41), (3.52)--(3.58)]{IILZ}, $e$ is $\epsilon$ and
$\omega_\vblk$ is $|J\rangle$. Pairing $I=\mathcal N\Psi$ gives
$\mathcal F=\mathcal N$ and the scalar term of their reduced equation (3.56).
The exponent agrees with their (3.61a).
At $r=3$, Nagoya's Theorem~4.4 constructs a rank-$5/2$ vector from a
rank-two seed in a specified exponential and power sector; Theorem~4.6
chooses its lower-mode scalar gauge up to a nonzero function of the
passive parameter $c_0$ \cite{Nagoya26}. The point of the direct
argument here is the scalar in the IILZ cyclic normalization, not a
new general existence theorem.

On the PP slice $c_1=0$, $c_2=-\mathrm{i}/2$, $\Lambda_5=-e$, the map is
\[
	x=-\mathrm{i}/(48e^2),\qquad I_{\rm PP}=\mathrm{const}\,\exp(\vblk/(60e^2))I.
\]
This fixes the block-side slice. For the genus expansion put
\begin{equation}\label{eq:h0-physical-dictionary}
	e=\sqrt h\,E,\qquad \vblk=-A/h,\qquad c=1+6\zeta .
\end{equation}
Here $E$ denotes the $H_0$ interaction parameter. Write
$G_g^{\rm int}=[h^{2g-2}]\log\widehat Z_{\rm nat}$ for the regular
interaction normalizer, whose stable $E$-constant is zero. The prescribed
power $\exp((\rho_2/30)\log e)$ is retained in the full scalar, but has no positive
stable-genus coefficient.

The half-turn used in the proof fixes $\vblk$. Reversal of $h$ at fixed
$A,E,c$ also reverses $\vblk$, and sends $e$ to either square root of
$-e^2$. Choose a quarter-turn $\sigma^2=-1$ and put $e'=e/\sigma$, $\vblk'=\sigma^{-2}\vblk=-\vblk$.
Under Lemma~\ref{lem:rotation}, the cyclic $L_2$ character becomes
$-\vblk'$, the $L_4$ character stays $1/4$, and the moving $L_5$
eigenvalue becomes $\sigma^{-5}e=e'$. Uniqueness gives
$U\Psi(e,\vblk)=\Psi(e',\vblk')$. Since
$U\mathsf A_e=\sigma^2\mathsf A_{e'}U$ and
$e^3\partial_e=\sigma^2(e')^3\partial_{e'}$ under this substitution, the
scalar obstruction obeys $\rho(e,\vblk)=\sigma^2\rho(e',\vblk')$.
Writing $\log\mathcal N=\alpha\log e+\sum_{k\ge1}U_k(\vblk,c)e^{2k}$,
the scalar equation gives $\alpha(-\vblk,c)=\alpha(\vblk,c)$ and
$U_k(-\vblk,c)=(-1)^kU_k(\vblk,c)$. Hence each regular term is invariant
under $h\mapsto-h$ in \eqref{eq:h0-physical-dictionary}. Removing
$e^\alpha$ before this comparison fixes the regular leading term to one.

The physical curve and monic chart are
\begin{equation}\label{eq:h0-geometric-dictionary}
	\begin{gathered}
		y_E^2=Ex^3+x^2/4+H,\qquad
		\xi=Ex+\frac1{12},\quad w=Ey_E,\\
		w^2=\xi^3+\mathfrak t \xi+u,\qquad
		\mathfrak t=-\frac1{48},\quad u=\frac1{864}+E^2H,\quad
		w\,\dd \xi=E^2y_E\,\dd x.
	\end{gathered}
\end{equation}
Choose the Gaussian sheet $y_0=(x/2)\sqrt{1+4H/x^2}$ and orient
$\gamma$ counterclockwise, excluding the escaping root. After expansion
in $E$ the normalized period is Laurent extraction $L=[x^{-1}]$.
Thus $L(y_E)=A$ fixes $H=H(A,E)$, and $w\,\dd\xi=E^2y_E\,\dd x$
gives $a=E^2A$. In this marking put
\begin{equation}\label{eq:h0-star-amplitude}
	\begin{aligned}
		F_g^\star(A,E;\zeta)
		         & =E^{4g-4}F_g^{H_0}\bigl(-1/48,1/864+E^2H,S_\gamma;\zeta\bigr),      \\
		S_\gamma & =-\frac{\oint_\gamma(Ex/4+1/48)\,\dd x/y_E}{\oint_\gamma\dd x/y_E}.
	\end{aligned}
\end{equation}
The notation $F_g^{H_0}(\mathfrak t,u,S;\zeta)$ makes explicit the
coupling and refinement conventions of
Theorem~\ref{thm:reconstruction}.

\begin{theorem}[Full refined stable $H_0$ correspondence]
	\label{thm:h0-stable-correspondence}
	Work on the selected marked Gaussian formal germ, coefficientwise in $E$, for a generic nonzero filling $A$ and generic refinement $\zeta$; coefficients are rational in $A$ and polynomial in $\zeta$. Lemma~\ref{lem:h0-rational-transport} uses the compact marking and the rational bounds established by Theorem~\ref{thm:allgenus} and Corollary~\ref{cor:all-mass}. For every
	fixed $g\ge2$, with the original native pairing and radial ordering,
	\begin{equation}\label{eq:h0-stable-correspondence}
		G_g^{\rm int}(A,E;\zeta)
		=F_g^\star(A,E;\zeta)-b_g(\zeta)A^{2-2g}.
	\end{equation}
	Here $F_g^\star$ is also the stable scalar of the continued cubic source
	in the Gaussian chart, as established in Lemma~\ref{lem:h0-rational-transport}.
	The coefficient $b_g(\zeta)$ is the full centred Gaussian coefficient in the same
	differential units. Adding this prescribed constant restores the intrinsic
	stable amplitude. Equality holds for the entire refinement polynomial,
	coefficientwise in $E$, not only at self-duality or in its top columns.
	The native side uses the marked value $S_\gamma$ and the stable coefficient grading.
\end{theorem}

\subsection{Transport from the cubic source}
\label{sec:h0-source-realization}
For the current equations it is convenient to factor off the remote
root of the $H_1$ quartic. Unlike the rescaling in
Section~\ref{sec:degeneration}, the resulting affine change shifts
the propagator. We must therefore transport the whole free energy,
including its constant term in $S$. Write $\delta$ for the critical
parameter and use the differential-preserving chart
\begin{equation}\label{eq:h0-critical-chart}
	\begin{gathered}
		y_\delta^2=(1-\delta \xi)(\xi^3+\mathfrak t \xi+u),\qquad
		\xi=a_cX+b_c,\quad a_c^6=-\delta^{-1},\quad b_c=(4\delta)^{-1},\\
		\mathfrak t_1=a_c^4\left(\frac3{8\delta}-\delta\mathfrak t\right),\quad
		m_1=a_c^3\left(\frac1{8\delta^2}+\frac{\mathfrak t}{2}-\delta u\right),\\
		u_1=a_c^2\left(\frac3{256\delta^3}
		+\frac{3\mathfrak t}{16\delta}+\frac{3u}{4}\right).
	\end{gathered}
\end{equation}
The quartic source differential is preserved by $Y_{\rm src}=a_cy_\delta$.
Branches are chosen coherently, with the compact cycle away from the remote
root. For source genus $g$ the actual Gaussian-restored rational
representative is $2^{2-2g}[\eps^{2g-2}]\log Z_{\raw}$ in native units,
with the Gaussian--Barnes reference of Corollary~\ref{cor:restore} retained.

\begin{lemma}[Fixed-genus rational scalar transport]
	\label{lem:h0-rational-transport}
	The literal pullback $\mathscr F_g(\delta,\mathfrak t,u,S)$ of that
	representative, with $S_{\rm src}=a_c^4(S+\delta\mathfrak t/12)$,
	has no negative powers of $\delta$ and satisfies
	\[
		\mathscr F_g(0,\mathfrak t,u,S)
		=F_g^{H_0}(\mathfrak t,u,S;\zeta),\qquad g\ge2.
	\]
	The specialization is taken on the rational representative at fixed genus.
\end{lemma}
\begin{proof}
	Theorem~\ref{thm:allgenus} identifies this actual source coefficient with the rational representative $F_g^{H_1}$, including its Gaussian normalization. Write $Q(\xi)=(1-\delta \xi)(\xi^3+\mathfrak t \xi+u)$ and
	$\langle f\rangle_\gamma=\oint_{\gamma_\delta} f\,\dd \xi/y_\delta\,/\,\oint_{\gamma_\delta}\dd \xi/y_\delta$
	for the average over the transported cut.
	The quartic second-kind formula gives
	$S_{\rm can,\gamma}=\delta\langle \xi^2\rangle_\gamma/2-\langle \xi\rangle_\gamma/4+
		\delta\mathfrak t/12$. Thus in the shifted coordinate
	$S=S_{\rm can}-\delta\mathfrak t/12$ the source propagator is
	$S_{\rm src}=a_c^4(S+\delta\mathfrak t/12)$.

	Choose the root $d=\delta\mathfrak t/3+O(\delta^2)$ of $Q''(d)=0$
	and set $\mu=(1-4\delta d)^{-1/5}$ near one. The substitution
	$\xi=d+\mu v_c$, $y=\mu y_\delta$ preserves the differential and
	gives the lower chart \eqref{eq:lowerchart} with
	\[
		r=\delta\mu^6,\qquad T=\mu^3Q'(d),\qquad U=\mu^2Q(d),\qquad
		S_f=\mu^4(S+\delta\mathfrak t/12).
	\]
	This change is regular and reduces to the identity on
	$(\mathfrak t,u,S)$ at $\delta=0$. Apply Theorem~\ref{thm:decoupling}
	in the lower chart, before pulling back: the independent propagator
	in the remote-root chart is shifted, not simply rescaled. A marked evaluation is regular where the first period is a unit. This gives precisely the stable scalar of the critical cubic source, with its inherited reference. In the subsequent Gaussian chart its coefficient in the physical loop unit $h$ is $F_g^\star$ by \eqref{eq:h0-star-amplitude}.
\end{proof}

\subsection{Why the ordered currents agree}
\label{sec:h0-native-bridge}
By \eqref{eq:nativedict} and \eqref{eq:lowerdict},
$J^2/M^6=(1+8r^2T)^2/432$ and
$q_*^2d=-16J^2/M^6+16\eps^2Q_s^2/M^6\to-1/27$.
Thus $(q_*^2d)^k$ tends to zero $q_*$-adically as $k$ increases,
but its image has critical order zero for every $k$.
Substitution is not continuous on the full native completion. At fixed order the matrix currents do admit critical continuation. We compare their stress tensor and ordered insertions with the corresponding native quantities on the Gaussian chart.

\paragraph{Two realizations of one hierarchy.}
On the source side, continue the centred cubic currents to the critical
chart \eqref{eq:h0-critical-chart} and add the direct pair kernel
$k(x,z)=1/(2(x-z)^2)$ to the two-point function. In the current
equations we use $\varepsilon=\lambda h$, $\lambda=-Q_s$ and $\tau=h^2$.
The resulting generating current $P_\eta$ and two-point function $D_\eta$ satisfy
\begin{equation}\label{eq:h0-common-ward}
	P_\eta^2+\varepsilon\partial_xP_\eta+\tau(D_\eta-k)_{\rm diag}
	=\mathcal M_\eta(x)+\sum_i\eta_i\mathcal D_iP_\eta(z_i)-\varepsilon\sum_i\frac{\eta_i}{(x-z_i)^3},
\end{equation}
with square-zero source labels $\eta_i$, the contact operators $\mathcal D_i=(x-z_i)^{-2}+(x-z_i)^{-1}\partial_{z_i}$, and a forcing $\mathcal M_\eta$ whose nonempty source coefficients are independent of $x$ (Lemma~\ref{lem:h0-critical-currents}, equation \eqref{eq:h0-dressed}).

On the native side, the rank-$5/2$ module has a free-field realization in which the Miura current $J(x)=p(x)+\varepsilon/x$ satisfies the exact stress identity $:J^2:+\varepsilon\partial_xJ=\sum_jT_jx^{j-2}$ of \eqref{eq:h0-exact-stress}. The ordered connected cumulants of $J$ in the original outgoing pairing obey \eqref{eq:h0-common-ward} with the same contact operators and a native constant in place of the source constant (Lemma~\ref{lem:h0-native-stress}). In the unsourced equation the forcing is $Ex^3+x^2/4+\langle T_2\rangle_0$. The stable coefficient of its constant term at order $h^{2g}$ is $H_{2g}$ (Section~\ref{sec:h0-calibration}).

\begin{proposition}[Ordered Ward bridge]\label{prop:h0-bridge}
	At each fixed index, the continued source currents and the ordered native currents of the original rank-$5/2$ pairing coincide, together with their direct-subtracted coincidences and stress accessories. In particular the transported source accessory \eqref{eq:h0-accessory-scale} is the native insertion of $T_2$.
\end{proposition}
\begin{proof}
	Use the common radial expansion and refinement grading of Appendix~\ref{app:h0-current-proof}. The planar curve, half-order Miura term and planar cylinder agree by Lemma~\ref{lem:h0-gaussian-completion}. At each subsequent row write \eqref{eq:h0-common-ward} as $2y_EQ=R+c$. The lower rows determine $R$, and the filling prescribes the same $L(Q)$ on both sides, where $L=[x^{-1}]$. Since $L(1/(2y_E))=1+O(E)$ is a unit,
	\[
		c=\frac{L(Q)-L(R/(2y_E))}{L(1/(2y_E))}.
	\]
	Thus the accessories and the currents agree by induction. The common radial expansion also gives equality after each regular, direct-subtracted coincidence, as justified in Lemma~\ref{lem:h0-gaussian-completion}.
\end{proof}

The comparison takes place at fixed index: nested compact periods become
ordered Laurent coefficients (Lemma~\ref{lem:h0-gaussian-projection}),
and Proposition~\ref{prop:h0-inserted-filtration} controls the
refinement order of each native mode word. A separate weight bound in
Lemma~\ref{lem:h0-native-support} makes the sum of such words finite
at a prescribed coincident Laurent coefficient. Neither estimate alone
would justify passing from mode words to the graded stress.

\subsection{Scalar flow, Gaussian anchor and stable calibration}
\label{sec:h0-calibration}
\begin{proof}[Proof of Theorem~\ref{thm:h0-stable-correspondence}]
	Lemma~\ref{lem:h0-rational-transport} identifies the critical scalar with
	the intrinsic one, while Lemmas~\ref{lem:h0-critical-currents} and
	\ref{lem:h0-gaussian-completion} identify its stress accessory with the
	original native accessory. We must still relate the correct scalar
	derivative and fix its full integration constant.

	\emph{From the matrix coupling to the quartic modulus.}
	Write $f_r=[\eps^{r-2}]\log Z_{\raw}$. At stable order
	the $H_1$ coupling identity \eqref{eq:cubic-exact-flow}
	at fixed centred individual fillings is $\partial_M f_r=-M u_r^{\rm src}/8$. Introduce
	$T_c=-M^2/2$, $F_r^{\rm src}=2^{-(r-2)}f_r$ and
	$\kappa_r^{\rm src}=2^{-r}u_r^{\rm src}$. Then
	\begin{equation}\label{eq:h0-source-coupling-flow}
		(\partial_{T_c}F_r^{\rm src})_{m,a}
		=\kappa_r^{\rm src}/2.
	\end{equation}
	The stable Gaussian terms depend only on the centred fillings, so
	their derivative here is zero.

	\emph{The limiting tangent.} We need the component along
	$\mathfrak t$ at fixed $a$, and must check that motion of the
	remote root leaves no extra derivative. In the full chart
	\eqref{eq:h0-critical-chart}, differentiate at fixed
	$m,a$ with the vector $a_c^{-2}\partial_{T_c}$. Its components obey
	\[
		\begin{aligned}
			\dot{\mathfrak t}
			                           & =\left(\frac5{8\delta^3}
			+\frac{\mathfrak t}{2\delta}+u\right)\dot\delta
			+2\delta\dot u,                                       \\
			\left(-\frac5{4\delta^2}-\frac{5\mathfrak t}{6}-u\delta\right)
			\dot\delta-2\delta^2\dot u & =-\delta,                \\
			a_\delta\dot\delta+a_{\mathfrak t}\dot{\mathfrak t}
			+a_u\dot u                 & =0.
		\end{aligned}
	\]
	Put $\dot\delta=\delta^3 w$ and divide the second equation by $-\delta$.
	At $\delta=0$ the three rows reduce to
	$\dot{\mathfrak t}-5w/8=0$, $5w/4=1$, and
	$a_{\mathfrak t}\dot{\mathfrak t}+a_u\dot u=0$.
	Since $a_u\ne0$, the solution is regular and the vector tends to
	$(\partial_{\mathfrak t})_a/2$, with $\dot\delta=O(\delta^3)$.
	Thus $\dot\delta\,\partial_\delta\mathscr F_g$ vanishes on specialization
	by Lemma~\ref{lem:h0-rational-transport}; the transverse derivative alone
	need not vanish. Equation~\eqref{eq:h0-source-coupling-flow}
	consequently yields $\kappa_{2g}=(\partial_{\mathfrak t}F_g^{H_0})_a$, where the left side is the actual transported constant in \eqref{eq:h0-accessory-scale}.

	\emph{Returning to the block variable.} The block equation
	differentiates in $E$ at fixed $A$, not in $\mathfrak t$ at fixed
	$a$. Homogeneity relates the two. Write $F=F_g^{H_0}$ in flat
	coordinates $(\mathfrak t,a)$ and put $p=2g-2$. Since the weights
	of $(\mathfrak t,a,F)$ are $(4,5,-5p)$,
	\[
		4\mathfrak t F_{\mathfrak t}+5aF_a=-5pF.
	\]
	At $\mathfrak t=-1/48$ this gives $F_{\mathfrak t}=60(pF+aF_a)$. The differential in \eqref{eq:h0-geometric-dictionary} gives $a=E^2A$ and $F_g^\star=E^{2p}F(-1/48,E^2A)$. The chain rule and the stress conversion \eqref{eq:h0-accessory-scale} therefore give
	\begin{equation}\label{eq:h0-scalar-accessory-flow}
		30E^3(\partial_E F_g^\star)_A
		=60E^{2p+2}(pF+aF_a)=E^{4g-2}\kappa_{2g}=H_{2g}.
	\end{equation}
	The native differential state gives $H_h=A+30h^2E^3\partial_E\log Z_{\rm nat}$. Thus $G_g^{\rm int}-F_g^\star$ is independent of $E$. On this same shrinking-cycle section $a=\eta+O(\eta^2)$ for $\eta=u-1/864$, the compact propagator is regular, $T_{\rm van}=-a$ and $p$ is even. Lemma~\ref{lem:gauss-anchor} gives $F=b_g(\zeta)a^{-p}+R(a)$ with $R\in\Q[\zeta][[a]]$. Substitution now fixes the entire constant,
	\begin{equation}\label{eq:h0-full-gaussian-anchor}
		F_g^\star=b_g(\zeta)A^{-p}+E^{2p}R(E^2A),\qquad
		[E^0]F_g^\star=b_g(\zeta)A^{-p}.
	\end{equation}
	The normalized native interaction has zero stable constant. This gives \eqref{eq:h0-stable-correspondence}.
\end{proof}

\paragraph{The genus-two normalization.}
At genus two \eqref{eq:b2} gives the sign and size of the subtraction:
\[
	G_2^{\rm int}=F_2^\star+\frac{7\zeta^2-28\zeta+24}{5760A^2}.
\]
At self-duality the added term is $1/(240A^2)$: it cancels the Gaussian
pole, leaving the normalized interaction with zero $E$-constant.
\subsection{The large-time Painlev\'e I partition function}
\label{sec:h0-painleve}
The gap statement needs only the geometric limit of
Lemma~\ref{lem:h0-rational-transport}, the modular calculation in
Lemma~\ref{lem:h0-pi-modular} and weak-gap uniqueness (\ref{input:weakgap}).
The ordered currents enter when we identify the block. Only the last,
self-dual comparison uses the smooth Fourier theorem in \ref{input:tau}.
With $\nu=-A$ and $\vblk=\nu/h$ as above, the large-time variable $s$
is related to the block parameter $e$ by
\begin{equation}\label{eq:h0-pi-units}
	s=(48\mathrm i E^2)^{-1},\qquad e=\sqrt h\,E,\qquad
	\beta_{\rm IILZ}=B,\qquad b=B^2+B^{-2},\qquad c=1-6(b-2).
\end{equation}
In particular $e^{-2}=48\mathrm i s/h$. Let $F_g^{(B)}(t,\nu)$ denote
the free energies of \cite[(4.40), (5.34)--(5.39)]{IILZ}. They use
$Y^2=4X^3+2tX+u$ and $s^4=24(-t)^5$, with the branch specified in
\eqref{eq:h0-pi-cubic}. Write $P_{\rm cl}=s^2/45+4\mathrm i\nu s/5$
and take the centred Barnes factor of \cite[(5.42)--(5.44)]{IILZ},
$C^{(B)}(\vblk)=\Gamma_B((B+B^{-1})/2+\vblk)^{-1}$.

At self-duality, Iorgov, Iwaki, Lisovyy and Zhuravlov proved the full
gap by topological recursion \cite[Thm.~4.9 and Cor.~5.3]{IILZ}.
At general refinement their uniqueness theorem requires only
$\nu^{2g-2}F_g^{(B)}-\kappa_g^{(B)}=O(q^{d_g})$, where
$d_g=\dim M_{14(g-1)}$; we prove that this remainder is $O(q^{2g-2})$.

\begin{corollary}[Strong $\beta$-deformed conifold gap for Painlev\'e I]\label{cor:pi-strong-gap}
	Let $F_g^{(B)}$ be the free energies defined by the \emph{weak} gap
	in \cite[Thm.~5.6]{IILZ}. Fix generic $t\ne0$. At either ordinary
	node, choose the local vanishing cycle $\gamma$ as the first cycle
	of the IILZ curve. Use its filling $\nu=\oint_\gamma Y\,\dd X/(2\pi i)$
	and nome $q=\exp(2\pi i\tau)$, with $\tau$ the elliptic modulus.
	For every $g\ge2$, with $p=2g-2$,
	\[
		\nu^p F_g^{(B)}=\kappa_g^{(B)}+O(q^p),\qquad
		\kappa_g^{(B)}=b_g(2-B^2-B^{-2}).
	\]
	In particular the overdetermined strong-gap system in the
	quasimodular class of \cite[\S5.2]{IILZ} has a solution.
\end{corollary}
\begin{proof}
	The intrinsic cubic amplitude has the full gap at both nodes by
	Theorem~\ref{thm:reconstruction}. Interpolation alone allows denominators
	in the fixed coupling, so it does not give existence in the smaller
	modular class. Polynomial descent from the quartic and the critical
	limit of Lemma~\ref{lem:h0-rational-transport} remove these denominators.
	Lemma~\ref{lem:h0-pi-modular} gives the descent, matches the anomaly and
	identifies the result with $F_g^{(B)}$ by weak-gap uniqueness. In the
	vanishing frame $\nu$ and $q$ both vanish simply at the node.
	Multiplying the regular remainder in $F_g^{(B)}-\kappa_g^{(B)}\nu^{-p}$
	by $\nu^p$ thus gives $O(q^p)$.
\end{proof}
For example, $d_2=1$: the weak gap fixes the double pole at genus two
but leaves open whether a simple pole is present. The corollary rules
out that pole and all subleading poles at higher genus, answering the gap question
in \cite[\S1.7]{IILZ}. The descent uses the genus-zero Weber
normalization (Lemma~\ref{lem:weber-all-indices}), not topological
recursion on the Painlev\'e elliptic curve.

\begin{theorem}[Refined partition function on the marked cusp]\label{thm:h0-iilz-refined}
	At fixed generic $\nu$ and $B$, choose the additive genus-one constant
	as allowed in \cite[(5.34)]{IILZ}. Then
	\begin{equation}\label{eq:h0-pi-partition}
		\log\!\left(C^{(B)}(\nu/h)\exp(P_{\rm cl}/h^2)
		\mathcal F(\sqrt h E\mid\nu/h)\right)
		=\sum_{g\ge0}h^{2g-2}F_g^{(B)}(t,\nu)+\frac{b-1}{10}\log h .
	\end{equation}
	The equality is coefficientwise in the genus and large-$s$ expansions,
	with the Stirling expansion of the prescribed Barnes factor.
	This is the graded form of \cite[Conj.~5.8]{IILZ}. With $h$ explicit,
	the block expression at $(s/h,\nu/h)$ differs from the genus exponential
	of their (5.39) by the factor $h^{(b-1)/10}$. It is independent of $s$
	and $\nu$, but cannot be absorbed in a $B$-only choice of constant for
	variable $h$. There is no extra factor in the unscaled normalization.
\end{theorem}
\begin{proof}
	At $g\ge2$, Theorem~\ref{thm:h0-stable-correspondence} gives the
	interaction $F_g^\star-b_g(\zeta)A^{2-2g}$. The Laplace representation
	of $\log C^{(B)}$ in \cite[(5.45)]{IILZ} has the signed term
	$-e^{-vw}K_B(w)\,\dd w/w^3$, with its regularizing subtractions at
	$w=0$; its centred kernel is $K_B(w)/w^2$, with $K_B$ from
	\eqref{eq:kernel}. The coefficient at $\vblk^{2-2g}$ is
	$-(2g-3)![w^{2g}]K_B(w)=b_g(\zeta)$, so the Barnes term restores the
	whole stable amplitude. Lemma~\ref{lem:h0-pi-modular} identifies it
	with $F_g^{(B)}$ by the modular anomaly and its weak gap.

	For $g=0,1$ the native scalar flow fixes the $E$-derivatives, and the
	periods of the marked cusp fix their integration functions
	(Lemma~\ref{lem:h0-pi-low}). The planar $\nu^2\log h$ terms cancel.
	At genus one, the block power contributes $(7b-12)\log h/120$ and
	the Barnes logarithm contributes $b\log h/24$. Their sum gives
	\eqref{eq:h0-pi-partition} after the choice of genus-one constant.
\end{proof}

At self-duality, $B=1$ and $c=1$. The series $\mathcal Z(s\mid \vblk)$ of
\cite[(2.23)--(2.25)]{IILZ} is the regular part of a Fourier coefficient
of the Painlev\'e~I tau function at fixed momentum $\vblk$. Poghosyan and
Poghossian checked its first two inverse-time coefficients using the block
together with their tree prefactor \cite[\S5, after (5.6)]{PP52}.
Passing from the all-genus expansion of Theorem~\ref{thm:h0-iilz-refined}
to this full fixed-momentum series is not a substitution $h=1$. Instead we
show that the block obeys the same two Fourier equations as $\mathcal Z$:
one fixes the momentum dependence, the other the value at zero momentum.

\begin{corollary}[The self-dual block and Painlev\'e I]\label{cor:h0-iilz-pi}
	If $e^{-2}=48\mathrm i s$, then
	\begin{equation}\label{eq:h0-pi-self-dual}
		e^{-\vblk^2-1/30}\mathcal F(e\mid \vblk)\big|_{c=1}
		=\mathcal Z(s\mid \vblk)\qquad\text{in }\C[\vblk][[s^{-1}]] .
	\end{equation}
	Here the prefactor is a power of the block variable $e$. This is
	\cite[Conj.~3.8]{IILZ}.
\end{corollary}
\begin{proof}
	Iwaki's theorem gives a formal tau function by summing the elliptic
	topological-recursion partition function over integer shifts of the
	filling \cite[Thm.~4.3]{IwakiPI}. Lemma~\ref{lem:h0-pi-fourier}
	transports its even and odd bilinear Fourier equations to the marked cusp.
	By Theorem~\ref{thm:h0-iilz-refined} the regular block satisfies these
	equations, as does $\mathcal Z$ by the Painlev\'e~I tau equation.

	Suppose the logarithms first differ by $P(\vblk)s^{-k}$. In the odd equation
	only the pair $(\vblk,\vblk+1)$ contributes to the difference at order
	$s^{-k-1}$. Its coefficient is a nonzero multiple of $P(\vblk+1)-P(\vblk)$
	by \eqref{eq:h0-pi-simple-root}. Hence the polynomial $P$ is constant.
	At $\vblk=0$ the Barnes zeros in the even equation leave a single term.
	Both tau series there give a Painlev\'e~I solution beginning with
	$-\sqrt{-t/6}$. The difference $Q$ of two such solutions obeys
	$Q''=6(q+\widetilde q)Q$. For nonzero Puiseux $Q$, differentiation twice
	lowers its leading exponent in $-t$ by at least two, while the right
	side raises it by $1/2$. Thus $Q=0$. The two log tau series can differ
	only by an affine function of $t$, which their common leading factor
	and unit regular coefficient fix to zero. This gives $P(0)=0$ and
	proves \eqref{eq:h0-pi-self-dual}.
\end{proof}
\section{Summary and outlook}\label{sec:outlook}
In this paper we have constructed a unified, all-genus framework linking
the six-dimensional $(1,0)$ minimal $\mathfrak{su}(3)$ parent geometry,
the four-dimensional refined $\Omega$-background BPS partition functions
of the rank-one Argyres--Douglas chain $H_2\to H_1\to H_0$, and their
two-dimensional irregular Virasoro conformal blocks and $\beta$-ensemble
matrix models.

\paragraph{Summary of results.}
Our analysis proceeded across three interconnected levels:
\begin{itemize}[itemsep=2pt]
	\item \emph{Six-dimensional embedding and four-dimensional geometry
		      (Sections~\ref{sec:parents}--\ref{sec:sw-geometry}).} Starting
	      from the Landau--Ginzburg mirror of the elliptic $(-3)$
	      threefold, we realized the complete four-parameter $H_2$
	      deformation on the exceptional divisor of a weighted
	      $(1,2,2,3)$ blow-up at the interior Argyres--Douglas point,
	      determined the exact large-radius-to-AD period connection
	      $C_0$, and identified which parent charges become light versus
	      heavy (showing how the $(\Z/3\Z)^2$ parent screening torsion
	      decouples from the local $D_4$ electromagnetic sector). Inside
	      the $H_2$ base we traced the $A_3$ ($H_1$) and $A_2$ ($H_0$)
	      strata, proved that every simple conifold node carries a
	      primitive vanishing $S^3$, and derived the full conifold gap
	      from the one-loop hypermultiplet Schwinger integral.
	\item \emph{Intrinsic refined BCOV amplitudes and decoupling
		      (Sections~\ref{sec:reconstruction}--\ref{sec:degeneration}).}
	      Packaging the refined amplitudes $F^{(n,h)}$ by total order
	      $g=n+h$ into polynomials $F_g(\zeta)$, we proved that the
	      refined holomorphic anomaly equations, full conifold gaps, and
	      decay at Coulomb infinity determine a unique intrinsic
	      polynomial $F_g(u,S)$ for each theory, together with an
	      explicit universal order-two formula. Tracking the escaping
	      conifold node in a second rescaled chart then proved the exact
	      all-genus decoupling chain $H_2\to H_1\to H_0$ purely within
	      four-dimensional geometry.
	\item \emph{All-order 4d/2d correspondence and Painlev\'e~I
		      (Sections~\ref{sec:special-geometry}--\ref{sec:h0-correspondence}).}
	      Crossing to the two-dimensional CFT side via the cubic and
	      Gaussian--Penner $\beta$-ensembles, we derived their refined
	      special geometry and polarization anomaly directly from loop
	      equations and proved all-order identities matching the
	      intrinsic free energies $F_g|_{S_A}$ to the irregular Virasoro
	      conformal blocks of ranks $2$, $3/2$, and $5/2$. At $H_1$ and
	      $H_0$ the restored matrix free energies agree with $F_g^{H_1}$
	      and $F_g^{H_0}$ without residual shift (and the self-dual $H_0$
	      block matches the large-time Painlev\'e~I Fourier series),
	      whereas at $H_2$ the Laguerre--Gaussian measure divides $Z_{\rm GP}$
	      by $Z_{\rm hyp}^{\rm punct}$ ($G(1-2n/\eps)$ at $B=1$), adding
	      $\Sigma_g(n)$ in source units ($2^{1-g}\Sigma_g(n)$ in geometric
	      units) relative to $F_g^{H_2,\prop}|_{S_A}$.
\end{itemize}

\paragraph{Open questions and future directions.}
The puncture factor $Z_{\rm hyp}^{\rm punct}$ separates what the marked
four-dimensional matrix source retains from what survives in an absolute
six-dimensional limit, pointing to five directions for future work:
\begin{enumerate}[label=(\roman*),itemsep=2pt]
	\item \emph{The six-dimensional partition function.} Writing
	      $Z_{\rm wells}=Z_{\rm hyp}(T)Z_{\rm hyp}(J-T)Z_{\rm hyp}(T-2n)$
	      and $Z_{\rm hyp}^{\rm punct}=Z_{\rm hyp}(-2n+(\eps_1+\eps_2)/2)$
	      (which reduces to $G(1-2n/\eps)$ at $B=1$), our four-dimensional
	      results give at every stable even order $g\ge2$ (suppressing
	      $g\le1$ prefactors)
	      \[
		      \widehat Z_{\rm GP}=\widehat\calF_2,\qquad
		      Z_{\rm GP}\sim\frac{Z_{\rm wells}}{Z_{\rm hyp}^{\rm punct}}\,\widehat\calF_2
		      \sim\frac{Z_{H_2}^{\rm BCOV}}{Z_{\rm hyp}^{\rm punct}},
	      \]
	      so $Z_{\rm GP}$ \emph{divides} by $Z_{\rm hyp}^{\rm punct}$ while
	      $Z_{H_2}^{\rm BCOV}\sim Z_{\rm GP}\cdot Z_{\rm hyp}^{\rm punct}$
	      \emph{multiplies} $Z_{\rm GP}$ by it. A separate six-dimensional
	      B-model calculation on the mirror of the noncompact elliptic
	      $(-3)$ threefold (lifted in the BCOV polynomial ring, calibrated
	      to the large-radius elliptic genus and transported to the marked
	      $H_2$ polarization) reproduces the genus-one Coulomb derivatives
	      and matches $Z_{H_2}^{\rm BCOV}$ at refined genus two
	      (all $\zeta^{0,1,2}$): $Z_{\rm loc}^{6d}\sim Z_{H_2}^{\rm BCOV}\sim Z_{\rm GP}\cdot Z_{\rm hyp}^{\rm punct}$,
	      or in geometric units ($\hbar_2=\sqrt2\eps$),
	      $F_{2,\rm loc}^{6d}=F_2^{H_2,\prop}|_{S_A}$ and
	      $F_{2,\rm loc}^{6d}-F_2^{\rm GP}=-(3+4\zeta-\zeta^2)/(5760\,n^2)$.
	      Deriving this limit directly from the continued refined
	      $\mathfrak{su}(3)$ string sum including $Z_0$ \cite{HKLV,DGHKKL}
	      (without assuming the BCOV ring) and fixing the $u$-independent
	      genus-one constants remain open.
	\item \emph{Physical interpretation of the puncture factor.} If
	      $Z_{\rm GP}$ is taken as the physical $H_2$ partition function,
	      then $Z_{\rm loc}^{6d}\sim Z_{\rm GP}\cdot Z_{\rm hyp}^{\rm punct}$
	      retains an extra $u$-independent factor ($G(1-2n/\eps)$ at $B=1$,
	      giving $-1/(1920n^2)$ at $g=2$), suggesting a decoupled free
	      hypermultiplet ($T_{H_2}\times H_{\rm free}$ at $n=0$); however,
	      no such state is yet identified in the parent spectrum, and away
	      from $B=1$ it carries the shift $(\eps_1+\eps_2)/2$ (whose even
	      part has the half-vector form of Remark~\ref{rem:sigma-vector}
	      without requiring a physical vector multiplet). Conversely, if
	      $Z_{H_2}^{\rm BCOV}$ is taken as $Z_{H_2}$, then $Z_{\rm loc}^{6d}$
	      matches it directly with no extra state, and $1/Z_{\rm hyp}^{\rm punct}$
	      is a Laguerre measure artifact breaking $S_3$ Weyl symmetry and
	      selecting a surface-carrying flavour charge in our marked frame.
	      The $H_2$ limit of 4d $SU(2)$ with $N_f=3$ offers an independent
	      test.
	\item \emph{Native confluence of irregular states.} On the upper
	      arrow $H_2\to H_1$ the matrix source must be re-expanded about
	      its two moving saddles (even a single Gaussian eigenvalue
	      rules out direct substitution into the weak rank-$2$ series
	      \eqref{eq:h2-weak-upper-test}), while on the lower arrow
	      $H_1\to H_0$ the criticality condition $q_*^2d\to-1/27$ rules
	      out continuous substitution on the full native completion
	      (Section~\ref{sec:h0-native-bridge}). Establishing direct
	      confluence of the normalized Virasoro states remains open in
	      both limits.
	\item \emph{Alternative CFT presentations.} The $H_1$ theory also
	      admits a rank-$3$ vacuum presentation \cite{NishinakaUetoko}
	      whose leading coefficients match the rank-$3/2$ pairing
	      \cite[\S5.2]{HNNT}. The common cubic source of
	      Theorem~\ref{thm:ward} points to an all-order identity between
	      these two chiral realizations once the leading prefactor is
	      fixed independently.
	\item \emph{Resurgence and Stokes data.}
	      Corollary~\ref{cor:h0-iilz-pi} identifies the formal
	      large-time series at fixed momentum. Passing from formal
	      asymptotic series to sectorial analytic partition functions
	      will require Borel resummation and control of the associated
	      non-perturbative Stokes data.
\end{enumerate}

\section*{Acknowledgements}
The authors would like to thank the ``AI for Math Alliance: Yau Laboratory
Alliance for Mathematics and Artificial Intelligence'' for its support.

\paragraph{Declaration of AI usage.} The authors used generative AI tools
extensively in developing proofs, writing
and checking computations, and drafting and revising the manuscript.
The authors chose the problem and strategy, directed the work and
take responsibility for the paper.

Selected arguments were formalized in Lean. These include the
coefficient identity for the normalized cubic interaction
(Theorem~\ref{thm:ward}), the normalized rank-$5/2$ state in the
induced module (Proposition~\ref{prop:h0-state}), and the formal
loop equations and small-circle normalizations for both saddle
expansions. The formal checks of period exchange, operator order and
Fourier projection are conditional on their respective geometric,
algebraic and analytic hypotheses. In particular, the passage from
the saddle expansions to global periods in Appendix~\ref{app:special-geometry}
has not been verified in full in Lean. Separate computations checked
finite series coefficients and evaluated examples of the two orders
of cylinder integration numerically. The Lean code is available upon request.

\appendix
\section{Local computations in the elliptic mirror}\label{app:sixd}
\subsection{The marked cycles and the path from large radius}\label{app:parent-cycle-matrix}
This subsection proves \eqref{eq:parent-adapted-eight}. The connection
is a product of three integer matrices,
\begin{equation}\label{eq:C0-factorization}
	C_0=B\,C_{\rm loc}\,G,\qquad
	\det B=-1,\quad \det C_{\rm loc}=3,\quad \det G=1,
\end{equation}
and each factor answers one question.
\begin{center}\small
	\renewcommand{\arraystretch}{1.15}
	\begin{tabular}{c|p{7.2cm}|l}
		factor        & what it records                                                                                                            & derived in                                                     \\ \hline
		$B$           & charges of the eight target cycles in the compact basis $(C,\ell_1,\ell_2,\ell_3,S_1,S_2,S_3,d)$, including the tube signs & App.~\ref{app:parent-factors}, \ref{app:parent-cylinder-proof} \\
		$C_{\rm loc}$ & compact charge periods in large-radius Frobenius sections                                                                  & App.~\ref{app:parent-seed-proof}                               \\
		$G$           & logarithm lift of the seed along the connector $\sigma$                                                                    & App.~\ref{app:parent-log-lift}
	\end{tabular}
\end{center}
Thus the sign of a tube enters only $B$, through the light block $U$ of
Appendix~\ref{app:parent-factors}, and the branch of a logarithm enters
only $G$. The comparison of cycles is made on the upper bypass, the
comparison of functions at large radius; both paths start at the
Fermat point $o$, and Lemma~\ref{lem:parent-clearance} shows that
neither meets the discriminant. Appendix~\ref{app:parent-assembly}
multiplies the factors.

Several steps end in a finite certificate: the dominance bounds and the
gcd in Lemma~\ref{lem:parent-clearance}, and the convergence weights in
Appendix~\ref{app:parent-log-lift}. Each is exact rational arithmetic
on data printed here, and the text states how to check it.

\subsubsection{The two paths and their clearance}\label{app:parent-clearance}
The connection~\eqref{eq:parent-adapted-eight} transports the periods
back along $\sigma$ to the Fermat point and then along $g$ to the
reference fibre, so both paths must avoid the discriminant. We first
specify them, then prove this in Lemma~\ref{lem:parent-clearance}.

\paragraph{The connector $\sigma$.} Write $B_i=\varsigma_i$, $o=(0,0,0,0)$, $\omega=e^{2\pi i/3}$.
Along the large-$a$ part of the connector use $\alpha=a/3$,
$m=m_{\rm aux}=\alpha(1-8/\alpha^3)^{1/4}$ on the positive branch,
$k=(-3\alpha^2-m^2)/(4(1+\alpha^3))$, $\Delta=B_1-B_2$ and $\Sigma=B_1+B_2$.
Here is an explicit connector $\sigma$. Go from $o$ on the positive
$a$ axis to $a_0=10^{60}$; at this $a$ follow
$B=(\omega^2r,r,r)$ to $r=10^4$. Reduce $|B_1|$ to $100$ and rotate
it to argument zero, keeping $B_2=B_3=10^4$. Join by a real segment
to $(D,\Delta,E')=(20\alpha,-50,-100/\alpha)$ at that $a$.
Descend on this locus to $\alpha=10^6$, then keep $\alpha,D$ fixed
and multiply $\Delta,E'$ by $e^{-\pi i u}$, $0\le u\le1$. These data
uniquely specify $B$: invert by
$2\Sigma=E'-(D-2m\Delta)k$, $2B_{1,2}=\Sigma\pm\Delta$,
$4B_3=D-2m\Delta-2\alpha\Sigma$. At the seed
$(\alpha,D,\Delta,E')=(10^6,2\cdot10^7,50,10^{-4})$.

\paragraph{The geometric path $g$.} Let $D(r)$ be the point of the weighted chart of Section~\ref{sec:minus-three}
at $\rho=r$ and $(u_2,m_2,n,\kappa)=(-4,1/50,3/100,1/25)$.
The reference fibre lies over $D(1/10)$. The geometric path $g$ goes from
$o$ along the $B_1$ axis to $-3+10^{-3}$, around $-3$ on the upper
semicircle to $-3-10^{-3}$, then by straight segments through
$(0,-3-10^{-3},-3/1000,0)$ to $D(1/10)$.

\begin{lemma}[Clearance]\label{lem:parent-clearance}
	Neither $\sigma$ nor $g$ meets the discriminant of the mirror family.
	The continuation along $D(r)$ is smooth for $0<r\le1/10$.
\end{lemma}
The proof treats the pieces of the two paths separately. Each piece
ends in a finite certificate:
\begin{center}\small
	\renewcommand{\arraystretch}{1.2}
	\begin{tabular}{>{\raggedright\arraybackslash}p{4.4cm}|>{\raggedright\arraybackslash}p{3.6cm}|>{\raggedright\arraybackslash}p{4.4cm}}
		piece of path                                       & method                          & certificate                                        \\ \hline
		initial ray of $\sigma$                             & explicit critical points        & sign of an imaginary part for $a>6$                \\
		radii, phase and positive interpolation of $\sigma$ & dominance of the $a^9$ term     & first box: tail below $2\cdot10^{-17}$ of the lead \\
		descent and rotation of $\sigma$                    & dominance of the $a^9$ term     & second box: tail below $53/1000$ of the lead       \\
		$B_1$ axis of $g$                                   & closed form at $a=0$            & the real zero $B_1=-3$ is bypassed                 \\
		bridge, last segment and radial extension           & gradient bounds in a convex box & $|C_a(x)|>1$ at every critical point
	\end{tabular}
\end{center}

\begin{proof}
	Both $g$ and the connector $\sigma$ avoid $a^3=-27$, so the boundary
	strata on the projective cover are smooth cubics with smooth Hesse
	intersection. In the affine chart $F=C_a(x)+v^2+v+v\sum B_ix_i=0$, where $v\ne0$ and $C_a=\sum x_i^3+ax_1x_2x_3$, Euler's
	identity gives the singular-fibre condition $v=1$, $C_a(x)=1$,
	$B=-\nabla C_a(x)$. In the algebra of dimension eight defined by
	$3x_i^2+ax_jx_k+B_i=0$, put
	$D_c=3^9(27+a^3)^3\det(m_{C_a-1})$, with $m$ denoting
	multiplication. The gradient quadrics are a complete intersection
	with no point at infinity, so the norm vanishes precisely on the
	critical incidence above.

	To see why finitely many coefficients suffice, write $H=27+a^3$.
	Homogenize the gradient equations as
	$Q_i=3x_i^2+ax_jx_k+B_i z^2$ and put $L=3z+\sum B_i x_i$.
	At $z=1$, Euler's identity in the quotient gives $L=-3(C_a-1)$.
	With the resultant normalized to be $+1$ on the ordered coordinate
	powers, the Poisson product formula gives
	\[
		\Res(Q_1,Q_2,Q_3,L)
		=\Res(Q_1|_{z=0},Q_2|_{z=0},Q_3|_{z=0})\,(-3)^8\det(m_{C_a-1})
		=9D_c .
	\]
	Indeed, at $z=0,\ x_3=1$ the first two quadrics have, for generic $a$,
	the origin and three points with $x_1x_2=a^2/9$. The third takes the
	values $3$ and $3+a^3/9$, respectively. The binary leading resultant
	at $x_3=0$ is $3^4$ and enters squared, giving
	$3^8\cdot3(3+a^3/9)^3=27H^3$ identically in $a$.
	Thus $D_c$ extends polynomially. The resultant has coefficient
	multidegrees $(4,4,4,8)$: its degree in $a$ is at most 12 and its
	total degree in $(a,B_1,B_2,B_3)$ at most 20.

	There is a sharper bound in $B$. Scaling $B$ by $\lambda^2$
	scales each critical point by $\lambda$, so each of the eight norm
	factors becomes $\lambda^3 C_a(x)-1$. Hence $\deg_B D_c\le12$.
	The norm is invariant under permutations and under the cube-root
	phases of product one. The latter force the three mass exponents in
	a monomial to agree modulo three. Within each residue class, factoring
	out the corresponding power of $p=B_1B_2B_3$ leaves a symmetric polynomial in the cubes,
	whose elementary symmetric functions are $s_1=\sum B_i^3$,
	$s_2=\sum_{i<j}B_i^3B_j^3$ and $p^3$. Thus only
	$a^j s_1^k s_2^l p^m$ with $j\le12$ and $k+2l+m\le4$ can occur.
	These are bounds before interpolation.

	For an explicit coefficient calculation, set $q=-a/3$, $b_i=-B_i/3$.
	In the affine quotient, for distinct $i,j,k$,
	\[
		x_i^2=q x_jx_k+b_i,\qquad
		(1-q^3)x_i^2x_j=b_i x_j+q b_j x_k+q^2 b_k x_i .
	\]
	The second rule is three applications of the first. These rules also
	reduce $x_i^2x_jx_k$ (multiply the second by $x_k$), so the eight
	squarefree monomials span a space closed under multiplication by each
	$x_i$. Since the quotient has length eight and $1-q^3=H/27\ne0$,
	they are a basis. Reducing the products of these monomials with
	$\sum b_i x_i-1$ gives the columns of $m_{C_a-1}$. Expanding its
	scaled determinant gives 60 nonzero invariant monomials; the highest
	power of $a$ is nine, with coefficient
	$p^3+27s_2+729s_1+27^3=\prod_i(B_i^3+27)$.

	On the initial ray of $\sigma$ the coordinate rotation reducing the
	three $B_i$ to the same real $r$ changes $a$ to $a'=\omega a$.
	Subtracting two gradient equations yields
	$(x_i-x_j)[3(x_i+x_j)-a'x_k]=0$. Substitution of the all-equal
	or two-equal cases in $C_{a'}=1$ gives
	$r^3=-(a'+3)$ or $r^3(a'+3)^2+27(a'^2-3a'+9)=0$.
	The former has nonreal right side, the latter has imaginary part
	proportional to $r^3(-a^2+6a)-27(a^2+3a)<0$ for $a>6$.
	At $B=0$ smoothness is immediate.
	For the remaining pieces use the two boxes below:
	\[
		\begin{array}{c|c|c|r}
			a\ge A     & L\le |B|\ \text{componentwise} & |B|\le U            &
			\prod_i(L_i^3-27)                                                               \\ \hline
			10^{60}    & (4,4,4)                        & (10001,10001,10001) & 50653       \\
			3\cdot10^6 & (4,44,24)                      & (6,56,26)           & 43471711773
		\end{array}
	\]
	The first bounds the change of radii, phase and positive interpolation;
	the second bounds descent and rotation. For the latter, substituting
	the specified $D,\Delta,E'$ gives $|B_1-5|<10^{-3}$,
	$|B_3+\alpha E'/4|<10^{-3}$ and $|\Delta|=50$.
	To check dominance expand $D_c=\sum d_{jklm}a^j s_1^k s_2^l p^m$.
	The absolute tail bound after division by $a^9$ is
	\[
		\sum_{j<9}|d_{jklm}|A^{j-9}
		\big(\textstyle\sum U_i^3\big)^k
		\big(\textstyle\sum_{i<h}(U_iU_h)^3\big)^l
		(U_1U_2U_3)^m .
	\]
	Here the sum includes all $k,l,m$. Substitution gives less than the
	last column in both cases: less than $2\cdot10^{-17}$ of it in the
	first and less than $53/1000$ of it in the second.
	The initial-ray sign and the first box bound persist on increasing $a_0$; together they identify the
	finite access with the transverse collar used in the boundary proof.

	On the $B_1$ axis of $g$ at $a=0$ the norm is $(1+B_1^3/27)^4$.
	For the rest of $g$ and the radial extension, put $R=1/10$ and
	$S(r)=(0,-3-r^3,0,0)$. For $0<r\le R$ consider the convex box
	\[
		|a|\le .05r,\quad |B_2|,|B_3|\le .35r^2,\quad
		B_1=-3+r^3U/4,\qquad -4.01\le U\le-3.99 .
	\]
	It contains $S(r)$ and $D(r)$ by \eqref{eq:UM-dict}--\eqref{eq:weighted-chart}:
	$|M_X|=|M_r|=\sqrt{.0124}<.112$ and
	$|B_2|/r^2\le(.112+3R\cdot4.01)/4$. At $R$ it also contains the
	bridge vertex. The Hesse cubic stays smooth. At any solution of the
	gradient equations put $M=\max_i|x_i|$ and $t=\max(|x_2|,|x_3|)/r$.
	Then $(3-|a|)M^2\le3+4.01r^3/4$, so $M<1.01$, and
	$3t^2\le .35+.0505t$, so $t<.4$. The first equation now gives
	\[
		|x_1|^2\ge1+(3.99/12-.05\cdot .4^2/3)r^3>1+.32r^3 .
	\]
	Hence $|C_a(x)|\ge1+(.48-2\cdot .4^3-.05\cdot1.01\cdot .4^2)r^3>1$,
	excluding the singular incidence.

	By convexity the two segments after the upper bypass can be replaced
	by the direct segment from $S(R)$ to $D(R)$. The rectangle
	$(s,t)\mapsto(1-t)S(s)+tD(s)$, $r\le s\le R$, $0\le t\le1$,
	then identifies transport down the ray with transport down the
	$B_1$ axis to $S(r)$ followed by the straight segment to $D(r)$.
	This keeps the bypass fixed and never passes through $r=0$.
\end{proof}

\subsubsection{The two changes of basis}\label{app:parent-factors}
\paragraph{Change from geometric cycles.}
Let $\Pi_{\rm cyl}$ be the column of raw periods of the eight capped
cylinders, in lexicographic order $000,001,\ldots,111$.
Unlike the Frobenius sections $f$ in \eqref{eq:parent-adapted-eight},
these are labelled by geometric cycles from the outset.
On the marked geometric continuation the full change of basis is
\[
	{\boldsymbol P}=\frac{K\Pi_{\rm cyl}}{(2\pi i)^3},\qquad
	K=\left(\begin{array}{rrrrrrrr}
			1  & 0  & 0  & 0  & 1  & 0  & 0  & 0  \\
			1  & 1  & 1  & 1  & 1  & 1  & 1  & 1  \\
			1  & 0  & 1  & 1  & 1  & 0  & 1  & 1  \\
			1  & 1  & 0  & 1  & 1  & 1  & 0  & 1  \\ \hline
			1  & 1  & 1  & -1 & 0  & -1 & -2 & -2 \\
			1  & 1  & 1  & -1 & 0  & -2 & -1 & -2 \\ \hline
			-1 & -1 & -1 & 0  & -1 & 0  & 0  & 1  \\
			-2 & -1 & -1 & 1  & -1 & 1  & 1  & 2
		\end{array}\right),\qquad \det K=1.
\]
For the construction, let $\Phi$ take cylinder charge columns to the
compact charge basis $(C,\ell_1,\ell_2,\ell_3,S_1,S_2,S_3,d)$, and let
$Q$ have as rows the electric, magnetic, two flavour, two heavy, fibre
and point charges before the local change of marking.
The cylinder coefficients of those periods are $Q\Phi^{-t}$.
On the branch $\arg(\varsigma_1+3)=+\pi$, comparison with the four
oriented local tube periods changes just the light rows by
\[
	U=\begin{pmatrix}0&1&0&0\\-1&-1&1&1\\0&0&0&1\\0&0&1&0\end{pmatrix},
	\qquad K=\operatorname{diag}(U,I_4)\,Q\Phi^{-t}.
\]
In particular the first four rows of $K$ occur as two identical
four-column blocks, each unimodular; their span is a primitive
rank-four sublattice in this geometric basis. We derive both factors
below; in particular the light block is not inferred from primitivity.

\paragraph{Change to Frobenius sections.}
Set $\tau=2\pi i$ in this calculation ($\tau$ here is not an elliptic modulus).
There are two changes to make at large radius: expand in the compact
charge functions $z$, normalized as $a$ times the raw periods divided
by $\tau^3$, and account for the logarithms at the seed.
Writing $z^\sigma=a C_{\rm loc}h$, $h=Gf$, the left half of the table
gives the rows of $C_{\rm loc}$;
the right half gives the charges of the target tubes and their
complement, that is, the rows of $B=\operatorname{diag}(U,I_4)Q$.
\[
	\begin{array}{c@{\quad}l|c@{\quad}l}
		\text{charge} & \multicolumn{1}{c|}{z^\sigma/a} & \text{target}     & \text{compact charge}           \\ \hline
		C             & h_2+h_5                         & e                 & C+2\ell_1-S_1+d                 \\
		\ell_1        & -h_1+h_3                        & m_0               & -2C-2\ell_1-\ell_2-\ell_3+S_1-d \\
		\ell_2        & 3h_2+h_3                        & f_1               & -2\ell_2+\ell_3+S_2-S_3         \\
		\ell_3        & h_3+h_4                         & f_2               & \ell_2-2\ell_3-S_2+S_3          \\
		S_1           & h_3+h_7                         & M_{1}^{\rm heavy} & -2\ell_1+2\ell_2+S_1-S_2-d      \\
		S_2           & h_1+6h_2+2h_3+h_6               & M_{2}^{\rm heavy} & -2\ell_1+2\ell_3+S_1-S_3-d      \\
		S_3           & h_1+2h_3+2h_4+h_8               & F                 & 3C+\ell_1+\ell_2+\ell_3         \\
		d             & h_1                             & d                 & d
	\end{array}
\]
\subsubsection{From capped cylinders to oriented vanishing tubes}\label{app:parent-cylinder-proof}
\paragraph{Periods of the cylinders.}
On the coarse chart set $C_a(x)=\sum x_i^3+ax_1x_2x_3$,
$F=C_a(x)+v^2+v+v\sum B_ix_i$, $v\ne0$, and take the left residue
$\Omega=\operatorname{Res}(\dd^3x\wedge\dd v/(vF))$.
At $o$ the surface over $-1<v<0$ is $\sum x_i^3=-v(v+1)$.
Apply $\prod(1-T_i)$ to its positive real simplex and then
$\prod T_i^{I_i}$, where $T_i$ multiplies $x_i$ by $\omega$.
These are the eight integral Pham cycles $\delta_I$ (the tensor
product of the two differences of adjacent cube roots in each factor).
Take the cylinder over a positive loop about $v=0$ and subtract the
thimble to $-1$ with boundary $(M-1)\delta_I$, where $M=\prod T_i$.
Indeed over the loop and the interval to the retained critical value
the cellular boundary on the middle chains is $(u,v')\mapsto
	(M-1)u+v'$. Its integral kernel is the graph of $1-M$; the capped
cylinders are a basis, not just eight independent period values.

Write $N=\sum n_i$, $n!=\prod n_i!$, $s_i=(p+n_i+1)/3$. Their
Taylor coefficients in the coarse form are
\begin{equation}\label{eq:cylinder-germ}
	[a^p B^n]\Pi_I=
	\frac{\tau(-1)^p e^{\pi iN/3}}{27p!\,n!\,\Gamma(1-N/3)^2}
	\prod_{i=1}^3\Gamma(s_i)(1-\omega^{3s_i})\omega^{3s_i I_i}.
\end{equation}
For the derivation put $c=-v(v+1)$. The simplex integral with
the monomial insertion contributes
$c^{p+N/3}\prod\Gamma(s_i)/(27\Gamma(1+p+N/3))$ times the three
phase differences. Differentiating $p+N$ times in $c$ leaves
$c^{-2N/3}/\Gamma(1-2N/3)$. For $3\nmid N$ the loaded contour
in $-v$ is the difference of the loops at 0 and 1, since the
two multipliers are both $\omega^N$. Its beta integral is
$(\omega^N-1)\mathrm B(N/3,1-2N/3)$, by continuation from the
convergent beta integral on the compact contour. Gamma reflection
gives \eqref{eq:cylinder-germ}; one must not use an improper
integral at $v=-1$. For $N=3j$ the cap vanishes in this component:
for $j>0$ the remaining form is proportional to
$v^{j-1}(v+1)^{-2j}\dd v$ and the zero-loop integral is zero;
for $j=0$ it is $\tau$. The value, four first and three mixed
$B_iB_j$ derivatives at $o$ therefore have, up to nonzero factors,
the eight characters $\prod_i\omega^{k_i I_i}$, $k_i\in\{1,2\}$.
Their matrix is a tensor cube of an invertible two-by-two matrix.

\paragraph{The period equations and a compact Frobenius basis.}
The cylinder germs give eight independent periods. To identify them as
functions it is useful to have a basis near large radius for the same
differential system.

Write $\partial_i=\partial_{B_i}$, $\theta_i=B_i\partial_i$,
$E=\sum\theta_i$, $H=27+a^3$. The raw period equations are
\begin{equation}\label{eq:raw-parent-system}
	\begin{aligned}
		Q_i & =3\partial_i^2+a\partial_j\partial_k+B_iE^2/9,            \\
		P_i & =H\partial_a\partial_i+a^2(1+\theta_j+\theta_k)\partial_i
		+9B_i\partial_j\partial_k+aB_jB_k E^2/9,                        \\
		R   & =H\partial_a^2+a^2(3+E)\partial_a+
		a(1+E+\textstyle\sum_{i<j}\theta_i\theta_j)+B_1B_2B_3 E^2/9,    \\
		T   & =9\partial_1\partial_2\partial_3-E^2\partial_a ,
	\end{aligned}
\end{equation}
where $i,j,k$ are distinct in the first two lines. For example put
$x=t y,\ v=t^3$: the cover form is proportional to
$\operatorname{Res}(\dd^3y\,\dd t/(tW))$,
$W=C_a(y)+\lambda t^3+tB\cdot y+c$. Rescaling gives
$\Pi_{\lambda c}=E^2\Pi/9$ at $\lambda=c=1$; total derivatives in
$y_i,t$ integrate to zero on a compact Leray tube. In particular
integrating $\partial_{y_i}(t^2/W^2)$ gives $Q_i$.
For the other reductions write $J(f)$ for the same tube integral
with integrand $f$ against $\dd^3y\,\dd t/t$, so $\Pi=J(1/W)$,
and $S_i=2J(ty_j^2y_k^2/W^3)$. Integration by parts successively
in $y_i,y_j,y_k$ gives
\[
	3\Pi_{ai}+aS_i+B_i\Pi_{jk}=0,\qquad
	9S_i=a\Pi_i+a^2\Pi_{ai}+aB_k\Pi_{ik}+aB_j\Pi_{ij}
	+B_jB_k\Pi_{\lambda c}.
\]
Eliminating $S_i$ gives $P_i$. For $R$, let $U,V,N$ be $2J$
of $y_2^3y_3^3,y_1y_2y_3^4,ty_2y_3^3$, respectively, over $W^3$.
The same integrations give
\begin{align*}
	3\Pi_{aa}+aU+B_1S_1      & =0,                        &
	3V+a\Pi_{aa}+B_3\Pi_{a3} & =-2\Pi_a,                    \\
	3N+a\Pi_{a2}+B_3\Pi_{23} & =-\Pi_2,                   &
	3U+aV+B_2N               & =(\Pi+a\Pi_a+B_3\Pi_3)/3 .
\end{align*}
Eliminate $U,V,N,S_1$ and use $\Pi_{\lambda c}=E^2\Pi/9$.
Finally integrate $t\partial_t(y_1y_2y_3/W^3)$: this gives
$3\Pi_{123}+\sum B_i\Pi_{cai}=0$, and
$\Pi_{cai}=-(E+1)\Pi_{ai}/3$ by rescaling. This is $T$.
At $o$ the leading symbols are $3\partial_i^2,27\partial_a\partial_i,
	27\partial_a^2,9\partial_1\partial_2\partial_3$. Thus seven second
derivatives and, on prolonging once, all twenty third derivatives
are eliminated. The corresponding minors remain nonzero on a dense
open set. There the eight state entries form a first-order system.
The independent cylinder germs already fill this bound.

Put $q=-B_1B_2B_3/a$ and $z_i=B_i^{-3}$; these coordinates are
distinct from the column $z$ of compact charge periods.
In the eight-dimensional ring
$\mathcal R=\Q[h,d_1,d_2,d_3]/(h^2,hd_i,d_id_j\ (i\ne j),d_i^3)$
put $U'=\sum d_i-h$, $e_i=h-3d_i$, $M=\sum m_i$, and
$A_j(x)=\Gamma(1+x)/\Gamma(1+j+x)$, evaluated as a finite product.
The generating series for the eight compact components is
\begin{equation}\label{eq:compact-frob}
	\mathcal I=e^{h\log q+\sum d_i\log z_i}
	\sum_{n,m_i\ge0} q^n z^m (1+h)_n A_{M-n}(U')^2
	\prod_i A_{m_i}(d_i)A_{n-3m_i}(e_i).
\end{equation}
It is $\mathcal I/a$, not $\mathcal I$, that satisfies
\eqref{eq:raw-parent-system}. Here are details for checking membership,
including the boundaries of the sum. Set $x=n+h$, $y_i=m_i+d_i$,
$A=\sum y_i-x$, $b_i=x-3y_i$, $Y_i=1+y_i$. In $(a,B)$ variables
the exponents are $-1-x,b_i$ and the coefficient includes $(-1)^n$.
Shifting $(n,m)$ by $(r,s)$ multiplies that signed coefficient by
\[
	\frac{(-1)^r(1+x)_r}
	{(1+A)_{\sum s_i-r}^2\prod_i(1+y_i)_{s_i}(1+b_i)_{r-3s_i}} .
\]
At an interior index, collecting the shifts of the four operators
leaves, after common factors are removed, respectively
\begin{align*}
	 & 3Y_i-(x+1)+(b_i-2),                                  \\
	 & -27Y_1Y_2Y_3-9(b_i-1)Y_jY_k+(x+2)(x+3-b_j)(x+3-b_k), \\
	 & 27Y_1Y_2Y_3-\textstyle\prod_i(x+3-b_i),\qquad
	9\textstyle\prod_i b_i-9\prod_i b_i .
\end{align*}
They vanish since $x+3-b_i=3Y_i$. These are meromorphic product
identities before restricting the regulators; multiply back before
specializing, so that no nilpotent is inverted. Negative exceptional
indices contribute zero: two negative $m_i$ supply $d_id_j$; a single
negative $m_i$ supplies $d_i$ accompanied by $U'^2$ if $M<n$ and
by some $e_j$, $j\ne i$, otherwise. At $n=0$ only $m=0$ and
$m=k\mathbf e_i$, $k>0$, survive, the latter with a factor $e_i$.
In both cases a product of two distinct $b_i$ kills the coefficient.
This treats the missing term at the bottom of $T$, the bottom of
$Q_i$, and the isolated cross derivative in $P_i$.
For the other bottom terms of $P_i,R$ the top surviving source has
$n=j=0,1,2$ (the largest shift is $(3,1,1,1)$). At the same $m$ its
coefficient $c_j$ is a regular multiple of $c_0$, since the only
new denominator factors have integer parts $l-3m_i$, $l=1,2$.
For $j=1,2$ combining it with its predecessor gives the two
multipliers on $c_j$
\[
	-b_i(x-b_k)(x-b_l)/x,\qquad \prod_i(x-b_i)/x
	\quad (\{i,k,l\}=\{1,2,3\},\ x=j+h).
\]
For $j=0$ the multipliers instead are
$b_i(-h+b_k+b_l)$ and $h^2-h\sum b_i+\sum_{i<l}b_i b_l$.
For $j>0$ use $x-b_i=3(m_i+d_i)$ on the two support types.
For $j=0$, $h b_i$ and $b_i b_l$ ($i\ne l$) kill $c_0$ directly.
This exhausts the truncated shifts.

The signed factorial degree of a coefficient is
$n-M-2(M-n)-\sum(n-3m_i)=0$; Stirling's bound therefore gives at
most exponential growth in $n+M$, times polynomial and squared
harmonic factors from the two regulator jets. Thus the series
converge normally at sufficiently small coordinates on fixed log
lifts. Their initial log polynomials are $1,\log q,\log z_i$ and
$(\log z_i)^2/2$. They are independent (take logarithms to $-\infty$
along rays in an open cone). By the rank bound these eight solutions
are a basis of the actual period system. This argument gives neither
their integral marking nor their identification with the seed
functions by itself.

\paragraph{Eight boundary data that separate periods.}
Start up the positive $a$ axis and then use $B=(\omega^2 r,r,r)$ at large $a$.
For positive radii take $\log z_i=-3\log r_i$ and
$\log q=\log(r_1r_2r_3/a)+\pi i/3$. The fibre logarithm
$3\log q+\sum\log z_i$ is $-3\log a+\pi i$.
For $a\Pi_I/\tau^3$ take, at $a=\infty$, the coefficient of
$\log a$ at $B=0$ times $-\tau$, then the constant, three linear
and three pure quadratic Taylor coefficients at $B=0$. Divide the
linear and quadratic data by $l$ and $b$, respectively, where, with
$g_j=\Gamma(j/3)$,
\[
	l=-g_1/(\tau g_2^2),\qquad b=g_2/(2\tau g_1^2).
\]
Writing $s=\sum I_i$, this gives the column of a matrix $\mathcal G$:
\[
	\left(\omega^s+\omega^{2s},\
	\frac{(\omega-\omega^2)(\omega^s-\omega^{2s})}{18},\
	\left(\frac{\omega^{1+s+I_i}}3\right)_i,\
	\left(\frac{\omega^{2+2s-I_i}}3\right)_i\right)^t .
\]
Indeed at $B=0$ the two surviving $p$ classes in
\eqref{eq:cylinder-germ} sum to ${}_2F_1(j/3,j/3;2j/3;-a^3/27)$,
$j=1,2$, times the constant and linear terms in $a$, respectively.
The repeated-root Gauss formula has bracket
$\log(a^3/27)+2\psi(1)-2\psi(j/3)=3\log a\pm\pi/\sqrt3$.
The first and mixed $B$ derivatives on this axis are their values
at $o$ times $(1+a^3/27)^{-1/3}$ and $(1+a^3/27)^{-2/3}$.
The pure second derivative is $-a/3$ times the complementary mixed
derivative (or compare coefficients in \eqref{eq:cylinder-germ}).
Taking half the pure second derivative gives the quadratic Taylor coefficient.
The eight characters above give $\det\mathcal G=-(2\omega+1)/9$.

We explain why these boundary data can be transported across the
transverse $B$ variables. The cover has projective equation
$x_1x_2x_3+a^{-1}(\sum x_i^3+t^3+s'^3+s't\sum B_ix_i)=0$;
remove $s't=0$ and take the phase invariants. At $a^{-1}=0$ the
double strata see the smooth Hesse cubics
$x_i^3+t^3+s'^3+B_i s'tx_i=0$ as long as $B_i^3\ne-27$;
the triple stratum sees the three simple zeros of $t^3+s'^3$.
At $t=0$ or $s'=0$ the binary cubics on double strata again have
simple zeros, and no zero at $s'=t=0$. Thus along a transverse
neighbourhood of the compact radial path the crossing models are
$u_1\cdots u_j+a^{-1}v'=0$, with $v'$ a unit or a local coordinate,
also relative to the removed divisors. Properness gives a uniform
punctured disk in $1/a$ on which the pairs are smooth. Regular
singularity of algebraic Gauss--Manin connections \cite{DeligneRS}
then gives convergent Laurent--log expansions there. On the large-radius
overlap, multiplying the raw periods by $a$ gives the components of
\eqref{eq:compact-frob} up to constant linear combinations. These have
no negative powers of $1/a$ and at most one power of $\log a$.
These properties extend coefficientwise throughout
the transverse tube by the identity theorem. This justifies taking
the indicated $B$ derivatives of the boundary function.

\paragraph{The compact columns on the same boundary.}\label{par:compact-charge-normalization}
Here is their normalization. For the point use the constant component;
for $C,\ell_i$ use the linear components in $\log q,\log z_i$ in
units of $\tau$. For $S_i$ take the quadratic component in the $i$th
plane plus $3/2$ times the linear and $5/4$ times the constant, with
each degree $j$ divided by $\tau^j$ before mixing. More precisely
these are the coefficients of the compact generating function
\eqref{eq:compact-frob} in its nilpotent variables. This convention
corresponds to $\mathcal O_C(-1),\mathcal O_{\ell_i}(-1),
	\mathcal O_{\mathbb P_i^2},\mathcal O_p$: for a plane the inverse Todd
class of its normal line is $1+3H/2+3H^2/2$ and the Gamma factor
is $1-H^2/4$ ($\int H^2=1$). Only these eight functions are at issue.

At $q=0$ the plane restriction of \eqref{eq:compact-frob} is
\[
	J(z,h)=z^h\sum_{k\ge0}z^k
	\frac{\Gamma(1+h)^3\Gamma(1-3h)}
	{\Gamma(1+k+h)^3\Gamma(1-3k-3h)} .
\]
To reach $B=0$ continue along positive $z$. Reflection gives the
Barnes kernel
$z^{s+h}\Gamma(-s)\Gamma(1+s)\Gamma(3s+3h)
	\Gamma(1+h)^3/(\Gamma(1+s+h)^3\Gamma(3h))$,
with $-\Re h<\Re s<0$. Closing right recovers $J$; on closing left
the pole $s=-h$ gives $1-2\zeta(2)h^2$ modulo $h^3$. The stationary
poles $s=-k$, $k\ge1$, have order $O(h^3)$ because of the three
reciprocal Gammas; the other moving poles $s=-h-k$, $k\ge1$, are
cancelled by that same denominator. For $j=1,2$ the family $s=-h-j/3-k$ gives
\[
	\tau(l,b)_j\,[h-\pi\cot(\pi j/3)h^2]V_j(z),\qquad
	V_j=z^{-j/3}\sum_{k\ge0}
	\frac{(-1)^k(j/3)_k^3\,j!}{(j+3k)!}\,z^{-k}.
\]
Here $(l,b)_1=l,(l,b)_2=b$; the inverse series converge for
$|27z|>1$. On our lift $z_i^{-1/3}=\beta_i B_i$ with
$\beta=(\omega,1,1)$. Consequently the compact boundary columns are
\begin{align*}
	z_d     & =1,\qquad z_{\ell_i}=l V_1(z_i)+b V_2(z_i),        \\
	z_{S_i} & =\tfrac43+
	l\left(\tfrac32+\tfrac{\omega-\omega^2}{6}\right)V_1(z_i)
	+b\left(\tfrac32-\tfrac{\omega-\omega^2}{6}\right)V_2(z_i),  \\
	z_C     & =-\log(a)/\tau+\tfrac16-\tfrac13\sum_i z_{\ell_i}.
\end{align*}
For the last line, $3C+\sum\ell_i$ kills all positive exceptional
degrees: their linear regulator is proportional to $h-3d_i$ in
\eqref{eq:compact-frob}. Its boundary is precisely the fibre logarithm
divided by $\tau$. In particular $1/6$ is a branch choice and
$4/3=5/4-2\zeta(2)/\tau^2$ is a finite Gamma term.

Apply the same eight boundary functionals to these columns to form
$\mathcal Q$. Then $\det\mathcal Q=(2\omega+1)/9$ and the desired
marking is obtained by solving $\mathcal Q\Phi=\mathcal G$:
\[
	\Phi=\begin{pmatrix}
		2  & -1 & -1 & -1 & -1 & -1 & -1 & 2  \\1&-2&-2&1&1&0&0&-1\\
		-1 & 1  & 0  & -2 & 1  & 0  & -2 & 2  \\-1&0&1&-2&1&-2&0&2\\
		0  & 1  & 1  & -1 & -1 & 0  & 0  & 1  \\1&-1&0&1&-1&0&1&-1\\
		1  & 0  & -1 & 1  & -1 & 1  & 0  & -1 \\-3&0&0&-1&4&-1&-1&1
	\end{pmatrix}.
\]
Because the eight cylinder boundary columns are independent in a
rank-eight solution space, this proves $a\Pi_{\rm cyl}/\tau^3=\Phi^t z$
as functions. In particular no inverse transpose is to be applied to
period columns at this step.

\paragraph{Which four local tubes?}
The charge comparison alone has not oriented the vanishing cycles.
Put $\delta=B_1+3$ with $\arg\delta=+\pi$, $a=B_2=B_3=0$ and
$d_b=27+B_1^3$. The period state consists of the value,
the $a,B_1,B_2,B_3$ derivatives and the $12,13,23$ mixed $B$
derivatives. On this slice the four state modes of the vanishing tubes are
determined by: the primitive $F'=2d_b^{-1/3}$ in the value slot;
the primitive $G'=-B_1d_b^{-2/3}$ in the $a$ slot (with
$3d_b^{-2/3}$ in slot $23$); and a copy in each transverse mass slot
of $h={}_2F_1(1/3,1/3;1;d_b/27)$. Here primes denote $B_1$
derivatives, both primitives vanish at $\delta=0$, and slots $12,13$
are the derivatives of the mass slots. These expressions follow by
restricting the period equations \eqref{eq:raw-parent-system};
in particular $d_bh''+3B_1^2h'+B_1h=0$. The other four solutions are
two integration constants and two logarithmic mass partners. The four
retained modes begin at $\delta^{2/3},\delta^{1/3},1,1$, respectively.

For a direct signed comparison take $x=\eta,\ v'=\xi$ in the
limiting cubic. On its unit Fermat fibre the edge $E_{ij}$ runs from
$u=0$ to 1 with $(x,v')=(\omega^iu^{1/3},\omega^j(1-u)^{1/3})$.
Put $S_{ij}=E_{ij}-E_{i+1,j}-E_{i,j+1}+E_{i+1,j+1}$ and suspend
with the positive residue circle in the two massive directions, the
orientation for which suspension multiplies the area form by
$2\pi/\sqrt3$ as in Section~\ref{sec:parent-period-connection}.
Use, in order, the four squares or sums
\[
	S_{11},\quad S_{00},\quad S_{00}+S_{01}+S_{11},\quad S_{00}+S_{10}+S_{11}.
\]
The last two sums trace the two infinity faces, with the signs in
Section~\ref{sec:parent-period-connection}: the edge graph has cyclic
order $0,1,2$ at each vertex in the other coordinate; on the left of
$E_{0j}$ the ratio $x/v'$ at infinity is
$\omega^{-j}e^{\pi i/3}$. The face sums for the two nonreal
slopes $x/(-v')=\omega^2,\omega$ are $S_{00}+S_{01}+S_{11}$ and
$-S_{00}-S_{10}-S_{11}$ with positive meridian orientation. These
are $q_-,q_+$, respectively, by the coordinate change
$Y=n-i\sqrt3\,X(\xi-\eta)$.

Strip the common column factors
$D_*=\tau^{-2}\operatorname{diag}(g_1^2/g_2,g_2^2/g_1,g_1g_2,g_1g_2)$
from the four mode coefficients of each normalized tube period. For
$S_{ij}$ the row that remains is
\[
	\frac1{1+2\omega}\left(
	\frac{\omega^{-1}}6(1-\omega)^2\omega^{i+j},\
	\frac{\omega}3(1-\omega^2)^2\omega^{2j-i},\
	-\frac{\omega^{2j-2i}}3,\ -\frac{\omega^{j-i}}3\right).
\]
Indeed the leading area primitive is $-x\,\dd v'$ modulo exact forms.
In the value integral this gives
$\mathrm B(4/3,1/3)/3$ times $\mu^2\omega^{i+j}$ on an edge,
where $\mu=(-\delta)^{1/3}>0$. For its variations differentiate the
boundary $x^3+v'^3+\delta+axv'+B_2v'+B_3x=0$ at zero perturbation:
the inserted factors are $xv',v',x$ divided by $3x^2$, multiplying
$\dd v'$. This gives $\mathrm B(2/3,2/3)$ for $a$ and
$\mathrm B(1/3,2/3)$ for the masses after taking edge differences
(equivalently continue the beta primitives at their common ends).
Use $\mu^2/\delta^{2/3}=\omega^{-1}$, $\mu/\delta^{1/3}=-\omega$
and the area factor $2\pi/(\sqrt3\,\tau^3)$.
The compact membranes transport in the smooth rescaled Fermat
family with analytic density: their values are $O(\mu^2)$, the
$a$ derivatives $O(\mu)$ and the mass derivatives regular in $\mu$.
This excludes the two integration constants and the two mass logarithms.

For comparison let $c_{p,n}$ be the row of cylinder coefficients
in \eqref{eq:cylinder-germ} divided by $\tau^3$. To find the modes of
any cylinder combination, resum that formula in $B_1$ by residue
classes modulo three and use Gauss connection at $-B_1^3/27=1$.
For the value the constant and retained coefficients are
$c_{0,000}-g_1g_2c_{0,100}$ and $3c_{0,100}/2$; for the $a$
derivative they are $c_{1,000}+6g_1g_2c_{1,200}$ and $-18c_{1,200}$.
In the $B_2$ slot the log cancels when
$c_{0,010}g_2/g_1^2=c_{0,110}g_1/g_2^2$ and the remaining constant is
the common value times $2\pi/\sqrt3$ (digamma reflection);
use $001,101$ instead for $B_3$. For example the two fractional
power factors in the value and $a$ formulas are
$\Gamma(4/3)\Gamma(-2/3)/g_1^2=-1/2$ and
$\Gamma(5/3)\Gamma(-1/3)/g_2^2=-2$ before restoring the powers of $B_1$.

Apply these formulas to the charge rows $C,\ C+2\ell_1-S_1+d,\
	\ell_2-2\ell_3-S_2+S_3,\ -2\ell_2+\ell_3+S_2-S_3$, using
$\Phi^{-1}$ on charge columns. All four omitted coefficients vanish.
After stripping $D_*$ the array is
\[
	\begin{pmatrix}
		-(\omega+2)/6 & (1-\omega)/3  & (2\omega+1)/9 & (2\omega+1)/9 \\
		(1-\omega)/6  & -(\omega+2)/3 & (2\omega+1)/9 & (2\omega+1)/9 \\
		0             & 0             & \omega/3      & (\omega+1)/3  \\0&0&(\omega+1)/3&\omega/3
	\end{pmatrix}.
\]
Taking the four stated sums of square rows gives $U$ times this
array, by $1+\omega+\omega^2=0$. Since the retained coefficients fix
the full slice states, uniqueness for the period equations propagates
the equality off the slice. This proves the light rows of $K$,
including their signs. The two heavy rows, by contrast, are fixed by
the charge choices in the table; adding a flavour cycle is a different
choice. Finally the two rows $F,d$ belong to the parent radical:
in cylinder coordinates the alternating form is
$(1-M)^t(S-S^t)(1-M)$, with $S=\left(\begin{smallmatrix}1&-1\\0&1
	\end{smallmatrix}\right)^{\otimes3}$ and
$M=\left(\begin{smallmatrix}0&-1\\1&-1\end{smallmatrix}\right)^{\otimes3}$.
Indeed on filling the missing $v=0$ fibre the cylinder becomes
the difference of end thimbles on $(1-M)\delta$, and $S-S^t$
is the suspended simplex intersection form. Both bottom rows of $K$
transpose into $\ker(1-M)$, of rank two.

This invariance also fixes the marked ratio in \eqref{eq:kk-gap}.
In \eqref{eq:cylinder-germ} the phase row
$(\prod_i\omega^{3s_i I_i})_I$ is a left eigenvector of $M$ with
eigenvalue $\omega^N$ whenever the phase differences are nonzero.
It therefore annihilates both invariant columns unless $3\mid N$.
For positive multiples of three the reciprocal Gamma factor vanishes.
Thus both periods depend only on $a$. The two Gauss series at $B=0$
above converge for $|a|<3$. Along $g$ and its radial extension, $a$
stays in this disk and returns to zero, so the limiting periods equal
their values at $o$. The constant term of \eqref{eq:cylinder-germ} is
\[
	\Pi_I(o)=\frac{2\pi i}{27}\Gamma(1/3)^3(1-\omega)^3\omega^{\sum_i I_i}.
\]
The $F,d$ rows of $K$ sum the phases $\omega^{\sum_i I_i}$ to
$-3\omega$ and $3(\omega^2-\omega)$, respectively. Hence
$\Pi_d(o)=-2\pi i\,\Gamma(1/3)^3$ and $\Pi_F(o)/\Pi_d(o)=1/(1-\omega)$.
\subsubsection{Matching the large-radius Frobenius functions}\label{app:parent-seed-proof}
The left half of the table in Appendix~\ref{app:parent-factors} identifies
the period functions needed for~\eqref{eq:parent-adapted-eight}: the full
degree-zero logarithmic polynomial fixes each Frobenius series by recurrence.

Write $\alpha=a/3$, $m=m_{\rm aux}=\alpha(1-8/\alpha^3)^{1/4}$
on the positive large-$a$ branch, and put
\begin{align*}
	A                 & =1+\alpha^3,\qquad k=(-3\alpha^2-m^2)/(4A),\qquad
	\Delta=B_1-B_2,\quad \Sigma=B_1+B_2,                                              \\
	D                 & =2\alpha\Sigma+4B_3+2m\Delta,\qquad E'=2\Sigma+(D-2m\Delta)k, \\
	V_0               & =4Ak^3+9\alpha^2k^2+6\alpha k+1,                              \\
	(y_1,y_2,y_3,y_4) & =\left(-\frac{D}{4m\Delta},\
	\frac{64A}{D^3},\ \frac{D^3V_0}{4A E'^3},\ \frac{\Delta^2 E'}{12}\right).
\end{align*}
These $y$'s denote moduli, not the coordinates of the original
potential. For $n\in\mathbb N^4$ define the \emph{absolute} Gamma
coefficient $g_n$ and generating series $\mathcal H$ by
\begin{gather*}
	Q=\begin{pmatrix}
		-1 & 0  & 1  & -1 & 1  & 0  & 0 & 0  & 0 & 0  \\
		0  & 1  & 0  & 0  & -3 & 0  & 0 & 1  & 0 & 1  \\
		0  & -1 & 0  & 0  & 3  & -3 & 1 & 0  & 0 & 0  \\
		0  & 0  & -1 & 2  & 0  & 1  & 0 & -1 & 0 & -1
	\end{pmatrix},\\
	g_n(\rho)=\frac{\Gamma(1+n_1+\rho_1)}
	{\prod_{j=2}^{10}\Gamma(1+Q_j\cdot(n+\rho))},\\
	\mathcal H(\rho)=\sum_{n\ge0}y^{n+\rho}g_n(\rho),\qquad
	X_0=\mathcal H(0),\quad (L_1,L_2,L_4,L_5)=\nabla_\rho\mathcal H(0)/\tau,\\
	M_i=\left(\tau^{-2}[b^2]-(2\tau)^{-1}[b]\right)\mathcal H(bv_i),
	\qquad (v_1,v_2,v_3)=((3,1,0,0),(0,1,0,0),(0,1,1,0)).
\end{gather*}
$Q_j$ denotes column $j$ of this relation matrix, not a charge.
Only the specified jets of $\mathcal H$ are used. Two features affect
even integer constants in the answer: $g_0(\rho)$ is not divided out,
and $M_i$ includes its first-jet term.

To compare the series, first approach the corner with $a>0$,
$1\ll B_1\ll B_2,B_3$. It is reached from the preceding sheet by
shrinking the first radius and rotating $B_1$ from argument
$-2\pi/3$ to 0. Thus the compact logs are real except for
$\arg q=\pi$ and the subtraction of $\tau$ from $-3\log B_1$.
The first three seed logs are real, $\arg y_4=\pi$.
In fact near this corner
\[
	(z_1,z_2,z_3,q)=(y_2 u_1,\ y_1^3y_2 u_2,\
	y_2y_3 u_3,\ y_1y_4 u_4),\qquad 3m/a=u_0,
\]
with holomorphic units $u_i(0)=1$. To check this put
$s=\alpha^{-3}$, $t=m/\alpha$, $L=\alpha k$, $\xi=y_1^6 y_2^3y_3y_4^3$.
Then $(1+s)^2 V_0/t^6=108\xi$ and
$V_0=-(1-t^2)(t^2+3)/(3-t^2)^2=-4s+O(s^2)$, so
$s=-27\xi(1+O(\xi))$. On the indicated root,
\begin{align*}
	\Delta & =-(1+s)^{1/3}/(t y_1 y_2^{1/3}),\qquad E'=12y_4/\Delta^2, \\
	B_1    & =E'/4+\Delta[1+tL(2y_1+1)]/2,\quad B_2=B_1-\Delta,        \\
	B_3    & =-\alpha E'/4-m\Delta(2y_1+1)(1+L)/2 .
\end{align*}
Here $1+tL,1+L=O(s)$. After extracting the indicated leading powers
the possible quotients $s/y_1,E'/(\Delta y_1),s\Delta/E'$ are
holomorphic and vanish at the corner. The fractional powers cancel
in $z_i,q$. In particular the compact geometric periods, multiplied
by $3m$, have power series in \emph{nonnegative} degrees of $y$ with
polynomial log coefficients.

We need one uniqueness property of this expansion. In homogeneous
cubic variables set $X'=X+kZ$, $S=\alpha X'+Z$, $U=Y+mX$ and
$(x_1,x_2,x_3)=((S+U)/2,(S-U)/2,X')$. The determinant is constant.
In the coarse chart multiply this triple by $V/T^2$, put
$v=V^2/T^3$. The resulting polynomial has weights $(1,1,1,2,3)$
in $(X,Y,Z,T,V)$. Multiplying it by
four gives the following nine monomials with independent coefficients
$c_0,\ldots,c_7,c_9$:
\[
	c_0XYZ+c_1X^3+c_2Y^2Z+T(c_3Y+c_4X+c_5Z)+c_6 Z^3
	+c_7T^3/V+c_9 V .
\]
On our slice their values, in that order of indices, are
$(6m,4A,3,2\Delta,D,E',V_0,4,4)$. The cubic cross terms vanish by
the equations for $k,m$ above. The ambient scale $(V/T^2)^3$
cancels from numerator and denominator of the residue; the
logarithmic Jacobian of $(V/T^2,V^2/T^3)$ in $(T,V)$ is $-1$.
Up to a constant the numerator in $Z=1$ is therefore
$\dd X\wedge\dd Y\wedge\dd T/T\wedge\dd V/V$.
No cycle has to be cut at $Z=0$: weighted scaling by $T/V$
sets $T=V=1/v$ globally on the open chart. Then multiplying the
denominator by $v^3$ recovers a spatial cubic, $v$ times a linear
form and the two terms $c_7 v,c_9 v^2$ in coarse variables. Thus
the whole compact Leray tube continues locally when the nine
coefficients vary independently. Variable and
overall rescaling give the raw period character of $c_0^{-1}$
(the area numerator has the weight of $XYZ$). The four independent
invariant coordinates are the signed monomials $y$ with relations
the rows of $Q$, column nine omitted; locally these parametrize the
coefficient quotient. Thus a raw period has the form $c_0^{-1}P(y)$.

For \emph{each} $n\ge0$ use the box of the relation $\lambda=n^t Q$.
Differentiating the closed period tube in the independent
coefficients gives
$\partial_c^{\lambda_+}\Pi=\partial_c^{\lambda_-}\Pi$: both insert
the same monomial and pole order. No derivative in the absent
coefficient is involved. Write $P=\sum y^n P_n(\ell)$,
$\ell=\log y$, $d=\partial_\ell^t Q$, $\beta=(-1,0,\ldots,0)$.
Since $y^n=(-1)^{n_1}c^\lambda$, the box at index $n$ reads
\[
	\prod_{\lambda_j>0}(\beta_j+\lambda_j+d_j)_{\underline{\lambda_j}}P_n
	=(-1)^{n_1}\prod_{\lambda_j<0}
	(\beta_j+d_j)_{\underline{-\lambda_j}}P_0 ,
\]
where the underline is a falling factorial and the columns here start
at $j=1$ (coefficient $c_0$). Since $\lambda_1=-n_1\le0$, every
factor on the left has nonzero constant term and is invertible on
polynomials of bounded log degree. Gamma recursion then gives
\[
	P_n=\frac{g_n(\partial_\ell)}{g_0(\partial_\ell)}\,P_0 .
\]
This proves uniqueness from the \emph{whole zero-index polynomial},
not merely its highest log. It also proves that the selected Gamma
jets with those polynomials are the corresponding geometric
functions: applying the ratio to $g_0(\rho)e^{\rho\cdot\ell}$ and
taking the desired regulator jet gives the $n$th coefficient
directly. We have used box equations only as necessary equations
for already geometric periods, not a rank assertion for the full
toric ideal.

It remains to compare the polynomials. Write $t_j=\ell_j/\tau$
in source order. In the $3m$ gauge the compact value at degree zero
is $1$ for $d$, $t_1+t_4$ for $C$, and
\[
	(T_1,T_2,T_3)=(t_2-1,\,3t_1+t_2,\,t_2+t_3)
\]
for $\ell_i$. For $S_i$ it is $T_i^2/2+3T_i/2+5/4$. On the other
hand $g_0(bv_i)=1/(\Gamma(1+b)^3\Gamma(1-3b))
	=1-6\zeta(2)b^2+O(b^3)$, for each of the three directions.
Hence the magnetic polynomials in source order are
$(v_i\cdot t)^2/2-(v_i\cdot t)/2+1/4$. Substitution gives the
left half of the table: for example the first compact plane gives
$M_2+L_2$, whereas the second gives $M_1+2(3L_1+L_2)+X_0$.
The box recurrence promotes these polynomial identities to the
identity of germs $z=a C_{\rm loc} f$ on this lift.

\subsubsection{The seed logarithms and the geometric path}\label{app:parent-log-lift}
Use the connector $\sigma$ specified in Appendix~\ref{app:parent-clearance}.
On the positive segment and descent $y_{1,2,3}>0$, $y_4<0$. On
the last arc their moduli are constant and their argument changes in
units of $\pi$ are $(1,0,3,-3)$: $y_1\propto\Delta^{-1}$,
$y_3\propto E'^{-3}$ and $y_4\propto\Delta^2 E'$. Thus the continued
arguments are $(1,0,3,-2)$ instead of the principal seed values
$(1,0,1,0)$, with no change of auxiliary root.
In general a shift of logs by $\tau s$ multiplies the $v_i$ regulator
series by $\exp(\tau b N)$, $N=v_i\cdot s$. It adds $s_j X_0$ to
the $j$th logarithm and
$N(v_i\cdot L)+(N^2-N)X_0/2$ to $M_i$. Here $s=(0,0,1,-1)$;
thus $G$ adds $X_0,-X_0,L_2+L_4$ to $L_4,L_5,M_3$, respectively,
and fixes the other five numerators. This is a change of functions,
not a monodromy acting on compact charges.

\paragraph{A convergence bound at the finite seed.}
The weights in the table below certify absolute convergence of the
Frobenius jets along the entire rotation, so the logarithm shifts
compare actual periods at the finite seed.

Take $Y=(101/1000,81/10000,81/10000,21/1000)$ and write $\lambda=n^t Q$.
Omit the zero column and the numerator. In the remaining order
$(2,3,4,5,6,7,8,10)$ the possible negative denominator forms for our
jets are one of columns $4,5,6$ or the duplicate pair $8,10$.
Indeed if $\lambda_2=n_2-n_3<0$, then either $n_4\ge3n_3$
and the duplicate pair is negative, or $\lambda_6=n_4-3n_3<0$.
In the latter case each magnetic direction fixes one of these
two zeros. If $\lambda_3=n_1-n_4<0$, then $n_2<n_4$ gives the
duplicate pair; otherwise $\lambda_6<0$ or
$\lambda_5=n_1-3n_2+3n_3<0$. Again each direction fixes a zero.
Each magnetic direction varies only one of $\lambda_4,\lambda_5,
	\lambda_6$, so two negatives there also kill its jet.
The negative duplicate pair by itself uses both regulator orders:
any further negative column then kills every retained jet.

On each of the four resulting closed cones take $p_j$ on the
remaining columns in increasing order. The following are integer
numerators with common denominator $1000$:
\[
	\begin{array}{c|l|c}
		\text{nonpositive columns} & 1000p_j\ (\text{other columns}) &
		\text{extreme rays}                                              \\\hline
		4                          & 62,487,303,1,1,69,77            & 4 \\
		5                          & 317,14,42,46,1,290,290          & 5 \\
		6                          & 20,167,28,174,315,150,146       & 5 \\
		8,10                       & 2,161,196,373,267,1             & 8
	\end{array}
\]
They give $Y^n<\prod p_j^{\lambda_j}$ on every nonzero ray.
The small table can be checked by taking triples of walls from
$n_i\ge0$ and the indicated signed $\lambda_j\ge0$: take the
four alternating three-column minors of each triple, retain each
nonzero feasible vector up to positive scaling, and compare the two
rational products. These are all the extreme rays by intersecting
the cone with $\sum n_i=1$. On the all-nonnegative locus the duplicate
pair vanishes: $\lambda_{4,5,6}\ge0$ implies $n_2\le n_4$.
The four cones thus suffice also at their faces.
The numerator factorial arguments (including those from reciprocal
Gamma zeros) sum to at most $L=\sum_{\lambda_j>0}\lambda_j$; their
product is at most $L!$. The multinomial bound
$L!/\prod_{\lambda_j>0}\lambda_j!\le\prod p_j^{-\lambda_j}$
therefore applies. Regulator and parameter derivatives cost only
powers and harmonic factors in $\sum n_i$. By linearity of log
weights the strict ray inequalities give a common geometric decay
over the entire closed polydisc of radii $Y$ for the power-series
coefficients, on fixed log lifts away from the axes.

To check containment, on the real descent and final arc the four
moduli are
\[
	\frac1{10t},\qquad \frac{1+\alpha^{-3}}{125},\qquad
	\frac{16}{125(1+t^2)(3-t^2)^3},\qquad \frac{250000}{12\alpha},
	\qquad t=m/\alpha .
\]
They are strictly below $Y$ for $\alpha\ge10^6$. On the preceding
straight segment $B_1/(B_2-B_1)\le1/10$, $B_1/B_3\le1/5$ and
$B_3/(B_2-B_1)<2$ (these linear inequalities hold at both ends).
In the forward formulas the ratios $D/(4\alpha B_1)$ and
$-\alpha E'/(4B_3)$ differ from one by less than $10^{-50}$ there:
use $0<1-t,1+\alpha k<8\alpha^{-3}$ and $a=a_0$.
In particular $|y_3|\le(1/125)(1+10^{-50})^3/(1-10^{-50})^3$;
the other three bounds follow from $B_1>4.99$, $|\Delta|\le10^4$
and the same ratios. The positive anchor and the seed thus belong to
the same convergent lift before the indicated change of arguments.

\subsubsection{Assembling the connection}\label{app:parent-assembly}
Continue the raw periods back along $\sigma$ and out along all of $g$;
divide by $a$ only at the reference fibre, not at $o$ where $a=0$.
Then $\boldsymbol P=Bz^g/a=B C_{\rm loc}G f^{\gamma_0}$ at the
reference fibre, where $a\ne0$. This is \eqref{eq:C0-factorization}
and proves \eqref{eq:parent-adapted-eight}.
For instance the fibre charge gives $-h_1+6h_2+3h_3+h_4+3h_5$:
the two logarithm shifts change the coefficient of $X_0$ from $-1$
to $-3$. The table gives $\det C_{\rm loc}=3$ and $\det B=-1$;
as $\det G=1$, it follows that $\det C_0=-3$.

Finally, the fixed-shape limits in
Section~\ref{sec:parent-period-connection} use the marking transported
along the radial extension of $g$ from $D(1/10)$ to $D(0)$ in the
weighted chart. The chart is smooth for $\rho>0$ and has the smooth
cubic limit at $\rho=0$, so the radial path gives a definite transport
of the local tube and cylinder cycles; the analytic density of the
rescaled Fermat family identifies their limiting periods with the slice
values. This is the marking of \eqref{eq:C0-factorization}. It does not
identify a marking reached by a different loop around $\rho=0$.
\subsection{The phase quotient at the light point}\label{app:quotient}
After dividing by the common scaling, put $s=y_1/y_2$ and $X_i=x_i/y_2$.
The monomials $s^3,sX_i$ determine $W/y_2^3$. Since $s\ne0$, each
point of this monomial chart has three lifts. If $\omega=e^{2\pi i/3}$,
they are permuted by $(s,X_i)\mapsto(\omega s,\omega^{-1}X_i)$.
\begin{lemma}[freeness of the orbifold group]\label{lem:free}
	Let $G_{\max}$ be the group of diagonal phases $(\omega^{e_1},\omega^{e_2},\omega^{e_3},\omega^{f_1},\omega^{f_2})$ under which all monomials of \eqref{eq:Wmirror} acquire a common character. Then $G_{\max}=\{(e,e,e,f_1,f_2):e+f_1+f_2\equiv0\bmod 3\}\simeq\Z_3^2$. Modulo the diagonal element, which acts trivially after the overall scaling, it is $\Z_3$, and every nontrivial element multiplies $y_1/y_2$ by a nontrivial cube root of unity. Hence the effective group $G_{\max}/\Z_3^{\rm diag}$ and each of its subgroups act freely on $\{y_1y_2\ne0\}$.
\end{lemma}
\begin{proof}
	The three monomials $y_1y_2x_i$ force $e_1=e_2=e_3=e$. The monomials $x_i^3,y_j^3$ have character $0$ modulo $3$, so the common character is $0$; then $x_1x_2x_3$ is automatic and $y_1y_2x_i$ gives $e+f_1+f_2\equiv0$. Divide by the diagonal element to set $f_2=0$; the element becomes $(-k,-k,-k,k,0)$ with $k=f_1-f_2$, which acts on $y_1/y_2$ by $\omega^k$. It is trivial iff $k\equiv0$, and for $k\not\equiv0$ it has no fixed point with $y_1y_2\ne0$.
\end{proof}
\section{Generic nodal jets for the genus-two formula}
\label{app:jets}

Both poles in the genus-two gap can be checked before choosing an AD family. Translate the double root $r$ to $x=0$ and write $e$ for the displacement of the Coulomb coordinate. All three pencils then have the form
\[
	P_e=x^2(q+jx+kx^2)+e(a+bx),\qquad q\ne0 .
\]
The letters $j,k$ in this appendix are polynomial coefficients. The required substitutions are
\[
	\begin{array}{c|c|c|c}
		    & (q,j,k)                         & (a,b) & c_\lambda \\ \hline
		H_0 & (3r,1,0)                        & (1,0) & 2         \\
		H_1 & (6r^2+t,4r,1)                   & (1,0) & 2         \\
		H_2 & (6r^2+6\kappa r+L,4r+2\kappa,1) & (r,1) & 1 .
	\end{array}
\]
The nodal values are obtained from $P(r)=P'(r)=0$. Thus $(t,u)=(-3r^2,2r^3)$ at $H_0$, $(m,u)=(-4r^3-2tr,3r^4+tr^2)$ at $H_1$, and $(v,n^2)=(-4r^3-6\kappa r^2-2Lr,3r^4+4\kappa r^3+Lr^2)$ at $H_2$.

Write $\Omega(e)/\Omega(0)=1+w_1e+O(e^2)$. The coefficients of $x,x^2$ in $(1+jx/q+kx^2/q)^{-3/2}$ are
\[
	A_1=-3j/(2q),\qquad A_2=-3k/(2q)+15j^2/(8q^2).
\]
On a fixed circle about zero, expand $\dd x/\sqrt{P_e}$ to first order in $e$ and take the residue. The second-kind numerator in these coordinates is $q/12+jx/4+kx^2/2$. Taking the ratio of its period to the holomorphic period gives
\[
	w_1=-\frac{a A_2+b A_1}{2q},\qquad
	S(0)=-q/12,\qquad S'(0)=\frac{j(a A_1+b)/4+ka/2}{2q}.
\]
The physical differential in each row has constant Coulomb derivative proportional to $\dd x/\sqrt{P_e}$. Consequently, up to orientation,
\[
	T(e)=\frac{e}{\sqrt{2c_\lambda q}}\left(1+\frac{w_1 e}{2}+O(e^2)\right).
\]

For a direct verification of the numerator, the two Weierstrass coefficients are
\begin{align*}
	f & =\frac{q^2}{12}+\left(ak-\frac{bj}{4}\right)e, \\
	G & =-\frac{q^3}{216}+
	\left(\frac{bqj}{48}+\frac{akq}{6}-\frac{aj^2}{16}\right)e-\frac{kb^2}{16}e^2 .
\end{align*}
Put $\Delta_i=\partial_e^i\Delta(0)$, $H_i=\partial_e^iH(0)$. In particular $\Delta_1=aq^3(4kq-j^2)/64$ and $H_0=-2\Delta_1/(3q)$. Substitution in \eqref{eq:N2} gives
\begin{equation}
	\mathcal N(0)=2q b_2\Delta_1^2,\qquad
	\frac{\dd}{\dd e}\mathcal N(e,S(e))\bigg|_{e=0}
	=2q b_2\big(\Delta_1\Delta_2-w_1\Delta_1^2\big).
	\label{eq:jetchecks}
\end{equation}
For the first equality use $S(0)$ and $H_0$ above. For the second, differentiate the same polynomial in $(f,G,H,H',\Delta,\Delta',\Delta'',S)$. The terms with $H''$ and $\Delta'''$ vanish at $\Delta=0$. The remaining derivatives use $H_1=f'G'-2fG''$ and $\Delta_2=6f(f')^2-54((G')^2+GG'')$ at zero. These identities are polynomial in $\zeta$ and hold for general $q,j,k,a,b$ after clearing powers of $q$. Finally $\Delta(e)^2=e^2\Delta_1^2(1+e\Delta_2/\Delta_1+O(e^2))$ at a simple discriminant zero. Dividing \eqref{eq:jetchecks} by this expansion gives $c_\lambda\mathcal N/\Delta^2=b_2 T^{-2}+O(1)$ for all three rows. This calculation fixes the coefficient of the simple pole in $e$ as well as the double pole.

\section{Proofs for the chiral correspondence}
\label{app:chiralproofs}

\begin{proof}[Proof of Proposition~\ref{prop:pbw}]
	\emph{(i) A triangular pairing.} Give the creator $L_{-j}$ weight $j+1$, including $L_0$, and filter $\mathcal W$ by weight. The associated graded module is the polynomial ring in variables $X_j$, $j\ge0$, of weight $j+1$, with $X_j$ representing $L_{-j}$. For $n\ge2$ use the shifted modes $A_n=L_n-\lambda_n$ with $\lambda_2=-1$ and $\lambda_{n\ge3}=0$. Their leading action on the associated graded module is
	\begin{equation}
		A_n\longmapsto -2(n-1)\partial_{X_{n-2}},\qquad \wt(X_j)=j+1 .\label{eq:pbwleading}
	\end{equation}
	Indeed $A_nL_{2-n}\omega=[L_n,L_{2-n}]\omega=2(n-1)L_2\omega=-2(n-1)\omega$. Every other term produced by commuting $A_n$ through a PBW word either lowers the weight by more than $n-1$ or vanishes on the generator, and the central term lowers the weight strictly more; this follows by induction on the length of the word. Consequently, for each $W$, the ordered products of the $A_n$ followed by cyclic projection define a pairing between PBW words of weight at most $W$ and ordered mode tests of the same weight, which is triangular with respect to weight, with nonzero diagonal entries $\prod_j m_j!(-2(j+1))^{m_j}$ for creator multiplicities $m_j$. Tests of larger weight vanish identically on words of weight at most $W$.

	\emph{(ii) The high-mode equations.} Prescribe the character $A_3\mapsto q_*$, all other $A_n\mapsto0$. It is compatible with the commutation relations, since the bracket of two distinct modes of index at least two has index at least five. The coefficient of $q_*^k$ of this character on ordered mode tests has weight exactly $2k$. Inverting the triangular pairing of (i) up to weight $2k$, with cyclic projection one at order zero and zero at positive orders, constructs a state $\Psi_0$ whose coefficient of $q_*^k$ has weight at most $2k$. Since the pairing separates vectors of bounded weight and the character is multiplicative, $\Psi_0$ satisfies the full high-mode equations \eqref{eq:high}, not only their cyclic projections. The same separation shows that a finite-coefficient solution of \eqref{eq:high} is unique up to multiplication by a scalar series in $q_*$. The diagonal entries are nonzero rational numbers, so the coefficients of $\Psi_0$ are polynomial in $c_{\Vir},z$.

	\emph{(iii) The normalizer equation.} Let $\mathcal L$ be the operator in \eqref{eq:normalizer}. The commutators with $L_n$ for $n\ge2$ show that $\mathcal L\Psi_0$ again satisfies \eqref{eq:high}: for $n=2$ the extra terms are $L_3+q_*L_2$ on the state, for $n=3$ the derivative of the moving eigenvalue cancels $3q_*L_3/2$, and the higher relations vanish. By the uniqueness in (ii), $\mathcal L\Psi_0=\rho(q_*)\Psi_0$, where $\rho_k=[q_*^k]\rho$ is the cyclic projection of $[q_*^k]\mathcal L\Psi_0$; in particular every $\rho_k$ is a polynomial in $c_{\Vir},z$. Its constant term vanishes, and
	\begin{equation}
		[q_*]\Psi_0=-L_{-1}\omega/4+3zL_0\omega/4
	\end{equation}
	gives $\rho_1=0$. Multiplication by
	\begin{equation}
		N(q_*)=\exp\left(\frac23\sum_{k\ge1}\frac{\rho_{k+1}}k q_*^k\right)\label{eq:Nnormalizer}
	\end{equation}
	therefore solves \eqref{eq:normalizer} with unit leading term, and the solution is unique because $\rho_1=0$ leaves no logarithmic term. Finally, $\ell_d$ is polynomial in $d$ on each PBW word, which proves the polynomial assertion; no Gram-determinant localization is used.
\end{proof}

\begin{proof}[Proof of Lemma~\ref{lem:SD}]
	First take $\beta>0$ so the normalized Gaussian functionals have a direct positive-measure definition before rotation, and work coefficientwise in the signed saddle expansion. On either well the power-sum rule \eqref{eq:moment} is the integration-by-parts identity for polynomial fields of the form $u_i^{d-1}P$, which span the equivariant fields over symmetric polynomials (with polynomial dependence on the other well as spectators). Rotate the second tangent with its specified phase. After writing the cross differences as the nonzero saddle separation times a unit series, each interaction coefficient is polynomial in the fluctuations. Applying the Gaussian identity to $\phi e^I$ gives (a), including cross-well terms. The identities extend to the polynomially continued coefficients at generic $B$ after clearing the Laurent powers; the normalized moments have no further rank denominators.

	For (b) it is important that the saddle centers and the Gaussian widths both vary. For one affine coordinate change $\xi_i=a_i({t_{\rm W}})+b_i({t_{\rm W}})u_i$, let $v_i(\xi_i)=\dot a_i+\dot b_i(\xi_i-a_i)/b_i$. The chain rule for the \emph{unnormalized} density times the coordinate Jacobian gives
	\begin{equation*}
		\partial_{t_{\rm W}}\bigl(O\rho\,\dd\xi\bigr)\big|_{u}
		=\left(\partial_{t_{\rm W}}(O\rho)\big|_{\xi}+\sum_i\partial_{\xi_i}(v_i O\rho)\right)\dd\xi.
	\end{equation*}
	This differentiates the saddle action, Gaussian scale, Jacobian and Vandermonde together. Each $v_i$ is affine and equivariant within its well. The total derivative term vanishes by (a), applied in the formal Gaussian expansion. At fixed $\xi$, $\partial_{t_{\rm W}}\rho=(\sum_i\xi_i)\rho$ and the insertion has no explicit ${t_{\rm W}}$ dependence. This proves (b) in the same coefficientwise sense. If an insertion depends on ${t_{\rm W}}$, its explicit derivative is included separately.
\end{proof}

\begin{proof}[Proof of Lemma~\ref{lem:degree}]
	For one Gaussian population the connected cumulant of $l$ traces of degrees $d_1,\dots,d_l$ has rank degree at most $2-l+\sum_i d_i/2$. This follows from the sourced version of \eqref{eq:moment}: in the linear term and in the connected split the total index decreases by two; in the disconnected split the two blocks have total trace number $l+1$ and total index decreased by two; in the join both trace number and index decrease by one and two, respectively. Each operation preserves the proposed upper bound (or improves it). The deterministic trace $p_0=N_i$ starts the induction; a higher connected cumulant containing it is zero. Rotation by $i$ does not affect rank degree.

	For two Gaussian wells, allow $a$ inserted traces, $c$ mixed Vandermonde vertices, $v_0$ classical potential vertices and $u_0$ vertices from an order-$\eps$ logarithm. Expand about the two nondegenerate classical centres, after extracting the constant and quadratic reference factors. A remaining classical vertex of degree $d\ge3$ has fluctuation order $d-2$; the order of a logarithmic or mixed vertex is its positive total degree, and an external trace contributes its degree. At total order $2k$ the total trace degree is $2k+2v_0$, distributed over $v_0+u_0+2c+a$ traces. Expand a connected cumulant of the products into single-well cumulant blocks. The $c$ mixed vertices are the only edges joining distinct blocks, so their number $b$ satisfies $b\le c+1$. This includes degree-zero traces, which can occur only as singleton blocks. The one-well estimate gives
	\[
		\deg_N\le 2b-(v_0+u_0+2c+a)+(2k+2v_0)/2\le k+2-u_0-a .
	\]
	Odd fluctuation orders vanish by simultaneous Gaussian reversal. With the factor $\eps^{2-a}$ in a connected resolvent, centering makes the lowest $\eps$ order at least $u_0$; its order $r$ and filling degree $d_f$ determine $k=r+d_f+a-2$. Thus only finitely many moments enter at fixed bidegree. This applies to Taylor-expanded rational insertions away from the centres and to formal deformations of the potential. For the unscaled vacuum logarithm take $a=0$ and omit the factor $\eps^2$.

	Since $\eta^{2k}=(\eps/(BM^3))^k$ and each centred population contains at most one inverse power of $\eps$, the lowest possible $\eps$ power in every connected coefficient is $-2$. Lemma~\ref{lem:rotation} with $s=-1$ maps the inducing character of $\mathcal W$ to $z\mapsto-z$ and the equations \eqref{eq:high}--\eqref{eq:normalizer} to those with $(q_*,z)\mapsto(-q_*,-z)$, leaving $d,c_{\Vir}$ and $\ell_d$ fixed. Hence $\calF_{3/2}(q_*,z,d)=\calF_{3/2}(-q_*,-z,d)$. At fixed $J_i,B$ this is precisely $\eps\mapsto-\eps$. Theorem~\ref{thm:ward} transfers this parity to the cubic logarithm. This gives \eqref{eq:completion}, a statement about the connected logarithm, not a uniform bound on the exponential.
\end{proof}
\section{Special geometry of the two formal sources: proofs}
\label{app:allgenus}\label{app:special-geometry}
For both sources in Table~\ref{tab:sg-data}, Theorem~\ref{thm:sg-main}
identifies the derivative that transfers filling between the cuts with
a period along the dual cycle. The difficulty is that the cycles in two
successive period integrals may intersect. For a stable correlator we
can reverse the order; the planar cylinder has a logarithmic double
primitive and must be treated separately (Lemma~\ref{lem:all-interchange}).
The normalized loop equations then give the filling and polarization
variations. For the free energy itself, comparison at the Gaussian
endpoint fixes what those equations leave undetermined in its filling
derivative (Lemma~\ref{lem:all-weber}).

\subsection{The loop hierarchy and the quartic cylinder}\label{app:cubic-insertions}
\paragraph{Finite insertions for the cubic source.}
Evaluate the cumulants \eqref{eq:source-correlators} in the normalized signed saddle functional, and put $h_r=[\eps^r]\mathcal H$. Their rows exist as formal series at the small-filling corner. By the connected count of Appendix~\ref{app:chiralproofs}, the fluctuation order is $2(r+d+n-2)$ at fixed $\eps$ order $r$, filling degree $d$ and number $n$ of insertions, so only finitely many moments contribute. All same-sheet coincidences are regular in this formal expansion away from the saddle neighbourhoods: before summing the filling series the external denominators are powers of the distances to the saddle centers, not differences of external coordinates. Symmetry follows directly from the cumulant definition.

The compact $A$ period of $R\dd x$ is $2\pi i(J_1-\eps Q_s/2)$: integration on a fixed circle around the first saddle selects the zeroth fluctuation term, and each higher pole has zero residue. This proves the one-point period normalization at every row. Likewise, a period of a higher connected insertion is zero, being a cumulant with a deterministic constant. The formal large-population planar loop equation and this period determine $R_0=(x^2+t/2-y)/2$ on the classical period inverse. These arguments take place in the joint filling coordinates of Lemma~\ref{lem:irreducible}; at generic parameters the formal expansions of $1/y$ and $1/\D$ are taken away from the saddles and after inverting the two filling axes when needed. No analytic continuation of an infinite genus sum is used.

For clarity, compare the planar loop solution $y_*=x^2+t/2-2R_0$
with the period inverse $y$ along $J_i=fj_i$. Both start at $x^2-M^2/4$
and their squares have the same linear coefficient $-4f(j_1+j_2)$
in $x$. Hence $d=y_*^2-y^2$ is constant in $x$. Equality of the first
cut actions gives
\[
	0=\oint_A(y_*-y)\dd x=d\oint_A\frac{\dd x}{y_*+y}.
\]
On the fixed circle about $c=M/2$ the last integral starts at
$2\pi i/(4c)$, a unit. Thus $d=0$, and the initial branch fixes the
sign. As the $j_i$ are independent this proves the joint formal identity.

Insert sources by adding $-\sum_i s_i/(z_i-x)$ to the centred potential. Only finitely many derivatives at $s_i=0$ are needed. The generating Schwinger--Dyson equation is
\begin{align}
	0={} & R_s^2-(x^2+t/2)R_s+\eps Q_s\partial_x R_s+\eps^2 W_{2,s}(x,x)
	+(J-\eps Q_s)x+\mathcal H_s\notag                                                        \\
	     & +\sum_i s_i\partial_{z_i}\frac{R_s(x)-R_s(z_i)}{x-z_i}.\label{eq:inserted-source}
\end{align}
It follows by integration by parts with $1/(x-X_i)$ expanded near each well: the self-interaction derivative and the Vandermonde join yield $\eps Q_s\partial_xR_s$, and a rational potential insertion gives the displayed divided difference. This is the same polynomial Gaussian integration by parts as Lemma~\ref{lem:SD}, applied coefficientwise to rational insertions. Derivatives with respect to the $s_i$ insert further connected resolvents by \eqref{eq:source-correlators}. The identities are first obtained at integer populations and then continued as polynomial identities in the populations, before extracting the centred rows. In particular the matrix model itself obeys these identities, not merely a solution of an abstract recursion.

At fixed centred fillings, $\partial_t$ inserts $-\frac12\sum X_i$ with the source scale in the exponent, or equivalently the coefficient at $z^{-2}$ of the new resolvent. The derivative is taken at fixed external coordinates. At fixed populations the moving Gaussian coordinates contribute total derivatives (the translation and dilation terms are affine fields in each well); they are annihilated by the formal integration by parts, including the Gaussian prefactors. Thus
\begin{equation}
	(\partial_t W_n)_{J_i}=-\tfrac12[z^{-2}]W_{n+1}(x_1,\ldots,x_n,z).\label{eq:linear-insert}
\end{equation}
All terms of the normalized source have the same prescribed measure; the constant part of the potential is irrelevant for connected insertions. In the once and twice inserted equations, the order-$r$ derivatives of $\mathcal H_s=[x^{-2}]R_s(x)$ can therefore be replaced, by cumulant symmetry, by $-2\mathscr V R_r(z)$ and $-2\mathscr V W_{2,r}(z,w)$, respectively, once the lower row has been identified with a rational representative. We need no global interchange of two intersecting meromorphic cycle integrals in this argument.

\paragraph{The common hierarchy.}
Expanding the loop equation in the sources and in $\eps$, and moving the two terms linear in the planar one-point function to the left, gives for both sources, at positive complexity and with $I=(x_2,\dots,x_n)$,
\begin{align}
	\mathsf y_\delta(x)W_{n,r}(x,I)={} & x^\delta\sum_{a+b=r,\,J'\subset I}' W_{|J'|+1,a}(x,J') W_{n-|J'|,b}(x,I\setminus J')
	+x^\delta W_{n+1,r-2}(x,x,I)\notag                                                                                                               \\
	                                   & +Q_s\partial_x\bigl(x^\delta W_{n,r-1}(x,I)\bigr)+\chi_{n,r}(I)\notag                                       \\
	                                   & +\sum_{z\in I}\partial_z\frac{x^\delta W_{n-1,r}(x,I\setminus z)-z^\delta W_{n-1,r}(z,I\setminus z)}{x-z} .
	\label{eq:all-loop}
\end{align}
The prime omits the two terms involving the planar one-point function, which have been absorbed on the left; negative-index rows vanish. The $x$-independent term is the \emph{accessory} $\chi_{n,r}(I)=(1+\delta)[x^{-2}]W_{n,r}(x,I)$. For $n=1$ it is $(1+\delta)a_r$, an unknown fixed by the period normalization below. For $n\ge2$ the coupling insertion \eqref{eq:linear-insert} (respectively its weighted analogue in Appendix~\ref{app:h2-coupling}) and symmetry of the actual cumulants give
\begin{equation}
	\chi_{n,r}(I)=-c_F\,\mathscr V_\varphi W_{n-1,r}(I),\qquad n\ge2 .
	\label{eq:all-accessory}
\end{equation}
For $\delta=0$, \eqref{eq:all-loop} is the expansion of \eqref{eq:inserted-source}; for $\delta=1$ it is the expansion of \eqref{eq:h2-weighted-loop}, where the weighted contact follows from $[x/(x-\lambda)-z/(z-\lambda)]/(x-z)=-\lambda/((x-\lambda)(z-\lambda))$ and $x(2R_0-2(x^2+\kappa x+n)/x)=-2y$. Every nonconstant term on the right of \eqref{eq:all-loop} has smaller complexity $n+r-2$.

The unstable seeds are, for both sources,
\begin{equation}
	R_1=-\frac{Q_sP'}{4P},\qquad
	W_{2,0}(x,z)\,\dd x\,\dd z=B_A(x,z)-\frac{\dd x\,\dd z}{(x-z)^2},
	\label{eq:sg-seeds}
\end{equation}
where $B_A$ is the $A$-normalized fundamental bidifferential. Write $P=x^4+2kx^3+\cdots$ with $k=0$ or $\kappa$, put $d=x-z$, and use $\rho$ from Table~\ref{tab:sg-data}. In both cases
\begin{equation}
	W_{2,0}(x,z)=\frac{P(z)+P'(z)d/2+(z^2+kz-\rho)d^2-y(x)y(z)}
	{2y(x)y(z)d^2}.\label{eq:quartic-cylinder}
\end{equation}
Indeed its polynomial numerator before the subtraction of $y(x)y(z)$ is symmetric by expansion. In the $x$ variable the polynomial divided by $d^2$ differs from $x^2+kx-\rho$ by $-y(x)\partial_x(y(x)/d)$: this follows by expanding $P(x)$ about $z$. Its $A$ period after division by $y(x)$ therefore vanishes by the definition of $\rho$; the bare $d^{-2}$ term is exact as well. At $x=z$ the physical-sheet singularity is removable, while the conjugate-sheet principal part is $-d^{-2}$. In the local square-root coordinates at the branch points this is the normalized fundamental bidifferential after adding the bare term, as in \eqref{eq:sg-seeds}. The compact $A$-period of $R\,\dd x$ is $2\pi i(J_1-\eps Q_s/2)$; the periods of all higher one-point rows and of every inserted row vanish, because integration on a fixed circle about the first centre selects the deterministic occupation. For $\delta=1$ the stable rows are regular at the two points over $x=0$: the planar one-point function, which has the puncture pole, never enters a stable product, and no division by $x$ occurs.

\subsection{Rationality, residues and coincidence}
At each filling degree the saddle expansion gives functions on one
sheet. To integrate along the dual cycle we need a single meromorphic
representative on the whole curve. In particular, cancellation of a
pole when two points coincide on one sheet says nothing about the
pole when they lie on opposite sheets.

\begin{lemma}[Rational inserted hierarchy]\label{lem:all-hierarchy}\label{lem:h2-hierarchy}
	Assume \ref{hyp:odd}. Each $W_{n,r}$, other than the unstable seeds, has a rational representative polynomial in $S$ with coefficients in
	\begin{equation}
		\Q[\text{curve parameters},Q_s,\D^{-1},x_i,x_i^{-\delta},y_i^{\pm1},(x_i-x_j)^{-1}],\qquad y_i^2=P(x_i).
		\label{eq:all-ring}
	\end{equation}
	It represents the actual cumulant in the marked filling germ. Stable rows are symmetric, have removable same-sheet diagonals, have zero residues in every variable, and for $\delta=1$ are regular over $x=0$. A stable row is $O(x^{-2})$ when one variable tends to infinity with the others fixed, and $O(X^{\delta-2})$ for a cluster $x_i=X+d_i$ escaping with fixed offsets away from conjugate diagonals. At stable one-point order the even rows are anti-invariant under the sheet involution, and the odd rows are exact rational differentials. The de Rham coefficients of $R_r\,\dd x$ lie in $\Q[\text{curve parameters},S,Q_s,\D^{-1}]$.
\end{lemma}
\begin{proof}
	\emph{Step 1 (the induction).} We spell out the induction, since rationality and residue-freeness must not be assumed in order to define the period normalizer. The connected estimate in Appendix~\ref{app:chiralproofs} constructs the source rows in the joint formal filling completion for both measures. The seeds are \eqref{eq:sg-seeds}; their properties were listed above. This also establishes the planar period convention used below.

	\emph{Step 2 (multipoint rows).} For $n\ge2$ division by $\mathsf y_\delta$ in \eqref{eq:all-loop} constructs the representative, with no period inversion. The derivative $\mathscr V_\varphi$ in \eqref{eq:all-accessory} includes motion of the marked $S$ and acts on $y_i$ by differentiating $y_i^2=P(x_i)$. Same-sheet diagonal restrictions of earlier rows introduce only powers of $y_i^{-1}$ (expand $y_j$ in $x_j-x_i$ before restricting). After constructing a new row, the identity with the actual source follows coefficientwise, because $y$ is invertible in the formal ring away from the saddle centers. Symmetry and removability of same-sheet diagonals then lift from the actual source by Lemma~\ref{lem:all-mono}, applied to differences or polar coefficients on the diagonals. The absence of poles along these divisors also gives regularity at their intersections away from the branch points, since the product of smooth curves is normal. Thus subsequent restrictions of lower rows are justified.

	\emph{Step 3 (parity and decay).} For an odd one-point row the accessory vanishes by \ref{hyp:odd}. For an even row we first construct its forcing with $a_r=0$. The simultaneous sheet sign of each stable row is $(-1)^{n+r}$; this follows termwise in \eqref{eq:all-loop} from the seeds, since differentiation in a parameter or an external coordinate preserves simultaneous parity, and division by $y$ reverses it. At an even step the $x$-independent accessory has the required parity after division. The exception is $R_0$, whose polynomial part has been absorbed in the recursion. In particular the even one-point forcing divided by $\mathsf y_\delta$, viewed as a differential, is anti-invariant and has no branch-point residue.

	For the decay, $R_1$ is $O(x^{-1})$ and $W_{2,0}$ is bounded in fixed-offset joint-infinity charts away from the conjugate diagonal and $O(x^{-4})$ on the same-sheet diagonal, since the fundamental and bare forms have regular difference in $1/x$. Inductively the right side of \eqref{eq:all-loop} is $O(X^{\delta})$ when its active variable belongs to an escaping cluster with fixed offsets: the weight $x^\delta$ costs $\delta$ powers, derivatives and divided differences preserve the bound on enlarged offset discs, and regular coincidence is obtained by Cauchy extraction on such discs. For a single escaping variable with fixed spectators, the planar covariance has order $-2$ and a contact differentiates a bounded difference, so the forcing is $O(1)$. Division by $\mathsf y_\delta=O(x^2)$ gives the two asserted bounds. Parameter derivatives of the rational representatives preserve them, since they hold on an open set of parameters. For a one-point forcing the accessory is independent of $x$; for a multipoint forcing it is a lower row. Symmetry permits any variable in the cluster to be active. This proves the bounds simultaneously with the induction. No period of a possibly third-kind even one-point forcing is used in deriving them. For $\delta=1$ the cluster bound is sharp: for $x,z$ on opposite sheets with $x-z=d\ne0$ fixed, $W_{2,0}=-d^{-2}+O(x^{-4})$, and $Q_s\partial_x(xW_{2,0})$ gives $Q_sx/(y(x)d^3)+O(x^{-2})$ in $W_{2,1}$.

	\emph{Step 4 (even one-point rows).} Write the row as
	$(1+\delta)R_r\,\dd x=(F+(1+\delta)a_r)\omega$ and reduce
	$F\omega$, which is second kind by Step~3. For a numerator
	$A\,\dd x/(P^h y)$ choose $I P'\equiv\D\pmod P$ and set
	$\Theta=-(AI\bmod P)/((h-\tfrac12)\D)$. Subtract
	$\dd(\Theta/y^{2h-1})$: its numerator in the same denominator is
	$\Theta'P-(h-\tfrac12)\Theta P'$, congruent to $A$ modulo $P$.
	This lowers $h$ by one. The resultant adjugate of $P,P'$ supplies
	$I$, since their resultant is $256\D$; no vertical parameter
	denominator is introduced. Removing large polynomial powers with
	$\dd(x^jy)$ leaves $c_0\omega+c_1x\,\omega+c_2\eta_\delta$;
	the infinity residues force $c_1=0$. The normalized period of
	$F\omega$ is $c_0+\rho c_2$ (see \eqref{eq:all-C}). Hence
	$(1+\delta)a_r=-(c_0+\rho c_2)$ is the unique accessory giving
	the source period, since $\Omega_A\ne0$.

	\emph{Step 5 (odd one-point rows).} An odd stable row is invariant under the sheet involution. It descends to a rational differential on the $x$-sphere, with possible residues only at the four branch values $r_i$ (Step~3 excludes infinity, and for $\delta=1$ the points over $0$ are regular). Let $a_i(S)$ be its residue at $r_i$. Project a representative of the first cut $A$ to a loop enclosing $r_1,r_2$ once. Its actual period is zero, so the residue theorem gives $a_1(S_A)+a_2(S_A)=0$.

	There are two uses of continuation here. First \emph{keep the roots
		labelled}. Over the finite root extension each $a_i(S)$ is a polynomial
	in $S$. A power of a pure braid about a collision that intersects $A$
	fixes the coefficients but carries $A$ through infinitely many
	projective markings (Lemma~\ref{lem:all-mono}). The period determinant
	separates their values of $S_A$. Thus it is the polynomial
	$a_1(S)+a_2(S)$, not just its value in the original cut, that vanishes.

	Now \emph{exchange the labels}. For the depressed quartic a half twist
	of two roots can be followed with the roots translated to keep their
	sum zero. For the punctured quartic choose the arc of the half twist
	in a disk avoiding zero and the two remaining roots. There is a single
	branch of $\log x$ on this disk; the sum of the two logarithms returns
	to itself after the exchange. Hence the square root $n$ of the product
	of all four roots also returns to itself. Such exchanges in the
	parameter family carry the polynomial identity to every pair
	$a_i+a_j=0$. In particular
	$2a_1=(a_1+a_2)+(a_1+a_3)-(a_2+a_3)=0$, and all four residues
	vanish. Partial fractions now give a rational primitive on the
	sphere. The exceptional seed $R_1\,\dd x=-Q_s\,\dd\log P/4$ has
	a nonzero cut period, so the first step does not apply to it.

	\emph{Step 6 (residues of multipoint rows).} For a stable multipoint row with $n\ge2$, take a residue in a spectator variable in \eqref{eq:all-loop}, leaving the other points generic. Products put that variable in one lower factor only. The contact with that spectator is an exact derivative in its coordinate; the other contacts and parameter derivatives preserve vanishing of residues of the lower forms. In the exceptional term with $R_1$ (one insertion at order one), the accessory and contact are exact derivatives, and its occurrence in a split is in the active coordinate only. In a diagonal restriction in two active slots, coinciding spectator poles are enclosed by a single local contour before the restriction, and the sum of their residues is zero. This proves residue-freeness in each spectator slot. Symmetry already lifted from the formal source proves it in the active slot. These steps close the residue and rationality induction. The assertions about the de Rham coefficients of the one-point rows follow from the same reductions.
\end{proof}

\subsection{Interchanging stable period contractions}
\begin{lemma}[Interchange of periods]\label{lem:all-interchange}\label{rem:interchange}
	Fix generic spectators and let $\alpha$ be a stable two-slot differential. Away from branch points (and, for $\delta=1$, the points over $0$) its only moving polar graph is the conjugate diagonal, with local equation $x=z$ in base coordinates on the two sheets; write its polar part as $\sum_{j=2}^m a_j(z)(x-z)^{-j}\dd x\,\dd z$ (there is no $j=1$ term, by residue-freeness). Put
	\[
		\kappa_0(z)=\sum_{j=2}^m\frac{(-1)^ja_j^{(j-2)}(z)}{(j-1)!}.
	\]
	Then $\kappa_0=0$. Consequently, near each point of the graph $\alpha=\dd_x\dd_zG+\alpha_{\rm reg}$ with $G$ meromorphic and $\alpha_{\rm reg}$ regular, and the iterated periods of $\alpha$ over compact cycles in the two slots can be taken in either order, even when the cycles intersect.
\end{lemma}
\begin{proof}
	The graph is parametrized by a point of the connected double cover
	and its conjugate. Removing the branch points, infinities and finitely
	many puncture and spectator positions leaves it connected. The Laurent
	coefficients agree on overlaps since we use the same base coordinate
	throughout. The polar primitive in $x$ is $\mathcal B=\sum_j a_j(z)(x-z)^{1-j}\dd z/(1-j)$, and $\kappa_0$, evaluated at $x$, is $\Res_{z=x}\mathcal B$. Its derivative is the $z$-residue of $\alpha$ along the graph, which is zero, so $\kappa_0$ is constant.

	To find the constant, use $x-z$ as the integration variable on
	$|x-z|=\rho_0$ near infinity. The cluster bound of
	Lemma~\ref{lem:all-hierarchy} is $O(|z|^{\delta-2})$ uniformly on
	this circle as $z$ varies over a disc of fixed radius about any
	sufficiently large centre. Cauchy extraction on the circle gives
	the same bound for $a_j$ on the disc, and Cauchy's estimates give
	it for each required derivative at the centre. Thus $\kappa_0=0$.
	Now $\mathcal B$ has a meromorphic primitive in $z$, which gives $G$.
	For instance, with polar coefficients $a,b,c$ of orders $4,3,2$ one finds $G=-\tfrac a6(x-z)^{-2}+(\tfrac{a'}6-\tfrac b2)(x-z)^{-1}$ exactly when $\kappa_0=c-b'/2+a''/6=0$.

	Choose compact representatives avoiding the fixed poles and meeting transversely after applying the sheet involution to one contour. There are finitely many intersections with the polar graph. In a small product neighbourhood of each intersection subtract $\dd_x\dd_z(\chi G)$, with $\chi$ a smooth cutoff supported there and equal to one near the intersection. Here $\dd_x,\dd_z$ are the exterior derivatives in the two surface variables. The remainder is smooth near the product of contours and closed in each slot, so its iterated integrals agree by Fubini. For the original meromorphic form, a small detour of the inner contour leaves its period unchanged by residue-freeness. Off the finitely many crossing parameters the inner period equals that of the smooth remainder; at a crossing define it by the detour, which gives the same continuous extension. On the detour the subtracted term integrates to zero by exactness in the inner slot. The integral of the smooth remainder tends to its ordinary integral as the detour shrinks. This gives the same value in either order.

	The planar covariance has $a_2=-1$ and $a_{j>2}=0$, hence $\kappa_0=-1$: its double primitive is logarithmic, which is why it is excluded and treated through its explicit bare term.
	Indeed, put $B'=A^\vee$ and $\rho=E_A/\Omega_A$ on the marked
	section. By \eqref{eq:quartic-cylinder} the inner $B'$ period is
	$(E_{B'}-\rho\Omega_{B'})\omega/2$, whereas the inner $A$ period
	vanishes. With the orientation of Lemma~\ref{lem:all-mono} this gives
	\[
		\oint_A\oint_{B'} W_{2,0}=2\pi i,\qquad
		\oint_{B'}\oint_A W_{2,0}=0 .
	\]
	Multiplication of the first result by
	$(-\Omega_A/(4\pi i))/\Omega_A$ gives the normalized value $-1/2$.
\end{proof}

The local interchange criterion in this proof does not use a loop
equation: second-kind poles in both slots and zero residue of the
first primitive along the moving polar graph suffice, with the compact
contours transverse there and avoiding the fixed poles. Residue-freeness
of the differential \emph{alone} does not suffice, as the cylinder
shows. The joint decay estimate is where the two ensembles enter: it
verifies the extra condition for every stable row.

\begin{lemma}[Compatibility of the finite period operations]\label{lem:finite-period-operations}
	In the smooth marked charts used in Lemmas~\ref{lem:all-filling}, \ref{lem:all-cutting} and~\ref{lem:all-weber}, the following operations on each fixed labelled coefficient are compatible: differentiation in free variables and in the locally transported parameters, regular same-sheet coincidence of free slots, and contraction of one or two new slots over the transported dual cycle. For intersecting compact cycles use the stable interchange of Lemma~\ref{lem:all-interchange}, and treat the planar covariance by its explicitly retained bare term. In particular the operations used in the linearized inserted equations can be compared before taking the required regular coincidence jets.
\end{lemma}
\begin{proof}
	Work locally in a smooth marked family, at generic distinct external positions first. The fixed poles of a meromorphic slot are branch points, punctures if present, and the conjugate positions of the other slots; the ordinary diagonal is removable for the cumulants. To specialize a prescribed finite set of free variables to same-sheet coincidences away from these fixed poles, choose small coordinate disks about their distinct target positions and their conjugates. Make the disks pairwise disjoint except for slots to be identified. Represent the compact cycles by paths avoiding their closures and the fixed poles. For a single contracted slot, one compact contour then works for the entire product of the free disks and a small parameter neighborhood: no free-bound polar graph meets it. On that product the pole-cleared integrands and their required ordinary-diagonal Taylor quotients are holomorphic in the free variables and parameters, including the same-sheet restrictions. This follows from the removable jets of the hierarchy and holomorphic division in a local coordinate; no restriction to a conjugate diagonal is made. The compact contour supplies a uniform bound on smaller disks by Cauchy's formula. Integration, differentiation and evaluation of the regular Taylor jets hence commute. If a contact is an exact derivative in the integrated variable, its integral is zero on that closed contour. For a normalized contraction, also differentiate the normalizing period; this is precisely the connection term in $C(D\alpha)=(D-k)C\alpha$.

	For two new dual slots in the cutting calculation take two nearby translates of the same lifted projected contour about the two branch points defining the dual class, with disjoint projected annuli. Such contours exist on the initial two-cut marked chart: the lift over an annulus surrounding two branch points has two separate sheets. They remain separated from one another and their conjugates, and avoid all the free disks. The same holds in a small transported parameter neighborhood. Their periods are unchanged by these deformations, since the stable moving poles have zero residues; for the planar covariance the bare double pole and its known period are retained separately. The resulting compact double integral has the same local holomorphy and finite-jet compatibility. The construction is local on the initial marking; continued identities are identities of meromorphic representatives, so no global choice of disjoint paths on the discriminant complement is needed.

	When comparing the $A$-normalization with a dual contraction, the
	two cycles can have nonzero intersection and we do not choose disjoint
	representatives. For example, consider a stable form integrated in
	one slot over $A$ and in another over $A^\vee$, with two further
	free positions tending to the same ordinary point. Keep the free
	positions distinct first. At an intersection of the integrated
	slots the meromorphic double primitive of Lemma~\ref{lem:all-interchange}
	allows the periods to be exchanged. Now both orders give the same
	holomorphic function of the free positions on their disks: the
	poles involving a free position stay off either contour. Its
	diagonal value and derivatives therefore agree. Reversing these
	steps without regularity would amount to taking a diagonal value
	of a polar term before it has been cancelled.

	These arguments cover the labelled operations used below: one
	contraction, two separated dual contractions, and the exchange of a
	stable cut with a dual period at distinct free positions. A finite
	expression is reduced to these cases by fixing the relevant contours
	for the whole coefficient identity before expanding it; the exchange
	is not applied to individual summands of a partially contracted
	expression. The explicit planar kernel period is retained at an
	unstable pair. Holomorphic Taylor division precedes every regular
	coincidence; no conjugate diagonal is restricted.
\end{proof}

\subsection{Filling insertion and the polarization equation}
For a residue-free differential $\alpha\equiv c_0\omega+c_2\eta_\delta$ modulo exact forms set
\begin{equation}
	\rho=-2S-\ell_\delta/6,\qquad \Lambda_\rho\alpha=c_0+\rho c_2,\qquad C\alpha=-c_2.
	\label{eq:all-C}
\end{equation}
The algebraic contraction $C$ is independent of $S$ at fixed curve parameters. In a normalized slot, $\Lambda_\rho\alpha=0$, the period determinant gives
\begin{equation}
	C\alpha|_{S_A}=-\frac{\Omega_A}{4\pi i}\oint_{A^\vee}\alpha|_{S_A}.
	\label{eq:all-C-period}
\end{equation}
All such contractions of multiforms can be defined over the field of the other spectral points: residue-free meromorphic forms represent classes of the compact algebraic de Rham cohomology, with basis $\omega,\eta_\delta$ by their nonzero period determinant. In particular the contraction has rational coefficients polynomial in $S$. Parameter derivatives of normalized forms give $C(D\alpha)=(D-k)C\alpha$, by differentiating \eqref{eq:all-C-period} on transported cycles and lifting by Lemma~\ref{lem:all-mono}. Here $D$ and $k$ are the lift and connection \eqref{eq:lift} in the Coulomb coordinate $u_\delta$. Differentiation at fixed external coordinates is the indicated Gauss--Manin operation on their meromorphic representatives. Derivatives of the logarithmic seed have zero residues and are exact.

Three identities below compare two candidates for the same derivative of the source. They all close by the following uniqueness statement for the linearized hierarchy.

\begin{lemma}[Linearized uniqueness]\label{lem:all-linear}
	Let $E_{n,r}(x,I)$, $n\ge1$, $r\ge0$, be formal differentials in the joint filling completion, symmetric in the spectators $I$, vanishing at $(n,r)=(1,0),(1,1),(2,0)$, and satisfying for every stable index the linearization of \eqref{eq:all-loop} at the actual source,
	\begin{align}
		\mathsf y_\delta(x)E_{n,r}(x,I)={} & x^\delta\sum_{a+b=r,\,J'\subset I}'\bigl(
		E_{|J'|+1,a}(x,J')W_{n-|J'|,b}(x,I\setminus J')\notag                                                                                          \\
		                                   & \hspace{25mm}+W_{|J'|+1,a}(x,J')E_{n-|J'|,b}(x,I\setminus J')\bigr)\notag                                 \\
		                                   & +Q_s\partial_x\bigl(x^\delta E_{n,r-1}\bigr)+x^\delta E_{n+1,r-2}(x,x,I)\notag                            \\
		                                   & +\sum_{z\in I}\partial_z\frac{x^\delta E_{n-1,r}(x,I\setminus z)-z^\delta E_{n-1,r}(z,I\setminus z)}{x-z}
		+a_{n,r}(I).\label{eq:all-defect-row}
	\end{align}
	with constants $a_{n,r}(I)$ independent of $x$. The prime deletes the planar one-point factors already absorbed on the left. Suppose that in each row a linear functional $N$ on the active slot with $N(\omega)\ne0$ annihilates $E_{n,r}$ (the $A$-period on the marked section, or $\Lambda_\rho$ in independent $S$). Then $E=0$.
\end{lemma}
\begin{proof}
	Induct on $n+r-2$. In every split on the right the complexities sum to $n+r-3$, and the derivative, diagonal and divided-difference terms have complexity $n+r-3$ as well. With the lower rows zero the right side is $a_{n,r}(I)$, so $E_{n,r}=a_{n,r}(I)\,\omega/(1+\delta)$, and $N(E_{n,r})=0$ forces $a_{n,r}=0$.
\end{proof}

\begin{lemma}[Filling insertion]\label{lem:all-filling}
	At fixed $J=J_1+J_2$ and fixed remaining couplings, the actual cumulants satisfy
	\begin{equation}
		\partial_{J_1} W_{n,r}(\mathbf x)=\oint_{A^\vee} W_{n+1,r}(\mathbf x,z)\dd z,
		\qquad C_z W_{n+1,r}=c_F\,D W_{n,r}.
		\label{eq:all-fill}
	\end{equation}
	The second identity holds in independent $S$. For $R_0$ the formula is read using $DR_0=-1/(2c_Fy)$.
\end{lemma}
\begin{proof}
	Let $E_{n,r}$ be the fixed-$J$ filling derivative minus the dual-period insertion in \eqref{eq:all-fill}, in coefficient notation with the differentials suppressed. For $q(x)=E_{1,0}(x)$ the two terms coincide: combine $\partial_{u_\delta}R_0=-1/(2c_F y)$ with $\partial_{u_\delta}J_1=-\Omega_A/(4\pi i c_F)$. This gives $2\pi i/(\Omega_A y)$, the dual period of $B_A$ in its second slot, and the bare term of \eqref{eq:sg-seeds} is exact.

	For the other two initial cases, apply the two operations to the unlinearized equations \eqref{eq:inserted-source} and \eqref{eq:h2-weighted-loop} and subtract. Write
	$\mathcal D_w f=\partial_w((x^\delta f(x)-w^\delta f(w))/(x-w))$.
	The explicit force and total filling are fixed. A contact with the new integrated label is an exact differential in that label. At half order and at one planar insertion, respectively, the remaining terms are
	\begin{align*}
		\mathsf y_\delta E_{1,1}(x)
		 & =2x^\delta R_1(x)q(x)+Q_s\partial_x(x^\delta q(x))+a_{1,1}, \\
		\mathsf y_\delta E_{2,0}(x,w)
		 & =2x^\delta W_{2,0}(x,w)q(x)+\mathcal D_w q+a_{2,0}(w),
	\end{align*}
	where each $a$ is independent of $x$. Since $q=0$, each defect in its active slot is a multiple of $\dd x/y$. Its $A$-period vanishes. On the derivative side the half-order period is constant and the cylinder period is zero. On the insertion side both integrands, $W_{2,1}$ and $W_{3,0}$, are stable, so Lemma~\ref{lem:all-interchange} allows the zero active $A$-period to be taken first. Since $\Omega_A\ne0$, both initial defects vanish.

	At stable indices the same subtraction gives \eqref{eq:all-defect-row}. Both operations distribute over split products, commute with regular coincidences and retain the existing spectator contacts by Lemma~\ref{lem:finite-period-operations}. The contact with the new label again integrates to zero. The differences of the accessories are independent of $x$, and the active $A$-periods vanish by fixed occupation and stable interchange. Lemma~\ref{lem:all-linear} now gives $E_{n,r}=0$ at every index. Contracting \eqref{eq:all-fill} on the marked section using \eqref{eq:all-C-period} and $\partial_{u_\delta}J_1$ gives the second identity there. Lemma~\ref{lem:all-mono} lifts it to independent $S$.
\end{proof}

\begin{lemma}[Polarization cutting]\label{lem:all-cutting}\label{lem:h2-cutting}
	For $\mathcal K_r=C(R_r\,\dd x)$, $r\ge2$, and $\mathcal K=\sum_{r\ge2}\eps^r \mathcal K_r$, the actual resolvent obeys
	\begin{equation}
		\partial_S R=2c_F^2\,\eps^2(D-k)DR+4c_F\,\mathcal KDR.
		\label{eq:all-cut-R}
	\end{equation}
	In particular, $\mathcal K_{2b+1}=0$ for $b\ge1$, $\mathcal K_2=c_F\,j$ with $j$ the seed \eqref{eq:seed} of the corresponding curve, and for $r\ge3$
	\begin{equation}
		\partial_S\mathcal K_r=(D-2k)\left(2c_F^2(D-k)\mathcal K_{r-2}+2c_F\!\!\sum_{\substack{a+b=r\\a,b\ge2}}\mathcal K_a\mathcal K_b\right),
		\label{eq:all-cut-K}
	\end{equation}\label{eq:h2-contracted}%
	where $\mathcal K_1=0$ in this formula.
\end{lemma}
\begin{proof}
	\emph{Step 1 (labeled sources).} We give the labeled-source calculation to distinguish the normalization of the polarization derivative from that of a potential derivative. Introduce arbitrarily many distinct formal source labels (each differentiated at most once) as in \eqref{eq:inserted-source} or \eqref{eq:h2-weighted-loop}, and work at each finite multi-index of source derivatives at zero. Write $R_s$ for this array of jets, $\delta_x$ for insertion of a new label at $x$, and $\mathscr C$ for insertion followed by $C$ in that new slot. The coefficient curve and $C$ in this jet algebra are undeformed; $\delta_x$ acts by adding a label, not by differentiating the coefficient curve. Use $A_s=C_{\rm act}R_s$ with the unsourced $R_0,\eps R_1$ omitted, so that $A_0=\mathcal K$. By symmetry, $\delta_x A_s=\mathscr C R_s(x)$ (including the planar covariance). On marked sections contractions are normalized transported dual periods times the factor in \eqref{eq:all-C-period}; with distinct labels their coefficientwise operations commute with external derivatives and regular restrictions as in Lemma~\ref{lem:finite-period-operations}. Identities of rational expressions extend by Lemma~\ref{lem:all-mono}.

	\emph{Step 2 (the linearized equation).} Denote by $\mathcal L_s$ the linearization of the source loop equation in the resolvent, excluding the unknown $x$-independent accessory. For $\delta=0$,
	\begin{align*}
		\mathcal L_s F={} & (2R_s-V')F+\eps Q_s\partial_xF+\eps^2\delta_x F
		+\sum_i s_i\partial_{z_i}\frac{F(x)-F(z_i)}{x-z_i},\qquad V'=x^2+t/2;
	\end{align*}
	for $\delta=1$ the quadratic and covariance terms acquire the factor $x$, $\eps Q_s\partial_x$ becomes $\eps Q_s\partial_x x$, and the contact numerator becomes $xF(x)-z_iF(z_i)$. Here the terms are understood as jet operations, so in the last term an already present source label is a spectator, not a new insertion in $F$. The coefficient of $\eps^2$ is the coincidence of one new label. Differentiate the source equation once or twice with new distinct labels and contract them. The only extra explicit contacts are total derivatives in the corresponding new label; after contracting another label they are still total derivatives, since contours may first be chosen off the external positions and transported locally. For the twice-contracted equation choose parallel translates of the dual cycle in the elliptic uniformization, disjoint from each other and from each other's images under the sheet involution, and avoiding the finitely many fixed poles. The residue-free periods are unchanged. In applying the contracted equation we use the marked dual-period integral as a linear operator on each term, rather than applying the normalized formula for $C$ to individual, possibly unnormalized, summands. The contact integrations can then be performed in either order on these disjoint contours, before any coincidence is taken. Products of insertions in distinct factors separate under contraction. Thus, writing $\equiv_x$ for equality modulo $x$-independent accessory terms, the exact product rule gives
	\begin{align*}
		\mathcal L_s(\mathscr C R_s)    & \equiv_x0,                                \\
		\mathcal L_s(\mathscr C^2 R_s)  & \equiv_x-2x^\delta(\mathscr C R_s)^2,     \\
		\mathcal L_s(A_s\mathscr C R_s) & \equiv_x\eps^2x^\delta(\mathscr C R_s)^2,
	\end{align*}
	the factor $x^\delta$ being common to the quadratic and covariance terms. In the last line $A_s$ is independent of the active $x$; the only nontrivial product term comes from $\eps^2\delta_x A_s$. The explicit contact operator factors past $A_s$: in the coefficient of a product of distinct source labels, a term carrying $s_i$ explicitly has all its other factors independent of label $i$. Thus the $z_i$ derivative acts only on the indicated divided difference, not on a factor depending on that source position. These equalities retain the accessory as an unknown constant, rather than incorrectly setting its derivative to zero.

	\emph{Step 3 (normalization and uniqueness).} Consequently $H_s=-\eps^2\mathscr C^2 R_s-2A_s\mathscr C R_s$ satisfies the same linearized equation modulo the accessory as $\partial_\rho R_s$; the original source equation has no explicit $\rho$ dependence. The normalizations are as follows. At fixed curve parameters, $\partial_\rho\Lambda_\rho=-C$ on residue-free forms. Hence $\Lambda_\rho\partial_\rho R_s=A_s$; the two omitted unsourced seeds are independent of $\rho$ and their derivatives vanish. By \eqref{eq:all-fill}, $\mathscr C R_s=c_FDR_s$, so its active normalized period is $-1/2$ at unsourced planar order and zero for all other rows. In addition
	\begin{equation*}
		\mathscr C^2 R_s=c_F^2(D-k)DR_s.
	\end{equation*}
	Indeed, keep the dual translates separated and apply \eqref{eq:all-fill}
	in the first new slot while the other label is still free. In that
	remaining slot the correlator \emph{before} differentiation has zero
	$A$-period, even for the planar cylinder. Thus \eqref{eq:all-C-period}
	gives $c_F(D-k)\mathscr C R_s$ for the second contraction.

	Only now take the active normalized period. On the marked section,
	for any second-kind form $\alpha$, normalized or not,
	\[
		D(\Lambda_\rho\alpha)
		=D\left(\Omega_A^{-1}\oint_A\alpha\right)
		=\Lambda_\rho((D-k)\alpha),\qquad k=D\log\Omega_A .
	\]
	For $\alpha=DR_s$ this derivative vanishes:
	$\Lambda_\rho DR_s$ is zero except for the constant planar value
	$-1/(2c_F)$. No exchange of three intersecting contours is needed.
	It follows that $\Lambda_\rho H_s=A_s$. The difference $\partial_\rho R_s-H_s$ solves the linearized normalized hierarchy with zero period. Its coefficients $E_{n,r}$, the $\eps^r$ coefficient with $n-1$ external labels of $\partial_\rho R_s-H_s$, form a family as in Lemma~\ref{lem:all-linear}, with zero active normalized period. The half-order defect is zero because the half seed has no polarization dependence. At $(n,r)=(2,0)$ the direct identity is $\partial_\rho W_{2,0}=-1/(2y(x)y(z))$: both $C$ contractions of the planar covariance and the planar $C$-insertion carry $-\omega/2$, giving exactly this coefficient of $-2A_s\mathscr C R_s$. Lemma~\ref{lem:all-linear} therefore gives $E=0$, without identifying any accessory before its normalization. Setting all sources to zero and using $\partial_S=-2\partial_\rho$ proves \eqref{eq:all-cut-R}.

	\emph{Step 4 (the contracted equation).} For a normalized form
	$\alpha$, $C(D\alpha)=(D-k)C\alpha$; its derivative is again
	normalized, so $C((D-k)D\alpha)=(D-2k)(D-k)C\alpha$.
	The planar derivative $DR_0\,\dd x=-\omega/(2c_F)$ is
	\emph{not} normalized. Its contraction vanishes in the quadratic
	term, but the term with $\eps^2$ differentiates it once more.
	Since $\Lambda_\rho D\omega=k=\mathfrak a_u S-\mathfrak b_u/2$
	and $\rho=-2S-\ell_\delta/6$, comparison of the coefficients of
	$\rho$ gives $C(D\omega)=\mathfrak a_u/2$. Thus the planar
	contribution is $-c_F\mathfrak a_u/2=\partial_S(c_Fj)$, only
	at $r=2$. This determines the slope of $\mathcal K_2$, not its
	constant term.

	The Coulomb derivative of the logarithmic seed is exact, and the
	stable odd contractions vanish by Lemma~\ref{lem:all-hierarchy}.
	In the quadratic term symmetry gives
	$\sum\mathcal K_a(D-k)\mathcal K_b
		=\tfrac12(D-2k)\sum\mathcal K_a\mathcal K_b$, proving
	\eqref{eq:all-cut-K} at $r\ge3$.

	To determine the \emph{whole} seed, put $w=\partial_{u_\delta}P=x^\delta$
	and take primes in $x$. In the order-two row the accessory in
	$R_2\,\dd x$ is $a_2\omega$, killed by $C$. Insert $R_1$ and the
	diagonal of \eqref{eq:quartic-cylinder} into
	$w(R_1^2+W_{2,0}(x,x))+Q_s(wR_1)'$. Modulo exact forms and
	multiples of $\omega$ the result is
	\[
		(1+\delta)R_2\,\dd x\equiv\frac{N}{P}\omega,\qquad
		N=wS-\frac{1+Q_s^2}{24}\,wP''
		+\frac{1-Q_s^2}{24}\,w'P'.
	\]
	Indeed $\dd(wP'/y^3)$ replaces $w(P')^2/P^2$ by
	$2(wP')'/(3P)$ in the coefficient of $\omega$, and
	$\eta_\delta=(P''/12-\ell_\delta/6)\omega$ in both rows of
	Table~\ref{tab:sg-data}.

	For a simple root $a$ write $p_a=P'(a)$. The form $N\omega/P$
	is regular at both infinities and has only double poles at the roots.
	In $x=a+z^2$, a local primitive of $\omega$ starts with
	$2z/\sqrt{p_a}$, and $N\omega/P$ starts with
	$2N(a)\,\dd z/(p_a^{3/2}z^2)$. The residue of their product
	is $4N(a)/p_a^2$. For $\eta_\delta$ the corresponding sum of
	residues is $2$, one from each infinity. The bilinear relation
	therefore gives $c_2=2\sum_a N(a)/p_a^2$ and $C=-c_2$.
	Applying this also to $D\omega=-w\omega/(2P)$ gives
	$\sum_a w(a)/p_a^2=\mathfrak a_u/2$. The residues of $w'/P$
	sum to zero, so $\sum_a w'(a)/p_a=0$. Finally
	$\partial_{u_\delta}a=-w(a)/p_a$; logarithmically differentiating
	$\Disc_xP=\prod_a p_a=256\D$ therefore gives
	$\partial_{u_\delta}\log\D=-\sum_a w(a)P''(a)/p_a^2$.
	Since $c_F=2/(1+\delta)$, the three sums give
	\[
		\frac{\mathcal K_2}{c_F}
		=-\frac{\mathfrak a_u S}{2}
		-\frac{1+Q_s^2}{24}\partial_{u_\delta}\log\D=j .
	\]
	This computation covers both quartics without using a source
	genus-one free energy.
\end{proof}

\subsection{The scalar dual period and its Weber reference}

The Gaussian reference rests on the genus-zero refined topological recursion of Kidwai and Osuga \cite{KO} and Osuga \cite{OsugaRTR}: their Weber free energy \cite[Thm.~4.6]{KO} and their genus-zero variational formula \cite[Prop.~2.11]{KO}, \cite[Thm.~3.5]{OsugaQtop}. We spell out the identification of their Weber differentials with the cumulants of the Gaussian $\beta$-ensemble because we need it at every stable index and in our normalization of the planar and half-order seeds. On curves of positive genus the corresponding refined statements are not available in general \cite{OsugaRTR}; for our two sources they are replaced by Lemmas~\ref{lem:all-filling} and~\ref{lem:all-cutting}.

\begin{lemma}[All-index identification on the Gaussian sphere]\label{lem:weber-all-indices}
	At fixed nonzero centred filling $T$, take $\mathsf D(x)^2=x^2-4T$ with $\mathsf D\sim x$ on the physical sheet, $y_{\rm W}=-\mathsf D/2$, and divisor parameter $\mu=0$. With $\mathcal Q=Q_s$, the normalized one-well Gaussian cumulants $W^{\rm W}_{n,r}\prod_i\dd x_i$ (except the uncentered planar resolvent) are the refined Weber differentials $\omega_{r/2,n}$ at every stable index $r+n-2>0$. The covariance and half-order seeds agree as well. In particular the stable one-point endpoint integral in source units is
	\begin{equation}\label{eq:weber-endpoint}
		\int_{\infty}^{0} W^{\rm W}_{1,2g}(x(z))\,\dd x(z)
		=(2-2g)b_g(\zeta)T^{1-2g},\qquad
		x=z+T/z,\quad g\ge2 .
	\end{equation}
	The genus-zero existence and variation theorems suffice for this equality.
\end{lemma}
\begin{proof}
	The Gaussian source has potential $x^2/2$ after translating and rescaling the saddle. Its derivative is linear, and its loop-equation accessory is the raw total occupation $\eps BN=T-\eps Q_s/2$. This is fixed even in the presence of spectral insertions, so it has no positive stable row and no differentiated accessory. Centering the one-point equation gives $W^{\rm W}_{1,1}\dd x=-Q_s\dd\log \mathsf D/2$; its covariance $W^{\rm W}_{2,0}\dd x\dd v$ is the fundamental sphere bidifferential minus $\dd x\dd v/(x-v)^2$, or equivalently the negative pullback of that bidifferential by the involution in one variable. These are the unstable data of \cite[Def.~2.4]{OsugaRTR} on this curve: the planar differential is $-\mathsf D\dd x/2$ and the additional divisor and compact-period terms in the half-order seed are zero. The source recursions for all positive complexities are exactly \eqref{eq:all-loop} with $\delta=0$, $\mathsf y_0=\mathsf D$ and $\chi_{n,r}=0$, not with the uncentered planar resolvent inserted in a stable product. In particular the cases $(n,r)=(1,2),(2,1),(3,0)$ are included.

	For the genus-zero refined recursion, use \cite[Thms.~2.8, 3.14, Eqs.~(2.19)--(2.23)]{OsugaRTR}. This covers every stable half-integral recursion index; the more restricted index range printed with \cite[Lem.~2.4, Eq.~(2.12)]{KO} need not be extended by assumption. On the sphere, with $p$ over $v$ and $p_0$ over $x$, the third-kind kernel in these equations is
	\[
		\eta^p(p_0)=\frac{\mathsf D(v)}{\mathsf D(x)(x-v)}\dd x .
	\]
	Indeed, the integral of $\dd z_0\dd z/(z_0-z)^2$ from $T/z$ to $z$ gives this expression after $x=z_0+T/z_0$, $v=z+T/z$. In (2.21) of \cite{OsugaRTR} the first term, divided by $-2\omega_{0,1}=\mathsf D\dd x$, gives the proper splits, the $r-2$ diagonal, the $Q_s$ derivative of the $r-1$ row, and the bare contact $W_{n-1,r}(x,I\setminus v)/(x-v)^2$ for each spectator $v$. The period correction in (2.23) is empty because the spectral genus is zero. Its contour integral has possible residues only at the chosen ordinary spectator lifts and the distinguished infinity. The stable Weber forms are regular at both infinities by \cite[Thm.~2.3]{KO}, while the half-order coefficient is $O(v^{-1})$ and the planar covariance with fixed spectator is $O(v^{-2})$. The split terms after removal of the planar factors, the derivative, the diagonal and the explicit contact thus make the stable recursion numerator divided by the planar differential regular at infinity, with vanishing residue after multiplication by $\eta^p$. For the diagonal term this uses the same-sheet regularity of the stable lower form at the infinity pair: the polar graph is the conjugate diagonal, disjoint from that pair of physical infinities. The planar covariance on its direct-subtracted diagonal is $O(v^{-4})$. Hence the infinity contributes no residue.

	At each ordinary spectator $v$, the lower forms are regular except for the explicit bare double contact. The contour correction is its residue: the kernel divided by the planar factor is $-\dd x/(\mathsf D(x)(x-v)\dd v)$, so the correction to the scalar coefficient is
	\[
		-\frac{1}{\mathsf D(x)}\partial_v\left(
		\frac{W_{n-1,r}(v,I\setminus v)}{x-v}\right).
	\]
	Together with the bare contact this is exactly
	\[
		\frac{1}{\mathsf D(x)}\partial_v\left(
		\frac{W_{n-1,r}(x,I\setminus v)-W_{n-1,r}(v,I\setminus v)}{x-v}\right).
	\]
	For $n=1$ both sums are empty and there is only the split, derivative and next-cumulant numerator. For $r=0$ or $1$ the terms with negative refinement index are absent; the unstable data just verified supply the boundary rows. This proves the equality of the two explicit recursions at every index, including the exceptional smallest positive complexities. Both have unique coefficients by division by $\mathsf D$ and induction in $n+r-2$. The coincidence used here is the regular same-sheet value (the planar bare double pole has already been subtracted). Thus the formal Gaussian source is identified with the genus-zero refined solution, not only with its spectral curve.

	The physical infinity $z=\infty$ has residue $-T$ for $y_{\rm W}\dd x$, while $z=0$ has residue $+T$. The orientation in \eqref{eq:weber-endpoint} is therefore the mass path in \cite[Prop.~2.11, Eq.~(2.37)]{KO}. At $\mu=0$ the Weber formula of \cite[Thm.~4.6]{KO} gives
	\[
		F_g^{\rm W}=\frac{B_{2,2g}(Q_s/2\mid B,-B^{-1})}{2g(2g-1)(2g-2)}T^{2-2g}.
	\]
	The double Bernoulli generating series is $w^2e^{Q_sw/2}/((e^{Bw}-1)(e^{-w/B}-1))=-K_B(w)$, so this is $b_g(\zeta)T^{2-2g}$. Differentiation at fixed $B$ proves \eqref{eq:weber-endpoint}. The stable differential is residue-free on the sphere, hence is $\dd G$ for a rational $G$ regular at $0,\infty$. The integral means $G(0)-G(\infty)$ along any path avoiding the branch poles, not an improper integral through them. For example, at $B=1$ the $w^4$ coefficient of $K_1(w)$ is $1/240$; the genus-two endpoint is $1/(120T^3)$ with this orientation.
\end{proof}

\begin{lemma}[Scalar filling identity]\label{lem:all-weber}\label{lem:h2-scalar-filling}
	For either source and every $g\ge2$, the restored scalar satisfies
	\begin{equation}
		\partial_{J_1} f_{2g}=\oint_{A^\vee}R_{2g}\,\dd x,\qquad
		\partial_{u_\delta} f_{2g}=c_F^{-1}\mathcal K_{2g}|_{S_A}.
		\label{eq:all-scalar-fill}
	\end{equation}\label{eq:all-weber}%
\end{lemma}
\begin{proof}
	\emph{Step 1 (a stiffness-independent defect).} We first show that $\partial_{J_1}f_{2g}-\oint_{A^\vee}R_{2g}\dd x$ is independent of a stiffness parameter at fixed fillings. For $\delta=0$ the stiffness is the coupling $t=-M^2/2$ itself. The coupling insertion gives $\partial_tf_r|_{J_i}=-a_r/2$ (Table~\ref{tab:sg-data}), and Lemma~\ref{lem:all-filling} and symmetry give for $r\ge4$ even
	\[
		\partial_{J_1}\partial_t f_r=-\tfrac12[x^{-2}]\oint_{A^\vee}W_{2,r}(x,z)\dd z
		=\oint_{A^\vee}\partial_t R_r(z)\dd z=\partial_t\oint_{A^\vee}R_r(z)\dd z.
	\]
	Here the coefficient-extraction circle at physical infinity is disjoint from the compact period contour; the last differentiation uses the locally transported marking.

	For $\delta=1$ fix $\kappa,n,T,J$ and use the potential $\lambda^{-2}U(x)-\eps Q_s\log x$, $U=x^2+2\kappa x+2n\log x$. Under $x=\lambda X$ it is the original model at $(\kappa/\lambda,n/\lambda^2)$ up to deterministic factors of order at most zero after centering, so the hierarchy and filling insertion apply for $\lambda\ne0$. Let $\mathcal I_U$ insert $U$: its polynomial part is read from infinity coefficients, and its logarithm through
	\[
		\log x-\log x_*=
		\int_\infty^0\left(\frac1{z-x}-\frac1{z-x_*}\right)\dd z
	\]
	along a path from physical infinity to the puncture. Near a fixed nonzero stiffness and mass, join the two cut arcs by an arc avoiding $0$ and the other branch points; a thin neighborhood of this tree avoids $0$, contains a representative of the dual cycle, and its exterior contains the path. The projected paths are disjoint, so neither diagonal between the period and insertion slots is met, and they stay fixed under small parameter variations while the cycles move by Gauss--Manin transport. Changing the representative around the puncture does not change periods, since the stable differential has zero residue there. For $x$ on the compact dual contour, $W_{2,2g}(x,z)\dd z$ is regular at $z=0$ and $O(z^{-2})$ at infinity, uniformly with parameter derivatives (Lemma~\ref{lem:all-hierarchy} and Cauchy estimates), and the one-point row obeys the same bounds. So the insertion integral has convergent tails, the two integrations commute, and the transported period may be differentiated. Reference subtraction and branch constants on the two saddle disks are deterministic at fixed occupations and vanish in a stable connected insertion. Differentiating the potential in the saddle density gives
	\[
		\partial_\lambda f_{2g}=2\lambda^{-3}\mathcal I_U R_{2g},
		\qquad
		\partial_\lambda R_{2g}=2\lambda^{-3}\mathcal I_U^{(z)}W_{2,2g}(x,z),
	\]
	and with Lemma~\ref{lem:all-filling} and covariance symmetry, $\partial_\lambda(\partial_T f_{2g}-\oint_{A^\vee}R_{2g}\dd x)=0$. On a disk about a center $a_i$, subtracting the resolvent at $a_i$ in the exterior path integral gives the Taylor series of $\log(1+(x-a_i)/a_i)$; the omitted disk constants multiply the deterministic occupations and cannot contribute at stable order.

	In both cases the defect is independent of stiffness at fixed fillings and fixed remaining parameters (in particular at fixed $U$ for $\delta=1$). We can thus evaluate it in the infinite-stiffness limit ($M\to\infty$, respectively $\lambda\to0$), in which the two wells become separate Gaussians.

	\emph{Step 2 (Gaussian specialization).} Let $\varepsilon_{\rm st}$ be the small stiffness parameter ($\varepsilon_{\rm st}=M^{-3/2}$ for $\delta=0$ and $\lambda$ for $\delta=1$), and use local Gaussian coordinates $\xi_i$ about the two centres $a_i$: for $\delta=0$, $x=M/2+M^{-1/2}\xi_1$ and $x=-M/2+iM^{-1/2}\xi_2$; for $\delta=1$, $x=a_i+\lambda\xi_i$. Each Gaussian covariance in these coordinates is positive in the algebraic moment convention; the second rotation is already included in the measure. Both nonquadratic potential vertices and cross-cut interaction vertices have positive $\varepsilon_{\rm st}$ degree, as does the logarithmic vertex for $\delta=1$, since the centers stay away from the puncture. The rescaled one-point differential at either cut therefore specializes coefficientwise in the centred filling expansion to the one-cut Gaussian resolvent differential. Inserted rows have the same property; the connected mixed-cut leading term is zero. To justify this specialization for the rational representatives, not just for each separate moment, use the joint period inverse and discriminant factorization at the two-empty-cut point (Lemma~\ref{lem:irreducible}). At fixed $J_i$, the rescaled polynomial and period ratio have Laurent expansions in $\varepsilon_{\rm st}$ with finite lower bound. After extracting the leading monomial from the discriminant, its leading coefficient is a nonzero constant times $J_1J_2$; in each local chart the rescaled $y$ has leading square proportional to $s_i^2-4J_i$, where $s_i=\xi_i$ for $\delta=0$ and $s_i=h_i^{1/2}\xi_i$ with the Hessian $h_i=U''(a_i)=2(a_i-a_j)/a_i$ for $\delta=1$.

	For the punctured source one can see the Hessian factor directly.
	Put $A(x)=(x-a_1)(x-a_2)$. The planar equation in the stiffness
	coordinate reads
	$y^2=\lambda^{-4}A(x)^2-2J\lambda^{-2}x^2+C_\lambda x$.
	Off the wells the planar resolvent
	$(\lambda^{-2}A-y)/x$ tends to $\sum_i J_i/(x-a_i)$, since the
	cuts shrink with those occupations. Squaring gives
	$\lambda^2 C_\lambda\to2(a_2J_1+a_1J_2)$.
	At $x=a_i+\lambda\xi_i$ it follows that
	$(\lambda y/x)^2\to h_i^2\xi_i^2/4-h_iJ_i$.
	In particular the sign of $\lambda y/x\sim\sqrt{h_i}\,\mathsf D_i/2$
	is fixed by the same physical sheet, not by a new contour choice.

	The denominators of \eqref{eq:all-ring}, after extracting their leading powers of $\varepsilon_{\rm st}$, are therefore units over the fraction field of the fillings with the Gaussian square roots adjoined, and at generic external positions. To compare the two expansions one can first multiply by these finitely many denominators and expand the Gaussian square roots at large $s_i$. Their leading terms are invertible in the Laurent field of $s_i$ and the localized filling completion. The actual cumulants in the rescaled coordinates have no negative powers of $\varepsilon_{\rm st}$ (the degree estimate with external traces proves coefficientwise finiteness as before). The equality after denominator clearing implies that the finitely many candidate negative coefficients of the rational representative vanish: each is rational on the Gaussian curve, and its expansion on the physical sheet at the empty-cut germ is injective. The leading coefficient likewise agrees with the Gaussian cumulant. This argument applies away from the limiting branch points; for local contour residues it applies on fixed circles surrounding the respective limiting branch points, which stay away from the moving poles. All comparisons are at fixed order, with no interchange of the full genus sum and degeneration.

	\emph{Step 3 (bilinear relation).} For stable one-point rows only the four branch points can be poles, and all residues of the differential itself vanish. In the two local charts, with $\mathsf D_i^2=s_i^2-4J_i$ and $\mathsf D_i\sim s_i$, the normalized first-kind form has limits
	\begin{equation*}
		\frac{\omega}{\Omega_A}\longrightarrow\pm\frac{\dd s_i}{2\pi i\,\mathsf D_i}
	\end{equation*}
	(for $\delta=0$: $M\omega\to\pm\dd\xi_i/\mathsf D_i$ and $M\Omega_A\to2\pi i$; for $\delta=1$: $\lambda^{-2}\omega\to(a_i-a_j)^{-1}\dd s_i/\mathsf D_i$ and $\lambda^{-2}\Omega_A\to2\pi i/(a_1-a_2)$), and the local resolvent is the Weber current with filling $J_i$ and ordinate $-\mathsf D_i/2$ of Lemma~\ref{lem:weber-all-indices}. The Riemann bilinear relation gives $\Omega_A\oint_{A^\vee}R_{2g}\dd x=2\pi i\sum_b\Res_b(\Phi_\omega R_{2g}\dd x)$, where the sum is over the four branch points and $\Phi_\omega$ is a local primitive of $\omega$. Constants in these primitives do not affect the residues. The sum can be specialized in the two local charts by the preceding fixed-circle argument. On either Weber curve write $s_i=z+J_i/z$, $\mathsf D_i=z-J_i/z$ so that $\dd s_i/\mathsf D_i=\dd z/z$; the physical infinity is $z=\infty$. If $\alpha$ is a stable Gaussian one-point differential, it is exact, $\alpha=\dd G$, and regular at both infinities. Integration by parts at its branch poles and the residue theorem give
	\begin{equation*}
		\sum_b\Res_b(\Phi_{\dd z/z}\alpha)=-\sum_b\Res_b(G\dd z/z)
		=G(0)-G(\infty)=\int_{\infty}^{0}\alpha.
	\end{equation*}
	Thus the original bilinear sum limits to the first Weber endpoint integral minus the second, without integration over a growing neck or an omitted exterior pole.

	\emph{Step 4 (Weber variation).} Apply Lemma~\ref{lem:weber-all-indices} to each local Gaussian well with $T=J_i$. Its endpoint integrals have the value in \eqref{eq:weber-endpoint}; their difference is
	\begin{equation*}
		\partial_{J_1}\bigl[b_g(\zeta)(J_1^{2-2g}+J_2^{2-2g})\bigr],\qquad J\text{ fixed}.
	\end{equation*}
	The restored scalar has exactly this \emph{derivative} at infinite
	stiffness: for $\delta=0$ by Corollary~\ref{cor:restore} and the
	connected filling expansion, for $\delta=1$ by the two centred
	Gaussian references. The stiffness-independent derivative defect is
	therefore zero. The rotation of the second saddle does not supply
	another sign: the minus sign is already the orientation of its
	normalized period, or equivalently $\partial_{J_1}J_2=-1$.
	This proves the first identity in \eqref{eq:all-scalar-fill}; the
	second follows from \eqref{eq:all-C-period} and
	$\partial_{u_\delta}J_1=-\Omega_A/(4\pi ic_F)$. An additive term
	independent of the transferred filling is not fixed by this argument.
\end{proof}
The filling comparison at genus one is not needed; the independent seed $\mathcal K_2=c_Fj$ suffices below.

\subsection{The comparison theorem}
\label{sec:all-induction}
Two properties of the curves enter the comparison besides the period calculus. Both are statements about the nodal locus.

\begin{lemma}[One discriminant component]\label{lem:irreducible}
	\emph{(a) The monic quartic.} Fix $t\ne0$. The discriminant $\D(u,m)$ of the $H_1$ curve is irreducible as a polynomial in $u$ over $\Q(t,m)$, and irreducible over $\C$ as a polynomial in $(u,m)$. Its zero set is the image of
	\begin{equation}
		r\longmapsto(u,m)=(3r^4+tr^2,\,-4r^3-2tr),\label{eq:nodeparam}
	\end{equation}
	on which $X=r$ is a double root. At $t=-1/2$ the two-empty-cut point $(u,m)=(1/16,0)$ is a transversal self-crossing of this curve, with branches $r\approx\pm1/2$ and tangents $(\pm1,-2)$. Near it the fillings are analytic local coordinates,
	\begin{equation}
		u-\tfrac1{16}=2(J_2-J_1)+O(J^2),\qquad m=-4(J_1+J_2),\label{eq:cornerjac}
	\end{equation}
	with Jacobian $16$, and the two branches are $\{J_1=0\}$ ($r\approx\tfrac12$) and $\{J_2=0\}$ ($r\approx-\tfrac12$). The third node over $m=0$ is $r=0$.

	\emph{(b) The punctured quartic.} Fix generic $\kappa$ and $n\ne0$. The nodal locus in the $(L,v)$-plane is irreducible, parametrized by the double root $a\ne0$ through
	\begin{equation}
		L=n^2/a^2-3a^2-4\kappa a,\qquad v=-4a^3-6\kappa a^2-2La .\label{eq:nodeparam-h2}
	\end{equation}
	With $\mathcal V=v-2\kappa n$ the quartic is $A(x)^2+x(\mathcal V-2Jx)$, $A(x)=x^2+\kappa x+n$. At the two simple centres $c_i$ (the roots of $A$) the residues of $-y\,\dd x/x$ give
	\begin{equation}
		J_i=-\frac{\mathcal V-2Jc_i}{2A'(c_i)}+O\bigl((\mathcal V,J)^2\bigr),\qquad (J_1,J_2)=(T,J-T).
		\label{eq:h2-cornerjac}
	\end{equation}
	The linear part has determinant $-1/[2(c_1-c_2)]$ in $(\mathcal V,J)$, so the fillings are formal coordinates and the two local nodal branches are the axes $J_i=0$.
\end{lemma}
\begin{proof}
	(a) A double root at $X=r$ means $P(r)=P'(r)=0$, which gives \eqref{eq:nodeparam}; conversely $r$ is the common root of $P$ and $P'$, hence rational in the parameters and the nodal value. The image of a line is irreducible, and $\D$ is reduced because a generic point of the locus has a single double root. Over $\Q(t,m)$ the three nodes are the three roots of the irreducible cubic $4r^3+2tr+m$. At $t=-1/2$ the values $r=\pm1/2$ both map to $(1/16,0)$ with the stated tangents. The fillings are periods of vanishing cycles with zero mutual intersection, so they are single-valued and analytic near the crossing. In the unshifted coordinate $q=X-1/2$ the first-cut action is $-\tfrac12\Res_{q=0} y\,\dd q$, with $y^2=q^2(q+1)^2+C-4Jq$ and $J=J_1+J_2$. Expanding on the sheet $y=q(q+1)$ at empty fillings gives $J_1=-C/4+O(J_i^2)$; comparison of constant terms gives $u=1/16+C+2J$. These are the linear terms in \eqref{eq:cornerjac}. Near either centre the two nearby roots define a monic quadratic $(q-d_i)^2-L_i/4$ with holomorphic coefficients (take contour root sums). The complementary quadratic is a unit there. Expanding the signed action on the cut circle gives $J_i=L_i$ times a unit, and the cross-pair root differences stay nonzero. Hence $\D=J_1J_2$ times a joint unit. The first-kind period is a unit on the shrinking cut, and the second-kind period is holomorphic on the same circle. The two compact cycles are opposite in compact homology and the second-kind form has zero residues at infinity. Their ratios therefore extend as one regular section $S_A$ across the corner.

	(b) $P(a)=P'(a)=0$ with $P(0)=n^2\ne0$ gives \eqref{eq:nodeparam-h2}, and $a$ is the common root of $P,P'$; the image of the punctured line is irreducible. On the sheet $y=A(x)$ at $\mathcal V=J=0$ the residue at a simple root $c_i$ of $A$ of $-y\,\dd x/x$ expanded to first order in $x(\mathcal V-2Jx)/(2A)$ gives \eqref{eq:h2-cornerjac}.
\end{proof}

\subsection{Proofs for the comparison}\label{app:cubic-closure}
\begin{corollary}[Polynomial deformation-parameter descent for $H_1$]\label{cor:all-mass}
	At every $g\ge2$,
	\begin{equation*}
		\D^{2g-2}F_g^{H_1}\in\Q[t,m,u,S,\zeta].
	\end{equation*}
\end{corollary}
\begin{proof}
	Theorem~\ref{thm:reconstruction} bounds the Coulomb denominator and numerator degree over the generic parameter field. Suppose a vertical irreducible polynomial $q(t,m)$ divides a coefficient denominator. Let $a>0$ be its maximal pole order and reduce $q^a F_g^{H_1}$ modulo $q$ at its generic point. This gives a nonzero proper rational polynomial $G$ in $S$ over the residue field, since $\D$ is monic in $u$ and the strict numerator degree bound persists. By \eqref{eq:sg-comparison}, $D F_g^{H_1}=2^{1-2g}\mathcal K_{2g}$ and the polynomial parameter ring of Lemma~\ref{lem:all-hierarchy}, $DG=0$ there (use the injective substitution $\zeta=-Q_s^2$ if desired). The coefficients of $D$ are regular at this generic vertical point. Also $H=tu/6-t^3/24-3m^2/16$ cannot vanish identically in $u$ modulo a single vertical prime, since its coefficients have no common nonconstant divisor in $\Q[t,m]$. The same highest-$S$ argument then makes $G$ independent of $S,u$, and properness forces $G=0$, a contradiction. No vertical prime remains. The bound of Theorem~\ref{thm:reconstruction} now gives the asserted polynomial numerator.\end{proof}

\begin{proof}[Proof of Proposition~\ref{prop:two-cut-anchor} and Theorem~\ref{thm:allgenus}]
	Put $p=2g-2$ and set $M=1$ first. Lemma~\ref{lem:irreducible} gives a regular compact section and $\D=J_1J_2$ times a unit. By Corollary~\ref{cor:all-mass}, the marked $F_g^{H_1}$ therefore lies in $(J_1J_2)^{-p}$ times the regular local ring of the corner. Subtract $b_g((2J_1)^{-p}+(2J_2)^{-p})$. Along each generic axis the other summand is regular, and Lemma~\ref{lem:gauss-anchor} removes the principal part of the first. The two compact cut cycles have opposite classes on the compact curve and give the same period ratio. The cleared numerator is thus divisible by each of $J_1^p,J_2^p$ and hence by their product. Its regular Taylor expansion is over $K_1$: the period inverse and normalized periods have rational Taylor coefficients in this chart and the discriminant numerator is polynomial.

	Rescaling $X=M\widehat X$, $Y=M^2\widehat Y$ gives actions of weight three. The geometric remainder is $M^{-3p}$ times a power series in $J_i/M^3$. On the matrix side the connected degree bound (Lemma~\ref{lem:degree}) gives the same form: at order $M^{-3k}$ the filling degree of a stable contribution is $k-p\ge0$. Corollary~\ref{cor:restore} gives the two Gaussian poles with $U_i=2J_i$. This proves Proposition~\ref{prop:two-cut-anchor}.

	For the cubic source, \eqref{eq:sg-comparison} with $e_0=1/2$ and $[\eps^{2g}]u_{\rm src}=-4a_{2g}$ gives \eqref{eq:allgenus-coupling}. The difference of the two stable scalars in geometric units has zero coupling derivative at fixed fillings and zero constant term at $M=\infty$ by the common Gaussian boundary. It vanishes coefficientwise. Corollary~\ref{cor:restore} then gives \eqref{eq:allgenus-scalar}. The corresponding punctured scalar is fixed by its weak boundary in Appendix~\ref{app:h2-coupling}.
\end{proof}
\section{Punctured source: scalar factors and native moments}
\label{app:collision}

The shifted endpoint gives the second normalization summarized in Section~\ref{sec:parent}. The later subsections identify the weak-coupling and moving-saddle completions and prove the rank-two source--block identity of Theorem~\ref{thm:h2-native}.

\subsection{The shifted inverse endpoint in \texorpdfstring{$H_2$}{H2}}

The normalization issue also appears in the punctured quartic. There the endpoint of a Laguerre-type source produces an extra Gamma product. Concretely, for $N_L$ eigenvalues consider the Laguerre $\beta$-ensemble with endpoint charge $\alpha_c=2n$,
\begin{equation}
	Z_L(N_L)=\frac1{N_L!}\int_{[0,\infty)^{N_L}}\prod_{i}\frac{\dd x_i}{2\pi}\,x_i^{\chi}e^{-(B/\eps)x_i}\prod_{i<j}|x_i-x_j|^{2\beta},\qquad
	\chi=-\frac{B(\alpha_c-\eps Q_s)}{\eps},\label{eq:laguerre}
\end{equation}
understood, like \eqref{eq:cubicZ}, through its Selberg evaluation continued in $\chi$. Relative to the Gaussian (Mehta) normalization this evaluation contains the additional product $\prod_{j=0}^{N_L-1}\Gamma(1+\chi+j\beta)$, which consists of a filled numerator and an inverse endpoint factor. Let $\mathcal A(N)=\log\bigl((N!)^{-1}\prod_{j=1}^N\Gamma(1+j\beta)\bigr)$ at integer rank, with the corresponding Barnes continuation, so that $\mathcal A(N+1)-\mathcal A(N)=\log\Gamma(\beta(N+1))+\log\beta$. If $z_0=-\alpha_c/(\eps B)$, then
\begin{equation}
	\sum_{j=0}^{N_L-1}\log\Gamma(1+\chi+j\beta)=\mathcal A(z_0+N_L)-\mathcal A(z_0)-N_L\log\beta .
\end{equation}
In centred action units the inverse endpoint has argument $-\alpha_c+\eps Q_s/2$. This is distinct from the filled numerator, which remains in the source. We denote by $G_\eps(x)$ the centred Gaussian formal logarithm, retaining its lower orders,
\begin{equation}
	G_\eps(x)=\eps^{-2}\left(\frac{x^2}2\log x-\frac{3x^2}4\right)
	+\frac{\zeta-2}{24}\log x+\sum_{g\ge2}\eps^{2g-2}b_g(\zeta)x^{2-2g}.\label{eq:Gaussianlog}
\end{equation}
The inverse endpoint contribution at stable even order is $\Sigma_g=-[\eps^{2g-2}]G_\eps(-\alpha_c+\eps Q_s/2)$. Its extraction must precede the removal of the lower terms of $G_\eps$.

\begin{proposition}[Shifted even determinant]\label{prop:shifted}
	For every $g\ge2$,
	\begin{align}
		\Sigma_g & =\frac{(2g-3)!}{\alpha_c^{2g-2}}[w^{2g}]
		\left(\cosh(Q_s w/2)K_B(w)\right)\label{eq:shiftkernel} \\
		         & =\frac{(2g-3)!}{\alpha_c^{2g-2}}\sum_{k=0}^g
		\frac{\Bern_{2k}\Bern_{2g-2k}B^{4k-2g}}{(2k)!(2g-2k)!},\label{eq:convolution}
	\end{align}
	where $\Bern_{j}$ denotes a Bernoulli number. Thus the even stable coefficients are one half of the symmetrized inverse pair of shifted Gaussian contributions, equivalently one half of the stable coefficient computed by \eqref{eq:kernel} with the vector-type kernel $-2\cosh(Q_s w/2)K_B(w)$. Since $Q_s=B-B^{-1}$ corresponds to the shift by $\eps_+/2$, this is the familiar relation between hypermultiplet and vector-multiplet one-loop kernels under the $\eps_+$ shift \cite{KW2}; the content of the proposition is the closed form and its application to the inverse endpoint.
\end{proposition}
\begin{proof}
	Taylor expand the full logarithm \eqref{eq:Gaussianlog} at $-\alpha_c$. For the term of stable order $j\ge2$, the coefficient of $\eps^{2g-2}$ is
	\begin{equation}
		b_j(\zeta)\binom{2g-3}{2g-2j}(Q_s/2)^{2g-2j}(-\alpha_c)^{2-2g}.
	\end{equation}
	The Taylor coefficients of the genus-zero and genus-one logarithms supply the terms of $w$-degree zero and two in the same kernel. Including the inverse sign gives the coefficient of $e^{Q_s w/2}K_B(w)$; its even part is \eqref{eq:shiftkernel}. Using $\cosh(a-b)=\cosh a\cosh b-\sinh a\sinh b$ gives
	\begin{equation}
		\cosh(Q_s w/2)K_B(w)=\frac{w^2}{4}\left(\coth(Bw/2)\coth(w/(2B))-1\right).
	\end{equation}
	Expand $(x/2)\coth(x/2)=\sum_{k\ge0}\Bern_{2k}x^{2k}/(2k)!$; the term $-w^2/4$ has no stable contribution. This proves \eqref{eq:convolution}.
\end{proof}

For instance
\begin{align}
	\alpha_c^2\Sigma_2 & =(3+4\zeta-\zeta^2)/720,                        \\
	\alpha_c^4\Sigma_3 & =-(\zeta-2)(2\zeta^2-8\zeta-5)/10080,           \\
	\alpha_c^6\Sigma_4 & =-(\zeta-3)(\zeta-1)(3\zeta^2-12\zeta-7)/30240.
\end{align}
In $H_2$ geometric units $\hbar_2=\sqrt2\eps$, the genus-two correction is $\Sigma_2/2=(3+4\zeta-\zeta^2)/(5760n^2)$. It is regular at ordinary discriminant zeros when the mass $n$ is nonzero, so the nodal gap cannot measure it. Conversely, a representative polynomial in masses with only discriminant denominators cannot carry this mass-wall pole: $[v^4]\D_{H_2}=-27/256$ is nonzero at $n=0$. Properness alone does not prohibit mass-only denominators in other conventions. At $B=1$ the inverse contribution reduces to the usual puncture Gaussian scalar with its inverse sign. At generic refinement it is not a centred hypermultiplet determinant. The vector-type expression is an equality of even stable coefficients only; the raw shift also has odd coefficients.

\subsection{Gaussian data under the geometric scalings}

The explicit determinant factors have a simple behavior under the upper scaling \eqref{eq:upperchart}. Indeed $n=(1-\delta M)/(2\delta^3)$. At fixed centred light actions the coefficient \eqref{eq:shiftkernel} is $O(\delta^{3p})$. A filled heavy Gaussian numerator with argument $U_\ell-2n$ and bounded light action $U_\ell$ has stable coefficient $b_g(U_\ell-2n)^{-p}=O(\delta^{3p})$ as well. The separate inverse endpoint and filled numerator therefore disappear at stable order in these formal products. The two light Gaussian terms of \eqref{eq:gaussianrestore} are not subtracted. The centred source itself specializes by Proposition~\ref{prop:gp-upper-limit}.

\subsection{Jack moments and centred source completion}
\label{app:h2-moments}
We establish the moment and completion lemmas used in Section~\ref{sec:h2-block}. The normalization is the one in \eqref{eq:h2-normalized-moments}.

\begin{lemma}[Jack moments and the stable Cauchy normalization]\label{lem:jack-moments}
	For a partition $\lambda$, write $d=|\lambda|$ and let $a(s),l(s),a'(s),l'(s)$ be the arm, leg, coarm and coleg of a box. Set
	\begin{align*}
		h^-_\lambda              & =\prod_{s\in\lambda}(l(s)+1+\alpha_J a(s)),   &
		h^+_\lambda              & =\prod_{s\in\lambda}(l(s)+\alpha_J(a(s)+1)),    \\
		b_\lambda^{(N)}          & =\prod_{s\in\lambda}(N-l'(s)+\alpha_J a'(s)), &
		[a]_\lambda^{(\alpha_J)} & =\prod_{i\ge1}(a-(i-1)/\alpha_J)_{\lambda_i}.
	\end{align*}
	Use the stable Jack scalar product $\langle p_\mu,p_\nu\rangle=\delta_{\mu\nu}z_\mu\alpha_J^{\ell(\mu)}$, where $z_\mu=\prod_j j^{m_j}m_j!$. Then
	\begin{align}
		P_\lambda(1^N)       & =b_\lambda^{(N)}/h^-_\lambda,                 &
		\|P_\lambda\|^2      & =h^+_\lambda/h^-_\lambda,\label{eq:jack-norm}   \\
		L_r(P_\lambda)       & =B^{-d}P_\lambda(1^r)
		[\chi+1+\beta(r-1)]_\lambda^{(\alpha_J)},\label{eq:jack-laguerre}      \\
		G_{N;a_0}(P_\lambda) & =P_\lambda(1^N)h^-_\lambda
		(\beta/a_0)^k[p_2^k]P_\lambda\quad(d=2k),\label{eq:jack-gaussian}
	\end{align}
	where $G_{N;a_0}$ has normalized weight $\prod_{i<j}(x_i-x_j)^{2\beta}\exp(-a_0\sum x_i^2/2)$ on the prescribed Gaussian branch. The odd-degree Gaussian moments vanish. Power-sum coefficients in these formulas are taken in the stable symmetric-function algebra, before rank specialization. The Cauchy kernel is
	\begin{equation}\label{eq:jack-cauchy}
		\prod_{i,j}(1-x_i y_j)^{-\beta}
		=\sum_\lambda \frac{P_\lambda(x)P_\lambda(y)}{\|P_\lambda\|^2} .
	\end{equation}
\end{lemma}
\begin{proof}
	In \cite[\S2.2, Eqs.~(2.5)--(2.7), (2.10), (2.18)--(2.20)]{Desrosiers} the Dyson index is $2\beta$ in our notation. This gives the displayed specialization, norm and Cauchy kernel. To make the Gaussian scale unambiguous we derive the moment formula directly from the generating identity (3.4) there, with the weight $e^{-\sum x_i^2}$. Its left side is the expectation of $_0F_0^{(\alpha_J)}(2x;y)$, whose $P_\lambda(y)$ coefficient by (2.22) is
	\[
		\frac{(2\alpha_J)^d}{h^+_\lambda P_\lambda(1^N)}\,G_{N;2}(P_\lambda).
	\]
	Taking the scalar product with $P_\lambda(y)$ multiplies this by $h^+_\lambda/h^-_\lambda$. The right side is $e^{p_2(y)}$; for $d=2k$ its scalar product is $(2\alpha_J)^k[p_2^k]P_\lambda$ and for odd $d$ it is zero. Thus the Gaussian moment at stiffness $2$ is $b_\lambda^{(N)}(2\alpha_J)^{-k}[p_2^k]P_\lambda$. Rescaling each variable by $\sqrt{2/a_0}$ gives \eqref{eq:jack-gaussian}.

	For the Laguerre case use the chiral generating identity (3.27) of \cite{Desrosiers} with its second auxiliary argument set to zero. The normalized weight is then $x^\chi e^{-x}$ before rescaling; the hypergeometric parameter is $\chi+1+\beta(r-1)$. Taking the scalar product of $_0F_1^{(\alpha_J)}$ with $P_\lambda$ and using $e^{p_1(y)}$ on the other side gives $b_\lambda^{(r)}[\chi+1+\beta(r-1)]_\lambda^{(\alpha_J)}[p_1^d]P_\lambda$. The coefficient $[p_1^d]P_\lambda$ equals $1/h^-_\lambda$: evaluate at $1^R$ and compare the coefficient of $R^d$ using \eqref{eq:jack-norm}, since all other power-sum monomials have fewer than $d$ factors. Rescaling the Laguerre variable by $B^{-1}$ proves \eqref{eq:jack-laguerre}.

	These scalar-product extractions may first be made with ranks at least $d$, where specialization is injective in degree $d$. The polynomial moment recursions \eqref{eq:h2-weak-moment-recursion} continue the identities to every integral population, including smaller ranks, and to the indicated formal parameters. For a direct normalization check, the Gaussian recursion gives $G(p_1^2)=N/a_0$ and $G(p_2)=N(1+\beta(N-1))/a_0$. With $P_{(2)}=(\alpha_Jp_2+p_1^2)/(1+\alpha_J)$ and $P_{(1,1)}=(p_1^2-p_2)/2$ one gets $G(P_{(2)})=P_{(2)}(1^N)/a_0$ and $G(P_{(1,1)})=-\beta P_{(1,1)}(1^N)/a_0$, as required by \eqref{eq:jack-gaussian}.
\end{proof}

\begin{lemma}[The weak-coupling source and its centred completion]\label{lem:h2-common-completion}
	The normalized moments in \eqref{eq:h2-normalized-moments} and the actual ordered saddle source of \eqref{eq:h2-potential} describe the same stable logarithm on the transported endpoint/Gaussian marking. More precisely, at fixed centred fillings, the weak-coupling expansion of the latter is obtained from the former by taking the connected logarithm, performing the centred rank substitution, and restoring the following leading product. Put $N=r+s$, and write
	\begin{align}
		L_{r,\chi}(B) & =\frac{B^{-r(\chi+1)-\beta r(r-1)}}{r!}
		\prod_{j=0}^{r-1}\frac{\Gamma(1+(j+1)\beta)\Gamma(\chi+1+j\beta)}{\Gamma(1+\beta)},\notag \\
		G_s(B)        & =\frac{(2\pi)^{s/2}B^{-s/2-\beta s(s-1)/2}}{s!}
		\prod_{j=1}^s\frac{\Gamma(1+j\beta)}{\Gamma(1+\beta)},\notag                              \\
		e_t           & =-r(\chi+1)-\beta r(r-1)+\chi s+2\beta rs,\notag                          \\
		Z_{\rm weak}  & =(2\pi)^{-N}(\eps/2)^{[N+\beta N(N-1)+\chi N]/2}
		e^{i\pi\chi s+Bs t_N^2/2}t_N^{e_t}L_{r,\chi}(B)G_s(B)\widehat Z_{r,s}(t_N).
		\label{eq:h2-weak-product}
	\end{align}
	The displayed phase uses $\log(-t_N+y)=\log t_N+i\pi+\log(1-y/t_N)$ and endpoint-minus-Gaussian cross differences. The products are continued in the prescribed Barnes convention. At every fixed stable order the formula agrees with the saddle construction in the joint formal filling germ at $(T,J-T)=(0,0)$. If a fixed-order meromorphic continuation of the latter is constructed, this equality identifies its weak-coupling germ at generic fillings.
\end{lemma}
\begin{proof}
	\emph{Step 1 (moment recursions and degree bounds).} For $p_d=\sum x_i^d$ put $p_0$ equal to the population. For a Gaussian population $s$ and a Laguerre population $r$ with log exponent $\chi$, integration by parts with a polynomial spectator $F$ gives
	\begin{align}
		B\langle p_{a+1}F\rangle_G & =(1-\beta)a\langle p_{a-1}F\rangle_G
		+\beta\sum_{j=0}^{a-1}\langle p_jp_{a-1-j}F\rangle_G
		+\left\langle\sum_i x_i^a\partial_iF\right\rangle_G,\notag               \\
		B\langle p_{a+1}F\rangle_L & =(\chi+(1-\beta)(a+1))\langle p_aF\rangle_L
		+\beta\sum_{j=0}^{a}\langle p_jp_{a-j}F\rangle_L
		+\left\langle\sum_i x_i^{a+1}\partial_iF\right\rangle_L ,
		\label{eq:h2-weak-moment-recursion}
	\end{align}
	with $a\ge0$ and terms with negative index omitted. They are polynomial in the populations, so they hold after rank continuation and prove polynomiality of every moment. With labelled power-sum sources a split produces one cumulant of length $\ell+1$ or a product of lengths summing to $\ell+1$, and a join a cumulant of length $\ell-1$. Induction on the total degree $d$ (a Gaussian step lowers $d$ by two, a Laguerre step by one, and the Laguerre linear term may multiply by $\chi$) gives
	\begin{equation}
		\deg_s\operatorname{Cum}_G(p_{d_1},\ldots,p_{d_\ell})\le d/2+2-\ell,
		\qquad
		\deg_{r,\chi}\operatorname{Cum}_L(p_{d_1},\ldots,p_{d_\ell})\le d+2-\ell .
		\label{eq:h2-weak-deg}
	\end{equation}
	For instance a Gaussian split product has degree at most $(d-2)/2+4-(\ell+1)$. Odd Gaussian degree vanishes by sign reversal.

	\emph{Step 2 (connected valuation).} Set $\sigma =\kappa^{-1}$, $U=\eps u$, $Y=\sqrt\eps\,y$, and substitute $r=T/(\eps B)-Q_s/(2B)$, $s=(J-T)/(\eps B)-Q_s/(2B)$, $\chi=-2Bn/\eps+BQ_s$. By \eqref{eq:h2-weak-deg} a cumulant of $\ell$ scaled traces has $\eps$-valuation at least $\ell-2$. The interaction logarithm is
	\[
		-\frac{B\sigma^2}{4\eps}\sum U_i^2
		+\chi\sum_j\log(1-\sigma Y_j/\sqrt2)
		+2\beta\sum_{i,j}\log(1-\sigma Y_j/\sqrt2+\sigma^2U_i/2),
	\]
	whose single-trace vertices have valuation at least $-1$ and double-trace vertices at least $0$ (a zero-degree trace is a deterministic singleton). By the moment--cumulant formula only connected incidence graphs contribute. A graph with $V$ cumulant blocks, $H$ vertices, $R$ internal incidences and $a$ external traces has valuation at least $(R+a-2V)+(R-2H)=a-2+2(R-V-H+1)\ge a-2$. Every vertex has positive $\sigma$ order, so at fixed $\sigma$ order the sum is finite and the centred logarithm lies in $\eps^{-2}\sigma \,K[[\sigma,\eps]]$, $K=\Q(B,n,T,J)$ with the square-root constants adjoined; external traces give the row grading after multiplication by $\eps^{2-a}$, and sign reversal removes half-integral powers of $\eps$.

	\emph{Step 3 (identification with the saddle source).} The substitutions $X=\sqrt{\eps/2}\,x$, $x=u/t_N$ for the endpoint variables and $x=-t_N+y$ for the others, keeping all Jacobians and constants, give \eqref{eq:h2-weak-product}. At integer populations take $n<0$ and $B,\eps,\sigma >0$ small. In $\xi=\kappa X$ the classical endpoint potential is $2\xi+2n\log\xi+\sigma^2\xi^2$, with a simple interior saddle at $\xi=-n$ when $\sigma =0$; in $X=-\kappa+z$ the Gaussian potential has unit quadratic coefficient. The two centers, their Hessians and their rescaled separation are analytic units near $\sigma =0$. At $\sigma =0$ each Laguerre polynomial moment is a convergent integral whose Laplace expansion about the unique nondegenerate interior minimum is the Gaussian fluctuation expansion with the same Vandermonde; hence the Selberg/Jack moment and the saddle coefficient agree to all orders. A $\sigma$-derivative of the integrand is a finite polynomial moment of the two base measures, and expanding about the $\sigma$-dependent minima differs only by total derivatives of polynomial Gaussian integrands (the Gaussian chain rule). So the two expansions agree at each fixed pair of Taylor and fluctuation degrees.

	\emph{Step 4 (continuation off the lattice).} After removing the elementary actions, scale powers, phases and Hessian factors (whose logarithms are at most quadratic in the populations), the coefficients at positive $\sigma$ order are polynomial in the populations at each fluctuation order, with coefficients algebraic in the continued saddle data and $B$. They therefore hold off the integer lattice on the declared branches. On the two-saddle side the connected count in Appendix~\ref{app:chiralproofs} admits only finitely many fluctuation degrees at fixed centred $\eps$ power and filling degree, and Step~2 gives the same on the weak side; hence the coefficients agree in the joint filling completion.

	\emph{Step 5 (Barnes products at $\sigma^0$).} The two Mehta factors use the same Barnes continuation on both sides. For the extra Laguerre factor, Proposition~\ref{prop:shifted} gives $\mathcal A(z_0+r)-\mathcal A(z_0)-r\log\beta$ with $z_0=-2n/(\eps B)$; at fixed integer $r$ its large-$z_0$ asymptotic is that of the finitely many Gamma logarithms. Expanding in $r/z_0=-T/(2n)+O(\eps)$ after centering, only finitely many terms enter at fixed filling degree and $\eps$ order, which gives the filled argument $T-2n$ and the inverse argument $-2n+\eps Q_s/2$ with their lower orders. This fixes the Barnes class rather than inferring a noninteger product from integer values.

	\emph{Step 6 (joint completion).} Write $V=\sigma v$. The fixed-circle period in $X=\sigma \xi$ gives $T=n-V/2+O(\sigma^2)$ with unit Jacobian, also near the two-empty-cut point, where the center is separated from the puncture by $n\ne0$; the other center is separated in $X=-\sigma^{-1}+z$. Near that corner the discriminant, after removing $\sigma^{-6}$, is $T(J-T)$ times a unit, the factor $T-2n$ being a unit, and $S+\kappa^2/12$ is regular as in Proposition~\ref{prop:weak-boundary}. Clearing the finite powers of the filling axes gives the faithful joint expansion of the rational representatives of Lemma~\ref{lem:h2-hierarchy}, which determines every weak coefficient of a meromorphic scalar representative. The source and moment comparison in Steps 1--5 already holds at each filling and weak degree independently of these rational representatives. Lemma~\ref{lem:h2-odd} uses the positive-order source moment comparison in Steps 1--4. To fix the remaining scalar constant in Theorem~\ref{thm:h2-coupling} one needs only the $\sigma^0$ Barnes comparison of Step~5. After that theorem supplies a meromorphic scalar representative, the joint identity identifies its generic weak expansion.
\end{proof}

\begin{lemma}[Rank exchange at fixed $\beta$]\label{lem:rank-exchange}
	Let $G_N$ be the normalized Gaussian $\beta$-ensemble functional on $N$ variables with weight $\prod_{i<j}(x_i-x_j)^{2\beta}e^{-a_0\sum_ix_i^2/2}$, and $I_{N,K}(t)=\langle\prod_{i=1}^N(t-x_i)^{-\beta K}\rangle_{G_N}$, expanded at $t=\infty$.
	\begin{enumerate}[label=(\alph*)]
		\item $t^{\beta NK}I_{N,K}(t)$ is a power series in $t^{-2}$ whose coefficients are $\sum_{|\lambda|=2k}c_\lambda P_\lambda(1^N)P_\lambda(1^K)$ with $c_\lambda$ independent of $N,K$; in particular it is symmetric in $N$ and $K$.
		\item At positive integral $\beta$ and nonnegative integral $N,K$, use the same one-variable Gaussian contour on both sides, with the same bypass of $t$ if needed. For $0\le r\le\min(N,K)$, let $I^{(r)}_{N,K}$ be the sector in which $r$ variables lie on small circles around $t$, divided by its leading term. Then $I^{(r)}_{N,K}=I^{(r)}_{K,N}$.
	\end{enumerate}
\end{lemma}
Fixed-$\beta$ dualities between averages of characteristic polynomials of different sizes go back to the $\beta\leftrightarrow1/\beta$ dualities of \cite{Desrosiers} and the references there; the form needed here, with negative powers and both sizes at the same $\beta$, follows directly from the Cauchy identity, and part (b) extends it to the sectors with poles.
\begin{proof}
	By Lemma~\ref{lem:jack-moments} the zero-pole expansion of $I_{N,K}$ is
	\begin{equation}\label{eq:jack-rank-symmetric}
		t^{\beta NK} I_{N,K}(t)=
		\sum_{k\ge0}t^{-2k}\!\sum_{|\lambda|=2k}
		\frac{h^-_\lambda}{\|P_\lambda\|^2}
		(\beta/a_0)^k[p_2^k]P_\lambda\,
		P_\lambda(1^N)P_\lambda(1^K),
	\end{equation}
	termwise symmetric in $N,K$ (both ensembles at stiffness $a_0$, later $a_0=B$). For positive integral $\beta=m$ the Vandermonde is a polynomial. Expanding it reduces each integral to products of one-variable Gaussian averages of rational functions with their only finite pole at $t$. Polynomial parts have ordinary Gaussian moments. Higher poles are derivatives of the simple-pole average $f(t)=\langle(t-x)^{-1}\rangle$, and integration by parts gives $f'=a_0(1-tf)$. Thus the two sides are polynomials in $f$ over $\mathbb C(t)$. The coefficient of $t^{-2k-1}$ in the zero-pole expansion of $f$ is $(2k-1)!!\,a_0^{-k}$. This series has zero radius of convergence in $t^{-1}$, whereas an algebraic Laurent series over $\mathbb C(t)$ converges in a punctured neighbourhood of infinity. The symmetric expansion therefore identifies the two polynomials in a free indeterminate.

	Replace the one-variable Gaussian functional $G$ by $G+\xi R$, where $R$ is the residue on the pole circle. Polynomial moments are unchanged, and $R$ kills total derivatives, so the same reduction substitutes $f+c\,\xi e^{-a_0t^2/2}$ in both polynomials, with the common contour constant $c$. Extracting $\xi^r$ gives $\binom Nr$ or $\binom Kr$ times the integral with $r$ pole circles. Dividing each sector by its own leading term cancels these multiplicities. This proves the required normalized exchange for $0\le r\le\min(N,K)$, where the leading Laguerre residues are nonzero. For example, at $\beta=a_0=1$ Andr\'eief's formula expresses both $I_{2,3}(t)$ and $I_{3,2}(t)$ as
	\[
		-\tfrac12(t^2+1)f(t)^2+\tfrac32 t f(t)-1 .
	\]
	Indeed, reduce the entries $\langle x^{i+j}(t-x)^{-K}\rangle$ by the same one-variable equation and divide the Hankel determinant by the Gaussian moment determinant. The quadratic term exhibits the sector with two pole circles explicitly.
\end{proof}

\subsection{Proof of the rank-two source--block identity}
\label{sec:rank-two-proof}
\begin{proof}[Proof of Theorem~\ref{thm:h2-native}]
	\emph{Screened vertex.} Use background charge $\rho=Q_s/\sqrt2$, screening charge $s_+=\sqrt2 B$, source charge $\gamma=-B(r+s)/\sqrt2$ and incoming charge $\mu=\sqrt2\theta+3\rho$; then $\gamma(\gamma-2\rho)/2=d_{\rm reg}$. At positive integral $\beta=m$ define
	\[
		U_r(z)=\frac{1}{r!}\operatorname{Res}_{w_i=z}
		\prod_{i=1}^r V_{s_+}(w_i)V_\gamma(z).
	\]
	The screen--screen and screen--vertex exponents $2m$ and $-m(r+s)$ are integers, so the residues are defined. The local variables $w_i=z+z^3y_i$ give the leading factor
	\[
		z^{-3d_{\rm reg}-2b_N\theta+3b_N^2}\exp[b_N/(2z^2)],
	\]
	and the target charge is $\mu-\sqrt2 b_N$. Neutrality with $M_N\ge0$ auxiliary Gaussian screenings gives $\chi=-\beta(r+M_N)$ and $\theta-b_N=-Q_s/2-BM_N$. With $K_N=r+s$, the local residue for $r$ variables with weight $e^{By}y^{-mK_N}$ has leading normalizer
	\[
		\frac{(-1)^{mr(r-1)/2} B^{r(mK_N-1)-mr(r-1)}}{r!}
		\prod_{j=0}^{r-1}\frac{\Gamma(1+(j+1)m)}
		{\Gamma(1+m)\Gamma(mK_N-jm)},
	\]
	nonzero for $K_N\ge r$. Expanding the polynomial Vandermonde, the normalized residue of a polynomial insertion $P$ is the Laguerre moment of $P(-u)$ at exponent $-mK_N$, since $\varepsilon\,\Gamma(1-mK_N+d+\varepsilon)\to(-1)^{mK_N-1-d}/(mK_N-1-d)!$ for $d<mK_N$ and $0$ otherwise. The screening field has weight one, so Ward total derivatives have zero residue and $[L_n,U_r(z)]=z^n(z\partial_z+(n+1)d_{\rm reg})U_r(z)$. Give $a_{-j}$ weight $j$. In $L_{2-j}$ the only term raising weight by $j$ is multiplication by $a_{-j}/\sqrt2$ from the coherent $a_2$. Hence ordered PBW words and oscillator monomials are related by a triangular matrix with nonzero diagonal in each finite filtration piece. Each $a_{-j}$ occurs at order at least $j$ in $z$. After division by the leading residue the screened vertex has the form and normalization of \cite[Def.~2.10]{Nagoya15}; uniqueness \cite[Thm.~2.12]{Nagoya15} identifies the vertex before pairing.

	\emph{Outgoing pairing.} At neutrality the outgoing functional is the Gaussian expectation of an oscillator polynomial with $a_{-j}\mapsto-\sqrt2B\sum_i x_i^j$ over $M_N$ eigenvalues. With $L_n=\frac12\sum_k:a_{n-k}a_k:-\rho(n+1)a_n$, the operators $L_1,L_0,L_{-h}$ become Gaussian total derivatives with vector fields $1,x_i,x_i^{h+1}$; in the last case the multiplication term is $\beta\sum_{j=0}^{h}p_jp_{h-j}+(1-\beta)(h+1)p_h-Bp_{h+2}$, $p_0=M_N$. So the functional annihilates $L_j$, $j\le1$, on the left and is one on the cyclic vector; these properties determine the outgoing covector.

	\emph{Inversion.} Put $N=r+s$ and $K=r+M_N$, with auxiliary Gaussian variables $X_\ell$. Normal ordering on the incoming coherent state and pairing with the Gaussian functional give, up to $z$-independent constants,
	\begin{align*}
		 & z^{\gamma\mu}e^{BN/(4z^2)}\prod_i w_i^{s_+\mu}(w_i-z)^{-\beta N}e^{-B/(2w_i^2)}
		\prod_{i<j}(w_i-w_j)^{2\beta}\prod_i\dd w_i                                        \\
		 & \qquad\times\left\langle\prod_{\ell=1}^{M_N}(1-zX_\ell)^{-\beta N}
		\prod_{i,\ell}(1-w_iX_\ell)^{2\beta}\right\rangle_{G_{M_N}} ,
	\end{align*}
	the inverse-square exponentials coming from the coherent term $a_2=1/\sqrt2$. Invert $w_i=1/\xi_i$, $z=1/t_N$. The factor $(w_i-z)^{-\beta N}$ becomes $(\xi_i t_N)^{\beta N}(t_N-\xi_i)^{-\beta N}$, and the Jacobian and the two Vandermondes contribute $\xi_i^{-2-2\beta(r-1)-2\beta M_N}$, so by neutrality $\mu+\gamma+rs_+=2\rho-\sqrt2 BM_N$ the net power $-s_+\mu+\beta N-2\beta(K-1)-2$ vanishes. The mixed factor joins the two Vandermondes into one $K$-variable Gaussian ensemble with insertion $\prod_{a=1}^{K}(t_N-X_a)^{-\beta N}$, of which $r$ variables lie on pole circles at $t_N$. The leading time factor outside this ensemble is $t_N^{-\gamma\mu+\beta NK}e^{BNt_N^2/4}$.

	\emph{Rank exchange.} Lemma~\ref{lem:rank-exchange}, with $t=t_N$,
	takes the $K$ variables with exponent $-\beta N$ to $N$ variables
	with exponent $-\beta K$. By permutation symmetry all choices of
	the $r$ pole slots give the same integral. The binomial multiplicity
	on each side cancels against that sector's own nonzero leading term,
	given by the residue calculation above.

	After the exchange translate all variables by $t_N$: the Gaussian factor gives $e^{-BNt_N^2/2}$, the potential becomes $x^2/2+t_Nx$ with power $\chi=-\beta K$, the pole variables $x=u/t_N$ give the normalized Laguerre functional at $\chi$ by the residue calculation above, and $x=-t_N+y$ gives the Gaussian variables. This is \eqref{eq:h2-normalized-moments} after its leading factors. Substituting $\eta=(Q_s+BN)/2$, $b_N=B(s-r)/2$, $\theta=\eta-BK-Q_s$ and $\beta=B^2$,
	\[
		t_N^{-\gamma\mu+\beta NK+e_t}\exp[B(2s-N)t_N^2/4]
		=t_N^{3d_{\rm reg}+b_N(2\theta-3b_N)}\exp[b_Nt_N^2/2],
	\]
	with $e_t$ as in \eqref{eq:h2-weak-product}, so the exchange also preserves the leading irregular channel.

	\emph{Continuation.} For each coefficient, the normalized Jack moments are polynomial in the populations and $\chi$ with coefficients in $\Q(B)$, and the vertex recursion of \cite[Thm.~2.12]{Nagoya15} is polynomial in its irregular data after inverting the constant highest character $1/4$; the outgoing functional adds no denominator, and the normalized Gaussian and Laguerre coefficients have none at positive integer $\beta$ (equivalently, by the polynomial recursions \eqref{eq:h2-weak-moment-recursion} with $B\ne0$). Fix nonnegative $r,s,M_N$ and substitute $\chi=-B^2(r+M_N)$. The cleared difference is rational in $B$ and vanishes at $B=\sqrt m$ for all positive integers $m$, hence identically. Over $\Q(B)$ it is then polynomial in $\chi$ and vanishes at the infinitely many values indexed by $M_N$, hence in $\chi$; finally it vanishes on the Zariski-dense lattice of $(r,s)$. The residue normalizer is nonzero for $r+s>0$, and the empty sector is one by definition. Lemma~\ref{lem:h2-common-completion} identifies the normalized interaction with the original marked saddle source. The reference product itself is given by \eqref{eq:h2-weak-product} and Proposition~\ref{prop:shifted}.
\end{proof}

\section{The Gaussian--Penner source: inputs to the comparison}
\label{app:h2-coupling}
Theorem~\ref{thm:h2-coupling} is the case $\delta=1$ of the comparison Theorem~\ref{thm:sg-comparison}. The weighted loop equation and coupling lift give the data of Table~\ref{tab:sg-data}, and Lemma~\ref{lem:h2-odd} supplies the parity hypothesis. Here the weak-coupling boundary fixes the remaining scalar. Two limits enter. Separating the two Gaussian saddles by a large stiffness fixes the filling derivative (Lemma~\ref{lem:all-weber}); the original weak-coupling chart, in which one saddle is a logarithmic endpoint, fixes the mass-only scalar through its shifted Laguerre reference.

\subsection{Source, loop equation and coupling lift}

Write $Q=Q_s=B-B^{-1}$, $J_i=\eps BN_i+\eps Q/2$, $J=J_1+J_2=n-m_2$ and $T=J_1$. Let
\[
	W(x)=x^2+2\kappa x+(2n-\eps Q)\log x,\quad
	P=x^4+2\kappa x^3+Lx^2+vx+n^2,\quad L=\kappa^2+2m_2.
\]
The centers are the two simple nonzero roots of $A=x^2+\kappa x+n$. Use the same branch and tangent convention for the saddle expansion and its Selberg comparison. Write $R_s$ for the one-point function with potential sources. Define the scaled cumulants by
$W_{a}=\eps^{2-2a}\operatorname{Cum}(\widehat R(x_1),\ldots,\widehat R(x_a))$,
$\widehat R(x)=\eps B\sum_i(x-x_i)^{-1}$. Denote their $\eps^r$ rows by $W_{a,r}$.

Appendix~\ref{app:chiralproofs} gives $\deg_N\le k+2-u_0-a$ at fluctuation order $2k$ for $a$ insertions and $u_0$ quantum logarithmic vertices. This is precisely the extra vertex from $\eps Q\log x$ here. Every centred source jet, including the rational insertions expanded at the two simple centres, therefore exists in the joint filling completion.

With a term $-s_j/(z_j-x)$ in the potential, use the test field $x_i/(x-x_i)$. Its Schwinger--Dyson equation, with the accessory written explicitly, is
\begin{align}
	0={} & x\bigl(R_s^2-(2x+2\kappa+2n/x)R_s+\eps Q\partial_xR_s
	+\eps^2 W_{2,s}(x,x)\bigr)
	+\eps Q R_s\notag                                            \\
	     & +2Jx+2\kappa n-\eps Q(2x+\kappa)-v_s
	+\sum_j s_j\partial_{z_j}\frac{xR_s(x)-z_jR_s(z_j)}{x-z_j}.
	\label{eq:h2-weighted-loop}
\end{align}
The accessory is
$v_s=2\kappa(n-J)+\eps Q\kappa-2[x^{-2}]R_s$, so $[\eps^r]v_{\rm src}=-2a_r$ for $r\ge2$.
The raw coefficient of $x^{-1}$ is $J-\eps Q$. Potential differentiation gives
\[
	\eps^2\partial_\kappa\log Z_{\rm GP}=-2[x^{-2}]R,
	\qquad
	\partial_\kappa W_{a,r}=-2[z^{-2}]W_{a+1,r}(\mathbf x,z)
\]
at fixed centred fillings and $n$. Thus every inserted accessory in the weighted loop equation is determined by $\mathscr V_\kappa W_{a-1,r}$, as in \eqref{eq:all-accessory}. After the planar terms are moved to the left, the linear coefficient in the active variable is $-2y$, $y^2=P$, and
\[
	R_0=(A-y)/x,\qquad R_1=-\frac Q4\frac{P'}{P}.
\]
For the second formula the order-one constant is fixed by the compact period, since the logarithmic derivative already gives $-Q/2$ in each cut. The exact compact periods of all higher one-point rows and of every inserted row vanish. This follows by expanding the insertions on a fixed circle about the center, where integrating the scaled trace gives the deterministic occupation.

Let $\omega=\dd x/y$ and $\eta=(x^2+\kappa x)\omega$. Write $\Omega_A=\oint_A\omega$,
$\rho=-2S-L/6$, and
\[
	\Lambda_\rho(c_0\omega+c_2\eta)=c_0+\rho c_2,\quad
	C(c_0\omega+c_2\eta)=-c_2 .
\]
For normalized residue-free differentials,
$C\alpha=-\Omega_A\oint_{A^\vee}\alpha/(4\pi i)$.
The marked Coulomb derivative $D=D_v$ and connection $k=D\log\Omega_A$ are given by \eqref{eq:lift} with $u=v$. The lift $\mathscr V_\kappa$ is the Gauss--Manin lift of
$\partial_\kappa+2\kappa\partial_L+(4S+L/3)\partial_v$ in independent $(\kappa,L,v)$. In fact the vanishing $A$-period of the planar coupling derivative of $y\,\dd x/x$ gives $\mathscr V_\kappa v=-2\rho$. For the explicit lift let $V_0=\partial_\kappa+2\kappa\partial_L+(4S+L/3)\partial_v$, acting with $S$ held fixed, and $H_\kappa=3G V_0 f-2f V_0 G$. The explicit lift is
\begin{equation}
	\mathscr V_\kappa=V_0+\frac{-3H_\kappa S^2/2+(V_0\D)S/6-fH_\kappa/8}{\D}\partial_S.
	\label{eq:h2-explicit-lift}
\end{equation}
This is \eqref{eq:GM} applied linearly to the three parameter variations; the coefficient $4S+L/3$ multiplies the lifted $v$ derivative, not the unlifted derivative. In particular the $v$ degrees of the three coefficients in the numerator of the $S$ lift are at most four, so this operator preserves coefficientwise properness at fixed $\kappa,L,n$. We use the Legendre period and orientation conventions of Section~\ref{sec:reconstruction}. In particular $T_v=-\Omega_A/(4\pi i)$, so $c_F=1$.

\paragraph{The planar cylinder.} Put $d=x-z$ and $y_z=y(z)$. At one planar insertion the weighted contact in \eqref{eq:h2-weighted-loop} is $1+y'_z/d-(y(x)-y_z)/d^2$. The accessory contributes $-\mathscr V_\kappa R_0(z)=-1+(z^2+\kappa z-\rho)/y_z$ on the right of the equation for $2y(x)W_{2,0}$. Their sum, divided by $2y(x)$, is the common normalized kernel \eqref{eq:quartic-cylinder} with $k=\kappa$.

The odd stable accessories vanish by Lemma~\ref{lem:h2-odd}. The remaining scalar constant is fixed by the original weak-coupling measure.

\subsection{The weak-coupling boundary}
Put $p=2g-2$, $\sigma =\kappa^{-1}$, $V=\sigma v$, $m=m_2$, and
$s=S+\kappa^2/12$. Work first at generic fixed $m,n,V$, so that the
three numbers $2m,2n,-2n$ are distinct. The endpoint and Gaussian
actions in source units are $T=n-V/2$ and $J-T$, where $J=n-m$.

\begin{proposition}[Weak-coupling boundary of the proper punctured quartic]
	\label{prop:weak-boundary}
	For each $g\ge2$ the constant coefficient at $\sigma =0$ exists in the finite chart and is independent of $s$. It is
	\[
		2^{1-g} b_g(\zeta)
		\bigl(T^{-p}+(J-T)^{-p}+(T-2n)^{-p}\bigr).
	\]
	In the Gaussian--Laguerre reference of Appendix~\ref{app:collision}, the restored value in the same geometric units includes the additional summand $2^{1-g}\Sigma_g$.
\end{proposition}
\begin{proof}
	Set $X=\sigma \xi$ at the logarithmic well and $X=-\sigma^{-1}+y$ at the other. Then $P(\sigma \xi)=\xi^2+V\xi+n^2+O(\sigma^2)$ and $\sigma^2P(-\sigma^{-1}+y)=y^2+2m-V+O(\sigma )$, with limiting differentials $\sqrt2\sqrt{\xi^2+V\xi+n^2}\,\dd\xi/\xi$ and $\sqrt2\sqrt{y^2+2m-V}\,\dd y$ up to orientation. The $V$-derivatives of the vanishing actions have magnitude $1/\sqrt2$ (a residue at infinity of an inverse square root of a monic quadratic), and zero action at the double roots gives the signed actions $\sqrt2 T$, $\sqrt2(T-2n)$, $\sqrt2(J-T)$, up to sign. There is also one remote node, and in the finite chart
	\[
		\sigma^6\D=(2m-V)(2n-V)(V+2n)/64+O(\sigma^2).
	\]
	With $S=s-1/(12\sigma^2)$ and $v=V/\sigma$, \eqref{eq:lift} and \eqref{eq:seed} give $D_v=\sigma D_f$, $k=\sigma k_f$, $j=\sigma j_f$ with coefficients regular at $\sigma =0$ after clearing the finite discriminant (the three numerators have pole order at most five in $\sigma$), so the finite anomaly has prefactor $\sigma^2$. The compact nodal sections in $s$ are holomorphic: at the endpoint by \eqref{eq:quarticS}, and at the Gaussian well because the only apparent pole is $\sigma^{-1}$ times the period of the exact form $y\,\dd y/\sqrt{y^2+2m-V}$. In the remote chart $w=\sigma^2V$, $s_e=\sigma^2s$, $X=z/\sigma$, the polynomial $\sigma^4P(z/\sigma )$ tends to $z^4+2z^3+z^2+wz$ with remote double root $z=-1/3$ at $w=4/27$, separate from the puncture; there $\partial_v=\sigma^3\partial_w$, the anomaly has prefactor $\sigma^4$ and the gap prefactor $\sigma^{2p}$, and the primitives in $s,s_e$ agree under $s_e=\sigma^2s$. The principal-part induction of Lemma~\ref{lem:escape} applies with the extra holomorphic multiplier $\sigma^2$, so the remote principal part tends to zero, the limiting finite solution is proper, and by Lemma~\ref{lem:gauss-anchor} its three principal parts computed above sum to the formula.

	For the source, after extracting the leading actions, Jacobians and separation, the endpoint potential is $2\xi+(2n-\eps Q_s)\log\xi+\sigma^2\xi^2$, and the Gaussian correction $\log(1-\sigma y)$ and mixed logarithm $\log(1-\sigma y+\sigma^2\xi)$ have positive $\sigma$ order. At each positive $\sigma$ order finitely many polynomial moments occur, reduced by Gaussian and Laguerre integration by parts, so the interaction logarithm has zero constant coefficient after rank continuation. The reference measures give the three filled Gaussians and the inverse endpoint of Proposition~\ref{prop:shifted}, and $\hbar_2=\sqrt2\eps$ gives the restoration.
\end{proof}

\subsection{Proof of Theorem~\ref{thm:h2-coupling}}
\begin{proof}[Proof of Theorem~\ref{thm:h2-coupling}]
	Apply Theorem~\ref{thm:sg-comparison} with $\delta=1$ and $\Phi_g=2^{g-1}F_g^{H_2,\prop}$. Hypothesis~\ref{hyp:odd} is Lemma~\ref{lem:h2-odd}. Hypothesis~\ref{hyp:gauss} was verified on the generic nodal axis after Theorem~\ref{thm:sg-comparison}.

	Theorem~\ref{thm:sg-comparison} then gives $\mathcal K_{2g}=D\Phi_g$ and, with $e_1=2$ and $[\eps^{2g}]v_{\rm src}=-2a_{2g}$, the first identity in \eqref{eq:h2-restored}. It also shows that $f_{2g}-\Phi_g|_{S_A}$ depends only on $n$ and the fillings.

	\emph{Restoration.} First sum the three finite principal parts of Proposition~\ref{prop:weak-boundary} at distinct nodal values. Pass to fixed fillings using $T=n-V/2+O(\sigma^2)$, $V=\sigma v$: the period inverse has a unit Jacobian, and $s=S_A+\kappa^2/12$ is bounded on the endpoint circle. The leading coefficient of $\sigma^6\D$ is then $T(J-T)(T-2n)/8$. In particular one need not take a limit of separate nodal collars as $J\to0$, when two of their centres coincide.

	For the comparison in the joint germ, multiply by $(T(J-T))^{2g-2}$ and clear the remaining geometric denominator after period substitution. Remove any common power of $\sigma$ first: the generic finite-chart limit excludes a vertical pole, so the specialized denominator is nonzero as a germ in the fillings. Lemma~\ref{lem:h2-common-completion} gives regular weak coefficients of the cleared source at fixed filling degree. Specializing this equality and cancelling in the fraction field of the fillings thus compares the \emph{summed} weak boundary with the $\sigma^0$ Barnes product of the same source. Its three filled terms coincide with the geometric terms; the single inverse end contributes $\Sigma_g=-[\eps^{2g-2}]G_\eps(-2n+\eps Q/2)$. This fixes the undifferentiated difference, without setting the fillings to zero in any Gaussian pole, and proves the second identity in \eqref{eq:h2-restored}.
\end{proof}
\section{The ordered critical-current comparison}
\label{app:h0-current-proof}
The critical Ward equation leaves a constant undetermined, but
Section~\ref{sec:h0-native-bridge} needs its value in the original
rank-$5/2$ pairing: with no other insertions it is the expectation of
$T_2$. We compare the ordered currents in that pairing with the matrix
currents continued to the Gaussian branch. There the compact period fixes
the constant in each row. When other currents are present, restoring
their contact terms recovers the unshifted stress insertion
(Lemma~\ref{lem:h0-gaussian-completion}).

\subsection{The original functional and its connected filtration}
\label{sec:h0-connected-support}
We give the filtration argument in the original induced module. To count powers, first keep $\varepsilon$ independent of $h$ and put $\tau=h^2$, $c=1-6\varepsilon^2/\tau$. The physical specialization is $\varepsilon=\lambda h$. Write $T_n=h^{2-n/2}L_n$. Their bracket has its noncentral term $\tau(n-m)T_{n+m}$ and central term $\tau(\tau-6\varepsilon^2)(n^3-n)\delta_{n+m,0}/12$. The cyclic values for $T_2,T_3,T_4,T_{n\ge5}$ are $A,0,1/4,0$. In the deformed high-mode state the $T_5$ eigenvalue is $E$.

Use symmetrized PBW monomials in $T_{2-d}$, $d\ge1$, as polynomial coordinates $X_d$ of weight $d$. The cyclic bra is evaluation at $X=0$ since the modes of index at most one form a subalgebra. The oscillator realization on polynomials in $t_j$, $j\ge1$, is
\[
	b_{-j}=t_j,\qquad b_j=\tfrac{\tau j}{2}\partial_{t_j}+\tfrac12\delta_{j,2},
	\qquad b_0=A-3\varepsilon/2,\qquad
	T_n=\sum_k:b_k b_{n-k}:+\varepsilon(n+1)b_n .
\]
Normal ordering places creators on the left. Acting on $1$ gives the stated cyclic values. Acting on a polynomial, $T_{2-d}$ has top weight term multiplication by $t_d$ from the coherent shift in $b_2$. All its other terms raise oscillator weight by at most $d-2$, by inspection of the two indices in the sum. The map $\Phi$ taking symmetrized PBW monomials to their action on $1$ is therefore triangular with diagonal one and polynomial inverse in each finite weight. The outgoing functional on oscillator polynomials is $p\mapsto (\Phi^{-1}p)(0)$. In particular the zero mode of the shifted current is $b_0+\varepsilon=A-\varepsilon/2$, and a connected insertion of that scalar among other slots vanishes.

The following order bound is used only in
Proposition~\ref{prop:h0-inserted-filtration}: it counts the inverse
powers of $\tau$ that derivatives can produce when they hit the phase
exponential.
\begin{lemma}[Order filtration in symmetrized PBW coordinates]\label{lem:h0-operator-order}
	Over the coefficient ring with $A,\varepsilon$ independent, the coefficients of $\tau^j$ in both $T_m$ and the transported $\Phi^{-1}b_l\Phi$ have differential order at most $j$. At order zero they are multiplication operators. The assertion is on finite polynomials, with differential order defined by iterated commutators with coordinate multiplications.
\end{lemma}
\begin{proof}
	For $T_m$ insert the test word $e^X$, $X=\sum u_dT_{2-d}$ of finite
	support, and write $T_me^X=e^Xe^{-\mathrm{ad}X}T_m$. A term with
	$r$ copies of $X$ in the adjoint expansion carries at least $\tau^r$,
	even if the last bracket is central. For a surviving creator $Y$,
	the PBW symbol of $e^XY$ is the derivative at $s=0$ of
	$\exp(\mathrm{BCH}(X,sY))$. A term of the BCH series linear in $Y$
	with $k$ more copies of $X$ has $k$ more brackets. After division
	by the commutative exponential, a term of $u$-degree $r+k$ therefore
	carries at least $\tau^{r+k}$.

	Explicitly, let $P=[\tau^j]T_m$ in PBW coordinates, $U=\sum u_dX_d$
	and $\delta_d P=[P,X_d]$, with $X_d$ acting by multiplication. Then
	\[
		[u^\alpha]\,e^{-U}P(e^U)
		=\frac{(\delta^\alpha P)(1)}{\alpha!}.
	\]
	This includes repeated indices. The left side vanishes for
	$|\alpha|>j$, so $P$ agrees on the test exponential, hence on
	every monomial, with $\sum_{|\alpha|\le j}
		((\delta^\alpha P)(1)/\alpha!)\partial_X^\alpha$.
	At order zero one gets multiplication by $X_d$ for a creator
	and by the cyclic character for a high mode.

	For the transported $b_l$, triangularity gives regular coefficients, and at $\tau=0$ the map $\Phi$ is a polynomial substitution and $b_l$ is multiplication. Induct on $j$ simultaneously in $l$ using
	\[
		[T_m,b_l]=\tau\bigl(-l b_{m+l}
		+\varepsilon m(m+1)\delta_{m+l,0}/2\bigr).
	\]
	In order $j$ of $[b_l,T_{2-d}]$ the right side involves only transported modes of order $j-1$, and the commutators of lower $b_l$ coefficients with the known positive-order parts of $T_{2-d}$ have order at most $j-1$, since a commutator of operators of orders $k,j-k$ has order at most $j-1$. As the order-zero part of $T_{2-d}$ is multiplication by $X_d$, the commutator of the unknown coefficient with each $X_d$ has order at most $j-1$, which is the bound by the commutator characterization. In a fixed weight the inverse map uses finitely many coordinates and no inverse of $\tau$.
\end{proof}

\begin{proposition}[Regular connected phase and inserted filtration]\label{prop:h0-inserted-filtration}
	For the unit-cyclic high-mode state in physical units, the phase $\mathscr P=\tau\log\Psi$ in the commutative PBW symbols is regular in $h$ coefficientwise in $E$, also before the specialization $\varepsilon=\lambda h$. After that specialization, for any fixed finite ordered list of oscillator or Virasoro modes the normalized connected cumulant of $n$ entries belongs to $\tau^{n-1}\Q(A,\lambda)[[h,E]]$ (allowing a fixed ramified coefficient ring in the phase argument before specialization). In particular the normalized current coefficients have the nonnegative refinement grading required by the ordered Ward comparison. The scalar normalizer has the connected degree and parity bound $\deg_{(1,2)}U_k(\vblk,c)\le k+2$, $U_k(-\vblk,c)=(-1)^kU_k(\vblk,c)$, with weights on $\vblk,c-1$.
\end{proposition}
\begin{proof}
	\emph{Regular phase.} Take the ordinary logarithm of the unit-cyclic
	state in PBW symbols. Then $\mathscr P(0,E)=0$, $\mathscr P=O(E)$,
	and each $\mathscr P_j=[E^j]\mathscr P$ is a finite polynomial with
	a Laurent lower bound in $h^{1/2}$. For $m\ge3$ write
	$T_m=\chi_m+\tau V_m+O(\tau^2)$, with $\chi_m$ the cyclic character.
	The order lemma makes $V_m$ first order at most; $T_m1=\chi_m$ makes
	it a derivation. Its value on $X_e$ is the order-zero cyclic symbol
	of $[T_m,T_{2-e}]/\tau$: apply $T_m-\chi_m$ to the one-creator
	vector. This is the full bracket even in symmetrized coordinates.
	For $m=d+2$ the bracket mode has index $4+d-e$, hence
	\[
		V_{d+2}X_e=0\quad(e<d),\qquad V_{d+2}X_d=2d\chi_4=d/2 .
	\]
	Conjugate the high-mode equations by $\exp(\mathscr P/\tau)$ and
	induct on $j$. A differential term $\tau^kD_k$ has order at most
	$k$, so differentiation of the exponential costs at most $k$ inverse
	powers of $\tau$. Terms involving only the regular lower phases are
	therefore regular, as is the moving $T_5$ character $E$. At degree
	$j$ the unknown enters only as $(T_m-\chi_m)\mathscr P_j/\tau$:
	a product with another positive phase degree would exceed $j$.
	A lowest negative coefficient would thus be killed by every $V_m$.
	On a polynomial with largest coordinate $X_d$, $V_{d+2}$ acts as
	$(d/2)\partial_{X_d}$. Descending leaves only a constant, and
	$\mathscr P_j(0)=0$ rules that out. This proves regularity before
	specializing $\varepsilon$.

	\emph{Connected bound.} Cancel the scalar normalizer in each moment.
	Conjugate the ordered modes by $e^{\mathscr P/\tau}$, apply them to
	$1$ and evaluate at the PBW origin. This is the original outgoing
	functional, since $\Psi(0,E)=1$. If $a$ derivatives of a term
	$\tau^kc(X)\partial^\gamma$, $|\gamma|\le k$, remain to act on
	later slots, at most $|\gamma|-a$ inverse powers of $\tau$ have
	been spent. The remaining coefficient is divisible by $\tau^a$.
	There is no infinite sum hidden here: at total $E$-degree $j$ at
	most $j$ phase factors can occur in the entire word. Terms with
	operator orders indexed by $k_1,\ldots,k_n$ thus carry at least
	$h^{2(\sum k_i-j)}$. At fixed $(E,h)$ bidegree only finitely many
	indices contribute. For those indices one acts from right to left
	on finite polynomials; at each slot only derivatives in the
	coordinates of its input and the finitely many phase coefficients
	through degree $j$ can act nontrivially.

	In the Leibniz expansion draw one edge for each derivative hitting
	a later slot. For a fixed assignment the value at $X=0$ factors
	over its connected components. Conversely those assignments occur
	with the same multiplicity in products of the corresponding ordered
	subword moments (distinguish the derivatives before distributing
	them). In the square-zero logarithm a graph with $s$ components
	therefore has multiplier
	$\sum_{\pi\in\Pi_s}(-1)^{|\pi|-1}(|\pi|-1)!=\mathbf1_{s=1}$.
	The surviving graphs cost at least $\tau^{n-1}$; the operators
	were never commuted to form the components. Finally the half-turn
	in Proposition~\ref{prop:h0-state} gives total creator weight
	$\sum d\equiv j\bmod 2$ at $e^j$. The substitutions
	$e^j=h^{j/2}E^j$ and $L_{2-d}=h^{-(1+d/2)}T_{2-d}$ therefore
	leave integral $h$ powers, as do the oscillator transport and
	$\varepsilon=\lambda h$.

	\emph{Normalizer.} With one insertion the normalized $T_2$ expectation is regular at independent $\varepsilon$, and by the differential-state equation and outgoing annihilations it equals $A+30\tau E^3\partial_E\log\mathcal N$. With $\log\mathcal N=\sum_{k\ge1}U_k(\vblk,c)e^{2k}$ plus the logarithmic power, its $E^{2k+2}$ term is $60kh^{k+2}U_k(-A/h,1-6\varepsilon^2/h^2)$. Distinct monomials $(c-1)^a\vblk^b$ give distinct $\varepsilon^{2a}A^b$, so regularity at independent $A,\varepsilon$ gives $\deg_{(1,2)}U_k\le k+2$. The automorphism $L_n\mapsto i^nL_n$ maps $(\vblk,e)\mapsto(-\vblk,ie)$ and fixes the unit leading coefficient, so $U_k(-\vblk,c)=(-1)^kU_k(\vblk,c)$. The logarithmic exponent is polynomial in $c,\vblk$ (Proposition~\ref{prop:h0-state}), with only nonpositive $h$ powers at fixed $\lambda$.
\end{proof}

\subsection{The critical current hierarchy and its contacts}
\label{sec:h0-critical-source}
The scalar comparison uses an ordered current realization in the same Gaussian completion. Use
\begin{equation}\label{eq:h0-current-units}
	\begin{gathered}
		h_{\rm mon}=E^2h=2h_{\rm src},\qquad
		\varepsilon_{\rm mon}=E^2\varepsilon=-2h_{\rm src}Q_s,\\
		\varepsilon=\lambda h,\qquad \lambda=-Q_s,\qquad \tau=h^2,\qquad
		a=-2J_{\rm compact},\quad A=E^{-2}a.
	\end{gathered}
\end{equation}
Here $h_{\rm src},J_{\rm compact}$ are source quantities transported to
the monic chart. The relation $L(P_h)=A-\varepsilon/2$ is in physical units.
For $n\ge2$, normalized connected currents acquire the factor
$s_n=(-1)^n2^{2-n}$ after affine pullback. The planar cylinder also
acquires the direct half-Cauchy term. Inverting the source coordinate of
an insertion, $V_{\rm src}(X)\mapsto V_{\rm src}(X)-s/(Z-X)$, gives
$\xi=a_cX+b_c$, $z=a_cZ+b_c$, and
$-s/(Z-X)=-a_cs/(z-\xi)$. Thus the insertion derivative scales by
$a_c^{-1}$, and an $n$-current source coefficient by $a_c^{-n}$.

\begin{lemma}[Compact critical-current continuation]
	\label{lem:h0-critical-currents}
	Each fixed-index centred source current, its prescribed finite regular
	jets and its ordered compact projections have a regular critical limit
	in \eqref{eq:h0-critical-chart}. The limiting normalized Ward forcing is
	the native forcing with the units \eqref{eq:h0-current-units}.
\end{lemma}
\begin{proof}
	\emph{The labelled equation before the limit.} Write $\epsilon=h_{\rm src}$ and use distinct square-zero labels $\eta_i$ for the source parameters of \eqref{eq:inserted-source}. After the affine substitution of \eqref{eq:h0-critical-chart} put
	\[
		\widetilde W_n(\xi_1,\ldots,\xi_n)=a_c^{-n}W_n(X_1,\ldots,X_n),\quad
		w_V(\xi)=a_c^{-1}(X^2+\mathfrak t_1/2),\quad
		s_i^{\rm src}=-\eta_i/(2a_c).
	\]
	By \eqref{eq:source-correlators} the coefficients of $P_\eta^u=w_V-2\widetilde R_{s(\eta)}$ and $D_\eta^u(\xi,z)=\widetilde W_{2,s(\eta)}(\xi,z)$ are the undressed currents $C_n^u$ (the $n$-current being $s_n\widetilde W_n$ for $n\ge2$): $P_\eta^u(\xi)=\sum_{B\subset I}\eta_B C^u_{|B|+1}(\xi,B)$ and $D_\eta^u(\xi,z)=\sum_{B\subset I}\eta_B C^u_{|B|+2}(\xi,z,B)$, $\eta_B=\prod_{i\in B}\eta_i$. In a term with explicit $\eta_i$ the label $i$ is omitted from the internal list, and evaluation at $z_i$ means replacement in its original position; the same convention is used for the native cumulants. Here $\varepsilon_m=-2\epsilon Q_s$ and $\tau_m=4\epsilon^2$. Complete the square in \eqref{eq:inserted-source}, multiply by $4a_c^{-2}$, and keep the transformed accessory. With
	\[
		k(\xi,z)=\frac{1}{2(\xi-z)^2},\qquad
		\mathcal D_i=\frac{1}{(\xi-z_i)^2}+\frac{1}{\xi-z_i}\partial_{z_i},\qquad
		\mathcal K_z f(\xi)=\partial_z\frac{f(\xi)-f(z)}{\xi-z},
	\]
	the source contact becomes $2\eta_i\mathcal K_{z_i}\widetilde R_s=\eta_i(\mathcal K_{z_i}w_V-\mathcal K_{z_i}P^u_\eta)$; the first summand is $a_c^{-3}\eta_i$, and $-\mathcal K_z f(\xi)=\mathcal D_z f(z)-2k(\xi,z)f(\xi)$. The background derivative of $w_V$ cancels the raw-filling shift as in \eqref{eq:cubic-centred-stress}. Hence
	\begin{align}
		(P_\eta^u)^2+\varepsilon_m\partial_\xi P_\eta^u+\tau_m D_\eta^u(\xi,\xi)
		={} & \mathcal M_\eta(\xi)\notag                   \\
		    & +\sum_i\eta_i\bigl(\mathcal D_iP_\eta^u(z_i)
		-2k(\xi,z_i)P_\eta^u(\xi)\bigr),
		\label{eq:h0-undressed}
	\end{align}
	\[
		\mathcal M_\eta(\xi)=a_c^{-2}\bigl[X^4+\mathfrak t_1 X^2-4JX
			+\mathfrak t_1^2/4-4\mathcal H_{s(\eta)}\bigr]
		+a_c^{-3}\sum_i\eta_i ,\qquad X=(\xi-b_c)/a_c,
	\]
	whose unsourced value is $y_\delta^2+a_c^{-2}(u_{\rm src}-u_1)$ and whose nonempty source coefficients are independent of $\xi$. For the planar cylinder the forcing constant is $2\widetilde H_{20}+a_c^{-3}=\Pi_\delta(\mathcal K_z y_\delta)$, $\widetilde H_{20}=a_c^{-3}H^{\rm src}_{20}$, $\Pi_\delta F=\oint F\dd \xi/y_\delta\,/\oint\dd \xi/y_\delta$, and the normalized undressed cylinder is
	\[
		W_{2,0}^{\rm aff}(\xi,z)=\frac{T(\xi,z)-\Pi_\delta T(\cdot,z)}{y_\delta(\xi)},
		\qquad T(\xi,z)=-\tfrac12\mathcal K_z y_\delta(\xi).
	\]
	Apart from the transformed accessory, the polynomial forcing depends on
	$\delta$ through $y_\delta^2$ and the bare-potential contact
	$a_c^{-3}\sum_i\eta_i$. Since $(a_c^{-3})^2=-\delta$, this contact is
	$O(|\delta|^{1/2})$ on the chosen lift. It must still be kept in the
	finite-$\delta$ projection above: it is the combined forcing that is
	continued.

	\emph{Quadratic dressing.} Put $C_2^d=C_2^u+k$ and $C_n^d=C_n^u$ otherwise, i.e.\ add $\sum_{i<j}\eta_i\eta_jk(z_i,z_j)$ to the connected logarithm. Then $P_\eta^d=P_\eta^u+B_\xi$ with $B_\xi=\sum_i\eta_ik(\xi,z_i)$, and $D_\eta^d=D_\eta^u+k$. Kernels are expanded in the inherited cone with the active variable inside the spectators, and the direct pair is subtracted before coincidence. The left side of \eqref{eq:h0-undressed} changes by $2B_\xi P_\eta^u+B_\xi^2+\varepsilon_m\partial_\xi B_\xi$: the first term cancels the active contact, $B_\xi^2$ converts the remaining contacts to dressed ones by $2k(\xi,z_i)k(\xi,z_j)=(\mathcal D_i+\mathcal D_j)k(z_i,z_j)$, and $\partial_\xi k(\xi,z_i)=-(\xi-z_i)^{-3}$. So at every source degree
	\begin{align}
		(P_\eta^d)^2+\varepsilon_m\partial_\xi P_\eta^d
		+\tau_m(D_\eta^d-k)_{\rm diag}
		={} & \mathcal M_\eta(\xi)+\sum_i\eta_i\mathcal D_iP_\eta^d(z_i)\notag \\
		    & -\varepsilon_m\sum_i\frac{\eta_i}{(\xi-z_i)^3} ,
		\label{eq:h0-dressed}
	\end{align}
	the last term being the background-charge contact at one spectator.

	\emph{Critical regularity.} Work on a smooth limiting cubic and
	transport the compact contour $\gamma_\delta$ around the same cut, away
	from the remote root. Write $\mathcal I_\delta(f)=
		(2\pi i)^{-1}\oint_{\gamma_\delta}f\,\dd\xi$.
	The planar one-point current is $y_\delta$ and its
	half-order correction is $-\varepsilon_m y_\delta'/(2y_\delta)$.
	By the occupation identity after \eqref{eq:source-correlators} the
	unsourced current has period $a-\varepsilon_m/2$, where
	$a=\mathcal I_\delta(y_\delta)$; mixed periods vanish.
	These seeds and the undressed planar cylinder above are regular on
	the contour.

	Use the undressed equation \eqref{eq:h0-undressed}. For $n$ slots
	at order $h_m^r$, $h_m=2\epsilon$, induct on $d=r+n-2$, starting
	from the seeds of $d=-1,0$. Remove the two products of the unknown
	row $Q_\delta$ with $y_\delta$. In each remaining split product the
	two complexities are nonnegative and sum to $d-1$. The derivative
	uses $(r-1,n)$, the coincidence $(r-2,n+1)$, and a spectator
	contact $(r,n-1)$, all of complexity $d-1$ when present.
	Collect this known forcing on the right as $R_\delta$. Only a
	constant $c_\delta$ in the active variable remains to be found;
	it may depend on the spectators. With $\ell_\delta$ the prescribed
	coefficient of the period, the equation and its solution for the
	constant are
	\[
		2y_\delta Q_\delta=R_\delta+c_\delta,\qquad
		c_\delta=
		\frac{\ell_\delta-\mathcal I_\delta(R_\delta/(2y_\delta))}
		{\mathcal I_\delta(1/(2y_\delta))},
		\qquad \ell_\delta=\mathcal I_\delta(Q_\delta).
	\]
	The denominator tends to the normalized period of $\dd \xi/(2y_0)$ on the
	nontrivial compact cycle of the smooth cubic, hence is nonzero.
	It is also $\partial_u a$ at $\delta=0$, so one may hold $a$ fixed
	on a holomorphic section. For $\delta\ne0$ the projected row is the
	actual source row: both satisfy the same equation, and a difference
	proportional to $1/y_\delta$ cannot have zero period unless it vanishes.

	It remains to justify taking the coincidence inside this induction.
	Choose small branch-free disks on the chosen sheets and use fixed,
	separated representatives for the nested contours, away from the
	free-variable disks. Off the contact diagonals the displayed solve
	is holomorphic in the variables and the parameter: $y_\delta$ is a
	unit there, and the integrations preserve holomorphy. Initially one
	may use the lift $q=a_c^{-3}$, $q^2=-\delta$. At each fixed index
	there are only finitely many products, derivatives and divided
	differences of lower rows. Multiplication by a fixed product of
	powers of the spectral differences therefore leaves a jointly
	holomorphic numerator, including at $q=0$. On a same-sheet diagonal
	the finite-quartic cancellation (Lemma~\ref{lem:all-hierarchy})
	makes its requisite normal Taylor coefficients vanish for $q\ne0$.
	To see the order of these operations explicitly, write $d=\xi-z$ in
	two of the free disks. After clearing the other poles the term is
	$N(q,d,z)/d^m$. For $j<m$ its Taylor coefficient
	$\partial_d^j N(q,0,z)/j!$ vanishes on the punctured $q$-disk and
	is holomorphic across $q=0$; it therefore vanishes there too.
	The diagonal at the limit is $\partial_d^m N(0,0,z)/m!$, not a
	quotient obtained by putting $d=0$ in the forcing. The same
	argument on the dense open part of each remaining diagonal makes
	its Taylor coefficients vanish up to the intersections.
	Dividing out these factors successively
	gives the regular restriction and its jets, also where same-sheet
	diagonals meet. This proves the induction without removing genuine
	conjugate-diagonal poles. At a simple moving branch point
	$\xi=e(\delta)+t^2$, $y_\delta/t$ is a unit, so a pole-cleared jet
	there costs only a finite power of $t$, not of $\delta$.
	The only explicit $q$ contact entered the
	combined cylinder constant above; the normalized rows depend on
	$\delta$ through $y_\delta$ and its periods. For dressed rows one
	restores the spectator contacts and subtracts the direct pair before
	coincidence. No oscillator identity is used in this continuation.

	\emph{Physical units.} The currents now have a limit. To compare
	their stress with the block we still have to rescale the contact
	terms and the accessory. At $\delta=0$ apply $\xi=Ex+1/12$, $w=Ey_E$.
	The connected normalization is $\tau^{1-n}$, one current contributes
	$E$, and $\tau_m=E^4\tau$, so
	\begin{equation}\label{eq:h0-hierarchy-scale}
		C_{n,m}(\xi_1,\ldots,\xi_n)=E^{4-3n} C_{n,\rm phys}(x_1,\ldots,x_n),\qquad
		k_m(\xi,z)=E^{-2}k_{\rm phys}(x,z_{\rm phys}),
	\end{equation}
	equivalently $\eta_{i,m}=E^3\eta_{i,\rm phys}$, $P_m=EP_{\rm phys}$, $D_m=E^{-2}D_{\rm phys}$. With $\partial_\xi=E^{-1}\partial_x$ and $\varepsilon_m=E^2\varepsilon$, every term of \eqref{eq:h0-dressed} carries $E^2$ (or $E^{5-3n}$ in its $n$-current row), and division gives the physical equation with $\tau=h^2$, $\varepsilon=\lambda h$; compact periods become $A-\varepsilon/2$ and zero. The unsourced stress is $a_c^{-2}(u_{\rm src}-u_1)+y_\delta^2$, whose order-$r$ coefficient in $h_m=2h_{\rm src}$ is $a_c^{-2}2^{-r}u_r^{\rm src}$, $u_r^{\rm src}=[h_{\rm src}^r]u_{\rm src}$. Hence
	\begin{equation}\label{eq:h0-accessory-scale}
		\kappa_r=\lim_{\delta\to0}a_c^{-2}2^{-r}u_r^{\rm src},\qquad
		H_r=E^{2r-2}\kappa_r\quad(r>0),
	\end{equation}
	using division of the stress by $E^2$ and $h_m=E^2h$; the planar part is $Ex^3+x^2/4+H$ by \eqref{eq:h0-geometric-dictionary}. Thus $H_{2g}=E^{4g-2}\kappa_{2g}$ is the unshifted physical stress, derived in the source convention alone.
\end{proof}

\subsection{Ordered Gaussian completion and native uniqueness}

\begin{lemma}[Laurent coincidence after contact cancellation]\label{lem:h0-laurent-clearing}
	Fix a coefficient of $E$ in a finite undressed expression from the continued hierarchy, with its nested compact integrations on the Gaussian sheet. Put $t_i=1/x_i$ for its free slots. If the same-sheet diagonal is removable at finite exterior points, it remains removable in the meromorphic germ at the simultaneous Gaussian infinities. The germ is a power series on a polydisc after multiplication by a finite coordinate monomial. In particular the direct-subtracted diagonal coefficients, including those with exterior spectators, are finite Laurent convolutions.
\end{lemma}
\begin{proof}
	Use the branch of $y_0/x$ which is a holomorphic unit for $t_i$ near zero. Each fixed coefficient of the binomial expansion of $y_E^{\pm1}$ is meromorphic there with a finite coordinate pole order. All internal integration contours in a fixed recursive tree lie in a bounded region. Free-bound factors $x_i-z$ have the form $t_i^{-1}(1-t_i z)$, with the second factor uniformly a unit for sufficiently small $t_i$ on these contours. A free-free factor satisfies $x_i-x_j=(t_j-t_i)/(t_it_j)$. Thus multiplying by finitely many coordinate powers and contact powers clears every denominator in the tree. After integrating, the numerator is holomorphic on a polydisc: differentiation and coefficient extraction on fixed compact contours preserve holomorphy, and the only period denominators in this completion are nonzero units independent of the free positions. When a lower restriction is used in the tree, apply this argument inductively after performing the lower cancellation.

	Explicitly, write such a coefficient as
	\[
		\frac{A(t_1,\ldots,t_n)}{\prod_i t_i^{N_i}
			\prod_{i<j}(t_i-t_j)^{m_{ij}}},
	\]
	where $A$ is holomorphic and $N_i,m_{ij}\ge0$. At a generic point of $t_i=t_j$ away from other divisors, ordinary-sheet removability forces the first $m_{ij}$ normal Taylor coefficients of $A$ to vanish. They are holomorphic functions on that hyperplane, so they vanish also at its intersections with all the other hyperplanes and coordinate divisors. Taylor division cancels $(t_i-t_j)^{m_{ij}}$ on a smaller polydisc. Repeat for each pair, using the same dense open subsets after each division; no restriction to a multiple intersection before cancellation is used. This leaves only coordinate poles. The fixed-contour construction and same-sheet removability of Lemma~\ref{lem:h0-critical-currents} ensure these hypotheses at every fixed shell, including the coincidence inputs to its next shell. The $E$ coefficients inherit removability because the lower jets are jointly regular in $E$ on the finite diagonal.

	Consequently an undressed coefficient has upper Laurent bounds $x_i^{a_i}$ with $a_i\le N_i$. Identifying two free slots at a prescribed total exponent $a_i+a_j=k$ restricts each to a finite interval, for example $k-N_j\le a_i\le N_i$. For ordered moments restore the direct half-Cauchy factors only after the division; their expanded monomials have powers $u^{m-1}z^{-m-1}$ with $m\ge1$ in the prescribed cone. Subtract the direct active pair before identifying it. Each remaining matching to exterior spectators has bounded $m$ at fixed exterior coefficients: the outermost contracted label determines its negative power, and one proceeds inward. For an uncontracted spectator the undressed upper bound applies. Finite partition sums and square-zero source inversion introduce only finitely many such normal-ordered terms and matchings. Hence all remaining shifts of the active upper bounds are finite and the same interval argument applies. This proves finiteness without declaring conjugate-sheet poles removable or interchanging nested integrations.
\end{proof}

\begin{lemma}[Nested contours and the Gaussian projection]
	\label{lem:h0-gaussian-projection}
	At each fixed target index the continued hierarchy has an $E$-regular
	expansion in the original Gaussian Laurent ordering, and its compact
	projections are given by \eqref{eq:h0-gaussian-projection}.
\end{lemma}
\begin{proof}
	Initially take generic $H\ne0$ independent of $E$. Unfold the finite
	recursive expression into a tree, copying each reused expression and
	renaming all bound variables. At every projection place its integration
	radius below all its free spectral radii, and all descendant radii below
	that radius. These inequalities are acyclic: interacting bound variables
	have nested scopes, whereas sibling products have independent copied
	variables. A finite system of circles therefore exists outside the
	Gaussian cut and inside the external variables in their inherited order.
	Spectral derivatives preserve scopes: locally the circles are fixed
	below every relevant free-variable neighborhood. Moduli derivatives also
	differentiate $y_E$ and the period denominator. The same fixed circles
	represent the transported cycles while roots move without crossing them,
	so no contour-velocity term occurs. A divided difference uses separate copies;
	all their internal contours stay below every enclosing free variable.
	Coincidence identifies free variables, not integration variables, so it
	introduces no reverse nesting condition.

	For small $E$ the two finite roots remain inside all these circles and
	the escaping root outside them. The branches of $y_E^{\pm1}$ are
	holomorphic in $E$ on the contours; moreover
	$\Omega_E=(2\pi i)^{-1}\oint_\gamma\dd x/y_E$ has $\Omega_0=2$. The allowed finite operations
	and division by this unit preserve $E$-regularity, including nested
	ordered periods. At each finite $E$ order expand
	\[
		y_E^{\pm1}=y_0^{\pm1}
		\left(1+\frac{Ex^3}{y_0^2}\right)^{\pm1/2}.
	\]
	Expanding each contact kernel in its prescribed inner/outer variables,
	then applying Cauchy extraction from the innermost node outward, gives
	\begin{equation}\label{eq:h0-gaussian-projection}
		\Pi_EF=\frac{L_x(F/y_E)}{L_x(1/y_E)}.
	\end{equation}
	Cauchy extraction preserves the ordering of the original nested periods. The escaping root remains encoded in the Taylor coefficients;
	it has not been removed from the curve. In particular
	$L(y_E'/y_E)=1$, retaining the half-period.

	Lemma~\ref{lem:h0-laurent-clearing} applies to the undressed finite tree. Its upper Laurent bounds give the direct-subtracted coincidence operations in the original cone, before using the sharper native oscillator support. Connected subtractions and finite nilpotent-source inversion preserve these properties.
\end{proof}

\begin{lemma}[The native stress array]
	\label{lem:h0-native-stress}
	In the original pairing the normalized sourced stress is \eqref{eq:h0-native-stress-array}; its coefficient of $x^{p-2}$ is the normalized insertion of $T_p$. For the empty list it equals $Ex^3+x^2/4+\langle T_2\rangle_0$, and for a nonempty list it has the contact form \eqref{eq:h0-native-constant-row}, with the same contact and differential operators as the physical version of \eqref{eq:h0-dressed}.
\end{lemma}
\begin{proof}
	Use the inverted shifted free-field current $J(x)=\sum_j(b_j+\varepsilon\delta_{j0})x^{j-1}=p(x)+\varepsilon/x$, with $[b_i,b_j]=\tau i\delta_{i+j,0}/2$ and, from the normally ordered oscillator formula of Section~\ref{sec:h0-connected-support},
	$[T_n,b_l]=\tau\bigl(-l b_{n+l}+\tfrac{\varepsilon}{2}n(n+1)\delta_{n+l,0}\bigr)$,
	where $T_n=h^{2-n/2}L_n$. Since $\varepsilon^2/x^2+\varepsilon\partial_x(\varepsilon/x)=0$, the operator identity including its scalar part is
	\begin{equation}
		:J^2:+\varepsilon\partial_xJ
		=:p^2:+\varepsilon\partial_xp+\frac{2\varepsilon p}{x}
		=\sum_{j\in\mathbb Z}T_j x^{j-2},
		\label{eq:h0-exact-stress}
	\end{equation}
	so the mode at $x^0$ is exactly the unshifted $T_2=hL_2$ with no counterterm. Put $X_\eta=\prod_i(1+\eta_iJ(z_i)/\tau)$ in the inherited order, $Z_\eta=\ell(X_\eta I)$ and $\langle O\rangle_\eta=\ell(OX_\eta I)/Z_\eta$. The coefficients of $\tau\log(Z_\eta/Z_0)$ are the arity-normalized ordered connected cumulants; with two inner active labels, $P_\eta(x)=\langle J(x)\rangle_\eta$ and $\tau D_\eta(u,v)=\langle J(u)J(v)\rangle_\eta-P_\eta(u)P_\eta(v)$. Subtract the direct contraction $\tau k(u,v)$ before coincidence. The finite sum for each coefficient is justified in Lemma~\ref{lem:h0-native-support} below, using only the ket and the mode algebra. Thus the normalized stress insertion is exactly
	\begin{equation}\label{eq:h0-native-stress-array}
		\mathcal S_\eta(x)=P_\eta(x)^2+\varepsilon\partial_xP_\eta(x)
		+\tau(D_\eta-k)_{\rm diag},
	\end{equation}
	with no spectator contraction discarded, and $[x^{p-2}]\mathcal S_\eta$ is the insertion of $T_p$.

	For the empty list the modes $p\le1$ kill the bra, $p\ge3$ act by their character on the ket, and $p=2$ is the accessory, so $\mathcal S_0=Ex^3+x^2/4+\langle T_2\rangle_0$. For a nonempty list commute $T_p$, $p\ge3$, through $X_\eta$; its ket eigenvalue cancels after division by $Z_\eta$ and extraction of a nonempty label coefficient. With $j_l=b_l+\varepsilon\delta_{l0}$ the replacement at a spectator is $[T_p,j_l]/\tau=-lj_{p+l}+\varepsilon p(p-1)\delta_{p+l,0}/2$, the first term in that label's position. Extracting $[\eta_I]$ with a replacement $O_i$ is the derivative of the connected logarithm with that label replaced (give it its own square-zero coefficient), and the explicit $\eta_i$ lets the denominator omit label $i$; a scalar replacement contributes only at one spectator. In the inner-$x$ cone, for $F(z)=\sum_lm_lz^{l-1}$, $[x^j]\bigl(F(z)/(x-z)^2+F'(z)/(x-z)\bigr)=\sum_l(j-l+2)m_lz^{l-j-3}$, which for $p=j+2$, $l=p+k$ is the replacement coefficient $-km_{p+k}$; and $[x^{p-2}](-\varepsilon/(x-z)^3)=\varepsilon p(p-1)z^{-p-1}/2$ for $p\ge2$. These are the two complete contact tails; the low rows have no negative powers in this cone and the missing constant row is the actual $T_2$ insertion. Explicitly, with
	$C_m(I)=\tau^{1-m}\kappa(J(z_1),\ldots,J(z_m))$ and $A_m^{\rm nat}(I)=\tau^{-m}\kappa(T_2,J(z_1),\ldots,J(z_m))$,
	\begin{align}
		[\eta_I]\mathcal S_\eta & =O_m(x;I)+K_m^{\rm nat}(I),\notag     \\
		O_m(x;I)                & =\sum_i\left[\frac{C_m(I)}{(x-z_i)^2}
			+\frac{\partial_i C_m(I)}{x-z_i}\right]
		-\mathbf1_{m=1}\frac{\varepsilon}{(x-z_1)^3},\notag             \\
		K_m^{\rm nat}(I)        & =A_m^{\rm nat}(I)-[x^0]O_m(x;I),
		\label{eq:h0-native-constant-row}
	\end{align}
	e.g.\ $K_1^{\rm nat}=A_1^{\rm nat}-P/z^2+P'/z-\varepsilon/z^3$; for $m>1$ the central term is absent but inherited lower contacts remain. This is the physical form of \eqref{eq:h0-dressed} with the native constant in place of the source constant, with the same contact and differential operators.

	For the ket derivative let $\mathsf A_E=T_2-2ET_1+6E^2T_0$, so $\mathsf A_EI=(A+30\tau E^3\partial_E)I$. The bra kills $T_1,T_0$ and the insertions are fixed in oscillator coordinates at fixed $A,h,\lambda$, so
	\[
		\frac{\ell(T_2X_\eta I)}{Z_\eta}
		=A+30\tau E^3\partial_E\log Z_\eta
		+\frac{\ell([\mathsf A_E,X_\eta]I)}{Z_\eta} ;
	\]
	at nonempty degree the logarithmic derivative is that of $Z_\eta/Z_0$, and at the empty list this is the unshifted accessory of the scalar flow.
\end{proof}

At empty source this derivative also checks the state normalization.
The power $e^\alpha$ in Proposition~\ref{prop:h0-state} contributes
$30h^2\alpha E^2$, while the regular part starts contributing at $E^4$.
With $\vblk=-A/h$ and $c=1-6\lambda^2$ this gives
\[
	\langle T_2\rangle_0
	=A+\bigl(30A^2+h^2(1+7\lambda^2/2)\bigr)E^2+O(E^4).
\]

\begin{lemma}[Finite native support]
	\label{lem:h0-native-support}
	At fixed $E$ order the ordered native current coefficients have separately bounded upper Laurent exponents in each uncontracted variable, and their direct-subtracted coincidences are finite convolutions in the same radial order as the continued source.
\end{lemma}
\begin{proof}
	Proposition~\ref{prop:h0-inserted-filtration} proves the connected filtration for each finite list of modes. For the field sums we also need spectral support before coincidence. In oscillator coordinates the part of $T_{d+2}-\chi_{d+2}$ lowering weight by exactly $d$ is $(\tau d/2)\partial_{t_d}$, $d\ge1$; all other terms lower it further. Here $\chi$ denotes the $E=0$ character. Induct on the $E$ degree $j$, starting from the constant ket. If the finite coefficient at $E^j$ had top weight $w>3j$, its top part would be killed by every $\partial_{t_d}$: the high-mode right side vanishes except for $d=3$, where the preceding coefficient has weight at most $3(j-1)<w-3$. This is impossible for $w>0$. Scalar normalization cancels in the paired currents. In a completely normal-ordered word, all positive derivatives act directly on the ket, so each positive index is at most $\max(3j,2)$ at $E^j$, including the coherent shift. Negative modes only multiply. This supplies separate upper Laurent bounds for each uncontracted variable before applying the outgoing bra. The inverted convention places the inner variable on the left in each ordered operator pair. Commuting $b_k$ from the left slot past $b_{-k}$ in the right slot contracts an inner $u$ with an outer $z$ and contributes $\frac{\tau}{2}\sum_{k\ge1} k u^{k-1} z^{-k-1}$.

	To take the diagonal, fix $E^j$ and all exterior exponents $\beta_i$
	first, with $u,v$ the two innermost slots. The spectator modes are
	now fixed: $l_i=\beta_i+1$. Cancel the scalar normalizer and let
	the spectator word act on the unit-cyclic ket \emph{first}. It
	produces a polynomial of weight at most
	\[
		W=3j+\sum_i\max(0,-l_i),\qquad N=\max(W,2)-1.
	\]
	Indeed, only a negative mode can raise weight. The same bound holds
	for any subword and ket degree at most $j$. On this polynomial use
	$J(u)J(v)-\tau k(u,v)={:}J(u)J(v){:}$, normal ordering just the
	two active slots. Each active positive derivative now acts on the
	polynomial, not on an active creator, so each active exponent is at
	most $N$. At merged exponent $p$ the sum is restricted to
	\[
		a+b=p,\qquad p-N\le a\le N .
	\]
	The subtraction is necessary: at $p=-2$ the direct kernel alone
	would contribute one term for every positive mode. It removes no
	action on the spectators. In particular the two active slots can
	still contract with \emph{two distinct} spectator creators.

	In the raw sourced numerator the direct pair multiplies $Z_\eta$,
	so after division its contribution is exactly $\tau k(u,v)$.
	At fixed label degree the inverse of $Z_\eta/Z_0$ and the product
	of the two means are finite sums over disjoint sublists. Every
	spectator exponent therefore still fixes a single mode in one
	factor. If the actives are in different factors, each separately
	obeys the same bound. Thus the interval above applies also to the
	direct-subtracted connected pair, uniformly in $h$; its refinement
	coefficients may be summed there using
	Proposition~\ref{prop:h0-inserted-filtration}. The native diagonal
	in \eqref{eq:h0-native-stress-array} is consequently a finite
	coefficient sum in the stated order, not an evaluation of the raw
	kernel at equal arguments.

	For example, at $E=0$ take both spectator modes to be $B=b_{-1}$.
	Then $T_2\,1=A$, $[T_2,B]=\tau b_1$, $b_1\,1=0$ and
	$[[T_2,B],B]=\tau^2/2$. Thus $T_2B\,1=AB\,1$ while
	$T_2B^2\,1=AB^2\,1+\tau^2/2$. All terms containing $A$ cancel
	in the ordered cumulant:
	\[
		[E^0 z_1^{-2}z_2^{-2}]\,A_2^{\rm nat}(z_1,z_2)
		=\tau^{-2}\kappa(T_2,B,B)\big|_{E=0}=\tfrac12 .
	\]
	Dropping double spectator contractions would lose this constant.
\end{proof}

\begin{lemma}[Recursive-contour Gaussian bridge]
	\label{lem:h0-gaussian-completion}
	At each fixed target index the currents and stress accessories of the continued hierarchy equal those of the original outgoing functional. In particular its direct-subtracted coincidences are the original native normal-ordered coincidences, including spectator contacts.
\end{lemma}
\begin{proof}
	\emph{The common coefficient space.} Work at fixed $E$ degree in
	the Gaussian Laurent expansion, with the active slots inside the
	spectators. On the source side Lemmas~\ref{lem:h0-laurent-clearing}
	and~\ref{lem:h0-gaussian-projection} give the diagonal and ordered
	projection directly from the compact contours, without using the
	native support. On the native side Lemma~\ref{lem:h0-native-support}
	bounds the active exponents after fixing the spectators. The same
	reasoning controls the replacement in \eqref{eq:h0-native-constant-row}:
	with every other exponent fixed, the old exponent $a$ at $z_i$ is
	bounded above by the weight after its outer subword, allowing for
	the coherent index $2$. Indeed in the prescribed order
	\[
		\mathcal D_i z_i^a=
		\sum_{s\ge0}(s+1-a)x^s z_i^{a-s-2}.
	\]
	A fixed output exponent $\beta_i$ forces $s=a-\beta_i-2\ge0$,
	leaving finitely many terms. The explicit background-charge contact
	is already a single kernel. At each $E$ degree the reciprocal
	$1/y_E$ too is Laurent bounded above, by the binomial expansion in
	Lemma~\ref{lem:h0-gaussian-projection}. Hence multiplication by
	this reciprocal and extraction of $L=[x^{-1}]$ only use finite
	sums at each prescribed coefficient.

	\emph{Initial data.} At planar one-point order both stresses have the form $P_0^2=Ex^3+x^2/4+H$. The coherent $b_2$ selects the Gaussian root beginning with $x/2$ at $E=0$. Its compact coefficient is $L(P_0)=A$. This determines $H$ on the selected branch because $U=L(1/(2y_E))=1+O(E)$ is a unit. At first order the Miura derivative forces $-\varepsilon y_E'/(2y_E)$ up to a multiple of $1/(2y_E)$. Since $L(y_E'/y_E)=1$, this already has the required coefficient $-\varepsilon/2$. For the planar cylinder, subtract the direct half-Cauchy contraction fixed by the Heisenberg bracket. The one-spectator Ward equation leaves only a difference $c(z)/(2y_E)$. Its compact coefficient is zero because the zero mode is scalar in a connected correlator with a spectator. Thus $U c(z)=0$ and the two cylinders agree.

	\emph{Induction.} At fixed $\lambda$, compare a row of order $h^r$ with $n-1$ spectator labels, of complexity $d=r+n-2$. Extract those labels in \eqref{eq:h0-dressed} and in \eqref{eq:h0-native-stress-array}--\eqref{eq:h0-native-constant-row}. Removing the two products of the target with the planar one-point current leaves split products whose complexities add to $d-1$. The derivative of the preceding order, the lower coincidence and the replacement contact also have complexity $d-1$. Thus induction identifies their sum $R$, including its prescribed coincidence. Both equations take the form $2y_EQ=R+c(I)$ for the unknown current $Q$. The known zero mode $\ell=L(Q)$ gives
	\begin{equation}\label{eq:h0-accessory-uniqueness}
		c(I)=\frac{\ell-L(R/(2y_E))}{U},\qquad U=L(1/(2y_E)).
	\end{equation}
	For a mixed row $\ell=0$; for an unsourced stable row it is the corresponding coefficient of $A-\varepsilon/2$. Because $U$ is a unit, equality of $R$ and $\ell$ determines first the constant, then the whole current, coefficientwise in $E$.

	In this induction the coincidence is always that of a lower
	two-active row: subtract its direct kernel, then sum at fixed
	exterior exponents. Equality of the separated coefficients implies
	equality of these sums since both have finite support on each
	required fibre. No simultaneous collision with an exterior
	spectator is used. Finally \eqref{eq:h0-native-constant-row}
	recovers the actual native stress insertion by adding $[x^0]O_m$
	to the common split constant for a nonempty list. For the empty
	list this constant is already the unshifted $\langle T_2\rangle_0$.
	Substitution of $H(A,E)$ gives \eqref{eq:h0-accessory-scale} and
	transfers the native support bounds to the continued currents.
\end{proof}
\section{Periods and Fourier coefficients at the Painlev\'e I cusp}
\label{app:h0-painleve}
\subsection{The marked cubic and the modular anomaly}
We use the notation of Section~\ref{sec:h0-painleve}. In this appendix
$\oint$ denotes an ordinary period, so $\oint_\gamma y_E\,\dd x=2\pi\mathrm i A$.
The first two lemmas keep the filling fixed: they identify the stable
free energies, then fix the two integration functions not determined
by the stable comparison. The last lemma passes to a different
expansion, at fixed Fourier momentum.
Let $H=H(A,E)$ and $P=Ex^3+x^2/4+H=y_E^2$ as in
\eqref{eq:h0-geometric-dictionary}. Choose $\ell^5=E/4$ and set
\begin{equation}\label{eq:h0-pi-cubic}
	X=\ell\left(x+\frac1{12E}\right),\qquad Y=-y_E/\ell,\qquad
	t=-\frac1{96E\ell^3},\qquad u=\frac{H+1/(864E^2)}{\ell^2}.
\end{equation}
Translation removes the quadratic term and gives $Y^2=4X^3+2tX+u$.
Since $Y\,\dd X=-y_E\,\dd x$, the IILZ period is $\nu=-A$.
To fix the cusp and its time branch, let $d=\Disc_xP=-H(1+432E^2H)/16$.
The IILZ discriminant and holomorphic period are
\[
	\Delta=16\ell^6d/E^4,\qquad \omega=\oint_\gamma\dd X/Y
	=-\ell^2\oint_\gamma\dd x/y_E .
\]
Here $H(A,0)=A$. With $g_2=-2t$, the nome satisfies
$q\sim\Delta/(1728g_2^3)\sim-AE^2=-\mathrm i\nu/(48s)$, and
$(\omega/2\pi)^5\sim-1/(24s)$, as in \cite[(4.68)--(4.69)]{IILZ}.
The nome does not fix the dual cycle: adding $j\gamma$ to $\gamma^\vee$
leaves $q$ unchanged but adds $\pi\mathrm i j\nu^2$ to $F_0$. We fix
the lift and the logarithms by the planar asymptotic (4.70a) there.

\begin{lemma}[The stable amplitudes in IILZ units]\label{lem:h0-pi-modular}
	For $g\ge2$ the marked amplitude $F_g^\star$ of
	\eqref{eq:h0-star-amplitude} is $F_g^{(B)}(t,\nu)$ in the chart
	\eqref{eq:h0-pi-cubic}.
\end{lemma}
\begin{proof}
	Put $p=2g-2$. On the monic cubic $w^2=z^3+Tz+U$ we first show that
	$\Delta_m^p F_g^{H_0}$ is polynomial in $T,U,S,\zeta$, where
	$\Delta_m=-(4T^3+27U^2)/256$. Apply Corollary~\ref{cor:all-mass} on the
	quartic before specializing in Lemma~\ref{lem:h0-rational-transport}.
	The affine chart \eqref{eq:h0-critical-chart} and its propagator shift
	are Laurent polynomials in a sixth root of $\delta$ with polynomial
	coefficients in $T,U,S$. The source invariants scale by $a_c^8,a_c^{12}$,
	so $\Delta_{\rm src}=a_c^{24}\Delta_\delta$. The discriminant of the
	product $(1-\delta \xi)(\xi^3+T\xi+U)$ gives
	$\Delta_\delta=\Delta_m(1+\delta^2T+\delta^3U)^2$. Consequently
	$\Delta_\delta^p\mathscr F_g$ is Laurent polynomial in that same root.
	Its constant term is $\Delta_m^p F_g^{H_0}$ by regularity of both
	factors in the critical chart. This gives polynomiality also in $T$.

	Theorem~\ref{thm:reconstruction} and Proposition~\ref{prop:homog} give
	the numerator weight $12p-5p=7p$ and degree at most $3g-3$ in $S$.
	The Eisenstein expressions of Section~\ref{sec:curves} therefore give
	the quasimodular class of \cite[(4.56)--(4.58)]{IILZ}, with weight
	$14(g-1)$ and common factor proportional to $(\omega^5/\eta^{24})^p$.
	Indeed $z=kX$, $w=-Y/k$, $k^5=4$, puts the IILZ cubic in monic form,
	reversing the differential. The sign drops out at even $p$. With
	consistent fifth roots, $z=E^{-4/5}(Ex+1/12)$, so homogeneity gives
	precisely the $E^{2p}$ factor in \eqref{eq:h0-star-amplitude}.

	For the anomaly put $r=\Omega_m/(2\pi)$ for the monic holomorphic
	period. Then $S=E_2/(12r^2)$, $\partial_{E_2}=(12r^2)^{-1}\partial_S$
	at fixed modular prefactor. Since $\nu=-\oint w\,\dd z/(2\pi\mathrm i)$,
	$\partial_U\nu=\mathrm i r/2$ at fixed $T$, so
	$\partial_\nu=-(2\mathrm i/r)D$ and $\partial_\nu^2=-4r^{-2}(D-D\log\Omega_m)D$.
	Substituting into \eqref{eq:hae2}--\eqref{eq:hae} with $c_\lambda=2$
	gives the factor $-1/24$ of \cite[(5.1)]{IILZ}. The seed
	\eqref{eq:seed} is the Coulomb derivative of
	$-\tfrac12\log\Omega_m-b\log\Delta_m/24$, as in their (5.34).
	It remains to compare the polar data. Put
	$\widehat B_j=(1-2^{1-j})\Bern_j/j!$, as in \cite[(5.36)]{IILZ}.
	The Bernoulli generating function at $1/2$ gives
	$z/(2\sinh(z/2))=-\sum_{j\ge0}\widehat B_{2j}z^{2j}$, including
	$\widehat B_0=-1$. Multiplying the series at $z=Bw,w/B$ gives
	\[
		b_g=-(2g-3)!\sum_{j=0}^g
		\widehat B_{2j}\widehat B_{2g-2j} B^{2g-4j}
		=\kappa_g^{(B)} .
	\]
	The signed monic action is the IILZ filling since $w\,\dd z=-Y\,\dd X$.
	At either node the discriminant has a simple zero and the vanishing
	period of $\dd X/Y$ is nonzero. Thus $q\sim\Delta/(1728g_2^3)$ and
	$\nu$ are both local coordinates in that node's frame. The full gap
	gives $\nu^p F_g=\kappa_g^{(B)}+O(q^p)$ at fixed $t$. This implies
	the weak gap (5.35), since $\dim M_{14(g-1)}<p$ by (5.16) there.
	Uniqueness in this polynomial class
	\cite[Thm.~5.6]{IILZ} proves the claim.
\end{proof}

\subsection{The two lower genera}
\begin{lemma}[Normalization at fixed filling in genera zero and one]\label{lem:h0-pi-low}
	In \eqref{eq:h0-pi-cubic}, the planar logarithm of the block with its
	classical and Barnes factors is $F_0$. At order $h^0$ their logarithm
	is $F_1^{(B)}+(b-1)\log h/10$ up to an additive constant depending only on $B$.
\end{lemma}
\begin{proof}
	Write $\Pi_\vee=\oint_{\gamma^\vee}Y\,\dd X$. Equation (4.40) of
	\cite{IILZ} reads $F_0=tu/5+\nu\Pi_\vee/2$. Their period formula (4.42)
	and the Legendre relation give $\nu\omega_\vee-\omega\Pi_\vee/(2\pi\mathrm i)=-4t/5$.
	Using $\partial_u\nu=\omega/(4\pi\mathrm i)$ and
	$\partial_u\Pi_\vee=\omega_\vee/2$ yields $\partial_\nu F_0=\Pi_\vee$.
	The weights of $t,\nu,F_0$ are $4,5,10$. Thus
	$4t(\partial_t F_0)_\nu=10F_0-5\nu\Pi_\vee=2tu$.
	From \eqref{eq:h0-pi-cubic}, $t_E=-8t/(5E)$ at fixed $A=-\nu$, so
	\[
		30E^3\partial_E F_0=H+\frac1{864E^2},\qquad
		30E^3\partial_E P_{\rm cl}=A+\frac1{864E^2}.
	\]
	Their difference is the planar part of the native scalar flow
	$H_h-A=30h^2E^3\partial_E\log\mathcal F$ of Section~\ref{sec:h0-calibration}.
	The flow leaves an arbitrary function of $\nu$, not just a
	numerical constant. Its value is fixed by the lifted dual period:
	on the logarithm branch of \cite[(4.70a)]{IILZ},
	\[
		F_0-P_{\rm cl}=\frac{\nu^2}{2}\log\frac{\nu}{48\mathrm i s}
		-\frac{3\nu^2}{4}+O(s^{-1}).
	\]
	The regular block starts with one, so its regular logarithm has zero
	$E$-constant. The block power contributes $\nu^2\log(\sqrt h E)$ to
	the planar coefficient; Barnes contributes
	$\tfrac12\nu^2\log(\nu/h)-\tfrac34\nu^2$ by \cite[(5.44)]{IILZ}.
	The $\log h$ terms cancel. Since $E^2=(48\mathrm i s)^{-1}$,
	the constant in inverse time agrees as a function of $\nu$.
	Changing the lift by $\gamma^\vee\mapsto\gamma^\vee+j\gamma$
	would change that function by $\pi\mathrm i j\nu^2$, without
	changing the nome or the flow.

	For genus one let $\langle f\rangle=\oint_\gamma f\,\dd x/y_E\,/\!\oint_\gamma\dd x/y_E$,
	$M=\langle x\rangle$, $I_j=\langle x^j/P\rangle$ and $\rho=EM/2$.
	Write $P'=\partial_xP$ and $\lambda^2=b-2$.
	The order-$h$ current in \eqref{eq:h0-common-ward} is
	$P_1=-\lambda P'/(4P)$: the compact contour encloses two zeros of
	$P$, so its normalized period is $-\lambda/2$, as required by the
	zero mode $A-\lambda h/2$ of Appendix~\ref{sec:h0-connected-support}.
	With $a=x-z$, the planar cylinder after direct subtraction is
	\[
		W(x,z)=\frac{P(z)+P'(z)a/2+(Ez/2-\rho)a^2-y_E(x)y_E(z)}
		{2y_E(x)y_E(z)a^2}.
	\]
	Indeed $2y_E(x)W=-\partial_z[(y_E(x)-y_E(z))/a]+(Ez/2-\rho)/y_E(z)$,
	the planar Ward equation with one spectator. The polynomial part of the
	numerator divided by $a^2$ equals $Ex/2-\rho-y_E(x)\partial_x(y_E(x)/a)$.
	The derivative and the bare double pole are exact in the $x$-period.
	What remains must integrate to zero, since the connected insertion of
	the scalar zero mode vanishes. Thus $\langle Ex/2-\rho\rangle=0$,
	fixing $\rho=EM/2$. On the diagonal the cylinder is
	$(Ex/2-\rho-P''/4)/(2P)+(P')^2/(16P^2)$.

	The order-$h^2$ current has zero compact period. Its constant accessory
	is therefore $H_2=\langle P_1^2+\lambda P_1'+W(x,x)\rangle$.
	In this average the coefficients of $P''/P$ and $(P')^2/P^2$ are
	$-\lambda^2/4-1/8$ and $(5\lambda^2+1)/16$. Integrating
	$\dd(P'/P^{3/2})$ replaces the second average by $2/3$ of the first:
	the combined coefficient is $-(\lambda^2+2)/24=-b/24$. Hence
	\begin{equation}\label{eq:h0-pi-one-accessory}
		H_2=\frac E4(I_1-MI_0)-\frac b{24}(6EI_1+I_0/2).
	\end{equation}
	Differentiate at fixed $A$. Integrating $\dd y_E$ and $\dd(xy_E)$ gives
	$H_E=-\langle x^3\rangle=2H/(5E)-M/(30E^2)$. Thus
	\[
		\partial_E\log\omega=\frac{2}{5E}-\frac{I_3+H_E I_0}{2},\qquad
		\partial_E\log\Delta=\frac{(\partial_E+H_E\partial_H)d}{d}-\frac{14}{5E}.
	\]
	To evaluate the moments, integrate $\dd(x^j/y_E)$ for $j=0,1,2$ and use
	$P/P=1$, $xP/P=x$. The resulting five linear equations are
	\begin{gather*}
		3EI_2+I_1/2=0,\qquad 3EI_3+I_2/2=2,\qquad 3EI_4+I_3/2=4M,\\
		EI_{j+3}+I_{j+2}/4+HI_j=\langle x^j\rangle,\qquad j=0,1 .
	\end{gather*}
	With $J=1+432E^2H$ they give $I_0=2E(72EH-M)/(HJ)$,
	$I_1=-24E(6EM+1)/J$, and $I_3=4(72EH-M)/J$. The two logarithmic
	derivatives reduce separately:
	\[
		(\partial_E\log\omega)_A=-\frac{I_1-MI_0}{60E^2},\qquad
		(\partial_E\log\Delta)_A=\frac{6EI_1+I_0/2}{30E^3}.
	\]
	Comparing with \eqref{eq:h0-pi-one-accessory} now gives
	\[
		H_2=30E^3\partial_E\left(-\tfrac12\log\omega-\tfrac b{24}\log\Delta\right)_A
		=30E^3(\partial_E F_1^{(B)})_A .
	\]
	Finally $\omega\sim\mathrm{const}\,E^{2/5}$ and
	$\Delta\sim\mathrm{const}\,\nu E^{-14/5}$. Thus $F_1^{(B)}$ begins with
	$\alpha_c\log E-(b/24)\log\nu+\mathrm{const}(B)$, where
	$\alpha_c=(19-7c)/360=(7b-12)/60$. The block power supplies
	$\alpha_c\log(\sqrt h E)$ and Barnes supplies $-(b/24)\log(\nu/h)$.
	Again the regular logarithm has zero constant. In particular the
	Barnes logarithm fixes the entire $\nu$-dependent integration
	function: its $-(b/24)\log\nu$ is the discriminant contribution
	on the same branch. The two $\log h$ terms \emph{add}, leaving
	$(\alpha_c/2+b/24)\log h=(b-1)\log h/10$. Only the additive
	constant depending on $B$ remains free.
\end{proof}

\subsection{The even and odd Fourier equations}
Work in the unscaled variables of Corollary~\ref{cor:h0-iilz-pi}. For a
unit regular series $R(s,\vblk)$ define $f_\vblk=K(s,\vblk)R(s,\vblk)$ with
\[
	K(s,\vblk)=(2\pi)^{-\vblk/2}G(1+\vblk)(48\mathrm i s)^{-\vblk^2/2-1/60}
	\exp(s^2/45+4\mathrm i \vblk s/5).
\]
The double-gamma identity at equal periods gives $C^{(1)}(\vblk)=(2\pi)^{-\vblk/2}G(1+\vblk)$ in
the centred convention. Thus $K$ is the leading factor of
\cite[(2.23)--(2.24)]{IILZ} up to a numerical constant.
Let $D_t$ be Hirota's derivative and write
\[
	\gamma_t=-5\,24^{1/5}/4,\qquad \partial_t=\gamma_t s^{1/5}\partial_s,\qquad
	\mathcal H_{uw}=\frac{(D_t^4+2t)f_u\cdot f_w}{\gamma_t^4 s^{4/5}f_uf_w}.
\]
If $q_{\rm PI}=-\partial_t^2\log\tau$, its Painlev\'e equation
$q_{\rm PI}''=6q_{\rm PI}^2+t$ is equivalent to
$(D_t^4+2t)\tau\cdot\tau=0$.

\begin{lemma}[The two Fourier equations at fixed momentum]\label{lem:h0-pi-fourier}
	The regular self-dual block and the series $\mathcal Z$ of
	\cite[(2.25)]{IILZ} each obey
	\begin{equation}\label{eq:h0-pi-fourier}
		\sum_{n\ge0} c_{mn}
		\frac{f_{\vblk-n}f_{\vblk+m+n}}{f_\vblk f_{\vblk+m}}\,\mathcal H_{\vblk-n,\vblk+m+n}=0,
		\qquad m=0,1 ,
	\end{equation}
	where $c_{00}=1$ and $c_{mn}=2$ otherwise. The ratios are formed at
	generic $\vblk$ and have polynomial coefficients after the common factors
	are cancelled.
\end{lemma}
\begin{proof}
	For the formal PI series, take a Fourier coefficient in its tau equation
	using \cite[(2.22)--(2.25)]{IILZ}. Translating $\vblk$ reduces any total
	Fourier index to $m=0$ or $1$. Pairing the two terms with arguments
	$\vblk-n,\vblk+m+n$ gives precisely \eqref{eq:h0-pi-fourier}.

	\emph{Start on a smooth fibre.} In Iwaki's formal tau-function theorem
	\cite[Rem.~4.1, Thm.~4.3]{IwakiPI} the summands are the
	topological-recursion partition functions at fillings $\nu_0+jh$.
	Differentiate in $t_0$ at fixed $\nu_0$ and Fourier parameter before
	extracting the Fourier coefficient: the period in the theta phase
	also depends on $t_0$. Equivalently differentiate the shifted
	partition functions themselves, not only their regular factors.
	After differentiation, absorb the phase linear in the shift into
	the Fourier coordinate and remove the common unshifted exponential.
	For each of the time derivatives of orders zero through four, Taylor
	expansion in $jh$ leaves, at each fixed Laurent order in $h$, a
	polynomial in $j$ times the quadratic theta weight. On the projection
	circle these terms are bounded by $C(1+|j|)^N e^{-c_0j^2}$ for some
	$c_0>0$ since $\operatorname{Im}\tau>0$. The five series have a
	common finite lower order, so each convolution is absolutely summable
	coefficientwise. We project first and only then divide by the central pair.
	The self-dual anomaly solution is this topological-recursion solution
	by \cite[Thms.~5.1--5.2]{IILZ}.

	The projected equation still holds at fixed filling. To read it
	at fixed block momentum we must bound the shifts that can contribute
	to each inverse-time coefficient. Put $t=h^{-4/5}t_0$, $s=s_0/h$ and
	$\vblk=\nu_0/h$. Then $h^4D_{t_0}^4+2t_0=h^{4/5}(D_t^4+2t)$, and the
	scalar in \eqref{eq:h0-pi-partition} cancels in the normalized
	Fourier equation: it is independent of both time and filling.
	A time-independent factor depending on the filling could change
	the weight of a shifted pair.

	\emph{Order of a single pair at the cusp.} Put $x=1/s_0$ and keep
	$\nu_0$ generic. For a fixed pair set $d=n(n+m)$. Iterating
	$G(z+1)=\Gamma(z)G(z)$ gives
	\begin{equation}\label{eq:h0-pi-barnes-shift}
		\frac{K(s,\vblk-n)K(s,\vblk+m+n)}{K(s,\vblk)K(s,\vblk+m)}
		=(48\mathrm i s)^{-d}
		\prod_{j=1}^{n}\prod_{r=0}^{m+2j-2}(\vblk+1-j+r).
	\end{equation}
	After $\vblk=\nu_0/h$, $s^{-1}=hx$, the ratio is $(x/(48\mathrm i))^d$
	times the product of the $d$ factors $\nu_0+h(1-j+r)$.
	The finite shift identity holds also for the Stirling series at
	generic $\nu_0$; it does not require an estimate uniform in $n$.
	Write $\log R=\sum_{k\ge1}r_k(\vblk)s^{-k}$.
	The block coefficients are polynomial by Proposition~\ref{prop:h0-state},
	and $\deg r_k\le k+2$ by the connected degree bound of
	Proposition~\ref{prop:h0-inserted-filtration}.
	In the paired logarithm of the regular factors the highest two powers
	cancel: the pairs contain the same number of terms and have the same
	sum of shifts. Its coefficient at $s^{-k}$ therefore has degree at most
	$k$. Consequently the regular ratio is a unit in the joint power
	series ring $\mathcal R=\C(\nu_0)[[h,x]]$.

	The four time derivatives need a separate bound: order $s^0$ alone
	does not control powers of $h$. In the jets $J_j$ of
	\eqref{eq:h0-pi-hirota} below, $r_k s^{-k}$ contributes a multiple of
	$r_k s^{-k-j}$. For $j\ge2$, $\deg r_k\le k+2$ suffices; for $j=1$
	only the difference of two shifts occurs, of degree at most $k+1$.
	For $\log K$, the growing $2s/45$ cancels from this first difference;
	the other first-jet terms are a constant times the shift difference
	and a difference of quadratics divided by $s$. The higher jets of
	$\log K$ are in $\mathcal R$ by the same differentiation rule.
	Thus the normalized Hirota factor belongs to $\mathcal R$ and the
	entire pair belongs to $x^d\mathcal R$.

	\emph{Taking a coefficient of the smooth equation.}
	On the elliptic side, after division by the central pair, the leading
	theta weight is $\exp(d\partial_{\nu_0}^2F_0)=q_{\rm nome}^d$, since
	$\partial_{\nu_0}F_0=\Pi_\vee$ and
	$\partial_{\nu_0}\Pi_\vee=2\pi\mathrm i\omega_\vee/\omega$.
	After this weight is removed the shift exponential starts with one
	and its exponent has positive $h$-order \cite[(4.2)]{IwakiPI}.
	For clarity, let $Z(t_0,\nu_0;h)$ denote the smooth partition
	function. Under the rescaling above, the normalized $j$th log jet
	at shift $a$ is
	\[
		J_j(\vblk+a)=\frac{h^j}{(\gamma_t s_0^{1/5})^j}\,
		\partial_{t_0}^{\,j}\log Z(t_0,\nu_0+ah;h).
	\]
	The planar term starts at $h^{j-2}$ for $j\ge2$. For $j=1$
	only a difference occurs, so the Taylor difference in filling
	provides the missing factor of $h$. At any fixed $h$-order
	these jets and the ratio after removal of the theta weight
	therefore involve only finitely many derivatives of the smooth
	free energies. Their shift coefficients are polynomials in $n$.
	It is the resulting cusp coefficients, not $F_0$
	and $F_1$ themselves, that have bounded poles. The planar $\log x$
	term is quadratic in $\nu_0$: the linear shift cancels between the
	pairs, the quadratic shift is already in $q_{\rm nome}^d$, and higher
	filling derivatives kill it. The one-loop $\log x$ term is independent
	of $\nu_0$ and cancels in the ratio. Time derivatives at fixed $\nu_0$
	differentiate these logs. The remaining germs are meromorphic on the
	chosen root chart by the period and modular formulas above.
	Thus one pole-order bound $M$ works for the finite list, independently
	of $n$. Multiply this fixed-$h$ coefficient by $x^M$. On a small
	closed cusp disc where $|q_{\rm nome}|\le r<1$, the resulting
	holomorphic summands are bounded by $C(1+|n|)^N r^{n(n+m)}$
	with $C,N$ independent of $n$. Normal convergence permits termwise
	Taylor extraction. Since $q_{\rm nome}$ has a simple zero in $x$,
	only $d\le k+M$ can enter the original $x^k$ coefficient.
	The joint-ring calculation above
	gives the sharper bound
	$n(n+m)\le k$ for any contribution to $[h^a x^k]$.
	Thus both rows vanish in $\mathcal R$. Finally
	$s^{-k}P(\vblk)\mapsto s_0^{-k}h^kP(\nu_0/h)$ is injective on polynomial
	coefficients. This gives \eqref{eq:h0-pi-fourier} in the unscaled variables.
\end{proof}
To extract the first difference of two regular series, put
$J_j(u)=(\gamma_t s^{1/5})^{-j}\partial_t^j\log f_u$. Then
$J_1=\partial_s\log f_u$ and $J_{j+1}=(\partial_s+j/(5s))J_j$.
For arguments $u,w$ write $X,Z$ for the differences of $J_1,J_3$ and
$Y,W$ for the sums of $J_2,J_4$. Hirota differentiation gives
\begin{equation}\label{eq:h0-pi-hirota}
	\mathcal H_{uw}=X^4+6X^2Y+3Y^2+4XZ+W-64/1875.
\end{equation}
Here $X=4\mathrm i(u-w)/5+O(s^{-1})$, $Y=8/75+O(s^{-1})$, and $Z,W$
have zero constant terms. In the central odd pair $u=\vblk$, $w=\vblk+1$,
the leading polynomial in $X$ has a simple root:
\begin{equation}\label{eq:h0-pi-simple-root}
	p(X)=X^4+16X^2/25,\qquad X_0=-4\mathrm i/5,\qquad p'(X_0)=128\mathrm i/125.
\end{equation}
A first change $P(\vblk)s^{-k}$ in $\log R$ changes $X$ by
$k[P(\vblk+1)-P(\vblk)]s^{-k-1}$ at leading order. Changes in $Y,Z,W$
enter one order later or beyond. Every other odd pair starts at
$s^{-n(n+1)}$ with $n\ge1$, so its change is $O(s^{-k-2})$.
This proves the difference formula used in Corollary~\ref{cor:h0-iilz-pi}.
For the even equation at $\vblk=0$, the factor $\vblk$ in
\eqref{eq:h0-pi-barnes-shift} removes all $n\ge1$.

\paragraph{A finite check.}
At $s^{-1}$ in the even row the central term $3Y^2$ contributes
$128\mathrm i \vblk/625$. The first shifted pair contributes
$2[\vblk/(48\mathrm i)]p(-8\mathrm i/5)=-128\mathrm i \vblk/625$.
More generally the three coefficients \cite[(2.26a)--(2.26c)]{IILZ}
determine both rows through $s^{-4}$. For $n=0$ the normalized product
ratio is one in both rows, so the unknown fourth log coefficient enters
only through derivatives, at $s^{-5}$ or later. For $n>0$ the factor
$s^{-n(n+m)}$ delays even the undifferentiated coefficient. At $s^{-k}$ the
momentum degree is at most $k$ by the shift cancellations above, so
five distinct momenta suffice for this finite check. The all-order
identity follows from the differentiated smooth equation.

\end{document}